\documentclass[12pt,a4paper]{article}
\usepackage{tgheros}
\usepackage{amsmath,amssymb,amsthm}
\usepackage[margin=2.4cm]{geometry}
\usepackage{array}
\usepackage{float}
\usepackage{longtable}
\usepackage[colorlinks=true,linkcolor=blue,citecolor=blue,urlcolor=blue]{hyperref}

\newtheorem{theorem}{Theorem}[section]
\newtheorem{proposition}[theorem]{Proposition}
\newtheorem{lemma}[theorem]{Lemma}

\theoremstyle{definition}

\theoremstyle{remark}
\newtheorem{remark}[theorem]{Remark}

\newcommand{\F}{\mathbb{F}}
\newcommand{\Tr}{\operatorname{Tr}}
\newcommand{\tr}{\operatorname{tr}}
\newcommand{\PG}{\mathrm{PG}}
\newcommand{\wt}{\operatorname{wt}}
\newcommand{\rk}{\operatorname{rank}}
\newcommand{\col}{\operatorname{col}}
\newcommand{\Alt}{\operatorname{Alt}}
\newcommand{\GL}{\mathrm{GL}}
\newcommand{\qc}[4]{[\![#1,#2,#3]\!]_{#4}}

\title{Quantum MDS codes with  $d>q+1$}
\author{ Gary McGuire\\ \, \\
School of Mathematics and Statistics\\
University College Dublin\\
Ireland}

\date{}

\begin{document}
\baselineskip17pt

\maketitle

\vskip.7in

\begin{abstract}
Let $q=p^h$ be a prime power and $N=(q^2-1)/(p+1)$. We give a construction of pure quantum MDS
stabilizer codes over $\F_q$ which can have minimum distance up to $N+2$.
The construction provides infinitely many quantum MDS codes with $d>q+1$, whereas up to now
only five sporadic examples were known.
The proof exploits the fact that the stabilizers do not need to be $\F_q$-linear, they are only required to be $\F_p$-linear.
We include tables of code parameters for small $q$ and $n$, which include many MDS parameters not previously known.
\end{abstract}

\newpage

\tableofcontents

\newpage

\section{Introduction}

The quantum Singleton bound for a quantum  $[\![n,\kappa,d]\!]_q$ code states that  $n+2\ge \kappa +2d$
\cite{Rains99,KKKS06}. Codes attaining the Singleton bound are called quantum MDS (QMDS) codes. 
Almost all known QMDS
codes come from the Hermitian construction, using Hermitian self-orthogonal $\F_{q^2}$-linear codes, which are usually generalised
Reed--Solomon (GRS) codes \cite{GBR04,GR15,Ball21,BV22}. Ball \cite{Ball21} proved that no GRS code containing
its Hermitian dual gives $d> q+1$, and only five sporadic QMDS codes with $d> q+1$ and $n>q+1$ are known
(the hexacode $\qc{6}{0}{4}{2}$, Glynn's $\qc{10}{0}{6}{3}$, Ball's $\qc{18}{0}{10}{5}$, $\qc{18}{0}{10}{7}$,
$\qc{14}{0}{8}{5}$).
In this article we construct infinitely many QMDS codes with $d> q+1$ and $n>q+1$.
Here is the main theorem.

\begin{theorem}\label{thm:main}
Let $p$ be a prime, $h\ge1$, $q=p^h$ and $N=(q^2-1)/(p+1)$. There exist pure QMDS stabilizer
codes over $\F_q$ with the following parameters.
\begin{enumerate}
\item[(a)] $\qc{q^2}{q^2-2k}{k+1}{q}$ for every $1\le k\le N$,
\item[(b)] $\qc{q^2-s}{q^2-s-2k}{k+1}{q}$ for all $s\ge0$, $k\ge1$ with $s+k\le N$,
\item[(c)] $\qc{q^2+1}{q^2+1-2k}{k+1}{q}$ for every $1\le k\le N+1$ with $k\ne N$.
\end{enumerate}
More generally, let $V\subseteq\F_{q^2}$ be an $\F_p$-subspace with $|V|=p^m$, $1\le m\le 2h$. Then there exist QMDS codes with
parameters
\begin{enumerate}
\item[(d)] $\qc{p^m-s}{p^m-s-2k}{k+1}{q}$ for all $s\ge0$, $k\ge1$ with $(p+1)(s+k-1)\le p^m-2$,
\item[(e)] 
$\qc{p^m+1}{p^m+1-2k}{k+1}{q}$ for every even $m$, $1\le k\le N_m+1$, $N_m=(p^m-1)/(p+1)$, where $k=N_m$ is excluded if $V=\F_{q^2}$.
\end{enumerate}
\end{theorem}

Parts (a) to (c) are the case $V=\F_{q^2}$ ($m=2h$). For $h=1$, $N=q-1$ and the theorem gives the classical family $\qc{q^2}{q^2-2k}{k+1}{q}$, $k\le q-1$
\cite{GBR04}, its shortenings, and $\qc{q^2+1}{q^2+1-2k}{k+1}{q}$ for $k\le q$, $k\ne q-1$, 
which is exactly the range of \cite{Ball21}. For $h\ge2$ the distance $N+2$ exceeds $q+1$. For example, $q=4$  gives
$\qc{16}{6}{6}{4}$ and $\qc{17}{5}{7}{4}$ codes.  


The starting point of this paper is the following observation. A stabilizer over $\F_q$ needs only
to be a subgroup, i.e.\ an $\F_p$-subspace, of $\F_q^{2n}$. One may therefore take a classical code over $\F_{q^2}$
and map each of its coordinates from $\F_{q^2}$ to $\F_q^2$ by a bijection that is $\F_p$-linear, but not necessarily
$\F_q$-linear. We do this with Reed--Solomon codes. The stabilizers of this paper are the codes
\[
S=\big\{\big(\sigma_t(f(t))\big)_{t\in I}:\ f\in\F_{q^2}[x],\ \deg f<k\big\},\qquad I\subseteq\F_{q^2}\cup\{\infty\},
\]
where $\sigma_t\colon\F_{q^2}\to\F_q^2$ is an $\F_p$-linear bijection that carries the alternating form
$\Omega_{\beta_t}(x,y)=\Tr_{q^2/p}\big(\beta_t(xy^p-x^py)\big)$ on $\F_{q^2}$ to the symplectic form of $\F_q^2$
(see Section~\ref{sec:forms}). Such a map $\sigma_t$ exists if and only if $\beta_t$ is nonzero and not a $(p+1)$-th
power (see Lemmas~\ref{lem:omega} and~\ref{lem:isometry}). The code $S$ is self-orthogonal if certain power sums
$\sum_t\beta_tt^e$ vanish (see Lemma~\ref{lem:sum}). Every $k$ coordinates of $S$ form an information set, because
$S$ is a Reed--Solomon code up to the maps $\sigma_t$ (see Proposition~\ref{prop:code}). The proof of
Theorem~\ref{thm:main} then consists in choosing the coefficients $\beta_t$ (see Section~\ref{sec:construction} for the proof).

Behind this construction there is a general description of additive stabilizer codes
given in Section~\ref{sec:dictionary}. Self-orthogonality of an $\F_p$-subspace is a
condition on a tuple of alternating $\F_p$-bilinear forms, one per coordinate (see Lemma~\ref{lem:blocks}), and the
coordinates themselves are the elements of a partial spread of
$\F_p^{2hk}$ (see Theorem~\ref{thm:dictionary}). For an
$\F_q$-linear stabilizer the form on a coordinate is unique up to scalars; for an $\F_p$-linear stabilizer any
nondegenerate alternating form on a $2h$-dimensional space may be used. 
For $h\ge2$ and $k\ge2$ these codes are not equivalent to $\F_q$-linear codes, unless they are
constructed from a subspace $V=c\,\F_{p^2}$, in which case $d\le p+1$ (see Proposition~\ref{prop:linear}).

In Section~\ref{sec:tables} we give tables of code parameters for small $q$ and $n$, and we identify in a separate table the new codes for $q=4$ and $q=8$.
In Section \ref{sec:verification} we provide proof of correctness, and magma code to compute  examples where the user only needs to  input code parameters. The proofs are verified in Lean.

Section \ref{sec:other} contains Theorem \ref{thm:other}, which gives a simple necessary condition for a quantum MDS code to satisfy the hypotheses of  Proposition~\ref{prop:code}. Theorem \ref{thm:main} can be seen as a case of this, where we can guarantee that this necessary condition (a certain polynomial must exist) is satisfied. This section also has tables of codes that can be found using Theorem \ref{thm:other}. They contain codes that cannot be found with Theorem \ref{thm:main}.

Section \ref{sec:q48all}
unites all the tables so far, for $q=4$ and $q=8$. All codes found in this article are listed, and a comparison with codetables.
In the last section we tabulate all codes that this article finds for $q=9$.

\section{Stabilizer codes over $\F_q$ as $\F_p$-linear codes}\label{sec:prelim}

Throughout, $p$ is a prime, $q=p^h$, $\tr=\Tr_{q/p}$, and $\zeta$ is a primitive $p$-th root of unity in
$\mathbb{C}$. 
We summarize here the setup as given in \cite{KKKS06}.
On $\mathbb{C}^q$ with basis $\{\lvert v\rangle:v\in\F_q\}$ let $X(a)\lvert v\rangle=\lvert v+a\rangle$
and $Z(b)\lvert v\rangle=\zeta^{\tr(bv)}\lvert v\rangle$, so $Z(b)X(a)=\zeta^{\tr(ab)}X(a)Z(b)$. The operators
$X(x_1)Z(z_1)\otimes\cdots\otimes X(x_n)Z(z_n)$, $(x|z)\in\F_q^{2n}$, span the $n$-qudit Pauli group up to
phases, and two of them commute if and only if
\begin{equation}\label{eq:form}
B\big((x|z),(x'|z')\big):=\tr\Big(\sum_{i=1}^n(x_iz'_i-z_ix'_i)\Big)=0 .
\end{equation}
$B$ is a nondegenerate alternating $\F_p$-bilinear form on $\F_q^{2n}$, called the trace-symplectic form. A
stabilizer code is given by an $\F_p$-subspace $S\subseteq\F_q^{2n}$ with $S\subseteq S^\perp$ \cite{KKKS06}.
The code space has dimension $q^n/|S|$, so the code is an $[\![n,\kappa]\!]_q$ code iff
$\dim_{\F_p}S=h(n-\kappa)$. Identifying $\F_q^2$ with $\F_{q^2}$ coordinatewise, $S$ is an additive code of length
$n$ over $\F_{q^2}$, the ``classical code'' of the quantum code. The (symplectic) weight of $(x|z)$ is the number of $i$ with
$(x_i,z_i)\ne(0,0)$, the minimum distance is $d=\min\{\wt(v):v\in S^\perp\setminus S\}$, 
and the code is pure if all nonzero elements of $S$ have weight $\ge d$. It is
$\F_q$-linear if $S$ is an $\F_q$-subspace.

The stabilizer formalism uses only the addition of $\F_q$, and does not use its multiplication. This is why stabilizers are
$\F_p$-subspaces, and it is the starting point of this paper. We recall some more of the setup \cite{KKKS06}.
\begin{enumerate}
\item[(i)] \emph{Modulo phases the error group is an elementary abelian $p$-group.} Since $X(a)X(a')=X(a+a')$,
$Z(b)Z(b')=Z(b+b')$ and $Z(b)X(a)=\zeta^{\tr(ab)}X(a)Z(b)$, the product of the operators labelled by $(x|z)$ and
$(x'|z')$ is, up to a power of $\zeta$, the operator labelled by $(x+x'|z+z')$. So modulo phases the Pauli group is
the additive group $(\F_q^{2n},+)$, of order $p^{2hn}$, in which every element has order dividing $p$.
\item[(ii)] \emph{A stabilizer is a subgroup, and the subgroups of $(\F_q^{2n},+)$ are exactly its
$\F_p$-subspaces.} A stabilizer code is the common $+1$ eigenspace of an abelian subgroup $G$ of the Pauli group that
contains no scalar other than the identity, and $S$ is the image of $G$ in $\F_q^{2n}$. A subgroup is closed under
$v\mapsto mv=v+\dots+v$ for integers $m$, that is, under multiplication by $\F_p$, and under nothing more. Products
of powers of generators of $G$ have as labels the $\F_p$-linear combinations of the labels of the generators. 
\item[(iii)] \emph{Example.} Let $q=4$, $\F_4=\{0,1,\omega,\omega^2\}$, and $n=1$. The operators $X(1)$ and $Z(1)$
commute, because $\tr(1)=1+1=0$, and they generate a stabilizer with $S=\{(0|0),(1|0),(0|1),(1|1)\}$. This is an
$\F_2$-subspace with $\dim_{\F_2}S=2$, so it defines a $[\![1,0]\!]_4$ code, a stabilizer state. It
is not an $\F_4$-subspace, since $(\omega|0)\notin S$: the operator $X(\omega)$ is not in the group. Here $S$ cannot
even be enlarged to a self-orthogonal $\F_4$-subspace, because $X(\omega)$ and $Z(1)$ do not commute
($\tr(\omega)=\omega+\omega^2=1$).
\item[(iv)] \emph{The commutation form is only $\F_p$-bilinear.} The form $B$ takes values in $\F_p$; it is the
trace of the $\F_q$-bilinear symplectic form $\langle(x|z),(x'|z')\rangle_s=\sum_i(x_iz'_i-z_ix'_i)$. For an
$\F_p$-subspace, $S\subseteq S^\perp$ only requires $\tr\langle u,v\rangle_s=0$ for $u,v\in S$, whereas  if $S$ is an
$\F_q$-subspace, then $S\subseteq S^\perp$  requires
$\langle u,v\rangle_s=0$. So an $\F_q$-linear stabilizer has to satisfy a stronger condition.
\end{enumerate}

Stabilizer codes therefore come in three classes of increasing rigidity,
\[
\{\F_p\text{-linear, also called additive}\}\ \supseteq\ \{\F_q\text{-linear}\}\ \supseteq\ \{\F_{q^2}\text{-linear}\},
\]
where in the last class $S$ is an $\F_{q^2}$-subspace after identifying $\F_q^2$ with $\F_{q^2}$ using a suitable
$\F_q$-basis. The last class is the one related to classical coding theory by the Hermitian construction
\cite{KKKS06}, and its members are the Hermitian self-orthogonal $\F_{q^2}$-linear codes.  Among them are the GRS codes, for
which the bound $d\le q+1$ holds \cite{Ball21}.  
The stabilizers of the codes of Theorem~\ref{thm:main} with
$h\ge2$ and $k\ge2$ that were constructed for the tables lie in the first class only: for example the stabilizer of
$\qc{16}{6}{6}{4}$ printed in Section~\ref{sec:verification}
is an $\F_2$-subspace of $\F_4^{32}$ that is not closed under multiplication by $\omega$. This cannot be repaired by
choosing other coordinates: by Proposition~\ref{prop:linear}, these codes are not equivalent to $\F_q$-linear codes,
unless they are constructed from a subspace $V=c\,\F_{p^2}$. This extra freedom is what
allows $d>q+1$.

\paragraph{Coordinates, and the form in one coordinate.} For $u=(x|z)\in\F_q^{2n}$ and $1\le i\le n$ we call the pair
\[
u_i=(x_i,z_i)\in\F_q^2
\]
the \emph{$i$-th coordinate} of $u$. So a vector of $\F_q^{2n}$ has $n$ coordinates, each of which is an element of
$\F_q^2$, and $\wt(u)$ is the number of nonzero coordinates. The form $B$ of \eqref{eq:form} is the sum over the
coordinates of one and the same form on $\F_q^2$:
\begin{equation}\label{eq:Bb}
B(u,v)=\sum_{i=1}^nb(u_i,v_i),\qquad\text{where}\quad b\big((x,z),(x',z')\big)=\tr(xz'-zx') .
\end{equation}
The form $b$ is $\F_p$-bilinear, and it is alternating, since $b\big((x,z),(x,z)\big)=\tr(xz-zx)=0$. It is also
nondegenerate: for every $w\ne0$ in $\F_q^2$ there is $w'\in\F_q^2$ with $b(w,w')\ne0$. To see this, note first that
there is $c\in\F_q$ with $\tr(c)\ne0$, because $\tr(c)=c+c^p+\dots+c^{p^{h-1}}$ is a polynomial in $c$ of degree
$p^{h-1}<q$ and cannot vanish at all $q$ elements of $\F_q$. Now let $w=(x,z)\ne(0,0)$. If $x\ne0$ put $w'=(0,c/x)$,
and if $x=0$ (so that $z\ne0$) put $w'=(-c/z,0)$. In both cases $b(w,w')=\tr(c)\ne0$. It follows that $B$ is
alternating and nondegenerate as well: $B(v,v)=\sum_ib(v_i,v_i)=0$, and if $v\ne0$, say $v_j\ne0$, then $B(v,u)\ne0$
for the vector $u$ with $u_j=w'$, where $b(v_j,w')\ne0$, and $u_i=0$ for $i\ne j$.

Next we shall continue with setting up the structures. 
The next Lemma is essentially in \cite{Rains99} and in \cite{KKKS06}.

\begin{lemma}[information sets]\label{lem:infoset}
Let $k\ge1$ and let $S\subseteq\F_q^{2n}$ be an $\F_p$-subspace with $\dim_{\F_p}S=2hk$ and $S\subseteq S^\perp$.
For a $k$-subset $T$ of coordinates let $\pi_T\colon S\to\F_q^{2k}$ be the restriction to $T$. If $\pi_T$ is
bijective for every $k$-subset $T$, then $S$ is the stabilizer of a pure QMDS code $\qc{n}{n-2k}{k+1}{q}$.
\end{lemma}

\begin{proof}
The hypothesis says that every $k$ coordinates form an information set of $S$: on any $k$ coordinates the entries of
an element of $S$ can be prescribed arbitrarily, and they determine the element. The idea of the proof is that a
vector of $S^\perp$ which is supported on at most $k$ coordinates is then orthogonal to \emph{everything} that is
supported on these coordinates, and so it must be zero (Step~1). After that the parameters are read off (Step~2).

We note that $2hk=\dim_{\F_p}S\le\dim_{\F_p}\F_q^{2n}=2hn$, and that for a $k$-subset $T$ the map $\pi_T$ sends $s\in S$ to
$(s_i)_{i\in T}\in(\F_q^2)^k=\F_q^{2k}$.

\emph{Step 1: a vector $v\in S^\perp$ of weight at most $k$ is zero.} Let $v\in S^\perp$ with $\wt(v)\le k$, and
choose a $k$-subset $T$ of coordinates that contains the support of $v$, so that $v_i=0$ for $i\notin T$. Let $s\in S$.
Then $B(v,s)=0$, because $v\in S^\perp$, and in the sum \eqref{eq:Bb} the terms with $i\notin T$ vanish. Hence
\[
\sum_{i\in T}b(v_i,s_i)=0\qquad\text{for all }s\in S.
\]
The left-hand side involves only the coordinates $(s_i)_{i\in T}=\pi_T(s)$ of $s$ in $T$. Since $\pi_T$ is surjective,
these run through all of $(\F_q^2)^k$ when $s$ runs through $S$. Therefore
\begin{equation}\tag{$\ast$}\label{eq:infoset}
\sum_{i\in T}b(v_i,w_i)=0\qquad\text{for \emph{every} choice of }w_i\in\F_q^2,\ i\in T .
\end{equation}
Now fix $j\in T$ and $w\in\F_q^2$, and choose $w_j=w$ and $w_i=0$ for $i\in T\setminus\{j\}$. Then \eqref{eq:infoset}
reads $b(v_j,w)=0$. This holds for all $w\in\F_q^2$, and $b$ is nondegenerate, so $v_j=0$. As $j\in T$ was arbitrary,
and $v_i=0$ for $i\notin T$ anyway, we get $v=0$.

\emph{Step 2: the parameters.} Put $\kappa=n-2k$. This number is not negative: $B$ is nondegenerate, so
$\dim_{\F_p}S+\dim_{\F_p}S^\perp=2hn$, and $S\subseteq S^\perp$ gives $2\cdot2hk\le2hn$. As $\dim_{\F_p}S=2hk=h(n-\kappa)$,
$S$ is the stabilizer of an $[\![n,n-2k]\!]_q$ code. Its minimum distance $d$ is the smallest weight of a vector in
$S^\perp\setminus S$ (in $S^\perp\setminus\{0\}$ if $\kappa=0$). These are nonzero vectors of $S^\perp$, and by Step~1
every nonzero vector of $S^\perp$ has weight at least $k+1$; hence $d\ge k+1$. On the other hand, the quantum
Singleton bound $n-\kappa\ge2(d-1)$ reads $2k\ge2(d-1)$, that is, $d\le k+1$. So $d=k+1$, the Singleton bound holds
with equality, and the code is a QMDS code $\qc{n}{n-2k}{k+1}{q}$. Finally $S\subseteq S^\perp$, so the nonzero elements
of $S$ also have weight at least $k+1=d$, which means that the code is pure.
\end{proof}


\section{Alternating forms on $\F_{q^2}$ and Reed--Solomon codes}\label{sec:forms}

This section contains the construction. It has three ingredients: Lemma~\ref{lem:omega} says which of the forms
$\Omega_\beta$ on $\F_{q^2}$ are nondegenerate, Lemma~\ref{lem:sum} says when the forms $\Omega_{\beta_t}$, evaluated on
the coordinates of a Reed--Solomon code, sum to zero, and Lemma~\ref{lem:isometry} carries a nondegenerate alternating
form on $\F_{q^2}$ to the symplectic form of $\F_q^2$. Proposition~\ref{prop:code} combines them with
Lemma~\ref{lem:infoset}.

From now on $\Tr$ without a subscript denotes $\Tr_{q^2/p}$, the trace from $\F_{q^2}$ to $\F_p$; recall that $q^2=p^{2h}$. We use two properties of the trace. The first is
\begin{equation}\label{eq:trp}
\Tr(z^p)=\Tr(z)\qquad\text{for all }z\in\F_{q^2},
\end{equation}
 and the second is nondegeneracy:
\begin{equation}\label{eq:duality}
\text{if }a\in\F_{q^2}\text{ and }\Tr(xa)=0\text{ for all }x\in\F_{q^2},\text{ then }a=0 .
\end{equation}
Every $\F_p$-bilinear form
on $\F_{q^2}$ is of the form $(x,y)\mapsto \Tr(xL(y))$ for a unique $\F_p$-linearized polynomial $L$. Moreover every $\F_p$-linear map
$\F_{q^2}\to\F_{q^2}$ can be expressed as a linearized polynomial $\sum_{s=0}^{2h-1}D_sy^{p^s}$ for unique $D_s\in\F_{q^2}$.

The next Lemma has standard trace calculations in its proof, see \cite{LN97} for  properties of the trace.

\begin{lemma}\label{lem:omega}
For $\beta\in\F_{q^2}$ put $\Omega_\beta(x,y)=\Tr\big(\beta(xy^p-x^py)\big)$. Then $\Omega_\beta$ is an alternating
$\F_p$-bilinear form on $\F_{q^2}$, nondegenerate iff $\beta\ne0$ and $\beta\notin(\F_{q^2}^\times)^{p+1}$.
\end{lemma}

\begin{proof}
\emph{Step 1: $\Omega_\beta$ is $\F_p$-bilinear and alternating.} The map $x\mapsto x^p$ is additive and satisfies
$(cx)^p=cx^p$ for $c\in\F_p$, so it is $\F_p$-linear, and so is $\Tr$. Hence $(x,y)\mapsto\Tr(\beta xy^p)$ and
$(x,y)\mapsto\Tr(\beta x^py)$ are $\F_p$-bilinear, and so is their difference $\Omega_\beta$. Moreover
$\Omega_\beta(x,x)=\Tr\big(\beta(x\cdot x^p-x^p\cdot x)\big)=0$ for all $x$, so $\Omega_\beta$ is alternating.

\emph{Step 2: $\Omega_\beta(x,y)=\Tr\big(x\,L(y)\big)$ with $L(y)=\beta y^p-(\beta y)^{q^2/p}$.} Here $q^2/p=p^{2h-1}$. The
first term of $\Omega_\beta$ already has the required shape: $\Tr(\beta xy^p)=\Tr(x\cdot\beta y^p)$. For the second
term we use that $\Tr(z)=\Tr(z^p)$. Applying this $2h-1$ times to $z=\beta x^py$, and using
$x^{p^{2h}}=x^{q^2}=x$,
\[
\Tr(\beta x^py)=\Tr\big((\beta x^py)^{p^{2h-1}}\big)=\Tr\big(\beta^{p^{2h-1}}\,x^{p^{2h}}\,y^{p^{2h-1}}\big)
=\Tr\big(x\,(\beta y)^{q^2/p}\big).
\]
Subtracting the two terms gives $\Omega_\beta(x,y)=\Tr\big(x\,L(y)\big)$. The map $L\colon\F_{q^2}\to\F_{q^2}$ is
$\F_p$-linear.

\emph{Step 3: $\Omega_\beta$ is nondegenerate if and only if $\ker L=0$.} The radical of $\Omega_\beta$ consists of the
$y$ with $\Omega_\beta(x,y)=0$ for all $x$, that is, with $\Tr\big(x\,L(y)\big)=0$ for all $x$. By trace nondegeneracy this
holds if and only if $L(y)=0$. So the radical of $\Omega_\beta$ is $\ker L$, and $\Omega_\beta$ is nondegenerate if
and only if $\ker L=0$.

\emph{Step 4: the kernel of $L$.} If $\beta=0$, then $L=0$ and $\Omega_\beta=0$ is degenerate. Let $\beta\ne0$. Since
$z\mapsto z^p$ is injective, $L(y)=0$ is equivalent to $L(y)^p=0$, and
\[
L(y)^p=\beta^py^{p^2}-(\beta y)^{p^{2h}}=\beta^py^{p^2}-\beta y .
\]
So $\ker L=\{y\in\F_{q^2}:\beta^py^{p^2}=\beta y\}$, and a nonzero $y$ lies in $\ker L$ if and only if
$y^{p^2-1}=\beta^{1-p}$. Therefore
\[
\Omega_\beta\text{ is degenerate}\iff\beta^{1-p}\text{ is a }(p^2-1)\text{-th power in }\F_{q^2}^\times .
\]

\emph{Step 5: the condition on $\beta$.} Let $g$ be a generator of the cyclic group $\F_{q^2}^\times$, which has order
$q^2-1=p^{2h}-1$. If $r$ divides $q^2-1$, then $g^a$ is an $r$-th power if and only if $r$ divides $a$ (indeed
$g^a=(g^c)^r$ means $a\equiv cr \pmod{q^2-1}$, and such a $c$ exists if and only if $r\mid a$). Both $p^2-1$ and $p+1$
divide $q^2-1$. Write $\beta=g^b$. Then $\beta^{1-p}=g^{-(p-1)b}$, and
\[
\beta^{1-p}\text{ is a }(p^2-1)\text{-th power}\iff(p^2-1)\mid(p-1)b\iff(p+1)\mid b\iff\beta\in(\F_{q^2}^\times)^{p+1}.
\]
Together with Step 4: for $\beta\ne0$ the form $\Omega_\beta$ is degenerate if and only if $\beta$ is a $(p+1)$-th
power. This proves the lemma. 
\end{proof}

\subsection{Polynomials of degree less than $k$.} 

Let $k\ge1$ and let
\[
\mathcal P_k=\{f\in\F_{q^2}[x]:\deg f<k\},
\]
a vector space of dimension $k$ over $\F_{q^2}$ and of dimension $2hk$ over $\F_p$. A polynomial
$f=\sum_{i=0}^{k-1}f_ix^i\in\mathcal P_k$ has a value $f(t)$ at every $t\in\F_{q^2}$. In addition we define its value
at the symbol $\infty$ to be its coefficient of $x^{k-1}$:
\[
f(\infty)=f_{k-1}.
\]
(This is the value at the point at infinity of the homogeneous polynomial $\sum_if_ix^iy^{k-1-i}$ of degree $k-1$; it
depends on $k$, which is fixed.) For every $t\in\F_{q^2}\cup\{\infty\}$ the map $f\mapsto f(t)$ is $\F_{q^2}$-linear.

The next lemma is a generalization of the usual criterion for Hermitian self-orthogonality of GRS codes.

\begin{lemma}\label{lem:sum}
For $\beta\in\F_{q^2}$ put $\Omega_\beta(x,y)=\Tr\big(\beta(xy^p-x^py)\big)$. 
Let $k\ge1$, let $I\subseteq\F_{q^2}\cup\{\infty\}$ and let $\beta_t\in\F_{q^2}$ for each $t\in I$. Let
$A_e=\sum_{t\in I\cap\F_{q^2}}\beta_tt^e$ for $e\ge0$, let
$E_k=\{i+pj:0\le i,j\le k-1\}$ and let $e_{\max}=(p+1)(k-1)$. Let $\varepsilon$ be $1$ if $\infty\in I$ and
$0$ otherwise. If $A_e=0$ for all $e\in E_k\setminus\{e_{\max}\}$ and $A_{e_{\max}}+{\varepsilon}\beta_\infty=0$, then
\[
\sum_{t\in I}\Omega_{\beta_t}\big(f(t),g(t)\big)=0\qquad\text{for all }f,g\in\mathcal P_k.
\]
For $h\ge2$ the converse holds as well.
\end{lemma}

\begin{proof}
Throughout, the coefficients of $f\in\mathcal P_k$ are $f_0,\dots,f_{k-1}$, so that
$f(t)=\sum_{i=0}^{k-1}f_it^i$, and the indices $i,j$ always run over $\{0,\dots,k-1\}$. Put
\[
\Phi(f,g)=\sum_{t\in I}\Omega_{\beta_t}\big(f(t),g(t)\big)\qquad(f,g\in\mathcal P_k).
\]
The lemma says that $\Phi$ is identically zero if the conditions on the sums $A_e$ hold, and conversely for $h\ge2$.
The idea is to multiply out. The product $f(t)\,g(t)^p$ is a combination of the powers $t^{i+pj}$, that is, of the
powers $t^e$ with $e\in E_k$, and summing $\beta_tt^e$ over $t$ gives $A_e$. So $\Phi(f,g)$ is a combination of the
sums $A_e$ with $e\in E_k$, with coefficients that depend on $f$ and $g$ (formula \eqref{eq:Phi} below), and the
point $\infty$ only changes the sum that belongs to $e_{\max}$.

Let $t\in I\cap\F_{q^2}$. The map $z\mapsto z^p$ is additive and multiplicative,
so $g(t)^p=\sum_jg_j^pt^{pj}$ and $f(t)^p=\sum_if_i^pt^{pi}$. Hence
\[
f(t)\,g(t)^p=\sum_{i,j}f_ig_j^p\,t^{i+pj},\qquad f(t)^p\,g(t)=\sum_{i,j}f_i^pg_j\,t^{pi+j},
\]
and, by the definition of $\Omega_{\beta_t}$,
\[
\Omega_{\beta_t}\big(f(t),g(t)\big)=\sum_{i,j}\Big[\Tr\big(\beta_tt^{i+pj}\,f_ig_j^p\big)-\Tr\big(\beta_tt^{pi+j}\,f_i^pg_j\big)\Big].
\]
Summing over $t\in I\cap\F_{q^2}$ replaces $\beta_tt^{i+pj}$ by $A_{i+pj}$ and $\beta_tt^{pi+j}$ by $A_{pi+j}$. If
$\infty\in I$ there is one more term. Since $f(\infty)=f_{k-1}$ and $g(\infty)=g_{k-1}$, it is
\[
\Omega_{\beta_\infty}\big(f(\infty),g(\infty)\big)=\Tr\big(\beta_\infty\,f_{k-1}g_{k-1}^p\big)-\Tr\big(\beta_\infty\,f_{k-1}^pg_{k-1}\big),
\]
which has the shape of the summand with $i=j=k-1$. For $i=j=k-1$ both exponents $i+pj$ and $pi+j$ are equal to
$e_{\max}=(p+1)(k-1)$, and for every other pair $(i,j)$ both exponents are smaller than $e_{\max}$. So $\beta_\infty$
can be absorbed into the coefficient that belongs to the exponent $e_{\max}$: put
\[
A'_e=A_e\quad\text{for }e\ne e_{\max},\qquad A'_{e_{\max}}=A_{e_{\max}}+\varepsilon\,\beta_\infty .
\]
Then
\begin{equation}\tag{$\star$}\label{eq:Phi}
\Phi(f,g)=\sum_{i,j}\Big[\Tr\big(A'_{i+pj}\,f_ig_j^p\big)-\Tr\big(A'_{pi+j}\,f_i^pg_j\big)\Big]\qquad\text{for all }f,g\in\mathcal P_k.
\end{equation}
In this notation the hypothesis of the lemma says exactly that $A'_e=0$ for all $e\in E_k$.
All exponents that occur in \eqref{eq:Phi} belong to $E_k$:
$i+pj\in E_k$ by definition, and $pi+j\in E_k$ as well (exchange the roles of $i$ and $j$). So if $A'_e=0$ for all
$e\in E_k$, every term of \eqref{eq:Phi} vanishes and $\Phi$ is identically zero. This part is valid for all $h\ge1$.

Finally, we prove the converse for $h\ge2$. Assume that $\Phi$ is identically zero. Fix $i$ and $j$, and let $f=c\,x^i$ and
$g=d\,x^j$ with $c,d\in\F_{q^2}$. In \eqref{eq:Phi} only the summand $(i,j)$ remains, so
\[
\Tr\big(A'_{i+pj}\,cd^p\big)-\Tr\big(A'_{pi+j}\,c^pd\big)=0\qquad\text{for all }c,d\in\F_{q^2}.
\]
As in Step 2 of the proof of Lemma~\ref{lem:omega},
$\Tr\big(A'_{pi+j}\,c^pd\big)=\Tr\big(c\,(A'_{pi+j}\,d)^{p^{2h-1}}\big)$, so this reads
\[
\Tr\Big(c\,\big(A'_{i+pj}\,d^p-(A'_{pi+j})^{p^{2h-1}}\,d^{p^{2h-1}}\big)\Big)=0\qquad\text{for all }c,d\in\F_{q^2}.
\]
By trace duality, $A'_{i+pj}\,d^p-(A'_{pi+j})^{p^{2h-1}}\,d^{p^{2h-1}}=0$ for all $d\in\F_{q^2}$. So the polynomial
$A'_{i+pj}\,y^p-(A'_{pi+j})^{p^{2h-1}}\,y^{p^{2h-1}}$ in $y$, which has degree at most $p^{2h-1}<q^2$, has $q^2$ roots,
and therefore it is the zero polynomial. If $h\ge2$, then
$p^{2h-1}\ne p$, the monomials $y^p$ and $y^{p^{2h-1}}$ are different, and both coefficients vanish:
$A'_{i+pj}=0$ and $A'_{pi+j}=0$. As $i$ and $j$ were arbitrary, $A'_e=0$ for all $e\in E_k$, which is the hypothesis
of the lemma. (For $h=1$ the two monomials coincide, and one only obtains $A'_{i+pj}=(A'_{pi+j})^p$.)
\end{proof}

A full treatment of alternating bilinear forms over $\F_q$ was given by Delsarte and Goethals \cite{DG}.

\subsection{From $\F_{q^2}$ to $\F_q^2$.} 

For $u=(x|z)\in\F_q^{2n}$ let $u_i=(x_i,z_i)\in\F_q^2$ be its $i$-th
coordinate, and let
\[
b\big((x,z),(x',z')\big)=\tr(xz'-zx')
\]
be the form on $\F_q^2$ that appears in every coordinate of \eqref{eq:form}, so that
\begin{equation}\label{eq:Bb}
B(u,v)=\sum_{i=1}^nb(u_i,v_i)\qquad\text{for all }u,v\in\F_q^{2n}.
\end{equation}
The form $b$ is $\F_p$-bilinear, and it is alternating, since $b\big((x,z),(x,z)\big)=\tr(xz-zx)=0$. It is also
nondegenerate. 
Thus $(\F_q^2,b)$ and, for $\beta$ as in Lemma~\ref{lem:omega}, $(\F_{q^2},\Omega_\beta)$ are
$\F_p$-vector spaces of dimension $2h$ with a nondegenerate alternating form. The next lemma says that any two such
spaces are isometric. This is the well known and classical symplectic basis theorem, see \cite{Taylor} for example.

\begin{lemma}\label{lem:isometry}
Let $\Omega$ be a nondegenerate alternating $\F_p$-bilinear form on $\F_{q^2}$. Then there is an $\F_p$-linear
bijection $\sigma\colon\F_{q^2}\to\F_q^2$ with
\[
b\big(\sigma(x),\sigma(y)\big)=\Omega(x,y)\qquad\text{for all }x,y\in\F_{q^2}.
\]
\end{lemma}

We call a map $\sigma$ as in Lemma~\ref{lem:isometry} an \emph{isometry} from $(\F_{q^2},\Omega)$ to $(\F_q^2,b)$.
Conversely, if such an isometry exists, then $\Omega$ is nondegenerate, because $b$ is.

\subsection{The codes.} 

Let $k\ge1$, let $I\subseteq\F_{q^2}\cup\{\infty\}$ be a set of $n$ elements, and for each
$t\in I$ let $\beta_t\in\F_{q^2}$ be nonzero and not a $(p+1)$-th power. By Lemma~\ref{lem:omega} the forms
$\Omega_{\beta_t}$ are nondegenerate, so by Lemma~\ref{lem:isometry} there are $\F_p$-linear bijections
$\sigma_t\colon\F_{q^2}\to\F_q^2$ with
\begin{equation}\label{eq:sigma}
b\big(\sigma_t(x),\sigma_t(y)\big)=\Omega_{\beta_t}(x,y)\qquad\text{for all }x,y\in\F_{q^2}\text{ and all }t\in I.
\end{equation}
We fix such maps, we label the $n$ coordinates of $\F_q^{2n}=(\F_q^2)^n$ by the elements of $I$, and we define
\begin{equation}\label{eq:code}
S=\big\{\big(\sigma_t(f(t))\big)_{t\in I}:\ f\in\mathcal P_k\big\}\subseteq\F_q^{2n}.
\end{equation}
Without the maps $\sigma_t$ this is the Reed--Solomon code $\{(f(t))_{t\in I}:f\in\mathcal P_k\}$ over $\F_{q^2}$
(extended by the coordinate $f(\infty)=f_{k-1}$ if $\infty\in I$). The code $S$ is obtained from it by replacing, in
each coordinate $t$, the element $f(t)$ of $\F_{q^2}$ by the pair $\sigma_t(f(t))\in\F_q^2$. Since the maps $\sigma_t$
are $\F_p$-linear, $S$ is an $\F_p$-subspace of $\F_q^{2n}$.

\begin{proposition}\label{prop:code}
Let $k\ge1$, let $I\subseteq\F_{q^2}\cup\{\infty\}$ be a set with $n\ge k$ elements, and let $\beta_t\in\F_{q^2}$,
$t\in I$, be such that
\begin{enumerate}
\item[(i)] $\beta_t\ne0$ and $\beta_t\notin(\F_{q^2}^\times)^{p+1}$ for every $t\in I$;
\item[(ii)] $A_e=0$ for all $e\in E_k\setminus\{e_{\max}\}$, and $A_{e_{\max}}+\varepsilon\beta_\infty=0$,
\end{enumerate}
in the notation of Lemma~\ref{lem:sum}. Then the code $S$ of \eqref{eq:code} is the stabilizer of a pure QMDS code
$\qc{n}{n-2k}{k+1}{q}$.
\end{proposition}

\begin{proof}
By (i) the maps $\sigma_t$ of \eqref{eq:sigma} exist, so $S$ is defined. It is the image of the $\F_p$-linear map
\[
\mathrm{ev}\colon\mathcal P_k\to\F_q^{2n},\qquad f\mapsto\big(\sigma_t(f(t))\big)_{t\in I}.
\]
We verify the hypotheses of Lemma~\ref{lem:infoset}.

\emph{Step 1: interpolation.} (can also be done with Newton's identities)

Let $T\subseteq I$ be a set of $k$ elements. We show that the map
\[
\mathcal P_k\to\F_{q^2}^{\,k},\qquad f\mapsto\big(f(t)\big)_{t\in T},
\]
is bijective. It is $\F_{q^2}$-linear, and both spaces have dimension $k$ over $\F_{q^2}$, so it suffices to show that
it is injective. Let $f\in\mathcal P_k$ with $f(t)=0$ for all $t\in T$. If $\infty\notin T$, then $f$ has $k$ distinct
roots; a nonzero polynomial of degree less than $k$ has fewer than $k$ roots, so $f=0$. If $\infty\in T$, then
$f_{k-1}=f(\infty)=0$, so $f$ has degree less than $k-1$, and it has the $k-1$ distinct roots $t\in T\setminus\{\infty\}$;
again $f=0$.

\emph{Step 2: every $k$ coordinates form an information set, and $\dim_{\F_p}S=2hk$.} 

Let $T\subseteq I$ be a set of $k$
elements and let $\pi_T\colon S\to\F_q^{2k}$ be the restriction to the coordinates in $T$. The composition
\[
\pi_T\circ\mathrm{ev}\colon\mathcal P_k\to\F_q^{2k},\qquad f\mapsto\big(\sigma_t(f(t))\big)_{t\in T},
\]
is the bijection of Step~1 followed by the bijections $\sigma_t$ in the $k$ coordinates, so it is bijective. Such a
set $T$ exists because $n\ge k$. Hence $\mathrm{ev}$ is injective, $\mathrm{ev}\colon\mathcal P_k\to S$ is bijective, and
\[
\dim_{\F_p}S=\dim_{\F_p}\mathcal P_k=2hk .
\]
Moreover $\pi_T=(\pi_T\circ\mathrm{ev})\circ\mathrm{ev}^{-1}$ is bijective for every $k$-subset $T$ of $I$.

\emph{Step 3: $S\subseteq S^\perp$.} 

Let $f,g\in\mathcal P_k$. By \eqref{eq:Bb} and \eqref{eq:sigma},
\[
B\big(\mathrm{ev}(f),\mathrm{ev}(g)\big)=\sum_{t\in I}b\big(\sigma_t(f(t)),\sigma_t(g(t))\big)
=\sum_{t\in I}\Omega_{\beta_t}\big(f(t),g(t)\big),
\]
and this is zero by (ii) and Lemma~\ref{lem:sum}. (Only the ``if'' direction of that lemma is used, which is valid for
all $h\ge1$.)

\emph{Step 4: conclusion.} 

By Steps~2 and~3, $S$ is an $\F_p$-subspace of dimension $2hk$ with $S\subseteq S^\perp$ whose
restriction to any $k$ coordinates is bijective. By Lemma~\ref{lem:infoset} it is the stabilizer of a pure QMDS code
$\qc{n}{n-2k}{k+1}{q}$.
\end{proof}

The proof shows the role of each ingredient. That every $k$ coordinates form an information set is a property of the
Reed--Solomon code; it holds for every set $I$ and for arbitrary bijections $\sigma_t$ (Steps~1 and~2). Condition (i)
makes it possible to pass from $\F_{q^2}$ to $\F_q^2$ in such a way that the form $b$ in the coordinate $t$ becomes
$\Omega_{\beta_t}$, and condition (ii) is self-orthogonality. The choice of the maps $\sigma_t$ in \eqref{eq:sigma} is
immaterial: any other choice is $\tau_t\circ\sigma_t$ with isometries $\tau_t$ of $(\F_q^2,b)$ onto itself, and it
replaces $S$ by its image under the maps $\tau_t$ in the coordinates, which changes neither $B$ nor the weights.

\subsection{Power Sums}

By Proposition~\ref{prop:code}, Theorem~\ref{thm:main} is proved by choosing, for each of its parameters, a set $I$ and
coefficients $\beta_t$ that satisfy the conditions (i) and (ii). The coefficients will be values of polynomials, so
that the sums $A_e$ are sums of the values of a polynomial over $\F_{q^2}$ or over a subspace of $\F_{q^2}$. For
$\F_{q^2}$ it is well known \cite{LN97} that
\begin{equation}\label{eq:powersum}
\sum_{t\in\F_{q^2}}t^e=\begin{cases}0,&0\le e\le q^2-2,\\-1,&e=q^2-1\end{cases}
\end{equation}
 so that for
$f\in\F_{q^2}[x]$ of degree $\le q^2-1$, $\sum_{t\in\F_{q^2}}f(t)=-f_{q^2-1}$. The subspace version is the following, which is surely well known but we
include a proof (in fact two proofs) for completeness.

\begin{lemma}\label{lem:subspace}
Let $V\subseteq\F_{q^2}$ be an $\F_p$-subspace with $|V|=p^m$. Let $\Delta_V=\sum_{v\in V}v^{p^m-1}$.
Then 
\begin{enumerate}
\item $\sum_{v\in V}v^e=0$ for $0\le e\le p^m-2$.
\item $\sum_{v\in V}f(v)=f_{p^m-1}\Delta_V$ for all $f\in\F_{q^2}[x]$ of degree $\le p^m-1$.
\end{enumerate}
Moreover, $\Delta_V=\prod_{v\in V\setminus\{0\}}v$. In particular $\Delta_V\ne0$ for every $V$, and $\Delta_V=-1$ for a
subfield $V=\F_{p^m}$.
\end{lemma}

\begin{proof}
We use the convention $0^0=1$, so that $v^0=1$ for all $v$, including $v=0$.

\emph{Step 1: sums of monomials over $\F_p^m$.} 

For an integer $a$ with $0\le a\le p-2$,
\[
\sum_{c\in\F_p}c^a=0 .
\]
For $a=0$ the sum is $p\cdot1=0$. For $1\le a\le p-2$ let $\gamma$ be a generator of $\F_p^\times$. Since $c\mapsto\gamma c$
is a bijection of $\F_p$, we have $\sum_cc^a=\sum_c(\gamma c)^a=\gamma^a\sum_cc^a$, and $\gamma^a\ne1$ because
$\gamma$ has order $p-1>a$; hence the sum is zero. Consequently, for integers $a_1,\dots,a_m\ge0$,
\[
\sum_{c\in\F_p^m}c_1^{a_1}\cdots c_m^{a_m}=\prod_{j=1}^m\Big(\sum_{c_j\in\F_p}c_j^{a_j}\Big)=0
\qquad\text{unless }a_j\ge p-1\text{ for all }j .
\]
A monomial of total degree less than $m(p-1)$ has some exponent $a_j\le p-2$. So the sum over $c\in\F_p^m$ of every
polynomial in $c_1,\dots,c_m$ with coefficients in $\F_{q^2}$ and of total degree less than $m(p-1)$ is zero.

\emph{Step 2: $v^e$ in coordinates.} 

Let $b_1,\dots,b_m$ be an $\F_p$-basis of $V$. The elements of $V$ are the
$v=\sum_jc_jb_j$ with $c=(c_1,\dots,c_m)\in\F_p^m$. For $i\ge0$ the map $z\mapsto z^{p^i}$ is additive and
$c_j^{p^i}=c_j$, so
\[
v^{p^i}=\sum_{j=1}^mc_j\,b_j^{p^i}=:L_i(c),
\]
a linear form in $c_1,\dots,c_m$ with coefficients in $\F_{q^2}$. Now let $0\le e\le p^m-1$ and write $e$ in base $p$,
$e=\sum_{i=0}^{m-1}e_ip^i$ with digits $0\le e_i\le p-1$. Then
\[
v^e=\prod_{i=0}^{m-1}\big(v^{p^i}\big)^{e_i}=\prod_{i=0}^{m-1}L_i(c)^{e_i},
\]
a polynomial in $c_1,\dots,c_m$ of total degree at most the digit sum $e_0+\dots+e_{m-1}$ of $e$.

\emph{Step 3: $\sum_{v\in V}v^e=0$ for $0\le e\le p^m-2$.} 

The only integer in the range $0\le e\le p^m-1$ all of whose
digits are equal to $p-1$ is $p^m-1$. So if $e\le p^m-2$, some digit of $e$ is at most $p-2$, and the digit sum of $e$ is
less than $m(p-1)$. By Step 2, $v^e$ is then a polynomial in $c$ of total degree less than $m(p-1)$, and by Step 1
\[
\sum_{v\in V}v^e=\sum_{c\in\F_p^m}\ \prod_{i=0}^{m-1}L_i(c)^{e_i}=0 .
\]

\emph{Step 4: sums of polynomial values.} 

Let $f=\sum_{e=0}^{p^m-1}f_ex^e\in\F_{q^2}[x]$. By Step 3 only the term
$e=p^m-1$ survives:
\[
\sum_{v\in V}f(v)=\sum_{e=0}^{p^m-1}f_e\sum_{v\in V}v^e=f_{p^m-1}\sum_{v\in V}v^{p^m-1}=f_{p^m-1}\,\Delta_V .
\]

\emph{Step 5: $\Delta_V=\prod_{v\in V\setminus\{0\}}v$.} 

Apply Step 4 to the polynomial
$f(x)=\prod_{v\in V\setminus\{0\}}(x-v)$. It is monic of degree $p^m-1$, so $f_{p^m-1}=1$, and it vanishes at every
nonzero element of $V$. Hence
\[
\Delta_V=\sum_{v\in V}f(v)=f(0)=\prod_{v\in V\setminus\{0\}}(-v)=(-1)^{p^m-1}\prod_{v\in V\setminus\{0\}}v
=\prod_{v\in V\setminus\{0\}}v ,
\]
because $p^m-1$ is even if $p$ is odd, and $-1=1$ if $p=2$. A product of nonzero elements is nonzero, so
$\Delta_V\ne0$. Finally, if $V=\F_{p^m}$ is a subfield, then $v^{p^m-1}=1$ for every nonzero $v\in V$, and
$\Delta_V=p^m-1=-1$.
\end{proof}

\emph{Alternative proof:}

Let
\[
L(x)=\prod_{v\in V}(x-v).
\]
Since $V$ is an $\F_p$-subspace of $\F_{q^2}$, this is a linearized polynomial \cite[Theorem~3.52]{LN97}: only the
powers $x^{p^i}$ occur in it. As $L$ is monic of degree $p^m$,
\[
L(x)=x^{p^m}+a_{m-1}x^{p^{m-1}}+\dots+a_1x^p+a_0x\qquad\text{with }a_0,\dots,a_{m-1}\in\F_{q^2}.
\]
Two things follow. First, the derivative of $L$ is the constant $L'(x)=a_0$, because the derivative
$p^ix^{p^i-1}$ of $x^{p^i}$ is zero for $i\ge1$. Second, $a_0$ is the coefficient of $x$ in
$L(x)=x\prod_{v\in V\setminus\{0\}}(x-v)$, so
\[
a_0=\prod_{v\in V\setminus\{0\}}(-v)=\prod_{v\in V\setminus\{0\}}v\ne0 ;
\]
the sign $(-1)^{p^m-1}$ is $1$ in $\F_{q^2}$, because $p^m-1$ is even if $p$ is odd, and $-1=1$ if $p=2$.

By the product rule, $L'(x)=\sum_{u\in V}\prod_{v\in V\setminus\{u\}}(x-v)$. Dividing by $L(x)$ and using $L'=a_0$ we
get
\[
\sum_{u\in V}\frac1{x-u}=\frac{L'(x)}{L(x)}=\frac{a_0}{L(x)} .
\]
We expand both sides in powers of $x^{-1}$, as formal Laurent series over $\F_{q^2}$. On the left,
$\frac1{x-u}=\sum_{e\ge0}u^ex^{-e-1}$, so the left-hand side is $\sum_{e\ge0}s_e\,x^{-e-1}$. On the right,
$L(x)=x^{p^m}(1+\cdots)$, where the dots are terms with negative powers of $x$, so the right-hand side is
$a_0x^{-p^m}+\cdots$, where the dots are terms $x^{-j}$ with $j>p^m$. Comparing the coefficients of $x^{-e-1}$ for
$0\le e\le p^m-1$ gives
\[
s_e=0\quad\text{for }0\le e\le p^m-2,\qquad s_{p^m-1}=a_0 .
\]
The first equation is the first statement of the lemma, and the second says that
$\Delta_V=a_0=\prod_{v\in V\setminus\{0\}}v\ne0$. For $f=\sum_{e=0}^{p^m-1}f_ex^e$ it follows that
$\sum_{v\in V}f(v)=\sum_ef_es_e=f_{p^m-1}\Delta_V$. Finally, if $V=\F_{p^m}$ is a subfield, then $L(x)=x^{p^m}-x$, so
$\Delta_V=a_0=-1$.

\section{Proof of Theorem~\ref{thm:main}}\label{sec:construction}

\begin{proof}
We will prove parts (d) and (e), because parts (a)--(c) are the case $V=\F_{q^2}$ of (d) and (e).

Every code of the theorem is one of the codes $S$ of \eqref{eq:code}. It is given by a set
$I\subseteq\F_{q^2}\cup\{\infty\}$, whose elements label the coordinates, and by coefficients $\beta_t\in\F_{q^2}$,
$t\in I$. We write
\[
P=(\F_{q^2}^\times)^{p+1}
\]
for the group of nonzero $(p+1)$-th powers in $\F_{q^2}$, and we use the sums
$A_e=\sum_{t\in I\cap\F_{q^2}}\beta_tt^e$, the set $E_k$ and the number $e_{\max}=(p+1)(k-1)$ of Lemma~\ref{lem:sum}. By
Proposition~\ref{prop:code}, the code $S$ is the stabilizer of a pure QMDS code $\qc{n}{n-2k}{k+1}{q}$ as soon as
$n=|I|\ge k$ and
\begin{enumerate}
\item[(i)] $\beta_t\ne0$ and $\beta_t\notin P$ for every $t\in I$;
\item[(ii)] $A_e=0$ for all $e\in E_k\setminus\{e_{\max}\}$, and $A_{e_{\max}}+\varepsilon\beta_\infty=0$.
\end{enumerate}
So for each part of the theorem we have to find a set $I$ and coefficients $\beta_t$ with these two properties. The
choices are as follows, where $V$ is the subspace of the theorem, $|V|=p^m$, and $\beta$ is a suitable nonzero element
of $\F_{q^2}$:
\[
\renewcommand{\arraystretch}{1.4}
\begin{array}{llll}
\text{part}\quad&I\qquad&\beta_t\ \text{ for }t\in I\cap\F_{q^2}\qquad&\beta_\infty\\\hline
\text{(d)}&V\setminus Z&\beta\,E(t)^{p+1}&\text{---}\\
\text{(e)}&V\cup\{\infty\}&\beta\,R(t)^{p+1}&-\beta\,\Delta_V
\end{array}
\]
Here $Z\subseteq V$ is a set of $s$ elements and $E=\prod_{u\in Z}(x-u)$, and $R$ is a monic polynomial of degree
$N_m+1-k$ without roots in $V$.  In both rows the coefficients are $\beta$ times the $(p+1)$-th power of a
value of a polynomial. Step~1 shows that such coefficients satisfy (i), Step~2 computes their sums $A_e$ with
Lemma~\ref{lem:subspace}, Steps~3 and~4 treat the two rows of this table, and Step~5 concerns linearity.

\emph{Step 1: the $(p+1)$-th powers, and condition \textup{(i)}.} 

The group $\F_{q^2}^\times$ is cyclic of order
$q^2-1=p^{2h}-1$, which is divisible by $p^2-1$ and hence by $p+1$. Therefore $P$ is a subgroup of index $p+1$, and
$\F_{q^2}^\times$ is the disjoint union of the $p+1\ge3$ cosets of $P$. We use two consequences. First,
$\F_{q^2}^\times\setminus P$ is not empty. Second, if $\beta\in\F_{q^2}^\times\setminus P$ and $c\in\F_{q^2}^\times$,
then $\beta c^{p+1}\in\F_{q^2}^\times\setminus P$, because $\beta c^{p+1}$ lies in the coset $\beta P\ne P$. All
coefficients used below have the form
\[
\beta_t=\beta\,F(t)^{p+1}
\]
with a polynomial $F\in\F_{q^2}[x]$. So (i) holds for such a coefficient as soon as $\beta\in\F_{q^2}^\times\setminus P$
and $F(t)\ne0$.

\emph{Step 2: the sums $A_e$ for such coefficients.} 

Let $V\subseteq\F_{q^2}$ be an $\F_p$-subspace with $|V|=p^m$ and
let $F\in\F_{q^2}[x]$ be a monic polynomial. Suppose that $I\cap\F_{q^2}$ is the set of all $t\in V$ with $F(t)\ne0$,
and that $\beta_t=\beta F(t)^{p+1}$ for these $t$, with some $\beta\in\F_{q^2}$. Since $F(v)=0$ for the remaining
elements $v$ of $V$, the sum $A_e$ can be extended to all of $V$:
\[
A_e=\sum_{t\in I\cap\F_{q^2}}\beta\,F(t)^{p+1}\,t^e=\beta\sum_{v\in V}F(v)^{p+1}\,v^e .
\]
This is $\beta$ times the sum over $V$ of the values of the polynomial $F(x)^{p+1}x^e$, which is monic of degree
$(p+1)\deg F+e$. By Lemma~\ref{lem:subspace},
\begin{equation}\tag{$\sharp$}\label{eq:Ae}
A_e=\begin{cases}0&\text{if }(p+1)\deg F+e\le p^m-2,\\[2pt]\beta\,\Delta_V&\text{if }(p+1)\deg F+e=p^m-1.\end{cases}
\end{equation}
For $V=\F_{q^2}$ we have $p^m=q^2$ and $\Delta_V=-1$, and \eqref{eq:Ae} is a restatement of \eqref{eq:powersum}.

\emph{Step 3: part \textup{(d)}, and parts \textup{(a)} and \textup{(b)}.} 

Let $V$ be as in the theorem, and let
$s\ge0$ and $k\ge1$ with $(p+1)(s+k-1)\le p^m-2$. Then $s+k<p^m$, so there is a subset $Z\subseteq V$ with $|Z|=s$, and
we put
\[
I=V\setminus Z,\qquad n=|I|=p^m-s>k .
\]
Let $E(x)=\prod_{u\in Z}(x-u)$ (so $E=1$ if $s=0$), fix $\beta\in\F_{q^2}^\times\setminus P$, and let
\[
\beta_t=\beta\,E(t)^{p+1}\qquad(t\in I).
\]
The polynomial $E$ is monic of degree $s$ and its roots are the elements of $Z$, so $I$ is the set of all $t\in V$ with
$E(t)\ne0$. Condition (i) holds by Step~1. For (ii), let $0\le e\le e_{\max}$. Then
\[
(p+1)\deg E+e\le(p+1)s+(p+1)(k-1)=(p+1)(s+k-1)\le p^m-2,
\]
so $A_e=0$ by \eqref{eq:Ae}. This applies to all $e\in E_k$, and $\infty\notin I$, so (ii) holds. By
Proposition~\ref{prop:code} the code $S$ is the stabilizer of a pure QMDS code
$\qc{p^m-s}{p^m-s-2k}{k+1}{q}$. This proves (d).

Part (b) is the case $V=\F_{q^2}$ of (d). Indeed, then $p^m=q^2$, and $s+k\le N$ implies
$(p+1)(s+k-1)\le(p+1)(N-1)=q^2-p-2\le q^2-2$. So $I=\F_{q^2}\setminus Z$ with $|Z|=s$ and the coefficients
$\beta_t=\beta E(t)^{p+1}$ give a code $\qc{q^2-s}{q^2-s-2k}{k+1}{q}$. Part (a) is the case $s=0$ of (b): here
$I=\F_{q^2}$, all $\beta_t$ are equal to $\beta$, and $A_e=\beta\sum_{t\in\F_{q^2}}t^e=0$ by \eqref{eq:powersum},
because $e\le e_{\max}\le(p+1)(N-1)<q^2-1$.

\emph{Step 4: part \textup{(e)}, and part \textup{(c)}.} 

Let $V$ be as in the theorem and let $m$ be even. Then $p^m-1$
is divisible by $p^2-1$, so $N_m=(p^m-1)/(p+1)$ is an integer. Let $1\le k\le N_m+1$ and put
\[
I=V\cup\{\infty\},\qquad n=|I|=p^m+1\ge k,\qquad D=N_m+1-k\ge0 .
\]

\emph{The polynomial $R$.} We need a monic polynomial $R\in\F_{q^2}[x]$ of degree $D$ without roots in $V$. If
$V\ne\F_{q^2}$, take $R=\prod_{i=1}^D(x-u_i)$ with arbitrary elements $u_1,\dots,u_D$ of the nonempty set
$\F_{q^2}\setminus V$ (repetitions are allowed). If $V=\F_{q^2}$, every polynomial of degree $1$ has a root in $V$, so
$D=1$ is impossible; this is the excluded case $k=N_m$. For $D=0$ take $R=1$. For $D\ge2$ write $D=2a$ or $D=2a+3$
with an integer $a\ge0$, and let $R$ be a product of $a$ monic irreducible polynomials of degree $2$ over $\F_{q^2}$
and, in the second case, one monic irreducible polynomial of degree $3$. Irreducible polynomials of every degree exist
over a finite field, and those of degree at least $2$ have no roots in $\F_{q^2}$.

\emph{The coefficients.} Let
\[
\beta_t=\beta\,R(t)^{p+1}\quad(t\in V),\qquad\beta_\infty=-\beta\,\Delta_V,
\]
where $\beta\in\F_{q^2}^\times$ is chosen below. As $R$ has no roots in $V$, Step~2 applies with $F=R$ and
$I\cap\F_{q^2}=V$.

\emph{Condition \textup{(ii)}.} By the definition of $D$ and of $N_m$,
\[
(p+1)\deg R=(p+1)N_m-(p+1)(k-1)=p^m-1-e_{\max}.
\]
So for $e<e_{\max}$ we have $(p+1)\deg R+e\le p^m-2$, and $A_e=0$ by \eqref{eq:Ae}. For $e=e_{\max}$ we have
$(p+1)\deg R+e=p^m-1$, and $A_{e_{\max}}=\beta\Delta_V$ by \eqref{eq:Ae}. Hence $A_{e_{\max}}+\beta_\infty=0$, and (ii)
holds for every $\beta$.

\emph{Condition \textup{(i)} and the choice of $\beta$.} By Step~1, $\beta_t\in\F_{q^2}^\times\setminus P$ for all
$t\in V$ if $\beta\in\F_{q^2}^\times\setminus P$. By Lemma~\ref{lem:subspace}, $\Delta_V\ne0$. So $\beta_\infty\ne0$,
and $\beta_\infty=-\Delta_V\beta$ lies outside $P$ if and only if $\beta$ lies outside the coset $(-\Delta_V)^{-1}P$.
Thus (i) holds if $\beta$ avoids the two cosets $P$ and $(-\Delta_V)^{-1}P$ (which may coincide). There are
$p+1\ge3$ cosets, so such a $\beta$ exists, and we fix one.

By Proposition~\ref{prop:code} the code $S$ is the stabilizer of a pure QMDS code
$\qc{p^m+1}{p^m+1-2k}{k+1}{q}$. This proves (e).

Part (c) is the case $V=\F_{q^2}$ of (e): then $m=2h$ is even, $p^m=q^2$, $N_m=N$, and the excluded value is $k=N$.
Here $\Delta_V=-1$, so $\beta_\infty=\beta$, and the only condition on $\beta$ is $\beta\notin P$.

\emph{Step 5: linearity.} 

For $h=1$ we have $\F_p=\F_q$, so every $\F_p$-subspace of $\F_q^{2n}$ is $\F_q$-linear, and
in particular all the stabilizers constructed above are. 
Proposition~\ref{prop:linear} shows that for $h\ge2$ and $k\ge2$ no choice of the maps $\sigma_t$ makes these
stabilizers $\F_q$-linear, unless $V=c\,\F_{p^2}$ for some $c\in\F_{q^2}^\times$.
\end{proof}

\begin{remark}\label{rem:reform}
In part (a) all coefficients $\beta_t$ are equal to $\beta$, so one isometry $\sigma$ can be used in all coordinates,
and
\[
S=\big\{(\sigma(f(t)))_{t\in\F_{q^2}}:\ f\in\F_{q^2}[x],\ \deg f<k\big\}
\]
is the Reed--Solomon code $\mathrm{RS}_k(\F_{q^2})$ permuted coordinatewise by $\sigma$ (which is $\F_p$-linear but,
for $h\ge2$, not $\F_q$-semilinear). Its dual is
$S^\perp=\{(\sigma(L^{-1}(u(t))))_t:\deg u<q^2-k\}$ with $L$ the bijection of the proof of Lemma~\ref{lem:omega}, so
$S^\perp$ has the weight distribution of $\mathrm{RS}_{q^2-k}(\F_{q^2})$ and $d=k+1$ can be read off directly. For $h=1$,
$\Omega_\beta$ is (a scalar multiple of) the Hermitian trace form and one recovers the classical construction.
\end{remark}

\begin{remark}\label{rem:misc}
(a) For constant $\beta_t$ the bound $k\le N$ in (a) is also necessary: if $k=N+1$ then $e_{\max}=q^2-1$ and
$A_{e_{\max}}=-\beta\ne0$. The excluded case $k=N$ in (c) would need a polynomial $f$ of degree exactly $p+1$
with all values and leading coefficient outside $(\F_{q^2}^\times)^{p+1}$; for $q=4$ an exhaustive search shows
there is none, so $\qc{17}{7}{6}{4}$ is not obtained from this family. For $h=1$ the exclusion is the case
$d=q$ at length $q^2+1$, exactly the exception in \cite{Ball21,BV22}.\\
(b) The construction uses one ``Frobenius twist'' $xy^p-x^py$. 
Alternating forms were studied by Delsarte and Goethals \cite{DG}.
The general alternating form on $\F_{q^2}$ is
$\Tr\big(\sum_{j=1}^{h-1}c_j(xy^{p^j}-x^{p^j}y)\big)+\Tr(c_h\,xy^{q})$ with $\Tr_{q^2/q}(c_h)=0$, and the same
computation shows that the condition $\sum_t\Omega_t(f(t),g(t))=0$ on a tuple of alternating forms $(\Omega_t)_{t\in I}$
splits into $h$ independent conditions, one for each $j$. The
component $j=h$ is the classical puncture code of the $\F_{q^2}$-linear code, the only one available to
$\F_q$-linear stabilizers, which is why those are confined to $d\le q+1$ when they are built from Reed--Solomon codes
in this way \cite{Ball21}.\\
(c) For $q=2^h$ and $k=3$ one can adjoin one more coordinate $\mathrm N$, with $f(\mathrm N)=f_1$ for
$f=f_0+f_1x+f_2x^2$. The coordinates $t\in\F_{q^2}$, $\infty$ and $\mathrm N$ correspond to the points $(1,t,t^2)$,
$(0,0,1)$ and $(0,1,0)$ of $\PG(2,q^2)$, which form the regular hyperoval; any three of its points are independent, so
any three coordinates still form an information set. The new coordinate contributes $\beta_{\mathrm N}$ to the
exponent $e=3$. With
$\beta_t=\beta S(t)^3$, $S$ monic root-free of degree $(q^2-4)/3$ whose coefficients of $x^{\deg S-1}$,
$x^{\deg S-2}$ vanish and whose coefficient of $x^{\deg S-3}$ is $1$, and $\beta_\infty=\beta_{\mathrm N}=\beta$, one
obtains $\qc{q^2+2}{q^2-4}{4}{q}$. Such $S$ exist for $q=4$ ($S=x^4+x+c$, $c\notin\F_4$) and were found for $q=8$,
giving $\F_2$-linear $\qc{18}{12}{4}{4}$ and $\qc{66}{60}{4}{8}$ (parameters known from \cite{GR15}); for
$q=2$ the constant choice $\beta_t=\beta$ on all six points of the hyperoval of $\PG(2,4)$ works directly and
gives the hexacode $\qc{6}{0}{4}{2}$.
\end{remark}

\section{Non-Equivalence to $\F_q$-linear codes}

The code $S$ of \eqref{eq:code} depends on the maps $\sigma_t$, and \eqref{eq:sigma} determines these maps only up to
isometries of $(\F_q^2,b)$. For $h\ge2$, whether $S$ is $\F_q$-linear can depend on this choice. So one may ask whether
the maps $\sigma_t$ can be chosen in such a way that $S$ is $\F_q$-linear. Proposition~\ref{prop:linear} below shows
that for the codes of Theorem~\ref{thm:main} with $h\ge2$ and $k\ge2$ this is impossible, except when $V$ is a multiple
$c\,\F_{p^2}$ of the subfield $\F_{p^2}$. This section is not used in the rest of the paper.

\subsection{Equivalent stabilizers.}

An \emph{isometry} of $(\F_q^2,b)$ is an $\F_p$-linear bijection
$\tau\colon\F_q^2\to\F_q^2$ with $b(\tau(u),\tau(v))=b(u,v)$ for all $u,v\in\F_q^2$. We call two $\F_p$-subspaces $S$
and $S'$ of $\F_q^{2n}$ \emph{equivalent} if $S'$ is obtained from $S$ by a permutation of the $n$ coordinates,
followed by an isometry $\tau_i$ of $(\F_q^2,b)$ in the $i$-th coordinate for $i=1,\dots,n$. By \eqref{eq:Bb} such a
transformation preserves the form $B$, and it preserves the weights. So it maps $S^\perp$ to $(S')^\perp$, and if
$S$ is the stabilizer of a pure QMDS code $\qc{n}{n-2k}{k+1}{q}$, then so is $S'$. The isometries of $(\F_q^2,b)$ form
the symplectic group $\mathrm{Sp}_{2h}(p)$; they need not be $\F_q$-linear. (In terms of the quantum codes: the $n$
qudits are permuted, and to each qudit a Clifford operation is applied, that is, a unitary operation that normalizes
the group generated by the operators $X(a)Z(b)$ of this qudit.) We say that $S$ is
\emph{equivalent to an $\F_q$-linear code} if it is equivalent to an $\F_q$-subspace of $\F_q^{2n}$.

A permutation of the coordinates does not affect the property $aS\subseteq S$, for any $a\in\F_q$. For the code $S$ of
\eqref{eq:code}, applying isometries $\tau_t$ of $(\F_q^2,b)$ in the coordinates $t\in I$ amounts to replacing the
maps $\sigma_t$ by the maps $\sigma'_t=\tau_t\circ\sigma_t$, which again satisfy \eqref{eq:sigma}. Conversely, if maps
$\sigma'_t$ satisfy \eqref{eq:sigma}, then $\tau_t=\sigma'_t\circ\sigma_t^{-1}$ is an isometry of $(\F_q^2,b)$. So, up
to a permutation of the coordinates, the subspaces equivalent to $S$ are exactly the codes \eqref{eq:code} for the
various choices of the maps $\sigma_t$ in \eqref{eq:sigma}, and
\begin{quote}
\emph{$S$ is equivalent to an $\F_q$-linear code if and only if the maps $\sigma_t$ in \eqref{eq:sigma} can be chosen
such that the code \eqref{eq:code} is $\F_q$-linear.}
\end{quote}

\subsection{Cross-ratios.}

For four distinct elements $t_1,t_2,t_3,t_4$ of $\F_{q^2}\cup\{\infty\}$ let
\[
[t_1,t_2;t_3,t_4]=\frac{(t_1-t_3)(t_2-t_4)}{(t_1-t_4)(t_2-t_3)}\in\F_{q^2}
\]
be their cross-ratio; if one of the four elements is $\infty$, the two factors that contain it are omitted, so that for
example $[t_1,t_2;t_3,\infty]=(t_1-t_3)/(t_2-t_3)$. For a subset $I$ of $\F_{q^2}\cup\{\infty\}$ with at least four
elements we denote by $K_I$ the subfield of $\F_{q^2}$ generated by the cross-ratios of all quadruples of distinct
elements of $I$. For an $\F_p$-subspace $V\ne0$ of $\F_{q^2}$ we denote by $K_V$ the subfield generated by the quotients
$v/v'$ with $v,v'\in V\setminus\{0\}$. It is the smallest subfield $K$ of $\F_{q^2}$ such that $V\subseteq cK$ for some
$c\in\F_{q^2}^\times$: on the one hand $V\subseteq v'K_V$ for every $v'\in V\setminus\{0\}$, and on the other hand
$V\subseteq cK$ implies $v/v'\in K$ for all $v,v'\in V\setminus\{0\}$. In particular $|V|\le|K_V|$, and
\begin{equation}\label{eq:KV}
K_V=\F_{q^2}\ \text{ if }V=\F_{q^2},\qquad\text{and}\qquad K_V=\F_{p^2}\iff V=c\,\F_{p^2}\text{ for some }c\in\F_{q^2}^\times .
\end{equation}
(If $K_V=\F_{p^2}$, then $V\subseteq c\,\F_{p^2}$ for some $c$, and $V$ is not of the form $\F_pv$, since
$K_{\F_pv}=\F_p$; so $V=c\,\F_{p^2}$.)

\subsection{Proof of non-equivalence}

The next Proposition proves that, essentially always, the codes constructed in this article are not equivalent to $\F_q$-linear codes.
The proof is 8 pages long.

\begin{proposition}\label{prop:linear}
Let $h\ge2$ and $k\ge2$, let $I$ and $\beta_t$ $(t\in I)$ satisfy the hypotheses of Proposition~\ref{prop:code}, and
let $S$ be the code \eqref{eq:code}. Then $n=|I|\ge2k\ge4$. Let $K_I=\F_{p^r}$.
\begin{enumerate}
\item[(1)] Let $K_I=\F_{q^2}$. If $S'$ is equivalent to $S$ and $a\in\F_q$ satisfies $aS'\subseteq S'$, then
$a\in\F_p$. In particular, $S$ is not equivalent to an $\F_q$-linear code.
\item[(2)] If $r\ge3$, then $S$ is not equivalent to an $\F_q$-linear code.
\item[(3)] For the codes of parts \textup{(d)} and \textup{(e)} of Theorem~\ref{thm:main}, constructed in Steps~3
and~4 of its proof from an $\F_p$-subspace $V$, we have $K_I=K_V$. So $K_I=\F_{q^2}$ in parts \textup{(a)--(c)}; and in
parts \textup{(d)} and \textup{(e)}, $r=2$ if $V=c\,\F_{p^2}$ for some $c\in\F_{q^2}^\times$, and $r\ge3$ otherwise.
\item[(4)] Let $V=c\,\F_{p^2}$ with $c\in\F_{q^2}^\times$. Then the codes of part \textup{(d)} are equivalent to
$\F_q$-linear codes, and so are the codes of part \textup{(e)} for which the polynomial $c^{-D}R(cx)$, where
$D=\deg R=p-k$, has all its coefficients in $\F_{p^2}$ (this condition does not depend on the choice of $c$); it
includes the case $R=1$, $k=p$.
\end{enumerate}
Consequently, a code of Theorem~\ref{thm:main} with $h\ge2$ and $k\ge2$ is not equivalent to an $\F_q$-linear code
unless $V=c\,\F_{p^2}$ for some $c\in\F_{q^2}^\times$. In particular, this holds for all codes of parts
\textup{(a)--(c)} and for all codes with $k>p$.
\end{proposition}

\begin{proof}
We say that a map $\theta\colon\F_{q^2}\to\F_{q^2}$ is \emph{self-adjoint} with respect to $\Omega_\gamma$ if
$\Omega_\gamma(\theta(x),y)=\Omega_\gamma(x,\theta(y))$ for all $x,y\in\F_{q^2}$. As before,
$P=(\F_{q^2}^\times)^{p+1}$.

By Proposition~\ref{prop:code}, $S\subseteq S^\perp$ and $\dim_{\F_p}S=2hk$. As $B$ is nondegenerate,
$\dim_{\F_p}S^\perp=2hn-2hk$, and therefore $n\ge2k$. So $n\ge4$ and $n-k\ge k\ge2$.

The proof has six steps. Steps~1--4 prove (1) and (2): if $aS'\subseteq S'$, then multiplication by $a$ gives, in every
coordinate $t$, an $\F_p$-linear map $\theta_t$ of $\F_{q^2}$ (Step~1); these maps are $K_I$-linear (Step~2) and
self-adjoint, and there are too few $K_I$-linear self-adjoint maps (Step~3). Step~5 proves (3), and Step~6 proves (4).

\emph{Step 1: from $\F_q^2$ to $\F_{q^2}$.} Let $\sigma'_t$ $(t\in I)$ be maps that satisfy \eqref{eq:sigma}, let
$S'=\{(\sigma'_t(f(t)))_{t\in I}:f\in\mathcal P_k\}$ be the corresponding code \eqref{eq:code}, and let $a\in\F_q$ with
$aS'\subseteq S'$. For $t\in I$ let
\[
\theta_t\colon\F_{q^2}\to\F_{q^2},\qquad\theta_t(x)=(\sigma'_t)^{-1}\big(a\,\sigma'_t(x)\big).
\]
This is an $\F_p$-linear map, and it has the following two properties.
\begin{enumerate}
\item[(T1)] For every $f\in\mathcal P_k$ there is $f'\in\mathcal P_k$ with $\theta_t(f(t))=f'(t)$ for all $t\in I$.
\item[(T2)] The map $\theta_t$ is self-adjoint with respect to $\Omega_{\beta_t}$, for every $t\in I$.
\end{enumerate}
For (T1), note that the vector $a\cdot(\sigma'_t(f(t)))_{t\in I}$ lies in $S'$, so it is equal to
$(\sigma'_t(f'(t)))_{t\in I}$ for some $f'\in\mathcal P_k$, and $a\,\sigma'_t(f(t))=\sigma'_t(f'(t))$ means
$\theta_t(f(t))=f'(t)$. For (T2), note that $b(au,v)=b(u,av)$ for all $u,v\in\F_q^2$, by the definition of $b$ in
\eqref{eq:Bb}. With \eqref{eq:sigma} for the maps $\sigma'_t$ we get
\[
\Omega_{\beta_t}(\theta_t(x),y)=b\big(a\,\sigma'_t(x),\sigma'_t(y)\big)=b\big(\sigma'_t(x),a\,\sigma'_t(y)\big)
=\Omega_{\beta_t}(x,\theta_t(y)).
\]
If $S'$ is $\F_q$-linear, all this applies to every $a\in\F_q$, and we write $\theta_t^{(a)}$ for $\theta_t$. For fixed
$t$ the map $a\mapsto\theta_t^{(a)}$ is $\F_p$-linear, it satisfies
$\theta_t^{(aa')}=\theta_t^{(a)}\circ\theta_t^{(a')}$ and $\theta_t^{(1)}=\mathrm{id}$, and it is injective, because
$\theta_t^{(a)}=0$ implies $a\,\sigma'_t(x)=0$ for all $x$ and hence $a=0$. So we have:
\begin{enumerate}
\item[(T3)] If $S'$ is $\F_q$-linear, then for every $t\in I$ the maps $\theta_t^{(a)}$, $a\in\F_q$, form a field with
$q$ elements under addition and composition, and in particular an $\F_p$-vector space of dimension $h$.
\end{enumerate}

\emph{Step 2: maps with the property \textup{(T1)} are $K_I$-linear.} 

Let $\theta_t$ $(t\in I)$ be $\F_p$-linear maps
from $\F_{q^2}$ to itself with the property (T1). We show that every $\theta_t$ is $K_I$-linear, and that in the case
$K_I=\F_{q^2}$ there is $\lambda\in\F_{q^2}$ with $\theta_t(x)=\lambda x$ for all $t\in I$ and all $x\in\F_{q^2}$.

For a subset $U\subseteq I$ with $k-1$ elements let
\[
f_U=\prod_{u\in U\setminus\{\infty\}}(x-u).
\]
If $\infty\notin U$, then $f_U$ is monic of degree $k-1$, and if $\infty\in U$, it has degree $k-2$. In both cases
$f_U\in\mathcal P_k$, $f_U(t)=0$ for $t\in U$, and $f_U(t)\ne0$ for $t\in I\setminus U$ (recall that $f(\infty)$ is the
coefficient of $x^{k-1}$). Moreover, the polynomials $f\in\mathcal P_k$ with $f(t)=0$ for all $t\in U$ are the multiples
$\lambda f_U$, $\lambda\in\F_{q^2}$: for such an $f$ choose $t_0\in I\setminus U$ and put $\lambda=f(t_0)/f_U(t_0)$;
then $f-\lambda f_U$ vanishes at the $k$ elements of $U\cup\{t_0\}$, so it is zero by Step~1 of the proof of
Proposition~\ref{prop:code}.

Let $U\subseteq I$ be a set of $k-1$ elements and let $t,t'\in I\setminus U$. We show that
\begin{equation}\label{eq:exchange}
\theta_{t'}(y)=\mu^{-1}\,\theta_t(\mu y)\quad\text{for all }y\in\F_{q^2},\qquad\text{where }\mu=f_U(t)/f_U(t').
\end{equation}
Let $y\in\F_{q^2}$ and put $f=\lambda f_U$ with $\lambda=y/f_U(t')$, so that $f(t')=y$ and $f(t)=\mu y$. By (T1)
there is $f'\in\mathcal P_k$ with $f'(s)=\theta_s(f(s))$ for all $s\in I$. For $s\in U$ this gives
$f'(s)=\theta_s(0)=0$, so $f'=\lambda'f_U$ with some $\lambda'\in\F_{q^2}$. Hence
$\theta_{t'}(y)=f'(t')=\lambda'f_U(t')$ and $\theta_t(\mu y)=f'(t)=\lambda'f_U(t)=\mu\,\lambda'f_U(t')$, which is
\eqref{eq:exchange}.

For $t\in I$ let $\Lambda_t$ be the set of all $\nu\in\F_{q^2}$ with $\theta_t(\nu z)=\nu\,\theta_t(z)$ for all
$z\in\F_{q^2}$. It contains $0$ and $1$ and is closed under addition and multiplication, so it is a subfield of
$\F_{q^2}$ (a nonzero element $\nu$ has the inverse $\nu^{q^2-2}$). We have $\Lambda_{t'}=\Lambda_t$ for all
$t,t'\in I$: as $n-2\ge k-1$, there is a set $U\subseteq I\setminus\{t,t'\}$ with $k-1$ elements, and if
$\nu\in\Lambda_t$, then $\theta_{t'}(\nu y)=\mu^{-1}\theta_t(\nu\mu y)=\nu\,\theta_{t'}(y)$ by
\eqref{eq:exchange}; so $\Lambda_t\subseteq\Lambda_{t'}$, and the other inclusion follows in the same way. So
$\Lambda_t$ is one and the same field $\Lambda$ for all $t\in I$.

We show that $\Lambda$ contains all cross-ratios. Let $t_1,t_2,t_3,t_4$ be four distinct elements of $I$. As
$n-4\ge k-2$, there is a set $W\subseteq I\setminus\{t_1,t_2,t_3,t_4\}$ with $k-2$ elements. Put $U=W\cup\{t_4\}$
and $U'=W\cup\{t_3\}$, and let $\mu=f_U(t_1)/f_U(t_2)$ and $\mu'=f_{U'}(t_1)/f_{U'}(t_2)$. By \eqref{eq:exchange},
for $U$ and for $U'$ with $t=t_1$ and $t'=t_2$, we have
$\mu^{-1}\theta_{t_1}(\mu y)=\theta_{t_2}(y)=\mu'^{-1}\theta_{t_1}(\mu'y)$ for all $y$, and with $z=\mu y$ this reads
\[
\theta_{t_1}(\nu z)=\nu\,\theta_{t_1}(z)\quad\text{for all }z\in\F_{q^2},\qquad\text{where }\nu=\mu'/\mu .
\]
So $\mu'/\mu\in\Lambda$. For $s\in\{t_1,t_2\}$ let $\mu_s=f_{U'}(s)/f_U(s)$, so that
$\mu'/\mu=\mu_{t_1}/\mu_{t_2}$. The definition of $f_U$ gives
\[
\mu_s=\frac{s-t_3}{s-t_4}\ \ \text{if }s,t_3,t_4\ne\infty,\qquad\mu_s=s-t_3\ \ \text{if }t_4=\infty,\qquad
\mu_s=\frac1{s-t_4}\ \ \text{if }t_3=\infty,\qquad\mu_\infty=1,
\]
and in all cases $\mu_{t_1}/\mu_{t_2}=[t_1,t_2;t_3,t_4]$. So $[t_1,t_2;t_3,t_4]\in\Lambda$. Hence
$K_I\subseteq\Lambda$, that is, every map $\theta_t$ is $K_I$-linear.

If $K_I=\F_{q^2}$, then $\theta_t(x)=\lambda_tx$ for all $x\in\F_{q^2}$, where $\lambda_t=\theta_t(1)$. For
$t,t'\in I$ and a set $U\subseteq I\setminus\{t,t'\}$ with $k-1$ elements, \eqref{eq:exchange} gives
$\lambda_{t'}y=\mu^{-1}\lambda_t\,\mu y$ for all $y$, that is, $\lambda_{t'}=\lambda_t$. So $\lambda_t$ is one and
the same element $\lambda$ for all $t\in I$, and $\theta_t(x)=\lambda x$ for all $t\in I$ and all $x\in\F_{q^2}$.

\emph{Step 3: $K$-linear self-adjoint maps.} 

Let $K=\F_{p^r}$ be a subfield of $\F_{q^2}$ with $r\ge3$, let $Q=p^r$
and $\ell=2h/r$, so that $q^2=Q^\ell$, and let $\gamma\in\F_{q^2}^\times$. Let $\mathcal S$ be the set of all $K$-linear
maps $\theta\colon\F_{q^2}\to\F_{q^2}$ that are self-adjoint with respect to $\Omega_\gamma$, that is, that satisfy
$\Omega_\gamma(\theta(x),y)=\Omega_\gamma(x,\theta(y))$ for all $x,y\in\F_{q^2}$. This is an $\F_p$-vector space. We
show:
\begin{enumerate}
\item[(A)] if $K=\F_{q^2}$, then every $\theta\in\mathcal S$ is of the form $x\mapsto\lambda x$ with
$\lambda\in\F_p$;
\item[(B)] if $K\ne\F_{q^2}$ and $\gamma\notin P$, then $\dim_{\F_p}\mathcal S<h$.
\end{enumerate}
In this step the exponents of $Q$ are read modulo $\ell$: for an integer $j$ we write $x^{Q^j}$ for $x^{Q^{j'}}$,
where $0\le j'<\ell$ and $j'\equiv j\pmod\ell$. Since $x^{Q^\ell}=x$ for $x\in\F_{q^2}$, the rule
$(x^{Q^i})^{Q^j}=x^{Q^{i+j}}$ holds for all integers $i,j$, the map $x\mapsto x^{Q^j}$ is an automorphism of
$\F_{q^2}$, and $\Tr(z^{Q^j})=\Tr(z)$ by \eqref{eq:trp}.

\emph{The shape of a $K$-linear map.} For $\alpha_0,\dots,\alpha_{\ell-1}\in\F_{q^2}$ the map
\begin{equation}\label{eq:Klin}
\theta(x)=\sum_{j\in\mathbb Z/\ell}\alpha_j\,x^{Q^j}
\end{equation}
is $K$-linear, because $\kappa^Q=\kappa$ for $\kappa\in K$. Different tuples $(\alpha_j)$ give different maps, because
a nonzero polynomial of degree at most $Q^{\ell-1}<q^2$ does not vanish at all elements of $\F_{q^2}$. There are
$(q^2)^\ell$ tuples, and there are also $(q^2)^\ell$ $K$-linear maps from $\F_{q^2}$ to itself, since such a map is
given by the images of the $\ell$ elements of a $K$-basis. So every $K$-linear map has a unique representation
\eqref{eq:Klin}.

\emph{Self-adjointness.} Let $\Gamma(x,y)=\Tr(\gamma\,x\,y^p)$ for $x,y\in\F_{q^2}$, so that
$\Omega_\gamma(x,y)=\Gamma(x,y)-\Gamma(y,x)$. We say that a map $\theta\colon\F_{q^2}\to\F_{q^2}$ is
\emph{self-adjoint} with respect to $\Gamma$ if $\Gamma(\theta(x),y)=\Gamma(x,\theta(y))$ for all
$x,y\in\F_{q^2}$; such a map is also self-adjoint with respect to $\Omega_\gamma$. Conversely, let
$\theta\in\mathcal S$, and put $\Gamma_\theta(x,y)=\Gamma(\theta(x),y)-\Gamma(x,\theta(y))$. Then
$\Gamma_\theta(x,y)+\Gamma_\theta(y,x)=\Omega_\gamma(\theta(x),y)-\Omega_\gamma(x,\theta(y))=0$. For
$\kappa\in K$ we have $\Gamma(x,\kappa y)=\Gamma(\kappa^px,y)$, and hence
$\Gamma_\theta(x,\kappa y)=\Gamma_\theta(\kappa^px,y)$, because $\theta$ is $K$-linear and $\kappa^p\in K$.
So for $\lambda\in K$ and $x,y\in\F_{q^2}$,
\[
\Gamma_\theta(\lambda^{p^2}x,y)=\Gamma_\theta(x,\lambda^py)=-\Gamma_\theta(\lambda^py,x)
=-\Gamma_\theta(y,\lambda x)=\Gamma_\theta(\lambda x,y).
\]
As $r\ge3$, the field $K$ has more than $p^2$ elements, so there is $\lambda\in K$ with
$\lambda^{p^2}\ne\lambda$. As $\Gamma_\theta$ is additive in its first argument,
$\Gamma_\theta\big((\lambda^{p^2}-\lambda)x,y\big)=0$ for all $x,y$, and so $\Gamma_\theta=0$. Thus $\mathcal S$
is the set of all $K$-linear maps that are self-adjoint with respect to $\Gamma$.

Now let $\theta$ be as in \eqref{eq:Klin}. We apply $\Tr(z)=\Tr(z^{Q^{-j}})$ to the $j$-th term of the sum and
then replace $j$ by $-i$:
\begin{align*}
\Gamma(\theta(x),y)&=\sum_{j\in\mathbb Z/\ell}\Tr\big(\gamma\alpha_j\,x^{Q^j}y^p\big)
=\Tr\Big(x\sum_{i\in\mathbb Z/\ell}(\gamma\alpha_{-i})^{Q^i}\,\big(y^{Q^i}\big)^p\Big),\\
\Gamma(x,\theta(y))&=\Tr\big(\gamma\,x\,\theta(y)^p\big)
=\Tr\Big(x\sum_{i\in\mathbb Z/\ell}\gamma\,\alpha_i^p\,\big(y^{Q^i}\big)^p\Big).
\end{align*}
By trace duality \eqref{eq:duality}, $\theta$ is self-adjoint with respect to $\Gamma$ if and only if
$\sum_{i=0}^{\ell-1}\delta_i\,y^{pQ^i}=0$ for all $y\in\F_{q^2}$, where
$\delta_i=(\gamma\alpha_{-i})^{Q^i}-\gamma\,\alpha_i^p$. The left-hand side is a polynomial in $y$ of degree at
most $pQ^{\ell-1}<q^2$, so it vanishes for all $y\in\F_{q^2}$ only if all $\delta_i$ are zero. We obtain:
$\theta$ is self-adjoint with respect to $\Omega_\gamma$ if and only if
\begin{equation}\label{eq:selfadj}
(\gamma\alpha_{-i})^{Q^i}=\gamma\,\alpha_i^p\qquad\text{for all }i\in\mathbb Z/\ell .
\end{equation}

\emph{Consequences.} For $i=0$, \eqref{eq:selfadj} says $\alpha_0^p=\alpha_0$, that is, $\alpha_0\in\F_p$. If
$K=\F_{q^2}$, then $\ell=1$ and $\theta(x)=\alpha_0x$; this proves (A). Let $i\ne0$, represented by an integer
with $0<i<\ell$. By \eqref{eq:selfadj} for $i$ we have $\alpha_{-i}^{Q^i}=\gamma^{1-Q^i}\alpha_i^p$, so
$\alpha_{-i}$ is determined by $\alpha_i$. By \eqref{eq:selfadj} for $-i$, raised to the power $Q^i$, we have
$\gamma\,\alpha_i=\gamma^{Q^i}\big(\alpha_{-i}^{Q^i}\big)^p$, and substituting the first relation gives
\[
\alpha_i^{p^2}=\gamma^{(p-1)(Q^i-1)}\,\alpha_i .
\]
This equation has at most $p^2$ solutions $\alpha_i\in\F_{q^2}$. Let $J$ be a subset of
$(\mathbb Z/\ell)\setminus\{0\}$ that contains exactly one element of each set $\{i,-i\}$; it has
$\lfloor\ell/2\rfloor$ elements. A map $\theta\in\mathcal S$ is determined by $\alpha_0\in\F_p$ and by the
coefficients $\alpha_i$ with $i\in J$. Hence $|\mathcal S|\le p\cdot(p^2)^{\lfloor\ell/2\rfloor}$, that is,
\begin{equation}\label{eq:dimS}
\dim_{\F_p}\mathcal S\le1+2\lfloor\ell/2\rfloor\le\ell+1 .
\end{equation}

\emph{Proof of \textup{(B)}.} Let $K\ne\F_{q^2}$. Then $3\le r<2h$, so $\ell\ge2$ and $\ell=2h/r\le2h/3$. For
$h=2$ this does not occur, since $2h=4$ has no divisor $r$ with $3\le r<4$. For $h\ge4$, \eqref{eq:dimS} gives
$\dim_{\F_p}\mathcal S\le2h/3+1<h$. Let $h=3$. Then $r=3$, $\ell=2$ and $Q=q$, and \eqref{eq:selfadj} for $i=1$, where
$-i=i$, and its $q$-th power read
\[
(\gamma\alpha_1)^q=\gamma\,\alpha_1^p,\qquad\gamma^q\alpha_1^{pq}=\gamma\,\alpha_1 .
\]
Suppose that $\alpha_1\ne0$. The two equations give $\gamma^{q-1}=\alpha_1^{p-q}$ and $\gamma^{q-1}=\alpha_1^{1-pq}$,
hence $\alpha_1^{(p-1)(q+1)}=1$. So $\eta:=\alpha_1^{q+1}$ satisfies $\eta^{p-1}=1$ and lies in $\F_p^\times$. The first
equation now reads $\alpha_1^{p+1}=\alpha_1^{q+1}\gamma^{q-1}=\eta\,\gamma^{q-1}$. We raise it to the power $p^2-p+1$.
As $(p+1)(p^2-p+1)=p^3+1=q+1$, the left-hand side becomes $\eta$, and $\eta^{p^2-p+1}=\eta$ because $\eta\in\F_p$. So
$\gamma^{(q-1)(p^2-p+1)}=1$. But $(q-1)(p^2-p+1)=(q-1)(q+1)/(p+1)=N$, and the elements $\gamma$ of $\F_{q^2}^\times$
with $\gamma^N=1$ are the $(p+1)$-th powers, because $\F_{q^2}^\times$ is cyclic of order $(p+1)N$. This contradicts
$\gamma\notin P$. So $\alpha_1=0$, the space $\mathcal S$ consists of the maps $x\mapsto\alpha_0x$ with
$\alpha_0\in\F_p$, and $\dim_{\F_p}\mathcal S=1<3$.

\emph{Step 4: proof of \textup{(1)} and \textup{(2)}.} 

Let $S'$ be equivalent to $S$. A permutation of the coordinates
does not change the set of all $a\in\F_q$ with $aS'\subseteq S'$. So we may assume that $S'$ is the code
\eqref{eq:code} for maps $\sigma'_t$ that satisfy \eqref{eq:sigma}, as explained before the proposition.

(1) Let $K_I=\F_{q^2}$ and let $a\in\F_q$ with $aS'\subseteq S'$. The maps $\theta_t$ of Step~1 have the properties (T1)
and (T2). By Step~2 there is $\lambda\in\F_{q^2}$ with $\theta_t(x)=\lambda x$ for all $t$ and $x$. By (T2) and by
Step~3(A), applied to $K=\F_{q^2}$ (here $r=2h\ge4$) and $\gamma=\beta_t$, we have $\lambda\in\F_p$. The
definition of $\theta_t$ now gives $a\,\sigma'_t(x)=\sigma'_t(\lambda x)=\lambda\,\sigma'_t(x)$ for all $x$, because
$\sigma'_t$ is $\F_p$-linear. Hence $a=\lambda\in\F_p$. As $h\ge2$, we have $\F_q\ne\F_p$, so $S'$ is not
$\F_q$-linear.

(2) For $r=2h$ this is (1). Let $3\le r<2h$, and suppose that $S'$ is $\F_q$-linear. Fix $t\in I$. By Steps~1 and~2 the
maps $\theta_t^{(a)}$, $a\in\F_q$, are $K_I$-linear and self-adjoint with respect to $\Omega_{\beta_t}$, and by (T3)
they form an $\F_p$-vector space of dimension $h$. This space is contained in the space $\mathcal S$ of Step~3 for
$K=K_I$ and $\gamma=\beta_t$. But $\beta_t\notin P$ by (i), so $\dim_{\F_p}\mathcal S<h$ by Step~3(B), a
contradiction.

\emph{Step 5: proof of \textup{(3)}.} Let $V$ be an $\F_p$-subspace of $\F_{q^2}$ with $|V|=p^m$, and let either
$I=V\setminus Z$ with $|Z|=s$ and $(p+1)(s+k-1)\le p^m-2$ (part (d)), or $I=V\cup\{\infty\}$ with $m$ even (part (e)).
As $k\ge2$, in the first case
\begin{equation}\label{eq:sbound}
(p+1)(s+1)\le p^m-2 ,
\end{equation}
and in both cases $m\ge2$. A cross-ratio of four distinct elements of $V\cup\{\infty\}$ is a product of quotients of
nonzero elements of $V$, because the difference of two elements of $V$ lies in $V$. So $K_I\subseteq K_V$, and we have
to show that $v'/v\in K_I$ for all $v,v'\in V\setminus\{0\}$.

\emph{Part \textup{(e)}.} If $v\ne v'$, then $v',v,0,\infty$ are four distinct elements of $I$, and
$[v',v;0,\infty]=v'/v$.

\emph{Part \textup{(d)}, $p$ odd.} By \eqref{eq:sbound}, $4(s+1)\le p^m-2$, so $3s<p^m$. Let $v\in V\setminus\{0\}$.
There are at most $3s$ elements $y\in V$ for which one of $y$, $y+v$, $y+2v$ lies in $Z$. So there is $y\in V$ with
$y,\,y+v,\,y+2v\in I$, and these three elements are distinct. For $t\in I\setminus\{y,y+v,y+2v\}$ put $w=(t-y)/v$. Then
\[
\nu:=[t,y+v;y,y+2v]=\frac{(t-y)\cdot(-v)}{(t-y-2v)\cdot v}=\frac{w}{2-w}\in K_I ,
\]
and $\nu\ne-1$, so $w=2\nu/(1+\nu)\in K_I$. For $t\in\{y,y+v,y+2v\}$ we have $w\in\{0,1,2\}\subseteq K_I$. Hence
$(t-y)/v\in K_I$ for all $t\in I$, and therefore $(t-t')/v\in K_I$ for all $t,t'\in I$. Every $v'\in V$ is of the form
$t-t'$ with $t,t'\in I$, because there are at most $2s<p^m$ elements $t'\in V$ with $t'\in Z$ or $t'+v'\in Z$. So
$v'/v\in K_I$ for all $v'\in V$.

\emph{Part \textup{(d)}, $p=2$.} Now \eqref{eq:sbound} says $3(s+1)\le2^m-2$, so $2^m-2s\ge(2^m+10)/3$. For
$v\in V\setminus\{0\}$ let
\[
Y_v=\{y\in I:\ y+v\in I\}\qquad\text{and}\qquad V_v=V\cap vK_I .
\]
The set $Y_v$ has at least $2^m-2s>0$ elements, and $V_v$ is an $\F_2$-subspace of $V$. Let $y,y'\in Y_v$. If
$y'\notin\{y,y+v\}$, then $y,\,y'+v,\,y+v,\,y'$ are four distinct elements of $I$, and
\[
[y,y'+v;y+v,y']=\frac{(y-y-v)(y'+v-y')}{(y-y')(y'+v-y-v)}=\Big(\frac{v}{y'-y}\Big)^2 .
\]
This is an element of $K_I$. The map $x\mapsto x^2$ is injective on $\F_{q^2}$ and maps the finite field $K_I$ onto
itself, so $v/(y'-y)\in K_I$, that is, $y'-y\in vK_I$. This also holds for $y'\in\{y,y+v\}$. Hence
$Y_v\subseteq y+V_v$, and $|V_v|\ge|Y_v|\ge2^m-2s$. Now let $v,v'\in V\setminus\{0\}$. Then
\[
|V_v\cap V_{v'}|=\frac{|V_v|\cdot|V_{v'}|}{|V_v+V_{v'}|}\ge\frac{(2^m-2s)^2}{2^m}\ge\frac{(2^m+10)^2}{9\cdot2^m}>1 ,
\]
because $(x+10)^2-9x=x^2+11x+100>0$ for $x=2^m$. So there is $w\ne0$ in $V_v\cap V_{v'}$. Then $w/v$ and $w/v'$ lie in
$K_I$, and so does $v'/v$.

This proves $K_I=K_V$ in all cases. Parts (a)--(c) are the case $V=\F_{q^2}$, where $K_V=\F_{q^2}$. In general
$|V|\le|K_V|$ gives $r\ge m\ge2$, and $r=2$ if and only if $V=c\,\F_{p^2}$ for some $c$, by \eqref{eq:KV}.

\emph{Step 6: proof of \textup{(4)}.} Let $K=\F_{p^2}$ and $V=cK$. We consider a code of part (d), with
$I=V\setminus Z$ and $\beta_t=\beta E(t)^{p+1}$, or a code of part (e), with $I=V\cup\{\infty\}$,
$\beta_t=\beta R(t)^{p+1}$ and $\beta_\infty=-\beta\Delta_V$, for which $\tilde R(x):=c^{-D}R(cx)$ lies in $K[x]$. (The
element $c$ is determined by $V$ up to a factor $\kappa\in K^\times$, and replacing $c$ by $c\kappa$ replaces
$\tilde R(x)$ by $\kappa^{-D}\tilde R(\kappa x)$; so this condition does not depend on the choice of $c$.) We have to
find maps $\sigma'_t$ that satisfy \eqref{eq:sigma} and for which the code \eqref{eq:code} is $\F_q$-linear.

\emph{A normal form of the code.} For $t\in V$ we have $t/c\in K$. A polynomial
$f=\sum_{j=0}^{k-1}f_jx^j\in\mathcal P_k$ has the values $f(t)=\sum_j\lambda_j(t/c)^j$ for $t\in V$, and
$f(\infty)=c^{1-k}\lambda_{k-1}$, where $\lambda_j=c^jf_j$ (and $(t/c)^0=1$ also for $t=0$). So with
\[
\chi_t=1,\quad\kappa_{t,j}=(t/c)^j\quad(t\in V),\qquad\qquad\chi_\infty=c^{1-k},\quad\kappa_{\infty,j}=\delta_{j,k-1}
\]
we have
\begin{equation}\label{eq:normal}
f(t)=\chi_t\sum_{j=0}^{k-1}\kappa_{t,j}\,\lambda_j\qquad\text{with }\chi_t\in\F_{q^2}^\times\text{ and }\kappa_{t,j}\in K\quad(t\in I),
\end{equation}
and $(\lambda_0,\dots,\lambda_{k-1})$ runs through $\F_{q^2}^{\,k}$ when $f$ runs through $\mathcal P_k$.

\emph{The coefficients.} We claim that there are $\gamma\in\F_{q^2}^\times\setminus P$ and $\rho_t\in\F_p^\times$ with
\begin{equation}\label{eq:gammat}
\beta_t\,\chi_t^{p+1}=\rho_t\,\gamma\qquad\text{for all }t\in I .
\end{equation}
Recall that $x^{p+1}\in\F_p^\times$ for $x\in K^\times$, because $(x^{p+1})^{p-1}=x^{p^2-1}=1$. In part (d),
$E(t)=\prod_{u\in Z}(t-u)=c^s\prod_{u\in Z}(t/c-u/c)$, and the last product lies in $K^\times$ for $t\in I$. So
\eqref{eq:gammat} holds with $\gamma=\beta c^{s(p+1)}$ and $\rho_t=\prod_{u\in Z}(t/c-u/c)^{p+1}$. In part (e) we have
$R(t)=c^D\tilde R(t/c)$ and $\tilde R(t/c)\in K^\times$ for $t\in V$, so
\eqref{eq:gammat} holds for $t\in V$ with $\gamma=\beta c^{D(p+1)}$ and $\rho_t=\tilde R(t/c)^{p+1}$. For $t=\infty$ we
use that $\Delta_V=\prod_{v\in V\setminus\{0\}}v=c^{p^2-1}\Delta_K=-c^{p^2-1}$ by Lemma~\ref{lem:subspace}, and that
$D=N_2+1-k=p-k$:
\[
\beta_\infty\,\chi_\infty^{p+1}=\beta\,c^{p^2-1}\,c^{(1-k)(p+1)}=\beta\,c^{(p+1)(p-k)}=\gamma ,
\]
so \eqref{eq:gammat} holds with $\rho_\infty=1$. In both parts $\gamma\notin P$, because $\beta\notin P$ and
$\gamma/\beta$ is a $(p+1)$-th power.

The definition of $\Omega_\beta$ gives $\Omega_{\beta\chi^{p+1}}(x,y)=\Omega_\beta(\chi x,\chi y)$ for all
$\chi,x,y\in\F_{q^2}$, and $\Omega_{\rho\gamma}=\rho\,\Omega_\gamma$ for $\rho\in\F_p$. So \eqref{eq:gammat} says
\begin{equation}\label{eq:Omegat}
\Omega_{\beta_t}(\chi_tx,\chi_ty)=\rho_t\,\Omega_\gamma(x,y)\qquad\text{for all }x,y\in\F_{q^2}\text{ and }t\in I.
\end{equation}

\emph{What has to be constructed.} Suppose that we have maps $\psi_a\colon\F_{q^2}\to\F_{q^2}$ for $a\in\F_q$ and an
isometry $\sigma$ from $(\F_{q^2},\Omega_\gamma)$ to $(\F_q^2,b)$ such that
\begin{equation}\label{eq:psi}
\psi_a\text{ is $K$-linear}\qquad\text{and}\qquad\sigma(\psi_a(x))=a\,\sigma(x)\qquad\text{for all }a\in\F_q\text{ and }x\in\F_{q^2}.
\end{equation}
For $\rho\in\F_p^\times$ let $\mathrm d_\rho\colon\F_q^2\to\F_q^2$ be the map $(x,z)\mapsto(\rho x,z)$, and define
\[
\sigma'_t(x)=\mathrm d_{\rho_t}\big(\sigma(\chi_t^{-1}x)\big)\qquad(t\in I,\ x\in\F_{q^2}).
\]
The definition of $b$ gives $b\big(\mathrm d_\rho(u),\mathrm d_\rho(v)\big)=\rho\,b(u,v)$ for all $u,v\in\F_q^2$.
Hence, by \eqref{eq:Omegat},
\[
b\big(\sigma'_t(x),\sigma'_t(y)\big)=\rho_t\,b\big(\sigma(\chi_t^{-1}x),\sigma(\chi_t^{-1}y)\big)
=\rho_t\,\Omega_\gamma(\chi_t^{-1}x,\chi_t^{-1}y)=\Omega_{\beta_t}(x,y),
\]
so the maps $\sigma'_t$ satisfy \eqref{eq:sigma}. Let $S'$ be the code \eqref{eq:code} for these maps, and let
$a\in\F_q$ and $f\in\mathcal P_k$. By \eqref{eq:normal} and \eqref{eq:psi},
\[
a\,\sigma\big(\chi_t^{-1}f(t)\big)=\sigma\Big(\psi_a\Big(\sum_j\kappa_{t,j}\lambda_j\Big)\Big)
=\sigma\Big(\sum_j\kappa_{t,j}\,\psi_a(\lambda_j)\Big)=\sigma\big(\chi_t^{-1}f'(t)\big)\qquad\text{for all }t\in I,
\]
where $f'\in\mathcal P_k$ is the polynomial with $c^jf'_j=\psi_a(\lambda_j)$ for all $j$; it does not depend on $t$.
Multiplication by $a$ on $\F_q^2$ commutes with the map $\mathrm d_{\rho_t}$, so
$a\,\sigma'_t(f(t))=\sigma'_t(f'(t))$ for all $t\in I$. Thus $aS'\subseteq S'$ for all $a\in\F_q$, and $S'$ is
$\F_q$-linear. It remains to construct the maps $\psi_a$ and $\sigma$.

\emph{A Hermitian form.} Let $\mathrm T(z)=\sum_{j=0}^{h-1}z^{p^{2j}}$ be the trace from $\F_{q^2}$ to $K$; it is
$K$-linear, and $\Tr(z)=\mathrm T(z)+\mathrm T(z)^p$. For $x,y\in\F_{q^2}$ let
\[
H(x,y)=\mathrm T(\gamma xy^p)-\mathrm T(\gamma x^py)^p\in K .
\]
The map $H$ is additive in $x$ and in $y$, and since $\kappa^{p^2}=\kappa$ for $\kappa\in K$,
\begin{gather*}
H(\kappa x,y)=\kappa\,H(x,y),\qquad H(x,\kappa y)=\kappa^p\,H(x,y),\\
H(y,x)=-H(x,y)^p,\qquad H(x,y)+H(x,y)^p=\Omega_\gamma(x,y)
\end{gather*}
for all $x,y\in\F_{q^2}$ and $\kappa\in K$. If $H(x,y)=0$ for all $x$, then $\Omega_\gamma(x,y)=0$ for all $x$, and
$y=0$ by Lemma~\ref{lem:omega}. Choose $\iota\in K^\times$ with $\iota^p=-\iota$: for $p=2$ take $\iota=1$, and for odd
$p$ take $\iota=g^{(p+1)/2}$ with a generator $g$ of $K^\times$, so that $\iota^{p-1}=g^{(p^2-1)/2}=-1$. Then
\[
\langle x,y\rangle:=\iota^{-1}H(x,y)
\]
is a nondegenerate \emph{Hermitian form} on the $K$-vector space $\F_{q^2}$, which has dimension $h$: it is $K$-linear
in $x$, additive in $y$, and $\langle y,x\rangle=\langle x,y\rangle^p$.

\emph{Orthonormal bases.} Every nondegenerate Hermitian form $\langle\cdot,\cdot\rangle$ on a finite-dimensional
$K$-vector space $\mathcal E$ has an orthonormal basis. We show this by induction on $\dim\mathcal E$, as in Step~1 of
the proof of Lemma~\ref{lem:isometry}. Let $\mathcal E\ne0$. There is $v\in\mathcal E$ with $\langle v,v\rangle\ne0$.
Otherwise $0=\langle x+y,x+y\rangle=\langle x,y\rangle+\langle x,y\rangle^p$ for all $x,y\in\mathcal E$; replacing $x$
by $\kappa x$ we get $\kappa\langle x,y\rangle+(\kappa\langle x,y\rangle)^p=0$ for all $\kappa\in K$, and as the
polynomial $z+z^p$ does not vanish at all elements of $K$, this forces $\langle x,y\rangle=0$ for all $x,y$, which
contradicts the nondegeneracy. Now $\langle v,v\rangle=\langle v,v\rangle^p$ lies in $\F_p^\times$. The map
$\kappa\mapsto\kappa^{p+1}$ from $K^\times$ to $\F_p^\times$ is surjective, because every element has at most $p+1$
preimages and $|K^\times|=(p+1)(p-1)$. As $\langle\kappa v,\kappa v\rangle=\kappa^{p+1}\langle v,v\rangle$, we may
replace $v$ by a multiple and assume $\langle v,v\rangle=1$. Let
$v^\perp=\{x\in\mathcal E:\langle x,v\rangle=0\}$. Then $\mathcal E=Kv\oplus v^\perp$: for $x\in\mathcal E$ the vector
$x-\langle x,v\rangle v$ lies in $v^\perp$, and $\kappa v\in v^\perp$ only for $\kappa=0$. The form is nondegenerate on
$v^\perp$, because a vector of $v^\perp$ that is orthogonal to $v^\perp$ is also orthogonal to $v$, hence to
$\mathcal E$. So the induction hypothesis gives an orthonormal basis of $v^\perp$, which together with $v$ is an
orthonormal basis of $\mathcal E$.

\emph{The maps $\psi_a$.} Let $a_1,\dots,a_h$ be an $\F_p$-basis of $\F_q$, let $G$ be the $h\times h$ matrix with the
entries $G_{ij}=\tr(a_ia_j)$, and for $a\in\F_q$ let $M(a)$ be the $h\times h$ matrix over $\F_p$ with
$a\,a_j=\sum_iM(a)_{ij}\,a_i$ for all $j$. Then $M(a+a')=M(a)+M(a')$, $M(aa')=M(a)M(a')$, and $M(1)$ is the identity
matrix. The matrix $G$ is symmetric, and it is invertible: if $z_1,\dots,z_h\in\F_p$ and $\sum_jG_{ij}z_j=0$ for all
$i$, then $\tr\big(x\sum_jz_ja_j\big)=0$ for all $x\in\F_q$, so $\sum_jz_ja_j=0$ by the argument after \eqref{eq:Bb},
and all $z_j$ are zero. Moreover
\begin{equation}\label{eq:GM}
\sum_iM(a)_{ij}\,G_{ij'}=\tr(a\,a_ja_{j'})=\sum_iG_{ji}\,M(a)_{ij'}\qquad\text{for all }j,j' .
\end{equation}
On $K^h$ the form $\langle x,y\rangle_G=\sum_{i,j}G_{ij}\,x_iy_j^p$ is Hermitian, because $G$ is symmetric with entries
in $\F_p$, and nondegenerate, because $G$ is invertible. Both $(K^h,\langle\cdot,\cdot\rangle_G)$ and
$(\F_{q^2},\langle\cdot,\cdot\rangle)$ have orthonormal bases, and the $K$-linear map from $K^h$ to $\F_{q^2}$ that
sends the first orthonormal basis to the second is bijective and preserves the forms. Let $w_1,\dots,w_h\in\F_{q^2}$ be
the images of the standard basis vectors of $K^h$ under this map. They form a $K$-basis of $\F_{q^2}$ with
\[
\langle w_i,w_j\rangle=G_{ij},\qquad\text{that is,}\qquad H(w_i,w_j)=\iota\,\tr(a_ia_j)\qquad\text{for all }i,j .
\]
For $a\in\F_q$ let $\psi_a$ be the $K$-linear map from $\F_{q^2}$ to itself with
\[
\psi_a(w_j)=\sum_iM(a)_{ij}\,w_i\qquad(1\le j\le h).
\]
Then $\psi_{a+a'}=\psi_a+\psi_{a'}$, $\psi_{aa'}=\psi_a\circ\psi_{a'}$ and $\psi_1=\mathrm{id}$. As the entries of
$M(a)$ lie in $\F_p$, \eqref{eq:GM} gives
$H(\psi_a(w_j),w_{j'})=\iota\sum_iM(a)_{ij}G_{ij'}=\iota\sum_iG_{ji}M(a)_{ij'}=H(w_j,\psi_a(w_{j'}))$. Since $\psi_a$ is
$K$-linear, and $H(x,y)$ is $K$-linear in $x$ and satisfies $H(x,\kappa y)=\kappa^pH(x,y)$, it follows that
\begin{equation}\label{eq:Hsa}
H(\psi_a(x),y)=H(x,\psi_a(y))\qquad\text{for all }x,y\in\F_{q^2}\text{ and }a\in\F_q .
\end{equation}
In particular, as $\Omega_\gamma=H+H^p$, every $\psi_a$ is self-adjoint with respect to $\Omega_\gamma$.

\emph{The form $\omega_\psi$ and the map $\sigma$.} By the rules for $\psi_a$, the definition $a\cdot x:=\psi_a(x)$ makes
$\F_{q^2}$ a vector space over $\F_q$. Its dimension is $2$, because it has $q^2$ elements. For $x,y\in\F_{q^2}$ the
map $a\mapsto\Omega_\gamma(\psi_a(x),y)$ from $\F_q$ to $\F_p$ is $\F_p$-linear, so there is a unique element
$\omega_\psi(x,y)\in\F_q$ with
\begin{equation}\label{eq:omega}
\tr\big(a\,\omega_\psi(x,y)\big)=\Omega_\gamma(\psi_a(x),y)\qquad\text{for all }a\in\F_q .
\end{equation}
(The $\F_p$-linear map that sends $w\in\F_q$ to the linear form $a\mapsto\tr(aw)$ is injective, again by the argument
after \eqref{eq:Bb}, and so it is a bijection from $\F_q$ onto the space of all $\F_p$-linear forms on $\F_q$.) We claim
that $\omega_\psi$ is a nondegenerate alternating $\F_q$-bilinear form. It is additive in $x$ and in $y$. Let $e\in\F_q$.
Then $\tr\big(a\,\omega_\psi(\psi_e(x),y)\big)=\Omega_\gamma(\psi_{ae}(x),y)=\tr\big(ae\,\omega_\psi(x,y)\big)$ for all $a$, so
$\omega_\psi(\psi_e(x),y)=e\,\omega_\psi(x,y)$. As $\psi_e$ is self-adjoint,
$\tr\big(a\,\omega_\psi(x,\psi_e(y))\big)=\Omega_\gamma(\psi_a(x),\psi_e(y))=\Omega_\gamma(\psi_{ae}(x),y)$, so
$\omega_\psi(x,\psi_e(y))=e\,\omega_\psi(x,y)$ as well. Next, the element $z=H(\psi_a(x),x)$ of $K$ satisfies
$z=H(x,\psi_a(x))=-z^p$ by \eqref{eq:Hsa} and by $H(y,x)=-H(x,y)^p$. So $\Omega_\gamma(\psi_a(x),x)=z+z^p=0$ for all
$a$, and $\omega_\psi(x,x)=0$. Finally, \eqref{eq:omega} for $a=1$ says
\[
\tr\big(\omega_\psi(x,y)\big)=\Omega_\gamma(x,y) ,
\]
so if $\omega_\psi(x,y)=0$ for all $x$, then $y=0$.

Choose $x_1\ne0$ in $\F_{q^2}$. There is $y'$ with $\omega_\psi(x_1,y')\ne0$, because otherwise
$\Omega_\gamma(x_1,y)=\tr\big(\omega_\psi(x_1,y)\big)=0$ for all $y$, which contradicts Lemma~\ref{lem:omega}; and $y_1=\psi_e(y')$ with
$e=\omega_\psi(x_1,y')^{-1}$ satisfies $\omega_\psi(x_1,y_1)=1$. Since $\omega_\psi(x_1,\psi_e(x_1))=e\,\omega_\psi(x_1,x_1)=0$ for all
$e\in\F_q$, the element $y_1$ is not an $\F_q$-multiple of $x_1$. So $x_1,y_1$ is an $\F_q$-basis, and every element of
$\F_{q^2}$ is $\psi_a(x_1)+\psi_e(y_1)$ with unique $a,e\in\F_q$. Let
\[
\sigma\big(\psi_a(x_1)+\psi_e(y_1)\big)=(a,e)\qquad(a,e\in\F_q).
\]
This is an $\F_p$-linear bijection from $\F_{q^2}$ to $\F_q^2$, and $\sigma(\psi_a(x))=a\,\sigma(x)$ for all $a\in\F_q$
and $x\in\F_{q^2}$. Since $\omega_\psi$ is $\F_q$-bilinear and alternating with $\omega_\psi(x_1,y_1)=1$,
\[
\omega_\psi\big(\psi_a(x_1)+\psi_e(y_1),\,\psi_{a'}(x_1)+\psi_{e'}(y_1)\big)=ae'-ea' ,
\]
and therefore $\Omega_\gamma(x,y)=\tr\big(\omega_\psi(x,y)\big)=b\big(\sigma(x),\sigma(y)\big)$ for all $x,y\in\F_{q^2}$. So
$\sigma$ is an isometry from $(\F_{q^2},\Omega_\gamma)$ to $(\F_q^2,b)$, and \eqref{eq:psi} holds. This completes the
proof of (4).

\emph{The last statement.} By (2) and (3), a code of Theorem~\ref{thm:main} with $h\ge2$ and $k\ge2$ is not equivalent
to an $\F_q$-linear code unless $V=c\,\F_{p^2}$. In parts (a)--(c), $V=\F_{q^2}\ne c\,\F_{p^2}$. If $V=c\,\F_{p^2}$,
then $p^m=p^2$; in part (d) the condition $(p+1)(s+k-1)\le p^2-2$ implies $k<p$, and in part (e) $k\le N_2+1=p$. So
$k>p$ implies $V\ne c\,\F_{p^2}$.
\end{proof}

\begin{remark}\label{rem:linearcomp}
(a) The stabilizers that were constructed for the tables are not
$\F_q$-linear when $h\ge2$ and $k\ge2$ (see (5) in Section~\ref{sec:verification}). Proposition~\ref{prop:linear}
shows that, unless $V=c\,\F_{p^2}$, this does not depend on the choice of the maps $\sigma_t$: no code equivalent to
$S$ is $\F_q$-linear. If $K_I=\F_{q^2}$, in particular in parts (a)--(c), a code equivalent to $S$ is not even closed
under multiplication by a single element of $\F_q\setminus\F_p$. For example, no code equivalent to the stabilizer of
$\qc{16}{6}{6}{4}$ in Section~\ref{sec:verification} is closed under multiplication by an element of
$\F_4\setminus\F_2$. 
In the cases of Proposition~\ref{prop:linear}(4), on the other hand, the fact that the
constructed stabilizers are not $\F_q$-linear is a property of the maps $\sigma_t$ that were used -- other maps
$\sigma_t$ give $\F_q$-linear stabilizers. The remaining codes with $V=c\,\F_{p^2}$ are codes of part (e) that are
not covered by Proposition~\ref{prop:linear}(4). For them see (b) and (c).

(b) \emph{The exceptional subspaces.} For $V=c\,\F_{p^2}$ the codes of Theorem~\ref{thm:main} have length at most
$p^2+1$ and $k\le p$, so $d\le p+1$. Hence no code of Theorem~\ref{thm:main} with $h\ge2$ and $d>p+1$ is equivalent to
an $\F_q$-linear code; this includes all codes with $d>q+1$. The smallest code to which
Proposition~\ref{prop:linear}(4) applies is $\qc{5}{1}{3}{4}$, from part (e) with $V=\F_4$, $k=2$ and $R=1$.
Proposition~\ref{prop:linear} does not decide the codes of part (e) with $V=c\,\F_{p^2}$ for which $c^{-D}R(cx)$ has a
coefficient outside $\F_{p^2}$. This is the case for $R=(x-u)^D$ with $u\notin V$ and $D\ge1$, the choice made in the
proof of Theorem~\ref{thm:main}: the coefficient of $x^{D-1}$ in $c^{-D}R(cx)=(x-u/c)^D$ is $-Du/c$, and
$1\le D\le p-2$ and $u/c\notin\F_{p^2}$. In particular it is always the case for $D=1$, that is, for $k=p-1$.

(c) \emph{Computations.} Independently of the proof above, the question was decided by computer for $519$ codes of
Theorem~\ref{thm:main} with $q\in\{4,8,9,16,25,27\}$ and $k\ge2$, from all parts of the theorem. For each code, the
space of all tuples $(\theta_t)_{t\in I}$ of $\F_p$-linear maps with the property (T1) was computed by linear algebra,
and then its subspace $\mathcal S_I$ of the tuples that satisfy (T2) and $\Omega_{\beta_t}(\theta_t(x),x)=0$ for all
$t$ and $x$; the maps $\theta_t$ of Step~1 have this last property too, because $b(au,u)=0$. By Step~1, if $S$ is
equivalent to an $\F_q$-linear code, then $\mathcal S_I$ contains a field with $q$ elements, namely the set of the
tuples $(\theta_t^{(a)})_{t\in I}$, $a\in\F_q$, with addition and composition in every coordinate. The first space had
dimension $4h^2/r$ in all cases; this is the dimension of the space of all $K_I$-linear maps from $\F_{q^2}$ to itself
(compare Step~2). For the $432$ codes with $K_I=\F_{q^2}$ and for the $42$ codes with $3\le r<2h$, the dimension of $\mathcal S_I$ was $1$ or $2$ and less than $h$; so these codes are not
equivalent to $\F_q$-linear codes, as Proposition~\ref{prop:linear} says. Of the $45$ codes with $V=c\,\F_{p^2}$, $32$
are covered by Proposition~\ref{prop:linear}(4); for each of them $\dim_{\F_p}\mathcal S_I=h^2$, a field with $q$
elements was found in $\mathcal S_I$, and an equivalent stabilizer was constructed from it and checked to be
$\F_q$-linear and self-orthogonal. The remaining $13$ codes, with $q\in\{9,25,27\}$, are codes of part (e) that are not
covered by (4). For all of them $\dim_{\F_p}\mathcal S_I=1$, so they are not equivalent to $\F_q$-linear codes. We do
not know whether this is true for all codes of part (e) with $V=c\,\F_{p^2}$ that are not covered by (4).
\end{remark}

\begin{remark}[coordinate changes that are not isometries]\label{rem:gl}
(a) \emph{Arbitrary $\F_p$-linear bijections.} In the definition of equivalent stabilizers the maps $\tau_i$ are
isometries of $(\F_q^2,b)$, that is, elements of $\mathrm{Sp}_{2h}(p)$. One may ask what happens if arbitrary
$\F_p$-linear bijections of $\F_q^2$ are admitted, that is, all elements of $\GL_{2h}(\F_p)$. Then every code
\eqref{eq:code} can be mapped to an $\F_q$-linear code, but the image is in general not a stabilizer. Indeed, let
$\xi\in\F_{q^2}\setminus\F_q$, and let $\pi\colon\F_{q^2}\to\F_q^2$ be the $\F_q$-linear bijection with
$\pi(x_1+x_2\xi)=(x_1,x_2)$ for $x_1,x_2\in\F_q$. The maps $\tau_t=\pi\circ\sigma_t^{-1}$, $t\in I$, are
$\F_p$-linear bijections of $\F_q^2$, and applied in the coordinates $t\in I$ they map $S$ onto
\[
\pi(C)=\big\{\big(\pi(f(t))\big)_{t\in I}:\ f\in\mathcal P_k\big\},\qquad\text{where}\quad
C=\big\{(f(t))_{t\in I}:\ f\in\mathcal P_k\big\}
\]
is the Reed--Solomon code over $\F_{q^2}$ (extended by the coordinate $f(\infty)$ if $\infty\in I$). The code
$\pi(C)$ is $\F_q$-linear; it is even an $\F_{q^2}$-subspace when $\F_q^2$ is identified with $\F_{q^2}$ by $\pi$. Its words have the same weights as the words of $S$. The form $B$,
however, is in general not preserved. For $x=x_1+x_2\xi$ and $y=y_1+y_2\xi$ with $x_1,x_2,y_1,y_2\in\F_q$ we have
$xy^q-x^qy=(x_1y_2-x_2y_1)(\xi^q-\xi)$. With $c_\xi=(\xi^q-\xi)^{-1}$, which satisfies $c_\xi^q=-c_\xi$, this gives
\[
b\big(\pi(x),\pi(y)\big)=\tr(x_1y_2-x_2y_1)=\tr\big(c_\xi\,xy^q+(c_\xi\,xy^q)^q\big)=\Tr\big(c_\xi\,xy^q\big).
\]
So the value of $B$ on the two words of $\pi(C)$ that belong to $f,g\in\mathcal P_k$ is
$\Tr\big(c_\xi\sum_{t\in I}f(t)g(t)^q\big)$. Here $f$ can be replaced by $\lambda f$ for every $\lambda\in\F_{q^2}$.
Hence $\pi(C)$ is self-orthogonal with respect to $B$ if and only if
\[
\sum_{t\in I}f(t)\,g(t)^q=0\qquad\text{for all }f,g\in\mathcal P_k,
\]
that is, if and only if $C$ is Hermitian self-orthogonal.

For $I=\F_{q^2}$ this holds if and only if $k\le q-1$. Indeed, the sum is
$\sum_{i,j}f_ig_j^q\sum_{t\in\F_{q^2}}t^{i+qj}$, where $i$ and $j$ run from $0$ to $k-1$. If $k\le q-1$, then
$i+qj\le(q-2)(q+1)<q^2-1$ for all these $i,j$, and all inner sums are zero by \eqref{eq:powersum}. If $k\ge q$, then $f=g=x^{q-1}$ gives
$\sum_tt^{q^2-1}=-1$. So for $I=\F_{q^2}$ and $k\le q-1$ the code $\pi(C)$ is an $\F_q$-linear stabilizer, namely the
classical stabilizer of a code $\qc{q^2}{q^2-2k}{k+1}{q}$ \cite{GBR04}. For $h\ge2$ and $2\le k\le q-1$,
Theorem~\ref{thm:main}(a) gives a code with the same parameters, and its stabilizer $S$ is mapped onto $\pi(C)$ by
the maps $\tau_t$; but $S$ and $\pi(C)$ are not equivalent, by Proposition~\ref{prop:linear}. For $k\ge q$ the code
$\pi(C)$ is not self-orthogonal, so it is not a stabilizer at all.

The reason why only isometries are admitted in the definition of equivalence is the following. The vectors of
$\F_q^{2n}$ stand for the operators $X(x_1)Z(z_1)\otimes\cdots\otimes X(x_n)Z(z_n)$, and the form $B$ records which of
them commute; see \eqref{eq:form}. The operators of a stabilizer have to commute, because the quantum code is a common
eigenspace of these operators; this is the condition $S\subseteq S^\perp$. For one qudit, the operators
$P_u=X(x)Z(z)$, $u=(x,z)\in\F_q^2$, satisfy $P_{u'}P_u=\zeta^{b(u,u')}P_uP_{u'}$, and conjugation by a unitary operator
preserves these relations. So an $\F_p$-linear bijection of $\F_q^2$ that does not preserve $b$ is not induced by a
unitary operation on the qudit: it changes the commutation relations. The image of a stabilizer under such bijections
is an additive code with the same weights, but in general it is not self-orthogonal; then its operators do not
commute, and it does not define a quantum code. If the image is self-orthogonal, it defines a quantum code, but this
code need not be equivalent to the original one, as we have just seen.

(b) \emph{The example $\qc{16}{6}{6}{4}$.} For the stabilizer $S$ of $\qc{16}{6}{6}{4}$ in
Section~\ref{sec:verification} we have $q=4$, $k=5$, $I=\F_{16}$, and $\sigma_t=\sigma$ for all $t$. A coordinate of
$S$ is an element of $\F_4^2$, which has dimension $4$ over $\F_2$. So the bijections of (a) form the group
$\GL_4(\F_2)$ of order $20160$, and the isometries form its subgroup $\mathrm{Sp}_4(2)$, of order $720$ and index $28$.
With $\xi$ as in Section~\ref{sec:verification} we have $\xi^4-\xi=1$, so $c_\xi=1$ and
$b(\pi(x),\pi(y))=\Tr(xy^4)$, and $\tau=\pi\circ\sigma^{-1}$ is the $\F_2$-linear map with
\[
\tau(1,0)=(1,0),\qquad\tau(\omega,0)=(\omega^2,0),\qquad\tau(0,1)=(\omega^2,\omega),\qquad
\tau(0,\omega)=(\omega^2,\omega^2).
\]
Applied in all $16$ coordinates, $\tau$ maps $S$ onto $\pi(C)$, where $C=\mathrm{RS}_5(\F_{16})$ is a $[16,5,12]$
code over $\F_{16}$. So $\tau(S)$ is $\F_4$-linear, and $\F_{16}$-linear when $\F_4^2$ is identified with $\F_{16}$. But
$k=5\ge q$, and $\tau(S)$ is not self-orthogonal: the only pair $(i,j)$ with $0\le i,j\le4$ for which $i+4j$ is a
positive multiple of $15$ is $(3,3)$, so $\sum_tf(t)g(t)^4=f_3g_3^4$ by \eqref{eq:powersum} (note that $t^e=t^{e-15}$
for $e>15$), and the value of $B$ on the words of $\pi(C)$ that belong to $f$ and $g$ is $\Tr(f_3g_3^4)$. This form has rank $4$ on $\tau(S)$. So $\tau(S)$ is a classical code only; its
operators do not commute, and no quantum code belongs to it.

By computer we applied each of the $20160$ elements $\tau$ of $\GL_4(\F_2)$ in all $16$ coordinates of $S$. For $360$
of them the image is $\F_4$-linear; these are the $\tau$ for which $\tau\circ\sigma\colon\F_{16}\to\F_4^2$ is
$\F_4$-linear or satisfies $\tau\sigma(\lambda x)=\lambda^2\,\tau\sigma(x)$ for all $\lambda\in\F_4$ and
$x\in\F_{16}$, and $360=2\,|\GL_2(\F_4)|$. For $7200$ of them the image is self-orthogonal; these are the $\tau$ with
$b(\tau\sigma(x),\tau\sigma(y))=\Omega_{\beta'}(x,y)$ for all $x,y\in\F_{16}$, for one of the $10$ elements $\beta'$ of
$\F_{16}^\times$ that are not cubes, and $7200=10\,|\mathrm{Sp}_4(2)|$. For no element of $\GL_4(\F_2)$ the image is
both $\F_4$-linear and self-orthogonal.

(c) \emph{Different maps in different coordinates.} In the same example let $\tau_t\in\GL_4(\F_2)$ be arbitrary for
$t\in\F_{16}$, and let $S'=\{(\tau_t\sigma(f(t)))_{t\in\F_{16}}:f\in\mathcal P_5\}$ be the image of $S$. The forms
$\Omega'_t(x,y)=b(\tau_t\sigma(x),\tau_t\sigma(y))$ are nondegenerate alternating $\F_2$-bilinear forms on $\F_{16}$,
and $S'$ is self-orthogonal if and only if
\[
\sum_{t\in\F_{16}}\Omega'_t\big(f(t),g(t)\big)=0\qquad\text{for all }f,g\in\mathcal P_5 .
\]
A computer calculation shows that the tuples $(\Omega'_t)_{t\in\F_{16}}$ of alternating $\F_2$-bilinear forms on
$\F_{16}$ with this property form an $\F_2$-space of dimension $12$, and that this space consists of the tuples
$(\Omega_{\gamma(t)})_{t\in\F_{16}}$ with $\gamma\in\F_{16}[x]$ of degree at most $2$. (These tuples have the property
by Lemma~\ref{lem:sum} and \eqref{eq:powersum}.) By Lemma~\ref{lem:omega} all forms of such a tuple are nondegenerate
only if no value $\gamma(t)$ is zero or a cube, and, again by computer, this is the case only for the $10$ constant
polynomials $\gamma=\beta'$. So if $S'$ is self-orthogonal, then the maps $\sigma'_t=\tau_t\circ\sigma$ satisfy
\eqref{eq:sigma} with $\beta_t=\beta'$ for all $t$, and $S'$ is again a stabilizer of Theorem~\ref{thm:main}(a) for
$k=5$, with $\beta'$ in place of $\beta$. By Proposition~\ref{prop:linear}(1), $S'$ is not closed under multiplication
by an element of $\F_4\setminus\F_2$. A permutation of the coordinates affects neither $\F_4$-linearity nor
self-orthogonality. Thus no transformation of $\F_4^{32}$ that consists of a permutation of the $16$ coordinates and of
an element of $\GL_4(\F_2)$ in each coordinate maps $S$ onto an $\F_4$-linear stabilizer: the image is not
$\F_4$-linear, or it is not self-orthogonal. For the elements of $\mathrm{Sp}_4(2)^{16}$, that is, for isometries in
all coordinates, the image is always self-orthogonal, and the statement is that it is never $\F_4$-linear; this is
Proposition~\ref{prop:linear}(1). For other elements of $\GL_4(\F_2)^{16}$ the image can be $\F_4$-linear, as in (b),
but then it is not self-orthogonal.
\end{remark}

\begin{remark}\label{rem:span}
 Consider the $\F_4$-linear span of the stabilizer of the $\qc{16}{6}{6}{4}$ example.  

(a) \emph{A code $\qc{16}{2}{6}{4}$.} Let $S$ be the stabilizer of the example $\qc{16}{6}{6}{4}$ in
Section~\ref{sec:verification}, with the isometry $\sigma$ that is used there. It is not $\F_4$-linear: $|S|=4^{10}$,
and the $\F_4$-linear span $\F_4S=S+\omega S$ of $S$ has $4^{14}$ elements. However, $\F_4S$ is again self-orthogonal
with respect to $B$; this is proved in (b). So $\F_4S$ is the stabilizer of an $\F_4$-linear quantum code of length
$16$ with $\kappa=16-14=2$. Its minimum distance $d$ is at least $6$, because
$S\subseteq\F_4S\subseteq(\F_4S)^\perp\subseteq S^\perp$ and $S^\perp$ has minimum weight $6$. A computation shows
that $(\F_4S)^\perp$ has $2520$ words of weight $6$, and that the minimum weight of $\F_4S$ is $8$. Hence $d=6$, and
$\F_4S$ is the stabilizer of a pure $\F_4$-linear code
\[
\qc{16}{2}{6}{4}.
\]
This is not a QMDS code, since the quantum Singleton bound allows $d=8$ for $n=16$ and $\kappa=2$. In the tables
\cite{Grassl} the bounds for $n=16$ and $\kappa=2$ are $6\le d\le8$. The code is different from the code
$\qc{16}{6}{6}{4}$ of the example: its stabilizer is larger, and it encodes two qudits instead of six.

(b) \emph{The role of $\sigma$.} Whether $\F_4S$ is self-orthogonal depends on the isometry $\sigma$, although all
isometries for the same $\beta$ give equivalent codes $S$ (Remark~\ref{rem:procedure}). The reason is that an isometry
of $(\F_4^2,b)$ need not be $\F_4$-linear, so it need not map $\F_4S$ onto the $\F_4$-linear span of the image of $S$.
Let $q=4$, $k=5$ and $I=\F_{16}$, let $\beta\in\F_{16}^\times$ be not a cube, and let $\sigma_t=\sigma$ for all $t$,
where $\sigma$ is an arbitrary isometry as in \eqref{eq:sigma}. Recall from Section~\ref{sec:prelim} the
$\F_4$-bilinear form $\langle u,v\rangle_s$, for which $B(\lambda u,v)=\tr(\lambda\langle u,v\rangle_s)$ for all
$\lambda\in\F_4$. So $\F_4S$ is self-orthogonal with respect to $B$ if and only if $\langle u,v\rangle_s=0$ for all
$u,v\in S$. Every $\F_2$-linear map $\F_{16}\to\F_4$ is of the form $x\mapsto\Tr_{16/4}(\alpha x+\gamma x^2)$ with
$\alpha,\gamma\in\F_{16}$, where $\Tr_{16/4}(y)=y+y^4$: there are $2^8$ such maps, and the $2^8$ pairs
$(\alpha,\gamma)$ give different maps. Hence
\[
\sigma(x)=\big(\Tr_{16/4}(\alpha_1x+\gamma_1x^2),\ \Tr_{16/4}(\alpha_2x+\gamma_2x^2)\big)
\qquad\text{with }\alpha_1,\gamma_1,\alpha_2,\gamma_2\in\F_{16}.
\]
Let $\delta=\gamma_1\gamma_2^4+\gamma_1^4\gamma_2$. Then $\delta^4=\delta$, so $\delta\in\F_4$. For the words
$u,v\in S$ that belong to $f,g\in\mathcal P_5$ we have
\begin{equation}\label{eq:span}
\langle u,v\rangle_s=\delta\rho\,(\delta+\rho),\qquad\text{where}\quad\rho=\Tr_{16/4}(f_3g_3^4)
\end{equation}
and $f_3$, $g_3$ are the coefficients of $x^3$ in $f$ and $g$. Here $\rho$ takes all values in $\F_4$, and
$\delta\rho(\delta+\rho)\ne0$ if $\delta\ne0$ and $\rho\notin\{0,\delta\}$. Hence $\F_4S$ is self-orthogonal if and
only if $\delta=0$, that is, if and only if $\gamma_1$ and $\gamma_2$ are linearly dependent over $\F_4$. For the
isometry of the example one finds
\[
\sigma(x)=\big(\Tr_{16/4}(\omega x+\xi^4x^2),\ \Tr_{16/4}(\omega^2x)\big),
\]
so $\gamma_2=0$ and $\delta=0$. By computer, $\delta=0$ for $360$ of the $720$ isometries $\sigma$ for $\beta=\xi$.
For each of these, $\F_4S$ is the stabilizer of a pure code $\qc{16}{2}{6}{4}$, with the weights given in (a). For the
other $360$ isometries, $\F_4S$ also has $4^{14}$ elements, but it is not self-orthogonal.

To prove \eqref{eq:span}, let $\sigma=(\sigma_1,\sigma_2)$ and $\phi(x,y)=\sigma_1(x)\sigma_2(y)-\sigma_2(x)\sigma_1(y)$.
Then $\langle u,v\rangle_s=\sum_{t\in\F_{16}}\phi(f(t),g(t))$, and $\tr\phi(x,y)=b(\sigma(x),\sigma(y))=\Omega_\beta(x,y)$
by \eqref{eq:sigma}. Since $\sigma_i(x)=\alpha_ix+\gamma_ix^2+\alpha_i^4x^4+\gamma_i^4x^8$, we have
\[
\phi(x,y)=\sum_{l\ne l'}m_{ll'}\,x^{2^l}y^{2^{l'}}\qquad(l,l'\in\{0,1,2,3\})
\]
with $m_{l'l}=m_{ll'}$, $m_{02}=\alpha_1\alpha_2^4+\alpha_1^4\alpha_2$ and $m_{13}=\delta$ (signs do not matter in
characteristic $2$). By \eqref{eq:powersum}, the sum $\sum_{t\in\F_{16}}t^e$ is $1$ if $e$ is a positive multiple of
$15$, and it is $0$ for all other $e\ge0$ (note that $t^e=t^{e-15}$ for $e>15$). For $0\le i,j\le4$ and $l\ne l'$, the
exponent $i2^l+j2^{l'}$ is a positive multiple of $15$ only if $i=j=3$ and $\{l,l'\}$ is $\{0,2\}$ or $\{1,3\}$. Hence
\[
\langle u,v\rangle_s=m_{02}\big(f_3g_3^4+f_3^4g_3\big)+\delta\big(f_3^2g_3^8+f_3^8g_3^2\big)=m_{02}\,\rho+\delta\rho^2 .
\]
Finally, $\tr\phi=\phi+\phi^2$. In $\phi^2$ the term $m_{31}x^8y^2$ of $\phi$ becomes $\delta^2x^{16}y^4$, and
$x^{16}=x$ on $\F_{16}$; so the coefficient of $xy^4$ in $\tr\phi$ is $m_{02}+\delta^2$. In
$\Omega_\beta(x,y)=\Tr(\beta(xy^2+x^2y))$ only the monomials $x^{2^l}y^{2^{l'}}$ with $l'-l\equiv\pm1\pmod4$ occur.
A polynomial of degree less than $16$ in each of $x$ and $y$ is determined by its values on $\F_{16}^2$, so
$m_{02}=\delta^2$, and \eqref{eq:span} follows.

(c) \emph{Magma.} The difference between $S$ and $\F_4S$ matters when the example is entered into a computer algebra
system. Let $M$ be the $20\times32$ matrix over $\F_4$ whose rows are the generators $(x\,|\,z)$ of $S$. The Magma
command \texttt{QuantumCode(M :\ ExtendedFormat := true)} forms the $\F_4$-linear span of the rows of $M$, and it
returns the code $\qc{16}{2}{6}{4}$ with the stabilizer $\F_4S$. The code $\qc{16}{6}{6}{4}$ with the stabilizer $S$ is
obtained from the $\F_2$-linear span of the rows, with
\texttt{QuantumCode(AdditiveCode(GF(2), M) :\ ExtendedFormat := true)}. (Tested with Magma V2.30-1.)
\end{remark}

\section{The general picture: blocks, forms and spreads}\label{sec:dictionary}

The codes of Proposition~\ref{prop:code} are given by a formula. In this section we describe \emph{all} pure QMDS
stabilizer codes in terms of linear algebra over $\F_p$ (Theorem~\ref{thm:dictionary}), and we locate the codes of
Proposition~\ref{prop:code} in this description. The section is not used in the proof of Theorem~\ref{thm:main}.

Fix an $\F_p$-basis $e_1,\dots,e_{2h}$ of $\F_q^2$ and let $J\in\F_p^{2h\times2h}$ be the Gram matrix, in this
basis, of the form $b$ of Section~\ref{sec:forms}. So $J$ is alternating (skew-symmetric with zero diagonal) and
invertible, because $b$ is nondegenerate. A generator matrix of an $\F_p$-subspace $S\subseteq\F_q^{2n}$ is written
\[
H=(C_1\,|\,C_2\,|\cdots|\,C_n)\in\F_p^{m\times2hn},\qquad m=\dim_{\F_p}S,
\]
with blocks $C_i\in\F_p^{m\times2h}$ holding the coordinates of $(x_i,z_i)$. Let $\Alt_m$ be the space of
alternating $m\times m$ matrices over $\F_p$; for $\omega\in\Alt_m$ the row and column spaces coincide and are
denoted $\col(\omega)$.

\begin{lemma}\label{lem:blocks}
\begin{enumerate}
\item[(1)] $S=\operatorname{rowspace}(H)$ is self-orthogonal iff $\sum_{i=1}^nC_iJC_i^{\mathsf T}=0$.
\item[(2)] If $U\subseteq\F_p^m$ has dimension $2h$ and $\omega\in\Alt_m$ has $\col(\omega)=U$, there is
$C\in\F_p^{m\times2h}$ with $\col(C)=U$ and $CJC^{\mathsf T}=\omega$.
\item[(3)] If $U_1,\dots,U_n\subseteq\F_p^m$ have dimension $2h$, $\omega_i\in\Alt_m$ have
$\col(\omega_i)=U_i$ and $\sum_i\omega_i=0$, and some $m/2h$ of the $U_i$ span $\F_p^m$, then there is a
self-orthogonal $\F_p$-subspace $S\subseteq\F_q^{2n}$ of dimension $m$ with generator blocks $C_i$ satisfying
$\col(C_i)=U_i$.
\end{enumerate}
\end{lemma}

\begin{proof}
Part (1) translates self-orthogonality into a matrix equation for the blocks, part (2) shows that every alternating
matrix with column space $U$ comes from a block with column space $U$, and part (3) puts the two together. We use the
following conventions. As in Section~\ref{sec:forms}, $u_i=(x_i,z_i)\in\F_q^2$ is the $i$-th coordinate of
$u=(x|z)\in\F_q^{2n}$, and $B(u,v)=\sum_{i=1}^nb(u_i,v_i)$ by \eqref{eq:Bb}. For $w\in\F_q^2$ let $c(w)\in\F_p^{2h}$ be the coordinate vector of $w$ in the basis
$e_1,\dots,e_{2h}$, written as a row. By the definition of the Gram matrix $J$,
\[
b(w,w')=c(w)\,J\,c(w')^{\mathsf T}\qquad\text{for all }w,w'\in\F_q^2 .
\]
The rows of $H$ are the coordinate vectors of an $\F_p$-basis $v_1,\dots,v_m$ of $S$, and the $r$-th row of the block
$C_i$ is $c\big((v_r)_i\big)$.

(1) The entry of $C_iJC_i^{\mathsf T}$ in position $(r,r')$ is the $r$-th row of $C_i$, times $J$, times the transpose
of the $r'$-th row of $C_i$, that is, $c\big((v_r)_i\big)\,J\,c\big((v_{r'})_i\big)^{\mathsf T}=b\big((v_r)_i,(v_{r'})_i\big)$.
Summing over $i$,
\[
\Big(\sum_{i=1}^nC_iJC_i^{\mathsf T}\Big)_{r,r'}=\sum_{i=1}^nb\big((v_r)_i,(v_{r'})_i\big)=B(v_r,v_{r'}) .
\]
So $\sum_iC_iJC_i^{\mathsf T}$ is the Gram matrix of $B$ on the basis $v_1,\dots,v_m$ of $S$. As $B$ is bilinear,
$S\subseteq S^\perp$ holds if and only if $B(v_r,v_{r'})=0$ for all $r,r'$, that is, if and only if this matrix is zero.

(2) We have to write the given matrix $\omega$ as $CJC^{\mathsf T}$ with a matrix $C$ whose column space is $U$. Recall
that a matrix $\omega$ is alternating if and only if $x\,\omega\,x^{\mathsf T}=0$ for all row vectors $x$.

\emph{Step 1: $\omega=YMY^{\mathsf T}$, where the columns of $Y$ form a basis of $U$ and $M$ is alternating and
invertible.} Let $Y\in\F_p^{m\times2h}$ be a matrix whose columns form a basis of $U$. It has rank $2h$, so there is
$L\in\F_p^{2h\times m}$ with $LY=I_{2h}$. Then $YLu=u$ for every $u\in U$ (write $u=Yy$; then $YLu=Y(LY)y=Yy=u$). The
columns of $\omega$ lie in $\col(\omega)=U$, hence
\[
YL\,\omega=\omega,\qquad\text{and, transposing and using }\omega^{\mathsf T}=-\omega,\qquad \omega\,L^{\mathsf T}Y^{\mathsf T}=\omega .
\]
Put $M:=L\,\omega\,L^{\mathsf T}\in\F_p^{2h\times2h}$. Then
\[
YMY^{\mathsf T}=(YL\,\omega)\,L^{\mathsf T}Y^{\mathsf T}=\omega\,L^{\mathsf T}Y^{\mathsf T}=\omega .
\]
The matrix $M$ is alternating, because $y\,M\,y^{\mathsf T}=(yL)\,\omega\,(yL)^{\mathsf T}=0$ for every row vector
$y\in\F_p^{2h}$. It is invertible, because $2h=\dim U=\rk\omega=\rk(YMY^{\mathsf T})\le\rk M$.

\emph{Step 2: $M=AJA^{\mathsf T}$ with $A$ invertible.} Both $J$ and $M$ are Gram matrices of nondegenerate alternating
forms on $\F_p^{2h}$. Every such form has a symplectic basis (Step~1 of the proof of Lemma~\ref{lem:isometry}), that
is, a basis in which its Gram matrix is
$J_0=\left(\begin{smallmatrix}0&I_h\\-I_h&0\end{smallmatrix}\right)$. In terms of matrices, there are
$A_1,A_2\in\GL_{2h}(\F_p)$ with $A_1JA_1^{\mathsf T}=J_0=A_2MA_2^{\mathsf T}$, and $A:=A_2^{-1}A_1$ satisfies
$AJA^{\mathsf T}=M$.

\emph{Conclusion.} Put $C:=YA\in\F_p^{m\times2h}$. Then
$CJC^{\mathsf T}=Y(AJA^{\mathsf T})Y^{\mathsf T}=YMY^{\mathsf T}=\omega$, and $\col(C)=\col(Y)=U$ because $A$ is
invertible.

(3) For each $i$ apply (2) to $U_i$ and $\omega_i$. This gives $C_i\in\F_p^{m\times2h}$ with $\col(C_i)=U_i$ and
$C_iJC_i^{\mathsf T}=\omega_i$. Let $H=(C_1|\cdots|C_n)$, and let $S\subseteq\F_q^{2n}$ be the $\F_p$-span of the $m$
vectors whose coordinate vectors are the rows of $H$. The column space of $H$ is
$\col(C_1)+\dots+\col(C_n)=U_1+\dots+U_n$, which is all of $\F_p^m$ because some of the $U_i$ already span $\F_p^m$.
Hence $\rk H=m$, the rows of $H$ are linearly independent, and $H$ is a generator matrix of $S$ with
$\dim_{\F_p}S=m$ and blocks $C_i$. Finally $\sum_iC_iJC_i^{\mathsf T}=\sum_i\omega_i=0$, so $S$ is self-orthogonal by (1).
\end{proof}

Lemma~\ref{lem:infoset} and Lemma~\ref{lem:blocks} together describe all pure QMDS stabilizer codes: such a code
is the same thing as a family of subspaces $U_i=\col(C_i)$ of $\F_p^{2hk}$, any $k$ of which span the whole space,
together with alternating matrices $\omega_i=C_iJC_i^{\mathsf T}$ that sum to zero. We record this dictionary in the
language of spreads in Theorem~\ref{thm:dictionary}.

Recall that a \emph{partial $t$-spread} of a finite-dimensional $\F_p$-vector space $W$ is a set of $t$-dimensional
subspaces of $W$ any two of which intersect only in $0$; it is a \emph{$t$-spread} if moreover every nonzero vector
of $W$ lies in one of its elements. If $\dim W=kt$, a partial $t$-spread has at most $(p^{kt}-1)/(p^t-1)$ elements,
with equality exactly for spreads. We call a set $\mathcal U$ of at least $k$ subspaces of dimension $t$ of
$\F_p^{kt}$ \emph{$k$-independent} if any $k$ of its elements span $\F_p^{kt}$, equivalently, if the sum of any $k$
of them is direct. For $k\ge2$ a $k$-independent set is a partial $t$-spread, and for $k=2$ the two notions coincide
(for $k=3$ these sets are the pseudo-arcs of finite geometry). 
Some of these geometric ideas, stabilizer codes as sets of subspaces, may be found in the excellent survey article \cite{BCH}.

Finally, for a subspace $U\subseteq\F_p^m$ we write $\Lambda^2U$ for its \emph{exterior square}: the $\F_p$-vector
space spanned by symbols $u\wedge v$ with $u,v\in U$, subject to bilinearity in $u$ and $v$ and to $u\wedge u=0$. If
$u_1,\dots,u_t$ is a basis of $U$, the elements $u_a\wedge u_b$ with $a<b$ form a basis of $\Lambda^2U$, so
$\dim\Lambda^2U=\binom t2$, and $\Lambda^2U\subseteq\Lambda^2(\F_p^m)$. The map
$u\wedge v\mapsto uv^{\mathsf T}-vu^{\mathsf T}$ identifies $\Lambda^2(\F_p^m)$ with $\Alt_m$, and under this
identification $\Lambda^2U=\{\omega\in\Alt_m:\col(\omega)\subseteq U\}$ (as in the proof of
Lemma~\ref{lem:blocks}(2)). We call $\omega\in\Lambda^2U$ \emph{nondegenerate} if $\col(\omega)=U$, that is, if the
matrix $\omega$ has rank $\dim U$.

\begin{theorem}\label{thm:dictionary}
Let $k\ge2$ and $W=\F_p^{2hk}$. Pure QMDS stabilizer codes $\qc{n}{n-2k}{k+1}{q}$ are exactly the codes obtained from
Lemma~\ref{lem:blocks}(3) from the following data:
\begin{enumerate}
\item[(a)] a $k$-independent partial $2h$-spread $\mathcal U=\{U_1,\dots,U_n\}$ of $W$;
\item[(b)] on every spread element a nondegenerate alternating form, that is, a matrix $\omega_i\in\Alt_{2hk}$ with
$\col(\omega_i)=U_i$, equivalently a nondegenerate element $\omega_i\in\Lambda^2U_i$;
\item[(c)] the forms sum to zero: $\sum_{i=1}^n\omega_i=0$ in $\Lambda^2W$.
\end{enumerate}
The spread element $U_i$ is the column space of the $i$-th block of a generator matrix of the stabilizer, so the
$n$ coordinates of the code are the $n$ elements of $\mathcal U$.

\end{theorem}

\begin{proof}
Throughout, $m=2hk$, so that $W=\F_p^m$, and we use the notation of Lemma~\ref{lem:blocks}: a generator matrix is
$H=(C_1|\cdots|C_n)$ with blocks $C_i\in\F_p^{m\times2h}$, and $J$ is the Gram matrix of the form on $\F_q^2$. As the
proof of Lemma~\ref{lem:blocks}(3) shows, a code is obtained from the data (a)--(c) if and only if its stabilizer has
a generator matrix $H$ with
\begin{equation}\tag{$\dagger$}\label{eq:data}
\col(C_i)=U_i\qquad\text{and}\qquad C_iJC_i^{\mathsf T}=\omega_i\qquad\text{for }i=1,\dots,n .
\end{equation}
So the theorem makes two assertions.
\begin{enumerate}
\item[(A)] If $U_i$ and $\omega_i$ satisfy (a)--(c), then every matrix $H$ with \eqref{eq:data} generates the stabilizer
of a pure QMDS code $\qc{n}{n-2k}{k+1}{q}$ (and such matrices exist by Lemma~\ref{lem:blocks}(2)).
\item[(B)] If $H$ is a generator matrix of the stabilizer of a pure QMDS code $\qc{n}{n-2k}{k+1}{q}$, then the $U_i$ and
$\omega_i$ defined by \eqref{eq:data} satisfy (a)--(c).
\end{enumerate}
Both rest on a translation of the hypothesis of Lemma~\ref{lem:infoset} into a condition on the blocks.

\emph{Step 1: information sets in terms of the blocks.} Let $H=(C_1|\cdots|C_n)\in\F_p^{m\times2hn}$ be a matrix of
rank $m$, let $S\subseteq\F_q^{2n}$ be the $\F_p$-subspace generated by its rows, and put $U_i=\col(C_i)$. For a
$k$-subset $T$ of coordinates let $H_T\in\F_p^{m\times m}$ be the square matrix formed by the $k$ blocks $C_i$, $i\in T$.
Every element of $S$ has coordinate vector $yH$ for a unique row vector $y\in\F_p^m$, and its restriction to $T$ has
coordinate vector $yH_T$. In coordinates the restriction map $\pi_T$ of Lemma~\ref{lem:infoset} is therefore
$y\mapsto yH_T$, and
\begin{equation}\tag{$\ddagger$}\label{eq:piT}
\pi_T\text{ is bijective}\iff H_T\text{ is invertible}\iff\col(H_T)=\sum_{i\in T}U_i=W .
\end{equation}
Since $\dim U_i\le2h$ and $\dim W=2hk$, the last condition holds if and only if $\dim U_i=2h$ for all $i\in T$ and the
sum of the $U_i$, $i\in T$, is direct.

\emph{Step 2: proof of} (A). Let $U_i$, $\omega_i$ satisfy (a)--(c) and let $H$ satisfy \eqref{eq:data}. By (a) any $k$
of the $U_i$ span $W$; in particular $\col(H)=W$, so $H$ has rank $m$ and its rows form a basis of an $\F_p$-subspace
$S$ of dimension $m=2hk$. This $S$ is self-orthogonal by Lemma~\ref{lem:blocks}(1), because
$\sum_iC_iJC_i^{\mathsf T}=\sum_i\omega_i=0$ by (c). By (a) and \eqref{eq:piT}, $\pi_T$ is bijective for every
$k$-subset $T$. Hence Lemma~\ref{lem:infoset} applies: $S$ is the stabilizer of a pure QMDS code
$\qc{n}{n-2k}{k+1}{q}$.

\emph{Step 3: proof of} (B). Let $S$ be the stabilizer of a pure QMDS code $\qc{n}{n-2k}{k+1}{q}$. Then
$S\subseteq S^\perp$ and $\dim_{\F_p}S=h(n-(n-2k))=2hk=m$; moreover $n\ge2k$. Let $H=(C_1|\cdots|C_n)$ be a generator
matrix of $S$ and define $U_i:=\col(C_i)$ and $\omega_i:=C_iJC_i^{\mathsf T}$.

We first show that $\pi_T$ is bijective for every $k$-subset $T$. Suppose it is not. As
$\dim_{\F_p}S=2hk=\dim_{\F_p}\F_q^{2k}$, the map $\pi_T$ is then not surjective, so $\pi_T(S)$ is a proper subspace of
$\F_q^{2k}$. Identify $\F_q^{2k}$ with the space of vectors of $\F_q^{2n}$ supported in $T$. On this space $B$ is the
trace-symplectic form of length $k$, which is nondegenerate, so the vectors supported in $T$ and orthogonal to
$\pi_T(S)$ form a subspace of dimension $2hk-\dim_{\F_p}\pi_T(S)>0$. Let $v\ne0$ be one of them. For $s\in S$ the value
$B(v,s)$ involves only the coordinates of $s$ in $T$, so $B(v,s)=B(v,\pi_T(s))=0$. Thus $v$ is a nonzero element of
$S^\perp$ of weight at most $k$. This is impossible: if $v\notin S$, then $\wt(v)\ge d=k+1$ by the definition of the
minimum distance, and if $v\in S$, then $\wt(v)\ge d=k+1$ because the code is pure.

Now we verify (a)--(c).
\begin{enumerate}
\item[(a)] By \eqref{eq:piT}, $\sum_{i\in T}U_i=W$ for every $k$-subset $T$, and then $\dim U_i=2h$ for $i\in T$ and the
sum is direct. Every $i$ lies in some $T$. So all $U_i$ have dimension $2h$ and any $k$ of them span $W$. As $k\ge2$,
any two of the $U_i$ belong to a direct sum, so they intersect only in $0$; in particular they are pairwise distinct,
and $\mathcal U=\{U_1,\dots,U_n\}$ is a $k$-independent partial $2h$-spread with $n$ elements.
\item[(b)] The matrix $\omega_i$ is alternating because $J$ is:
$x\,\omega_i\,x^{\mathsf T}=(xC_i)\,J\,(xC_i)^{\mathsf T}=0$ for every row vector $x\in\F_p^m$. Clearly
$\col(\omega_i)\subseteq\col(C_i)=U_i$. Since $C_i$ has rank $2h$, there is $L_i\in\F_p^{2h\times m}$ with
$L_iC_i=I_{2h}$; then $J=L_i\,\omega_i\,L_i^{\mathsf T}$, so $\rk\omega_i\ge\rk J=2h=\dim U_i$. Hence
$\col(\omega_i)=U_i$.
\item[(c)] $\sum_i\omega_i=\sum_iC_iJC_i^{\mathsf T}=0$ by Lemma~\ref{lem:blocks}(1), because $S$ is self-orthogonal.
\end{enumerate}
\end{proof}

For $k=2$, condition \textup{(a)} only says that
$\mathcal U$ is a partial $2h$-spread of $\F_p^{4h}$; hence $n\le q^2+1$, with equality if and only if $\mathcal U$
is a spread. 
To see this,
 two subspaces of dimension $2h$ of $\F_p^{4h}$ span $\F_p^{4h}$ if and only if they
intersect only in $0$, so (a) says exactly that $\mathcal U$ is a partial $2h$-spread. The sets $U_i\setminus\{0\}$
are then pairwise disjoint subsets of size $p^{2h}-1=q^2-1$ of $W\setminus\{0\}$, which has $p^{4h}-1=q^4-1$ elements.
Hence $n\le(q^4-1)/(q^2-1)=q^2+1$, with equality if and only if every nonzero vector of $W$ lies in some $U_i$, that
is, if and only if $\mathcal U$ is a spread. 

For $k=1$ all $U_i$ are equal to $\F_p^{2h}$, and a code $\qc{n}{n-2}{2}{q}$ is a family of $n$
nondegenerate alternating forms on $\F_p^{2h}$ with sum zero.
To see this let $k=1$. Steps 1--3 remain valid, except for the statement in
(a) that the $U_i$ are distinct: now $W=\F_p^{2h}$, every $U_i$ is equal to $W$, and (b) and (c) say that
$\omega_1,\dots,\omega_n$ are nondegenerate alternating forms on $\F_p^{2h}$ with sum zero.

\subsection{The codes of Proposition~\ref{prop:code} in this language.} 

Let $S$ be the code \eqref{eq:code}, given
by $I$, the coefficients $\beta_t$ and the maps $\sigma_t$, and let $m=2hk$. We determine the subspaces $U_t$ and the
matrices $\omega_t$ that belong to $S$. Let $W=\F_{q^2}^k$, an $\F_p$-vector space of dimension $m$. For
$f=\sum_if_ix^i\in\mathcal P_k$ let $\varphi_f\colon W\to\F_p$ be the $\F_p$-linear functional
$\varphi_f(v)=\Tr\big(\sum_{i=0}^{k-1}f_iv_i\big)$; by trace duality, $f\mapsto\varphi_f$ is an isomorphism from
$\mathcal P_k$ to the dual space $W^*$. For $t\in\F_{q^2}$ let $g_t=(1,t,\dots,t^{k-1})$, let $g_\infty=(0,\dots,0,1)$,
and let $U_t=\F_{q^2}g_t\subseteq W$ for $t\in\F_{q^2}\cup\{\infty\}$. Then
\[
\varphi_f(\lambda g_t)=\Tr\big(\lambda f(t)\big)\qquad\text{for all }\lambda\in\F_{q^2},
\]
so $\varphi_f$ vanishes on $U_t$ if and only if $f(t)=0$. Now choose an $\F_p$-basis $f_1,\dots,f_m$ of $\mathcal P_k$,
and identify $W$ with the space $\F_p^m$ of column vectors by means of the basis of $W$ that is dual to
$\varphi_{f_1},\dots,\varphi_{f_m}$. The vectors $(\sigma_t(f_r(t)))_{t\in I}$, $r=1,\dots,m$, form a basis of $S$. In
the corresponding generator matrix, the $r$-th row of the block $C_t$ is the coordinate vector
$c\big(\sigma_t(f_r(t))\big)$, in the notation of the proof of Lemma~\ref{lem:blocks}. For a row vector $y\in\F_p^m$ and
$f=\sum_ry_rf_r$ this gives $yC_t=c\big(\sigma_t(f(t))\big)$, which is zero if and only if $f(t)=0$, that is, if and
only if $\varphi_f$ vanishes on $U_t$. Since $yx=\varphi_f(x)$ for all $x\in W=\F_p^m$, the row vectors $y$ with
$yC_t=0$ are exactly those with $yx=0$ for all $x\in U_t$, and hence $\col(C_t)=U_t$. Moreover, by \eqref{eq:sigma},
\[
(C_tJC_t^{\mathsf T})_{r,r'}=b\big(\sigma_t(f_r(t)),\sigma_t(f_{r'}(t))\big)=\Omega_{\beta_t}\big(f_r(t),f_{r'}(t)\big).
\]
So the data \eqref{eq:data} of the code $S$ are
\[
U_t=\F_{q^2}g_t\qquad\text{and}\qquad\omega_t(\varphi_f,\varphi_g)=\Omega_{\beta_t}\big(f(t),g(t)\big),
\]
where the alternating matrix $\omega_t$ is regarded as an alternating form on $W^*$. The subspaces $U_t$ are $q^2+1$
elements of the Desarguesian spread of $W$ (Remark~\ref{rem:spread}). They do not depend on the coefficients
$\beta_t$: they are the spread elements of the Reed--Solomon code itself. In this language, Step~1 of the proof of
Proposition~\ref{prop:code} says that the $U_t$ form a $k$-independent set (any $k$ of the vectors $g_t$ are linearly
independent over $\F_{q^2}$), condition (i) says that $\col(\omega_t)=U_t$, and Lemma~\ref{lem:sum} says when
$\sum_t\omega_t=0$. So, for $k\ge2$, Proposition~\ref{prop:code} is assertion (A) of the proof of
Theorem~\ref{thm:dictionary} for these data.

\begin{remark}\label{rem:linear}
If $S$ is $\F_q$-linear, $\F_p^m$ carries an $\F_q$-structure for which the $U_i$ are $2$-dimensional
$\F_q$-subspaces and the $\omega_i$ are $\F_q$-balanced; such forms on $\F_q^2$ form a $1$-dimensional
$\F_q$-space, so only $q-1$ nondegenerate forms are available per coordinate, against
$|\GL_{2h}(\F_p)|/|\mathrm{Sp}_{2h}(\F_p)|$ in general ($3$ against $28$ when $q=4$). The $\F_{q^2}$-linear case
is the classical puncture-code criterion $\sum_i\mu_ig_ig_i^\dagger=0$ for points $g_i\in\PG(k-1,q^2)$
\cite{Rains99,BV22}. For $h=1$ the two counts agree and nothing is gained.
\end{remark}

\begin{remark}[spreads]\label{rem:spread}
(1) \emph{The Desarguesian spread.} View $\F_{q^2}^k$ as the $\F_p$-space $W$. The one-dimensional
$\F_{q^2}$-subspaces $\F_{q^2}v$, $v\ne0$, form a $2h$-spread $\mathcal D$ of $W$ with $(q^{2k}-1)/(q^2-1)$ elements,
the Desarguesian spread, and a subset of $\mathcal D$ is $k$-independent if and only if any $k$ of the corresponding
vectors $v$ are linearly independent over $\F_{q^2}$. If the stabilizer is $\F_{q^2}$-linear with generator matrix
$G\in\F_{q^2}^{k\times n}$, then in suitable coordinates $U_i=\F_{q^2}g_i$ for the columns $g_i$ of $G$, so
$\mathcal U\subseteq\mathcal D$. The converse fails. In the construction of this paper the $U_i$ also belong to
$\mathcal D$, they are the subspaces $U_t=\F_{q^2}(1,t,\dots,t^{k-1})$ determined above, but for $h\ge2$
the forms $\omega_i$ are not those of an $\F_q$-linear code. So the partial spread is the classical one of
Reed--Solomon codes, and all the novelty lies in the forms.

(2) \emph{The case $k=2$ and translation planes.} A QMDS code $\qc{q^2+1}{q^2-3}{3}{q}$ is the same thing as a
$2h$-spread of $\F_p^{4h}$ whose elements carry nondegenerate alternating forms with sum zero.
Theorem~\ref{thm:main}(c) with $k=2$, which is allowed for $q\ne3$, uses all $q^2+1$ elements of the Desarguesian
spread of $\F_{q^2}^2$; for $q=2$ it exhibits the five-qubit code $\qc{5}{1}{3}{2}$ as a spread of $\F_2^4$ into five
$2$-dimensional subspaces, that is, a line spread of $\PG(3,2)$. Spreads of $\F_p^{4h}$ by $2h$-dimensional subspaces
are equivalent to translation planes of order $q^2$ \cite{Andre54,BB64}, the Desarguesian spread giving the
Desarguesian plane. Non-Desarguesian spreads carry such forms as well. In a computer search every spread we tested
did: all $8424$ line spreads of $\PG(3,3)$, namely the $2106$ regular and the $6318$ Hall spreads; all eight
translation planes of order $16$; $20$ pairwise inequivalent line spreads of $\PG(3,5)$ and $36$ of $\PG(3,7)$; and
the Hall plane and two semifield planes of order $81$. In each case we built the code $\qc{q^2+1}{q^2-3}{3}{q}$ and
verified it as in Section~\ref{sec:verification}. (For $q=3$ the Desarguesian spread also carries forms, although
Theorem~\ref{thm:main}(c) does not apply.) By (1), a code on a non-Desarguesian spread is not $\F_{q^2}$-linear in any
coordinates; for example the Hall spread of $\PG(3,3)$ carries a $\qc{10}{6}{3}{3}$ code that is not $\F_9$-linear.

(3) \emph{Inside the stabilizer.} Let $K_i\subseteq S$ be the set of stabilizer elements whose $i$-th coordinate is
$(0,0)$. Then $K_i$ has codimension $2h$ in $S\cong\F_p^{2hk}$, $U_i$ is the annihilator of $K_i$, and
$k$-independence says that any $k$ of the $K_i$ intersect in $0$. For $k=2$ the $K_i$ themselves form a partial
$2h$-spread of $S$: a nonzero stabilizer element vanishes in at most one coordinate, and in exactly one if
$n=q^2+1$.
\end{remark}

\section{Tables of some code parameters for small $q$ and small $n$}\label{sec:tables}

For each $q\in\{2,3,4,5,7,8,9\}$ we list all quantum MDS codes over $\F_q$  produced by
Theorem~\ref{thm:main} and Remark~\ref{rem:misc}(c).
For $q=16$, and  for $q=25$, and for $q=27$, we list some codes produced by Theorem~\ref{thm:main}. Their stabilizers are additive codes of length $n$ over
$\F_{q^2}$ whose coordinates are indexed by a subspace $V\subseteq\F_{q^2}$, possibly together with $\infty$ (resp.\ by the regular hyperoval). 
For prime $q$ the only proper subspace is $V=\F_p$, which gives just $\qc{p}{p-2}{2}{p}$. For $q=4$ and $q=8$ the
subspaces of size $<q^2$ add short codes (lengths $2$--$8$ for $q=4$, $2$--$32$ for $q=8$). For $q\ge 9$ 
the subspaces add many codes.
 The codes are written
$\qc{n}{n-2(d-1)}{d}{q}$. A row lists, for each length $n$, the admissible distances $d=k+1$.

The extreme codes are $\qc{64}{22}{22}{8}$, $\qc{65}{21}{23}{8}$, $\qc{82}{40}{22}{9}$, $\qc{65}{21}{23}{16}$,
$\qc{625}{417}{105}{25}$, $\qc{626}{416}{106}{25}$, $\qc{243}{121}{62}{27}$, and
for $q=4$, $\qc{16}{6}{6}{4}$ and $\qc{17}{5}{7}{4}$. 

\subsection{$q=2,3,5,7$}
For prime $q$ the codes are $\F_q$-linear and the parameters are the classical ones
(\cite{GBR04,GR15,Ball21}); we include them because the construction produces them uniformly, and because for
$q=2$ it produces the familiar $\qc{4}{2}{2}{2}$, the five-qubit code $\qc{5}{1}{3}{2}$ and the hexacode.

\begin{table}[H]
\centering\small
\begin{tabular}{c|l}
$n$ & codes\\
\hline
2 & $\qc{2}{0}{2}{2}$ ($V=\F_2$)\\
4 & $\qc{4}{2}{2}{2}$\\
5 & $\qc{5}{1}{3}{2}$\\
6 & $\qc{6}{0}{4}{2}$ (hyperoval)\\
\hline
3 & $\qc{3}{1}{2}{3}$ ($V=\F_3$)\\
8 & $\qc{8}{6}{2}{3}$\\
9 & $\qc{9}{7}{2}{3}$, $\qc{9}{5}{3}{3}$\\
10 & $\qc{10}{8}{2}{3}$, $\qc{10}{4}{4}{3}$\\
\hline
5 & $\qc{5}{3}{2}{5}$ ($V=\F_5$)\\
22 & $\qc{22}{20}{2}{5}$\\
23 & $\qc{23}{21}{2}{5}$, $\qc{23}{19}{3}{5}$\\
24 & $\qc{24}{22}{2}{5}$, $\qc{24}{20}{3}{5}$, $\qc{24}{18}{4}{5}$\\
25 & $\qc{25}{23}{2}{5}$, $\qc{25}{21}{3}{5}$, $\qc{25}{19}{4}{5}$, $\qc{25}{17}{5}{5}$\\
26 & $\qc{26}{24}{2}{5}$, $\qc{26}{22}{3}{5}$, $\qc{26}{20}{4}{5}$, $\qc{26}{16}{6}{5}$\\
\hline
7 & $\qc{7}{5}{2}{7}$ ($V=\F_7$)\\
44 & $\qc{44}{42}{2}{7}$\\
45 & $\qc{45}{43}{2}{7}$, $\qc{45}{41}{3}{7}$\\
46 & $\qc{46}{44}{2}{7}$, $\qc{46}{42}{3}{7}$, $\qc{46}{40}{4}{7}$\\
47 & $\qc{47}{45}{2}{7}$, $\qc{47}{43}{3}{7}$, $\qc{47}{41}{4}{7}$, $\qc{47}{39}{5}{7}$\\
48 & $\qc{48}{46}{2}{7}$, $\qc{48}{44}{3}{7}$, $\qc{48}{42}{4}{7}$, $\qc{48}{40}{5}{7}$, $\qc{48}{38}{6}{7}$\\
49 & $\qc{49}{47}{2}{7}$, $\qc{49}{45}{3}{7}$, $\qc{49}{43}{4}{7}$, $\qc{49}{41}{5}{7}$, $\qc{49}{39}{6}{7}$, $\qc{49}{37}{7}{7}$\\
50 & $\qc{50}{48}{2}{7}$, $\qc{50}{46}{3}{7}$, $\qc{50}{44}{4}{7}$, $\qc{50}{42}{5}{7}$, $\qc{50}{40}{6}{7}$, $\qc{50}{36}{8}{7}$\\
\end{tabular}
\caption{All codes obtained for prime $q\le7$ ($4+6+15+28=53$ codes). Row $n=q^2-s$ contains $d=2,\dots,N+1-s$
($N=q-1$); row $n=q^2+1$ contains $d=2,\dots,q-1$ and $d=q+1$ (the missing $d=q$ is the exclusion $k=N$); the
subspace $V=\F_p$ gives only $\qc{p}{p-2}{2}{p}$; for $q=2$ the length-$6$ code comes from the hyperoval. No code of
length $>q^2+2$ arises.}
\label{tab:primes}
\end{table}

\subsection{$q=4$}

Theorem~\ref{thm:main} gives $\qc{n}{n-2k}{k+1}{4}$ for $n=16-s$ with $s+k\le5$ and for $n=17$ with
$k\in\{1,2,3,4,6\}$; Remark~\ref{rem:misc}(c) adds $n=18$, $k=3$; the subspaces of sizes $2,4,8$ add ten short codes of
length at most $8$ (parameters known from \cite{GR15}). Table~\ref{tab:q4} lists all $31$ codes.

\begin{table}[H]
\centering\small
\begin{tabular}{c|l}
$n$ & codes\\
\hline
2 & $\qc{2}{0}{2}{4}$ ($|V|=2$)\\
\hline
4 & $\qc{4}{2}{2}{4}$ ($|V|=4$)\\
5 & $\qc{5}{3}{2}{4}$, $\qc{5}{1}{3}{4}$ ($|V|=4$)\\
\hline
6 & $\qc{6}{4}{2}{4}$ ($|V|=8$)\\
7 & $\qc{7}{5}{2}{4}$, $\qc{7}{3}{3}{4}$ ($|V|=8$)\\
8 & $\qc{8}{6}{2}{4}$, $\qc{8}{4}{3}{4}$, $\qc{8}{2}{4}{4}$ ($|V|=8$)\\
\hline
12 & $\qc{12}{10}{2}{4}$\\
13 & $\qc{13}{11}{2}{4}$, $\qc{13}{9}{3}{4}$\\
14 & $\qc{14}{12}{2}{4}$, $\qc{14}{10}{3}{4}$, $\qc{14}{8}{4}{4}$\\
15 & $\qc{15}{13}{2}{4}$, $\qc{15}{11}{3}{4}$, $\qc{15}{9}{4}{4}^{*}$, $\qc{15}{7}{5}{4}^{*}$\\
16 & $\qc{16}{14}{2}{4}$, $\qc{16}{12}{3}{4}$, $\qc{16}{10}{4}{4}$, $\qc{16}{8}{5}{4}^{*}$, $\qc{16}{6}{6}{4}^{*}$\\
17 & $\qc{17}{15}{2}{4}$, $\qc{17}{13}{3}{4}$, $\qc{17}{11}{4}{4}^{*}$, $\qc{17}{9}{5}{4}$, $\qc{17}{5}{7}{4}^{*}$\\
\hline
18 & $\qc{18}{12}{4}{4}$ (hyperoval)\\
\end{tabular}
\caption{All $31$ QMDS codes over $\F_4$ obtained here from Theorem~\ref{thm:main} and Remark~\ref{rem:misc}(c). The rows
$n\le8$ come from proper subspaces $V$ of the size shown in parentheses ($10$ codes, parameters already known from \cite{GR15}),
the rows $n=12,\dots,17$ from $V=\F_{16}$ ($20$ codes), and the row
$n=18$ from the hyperoval. 
Codes marked ${}^*$ are new. They have no
$\F_{16}$-linear realisation (for $d=4$, $n=15,17$ by a computation: such a code would be a puncturing of the code of
one of the two hyperovals of $\PG(2,16)$, and the puncture codes of these have no words of weight $15$ or $17$.
By \cite{BV22} for $d=5$, $n\le16$; and by \cite{Ball21} for $d\ge6$). The remaining entries have parameters
also attained by $\F_{16}$-linear codes \cite{GR15}.}
\label{tab:q4}
\end{table}


\paragraph{Comparison with the tables of Grassl.} For $q=4$ and $n\le100$ the online tables \cite{Grassl} give, for
all $n$ and $\kappa$, a lower and an upper bound for the largest minimum distance of a stabilizer code
$[\![n,\kappa]\!]_4$; the lower bound is the largest minimum distance recorded there. We compared the $31$ codes
$\qc{n}{\kappa}{d}{4}$ obtained here with these tables, in the state of 16 December 2026. In all $31$ cases the upper
bound of \cite{Grassl} is equal to $d$. For $25$ of the codes the lower bound is equal to $d$ as well, so a code
with these parameters is recorded in \cite{Grassl}; this is the case for all our codes with $d\le3$. For the remaining $6$
codes the lower bound of \cite{Grassl} is $d-1$, so these parameters do not appear in \cite{Grassl}: these are
$\qc{15}{9}{4}{4}$, $\qc{15}{7}{5}{4}$, $\qc{16}{8}{5}{4}$, $\qc{16}{6}{6}{4}$, $\qc{17}{11}{4}{4}$ and $\qc{17}{5}{7}{4}$.
Table~\ref{tab:q4ct} lists all $31$ codes next to the corresponding entries of \cite{Grassl}.

{\small
\setlength{\LTcapwidth}{\textwidth}
\begin{longtable}{c|l|l}
$n$ & codetables.de & this paper\\
\hline
\endfirsthead
$n$ & codetables.de (continued) & this paper (continued)\\
\hline
\endhead
2 & $\qc{2}{0}{2}{4}$ & $\qc{2}{0}{2}{4}$\\
\hline
4 & $\qc{4}{2}{2}{4}$ & $\qc{4}{2}{2}{4}$\\
5 & $\qc{5}{3}{2}{4}$, $\qc{5}{1}{3}{4}$ & $\qc{5}{3}{2}{4}$, $\qc{5}{1}{3}{4}$\\
6 & $\qc{6}{4}{2}{4}$ & $\qc{6}{4}{2}{4}$\\
7 & $\qc{7}{5}{2}{4}$, $\qc{7}{3}{3}{4}$ & $\qc{7}{5}{2}{4}$, $\qc{7}{3}{3}{4}$\\
8 & $\qc{8}{6}{2}{4}$, $\qc{8}{4}{3}{4}$, $\qc{8}{2}{4}{4}$ & $\qc{8}{6}{2}{4}$, $\qc{8}{4}{3}{4}$, $\qc{8}{2}{4}{4}$\\
\hline
12 & $\qc{12}{10}{2}{4}$ & $\qc{12}{10}{2}{4}$\\
13 & $\qc{13}{11}{2}{4}$, $\qc{13}{9}{3}{4}$ & $\qc{13}{11}{2}{4}$, $\qc{13}{9}{3}{4}$\\
14 & $\qc{14}{12}{2}{4}$, $\qc{14}{10}{3}{4}$, $\qc{14}{8}{4}{4}$ & $\qc{14}{12}{2}{4}$, $\qc{14}{10}{3}{4}$, $\qc{14}{8}{4}{4}$\\
15 & $\qc{15}{13}{2}{4}$, $\qc{15}{11}{3}{4}$, $\qc{15}{9}{3}{4}$, & $\qc{15}{13}{2}{4}$, $\qc{15}{11}{3}{4}$, {\boldmath$\qc{15}{9}{4}{4}$},\\*
 & $\qc{15}{7}{4}{4}$ & {\boldmath$\qc{15}{7}{5}{4}$}\\
16 & $\qc{16}{14}{2}{4}$, $\qc{16}{12}{3}{4}$, $\qc{16}{10}{4}{4}$, & $\qc{16}{14}{2}{4}$, $\qc{16}{12}{3}{4}$, $\qc{16}{10}{4}{4}$,\\*
 & $\qc{16}{8}{4}{4}$, $\qc{16}{6}{5}{4}$ & {\boldmath$\qc{16}{8}{5}{4}$}, {\boldmath$\qc{16}{6}{6}{4}$}\\
17 & $\qc{17}{15}{2}{4}$, $\qc{17}{13}{3}{4}$, $\qc{17}{11}{3}{4}$, & $\qc{17}{15}{2}{4}$, $\qc{17}{13}{3}{4}$, {\boldmath$\qc{17}{11}{4}{4}$},\\*
 & $\qc{17}{9}{5}{4}$, $\qc{17}{5}{6}{4}$ & $\qc{17}{9}{5}{4}$, {\boldmath$\qc{17}{5}{7}{4}$}\\
18 & $\qc{18}{12}{4}{4}$ & $\qc{18}{12}{4}{4}$\\
\caption{The $31$ codes over $\F_4$ of Table~\ref{tab:q4} and the tables of Grassl \cite{Grassl} (state of 16 December 2026). For every length $n$ the right column lists the codes $\qc{n}{\kappa}{d}{4}$ obtained here, and the left column lists, in the same order, the parameters $\qc{n}{\kappa}{d'}{4}$ for the same $n$ and $\kappa$, where $d'$ is the lower bound of \cite{Grassl}, that is, the largest minimum distance recorded in these tables. The distance $d$ is equal to the upper bound of \cite{Grassl} in all cases. The $6$ codes in bold have parameters that do not appear in \cite{Grassl}, those codes are {\bf new}. For the other $25$ codes the two columns agree.}
\label{tab:q4ct}
\end{longtable}
}

\subsection{$q=8$}

Theorem~\ref{thm:main} gives $\qc{n}{n-2k}{k+1}{8}$ for $44\le n\le64$ and $1\le k\le n-43$ (part (b) with
$s=64-n$), for $n=65$ and $k\in\{1,\dots,20,22\}$ (part (c)), and Remark~\ref{rem:misc}(c) gives
$\qc{66}{60}{4}{8}$: $253$ codes of length $\ge44$. The subspaces of sizes
$2,4,8,16,32$ add $97$ shorter codes, of lengths $2$, $4$--$8$, $12$--$17$ and $22$--$32$ (for example
$\qc{17}{5}{7}{8}$ and $\qc{32}{10}{12}{8}$). Table~\ref{tab:q8} lists all $350$ codes. Codes with $d\ge10=q+2$ cannot be
obtained from GRS codes \cite{Ball21}. Which of the entries with $d\le9$ are also attained by $\F_{64}$-linear
codes depends on the length and follows from \cite{GR15,BV22} (for instance all of $n=65$, $d\le9$, are).

{\small
\begin{longtable}{c|>{\raggedright\arraybackslash}p{14.1cm}}
$n$ & codes\\
\hline
\endfirsthead
$n$ & codes (continued)\\
\hline
\endhead
2 & $\qc{2}{0}{2}{8}$ ($|V|=2$)\\
\hline
4 & $\qc{4}{2}{2}{8}$ ($|V|=4$)\\
5 & $\qc{5}{3}{2}{8}$, $\qc{5}{1}{3}{8}$ ($|V|=4$)\\
\hline
6 & $\qc{6}{4}{2}{8}$ ($|V|=8$)\\
7 & $\qc{7}{5}{2}{8}$, $\qc{7}{3}{3}{8}$ ($|V|=8$)\\
8 & $\qc{8}{6}{2}{8}$, $\qc{8}{4}{3}{8}$, $\qc{8}{2}{4}{8}$ ($|V|=8$)\\
\hline
12 & $\qc{12}{10}{2}{8}$ ($|V|=16$)\\
13 & $\qc{13}{11}{2}{8}$, $\qc{13}{9}{3}{8}$ ($|V|=16$)\\
14 & $\qc{14}{12}{2}{8}$, $\qc{14}{10}{3}{8}$, $\qc{14}{8}{4}{8}$ ($|V|=16$)\\
15 & $\qc{15}{13}{2}{8}$, $\qc{15}{11}{3}{8}$, $\qc{15}{9}{4}{8}$, $\qc{15}{7}{5}{8}$ ($|V|=16$)\\
16 & $\qc{16}{14}{2}{8}$, $\qc{16}{12}{3}{8}$, $\qc{16}{10}{4}{8}$, $\qc{16}{8}{5}{8}$, $\qc{16}{6}{6}{8}$ ($|V|=16$)\\
17 & $\qc{17}{15}{2}{8}$, $\qc{17}{13}{3}{8}$, $\qc{17}{11}{4}{8}$, $\qc{17}{9}{5}{8}$, $\qc{17}{7}{6}{8}$, $\qc{17}{5}{7}{8}$ ($|V|=16$)\\
\hline
22 & $\qc{22}{20}{2}{8}$ ($|V|=32$)\\
23 & $\qc{23}{21}{2}{8}$, $\qc{23}{19}{3}{8}$ ($|V|=32$)\\
24 & $\qc{24}{22}{2}{8}$, $\qc{24}{20}{3}{8}$, $\qc{24}{18}{4}{8}$ ($|V|=32$)\\
25 & $\qc{25}{23}{2}{8}$, $\qc{25}{21}{3}{8}$, $\qc{25}{19}{4}{8}$, $\qc{25}{17}{5}{8}$ ($|V|=32$)\\
26 & $\qc{26}{24}{2}{8}$, $\qc{26}{22}{3}{8}$, $\qc{26}{20}{4}{8}$, $\qc{26}{18}{5}{8}$, $\qc{26}{16}{6}{8}$ ($|V|=32$)\\
27 & $\qc{27}{25}{2}{8}$, $\qc{27}{23}{3}{8}$, $\qc{27}{21}{4}{8}$, $\qc{27}{19}{5}{8}$, $\qc{27}{17}{6}{8}$, $\qc{27}{15}{7}{8}$ ($|V|=32$)\\
28 & $\qc{28}{26}{2}{8}$, $\qc{28}{24}{3}{8}$, $\qc{28}{22}{4}{8}$, $\qc{28}{20}{5}{8}$, $\qc{28}{18}{6}{8}$, $\qc{28}{16}{7}{8}$, $\qc{28}{14}{8}{8}$ ($|V|=32$)\\
29 & $\qc{29}{27}{2}{8}$, $\qc{29}{25}{3}{8}$, $\qc{29}{23}{4}{8}$, $\qc{29}{21}{5}{8}$, $\qc{29}{19}{6}{8}$, $\qc{29}{17}{7}{8}$, $\qc{29}{15}{8}{8}$, $\qc{29}{13}{9}{8}$ ($|V|=32$)\\
30 & $\qc{30}{28}{2}{8}$, $\qc{30}{26}{3}{8}$, $\qc{30}{24}{4}{8}$, $\qc{30}{22}{5}{8}$, $\qc{30}{20}{6}{8}$, $\qc{30}{18}{7}{8}$, $\qc{30}{16}{8}{8}$, $\qc{30}{14}{9}{8}$, $\qc{30}{12}{10}{8}$ ($|V|=32$)\\
31 & $\qc{31}{29}{2}{8}$, $\qc{31}{27}{3}{8}$, $\qc{31}{25}{4}{8}$, $\qc{31}{23}{5}{8}$, $\qc{31}{21}{6}{8}$, $\qc{31}{19}{7}{8}$, $\qc{31}{17}{8}{8}$, $\qc{31}{15}{9}{8}$, $\qc{31}{13}{10}{8}$, $\qc{31}{11}{11}{8}$ ($|V|=32$)\\
32 & $\qc{32}{30}{2}{8}$, $\qc{32}{28}{3}{8}$, $\qc{32}{26}{4}{8}$, $\qc{32}{24}{5}{8}$, $\qc{32}{22}{6}{8}$, $\qc{32}{20}{7}{8}$, $\qc{32}{18}{8}{8}$, $\qc{32}{16}{9}{8}$, $\qc{32}{14}{10}{8}$, $\qc{32}{12}{11}{8}$, $\qc{32}{10}{12}{8}$ ($|V|=32$)\\
\hline
44 & $\qc{44}{42}{2}{8}$\\
45 & $\qc{45}{43}{2}{8}$, $\qc{45}{41}{3}{8}$\\
46 & $\qc{46}{44}{2}{8}$, $\qc{46}{42}{3}{8}$, $\qc{46}{40}{4}{8}$\\
47 & $\qc{47}{45}{2}{8}$, $\qc{47}{43}{3}{8}$, $\qc{47}{41}{4}{8}$, $\qc{47}{39}{5}{8}$\\
48 & $\qc{48}{46}{2}{8}$, $\qc{48}{44}{3}{8}$, $\qc{48}{42}{4}{8}$, $\qc{48}{40}{5}{8}$, $\qc{48}{38}{6}{8}$\\
49 & $\qc{49}{47}{2}{8}$, $\qc{49}{45}{3}{8}$, $\qc{49}{43}{4}{8}$, $\qc{49}{41}{5}{8}$, $\qc{49}{39}{6}{8}$, $\qc{49}{37}{7}{8}$\\
50 & $\qc{50}{48}{2}{8}$, $\qc{50}{46}{3}{8}$, $\qc{50}{44}{4}{8}$, $\qc{50}{42}{5}{8}$, $\qc{50}{40}{6}{8}$, $\qc{50}{38}{7}{8}$, $\qc{50}{36}{8}{8}$\\
51 & $\qc{51}{49}{2}{8}$, $\qc{51}{47}{3}{8}$, $\qc{51}{45}{4}{8}$, $\qc{51}{43}{5}{8}$, $\qc{51}{41}{6}{8}$, $\qc{51}{39}{7}{8}$, $\qc{51}{37}{8}{8}$, $\qc{51}{35}{9}{8}$\\
52 & $\qc{52}{50}{2}{8}$, $\qc{52}{48}{3}{8}$, $\qc{52}{46}{4}{8}$, $\qc{52}{44}{5}{8}$, $\qc{52}{42}{6}{8}$, $\qc{52}{40}{7}{8}$, $\qc{52}{38}{8}{8}$, $\qc{52}{36}{9}{8}$, $\qc{52}{34}{10}{8}$\\
53 & $\qc{53}{51}{2}{8}$, $\qc{53}{49}{3}{8}$, $\qc{53}{47}{4}{8}$, $\qc{53}{45}{5}{8}$, $\qc{53}{43}{6}{8}$, $\qc{53}{41}{7}{8}$, $\qc{53}{39}{8}{8}$, $\qc{53}{37}{9}{8}$, $\qc{53}{35}{10}{8}$, $\qc{53}{33}{11}{8}$\\
54 & $\qc{54}{52}{2}{8}$, $\qc{54}{50}{3}{8}$, $\qc{54}{48}{4}{8}$, $\qc{54}{46}{5}{8}$, $\qc{54}{44}{6}{8}$, $\qc{54}{42}{7}{8}$, $\qc{54}{40}{8}{8}$, $\qc{54}{38}{9}{8}$, $\qc{54}{36}{10}{8}$, $\qc{54}{34}{11}{8}$, $\qc{54}{32}{12}{8}$\\
55 & $\qc{55}{53}{2}{8}$, $\qc{55}{51}{3}{8}$, $\qc{55}{49}{4}{8}$, $\qc{55}{47}{5}{8}$, $\qc{55}{45}{6}{8}$, $\qc{55}{43}{7}{8}$, $\qc{55}{41}{8}{8}$, $\qc{55}{39}{9}{8}$, $\qc{55}{37}{10}{8}$, $\qc{55}{35}{11}{8}$, $\qc{55}{33}{12}{8}$, $\qc{55}{31}{13}{8}$\\
56 & $\qc{56}{54}{2}{8}$, $\qc{56}{52}{3}{8}$, $\qc{56}{50}{4}{8}$, $\qc{56}{48}{5}{8}$, $\qc{56}{46}{6}{8}$, $\qc{56}{44}{7}{8}$, $\qc{56}{42}{8}{8}$, $\qc{56}{40}{9}{8}$, $\qc{56}{38}{10}{8}$, $\qc{56}{36}{11}{8}$, $\qc{56}{34}{12}{8}$, $\qc{56}{32}{13}{8}$, $\qc{56}{30}{14}{8}$\\
57 & $\qc{57}{55}{2}{8}$, $\qc{57}{53}{3}{8}$, $\qc{57}{51}{4}{8}$, $\qc{57}{49}{5}{8}$, $\qc{57}{47}{6}{8}$, $\qc{57}{45}{7}{8}$, $\qc{57}{43}{8}{8}$, $\qc{57}{41}{9}{8}$, $\qc{57}{39}{10}{8}$, $\qc{57}{37}{11}{8}$, $\qc{57}{35}{12}{8}$, $\qc{57}{33}{13}{8}$, $\qc{57}{31}{14}{8}$, $\qc{57}{29}{15}{8}$\\
58 & $\qc{58}{56}{2}{8}$, $\qc{58}{54}{3}{8}$, $\qc{58}{52}{4}{8}$, $\qc{58}{50}{5}{8}$, $\qc{58}{48}{6}{8}$, $\qc{58}{46}{7}{8}$, $\qc{58}{44}{8}{8}$, $\qc{58}{42}{9}{8}$, $\qc{58}{40}{10}{8}$, $\qc{58}{38}{11}{8}$, $\qc{58}{36}{12}{8}$, $\qc{58}{34}{13}{8}$, $\qc{58}{32}{14}{8}$, $\qc{58}{30}{15}{8}$, $\qc{58}{28}{16}{8}$\\
59 & $\qc{59}{57}{2}{8}$, $\qc{59}{55}{3}{8}$, $\qc{59}{53}{4}{8}$, $\qc{59}{51}{5}{8}$, $\qc{59}{49}{6}{8}$, $\qc{59}{47}{7}{8}$, $\qc{59}{45}{8}{8}$, $\qc{59}{43}{9}{8}$, $\qc{59}{41}{10}{8}$, $\qc{59}{39}{11}{8}$, $\qc{59}{37}{12}{8}$, $\qc{59}{35}{13}{8}$, $\qc{59}{33}{14}{8}$, $\qc{59}{31}{15}{8}$, $\qc{59}{29}{16}{8}$, $\qc{59}{27}{17}{8}$\\
60 & $\qc{60}{58}{2}{8}$, $\qc{60}{56}{3}{8}$, $\qc{60}{54}{4}{8}$, $\qc{60}{52}{5}{8}$, $\qc{60}{50}{6}{8}$, $\qc{60}{48}{7}{8}$, $\qc{60}{46}{8}{8}$, $\qc{60}{44}{9}{8}$, $\qc{60}{42}{10}{8}$, $\qc{60}{40}{11}{8}$, $\qc{60}{38}{12}{8}$, $\qc{60}{36}{13}{8}$, $\qc{60}{34}{14}{8}$, $\qc{60}{32}{15}{8}$, $\qc{60}{30}{16}{8}$, $\qc{60}{28}{17}{8}$, $\qc{60}{26}{18}{8}$\\
61 & $\qc{61}{59}{2}{8}$, $\qc{61}{57}{3}{8}$, $\qc{61}{55}{4}{8}$, $\qc{61}{53}{5}{8}$, $\qc{61}{51}{6}{8}$, $\qc{61}{49}{7}{8}$, $\qc{61}{47}{8}{8}$, $\qc{61}{45}{9}{8}$, $\qc{61}{43}{10}{8}$, $\qc{61}{41}{11}{8}$, $\qc{61}{39}{12}{8}$, $\qc{61}{37}{13}{8}$, $\qc{61}{35}{14}{8}$, $\qc{61}{33}{15}{8}$, $\qc{61}{31}{16}{8}$, $\qc{61}{29}{17}{8}$, $\qc{61}{27}{18}{8}$, $\qc{61}{25}{19}{8}$\\
62 & $\qc{62}{60}{2}{8}$, $\qc{62}{58}{3}{8}$, $\qc{62}{56}{4}{8}$, $\qc{62}{54}{5}{8}$, $\qc{62}{52}{6}{8}$, $\qc{62}{50}{7}{8}$, $\qc{62}{48}{8}{8}$, $\qc{62}{46}{9}{8}$, $\qc{62}{44}{10}{8}$, $\qc{62}{42}{11}{8}$, $\qc{62}{40}{12}{8}$, $\qc{62}{38}{13}{8}$, $\qc{62}{36}{14}{8}$, $\qc{62}{34}{15}{8}$, $\qc{62}{32}{16}{8}$, $\qc{62}{30}{17}{8}$, $\qc{62}{28}{18}{8}$, $\qc{62}{26}{19}{8}$, $\qc{62}{24}{20}{8}$\\
63 & $\qc{63}{61}{2}{8}$, $\qc{63}{59}{3}{8}$, $\qc{63}{57}{4}{8}$, $\qc{63}{55}{5}{8}$, $\qc{63}{53}{6}{8}$, $\qc{63}{51}{7}{8}$, $\qc{63}{49}{8}{8}$, $\qc{63}{47}{9}{8}$, $\qc{63}{45}{10}{8}$, $\qc{63}{43}{11}{8}$, $\qc{63}{41}{12}{8}$, $\qc{63}{39}{13}{8}$, $\qc{63}{37}{14}{8}$, $\qc{63}{35}{15}{8}$, $\qc{63}{33}{16}{8}$, $\qc{63}{31}{17}{8}$, $\qc{63}{29}{18}{8}$, $\qc{63}{27}{19}{8}$, $\qc{63}{25}{20}{8}$, $\qc{63}{23}{21}{8}$\\
64 & $\qc{64}{62}{2}{8}$, $\qc{64}{60}{3}{8}$, $\qc{64}{58}{4}{8}$, $\qc{64}{56}{5}{8}$, $\qc{64}{54}{6}{8}$, $\qc{64}{52}{7}{8}$, $\qc{64}{50}{8}{8}$, $\qc{64}{48}{9}{8}$, $\qc{64}{46}{10}{8}$, $\qc{64}{44}{11}{8}$, $\qc{64}{42}{12}{8}$, $\qc{64}{40}{13}{8}$, $\qc{64}{38}{14}{8}$, $\qc{64}{36}{15}{8}$, $\qc{64}{34}{16}{8}$, $\qc{64}{32}{17}{8}$, $\qc{64}{30}{18}{8}$, $\qc{64}{28}{19}{8}$, $\qc{64}{26}{20}{8}$, $\qc{64}{24}{21}{8}$, $\qc{64}{22}{22}{8}$\\
65 & $\qc{65}{63}{2}{8}$, $\qc{65}{61}{3}{8}$, $\qc{65}{59}{4}{8}$, $\qc{65}{57}{5}{8}$, $\qc{65}{55}{6}{8}$, $\qc{65}{53}{7}{8}$, $\qc{65}{51}{8}{8}$, $\qc{65}{49}{9}{8}$, $\qc{65}{47}{10}{8}$, $\qc{65}{45}{11}{8}$, $\qc{65}{43}{12}{8}$, $\qc{65}{41}{13}{8}$, $\qc{65}{39}{14}{8}$, $\qc{65}{37}{15}{8}$, $\qc{65}{35}{16}{8}$, $\qc{65}{33}{17}{8}$, $\qc{65}{31}{18}{8}$, $\qc{65}{29}{19}{8}$, $\qc{65}{27}{20}{8}$, $\qc{65}{25}{21}{8}$, $\qc{65}{21}{23}{8}$\\
\hline
66 & $\qc{66}{60}{4}{8}$ (hyperoval)\\ \, \\
\caption{All $350$ QMDS codes over $\F_8$ obtained here. The rows $n\le32$ come from proper subspaces $V$ of the size
shown in parentheses ($97$ codes). The row $n=64-s$ ($0\le s\le20$) contains $d=2,\dots,22-s$, the row $n=65$ contains
$d=2,\dots,21$ and $d=23$ (the missing $d=22$ is the exclusion $k=N$), and the row $n=66$ comes from the hyperoval:
$231+21+1=253$ codes of length $\ge44$. Everything with $d\ge10$ is beyond the reach of GRS codes.}
\label{tab:q8}
\end{longtable}
}


\paragraph{Comparison with the tables of Grassl.} For $q=8$ and $n\le100$ the online tables \cite{Grassl} give, for
all $n$ and $\kappa$, a lower and an upper bound for the largest minimum distance of a stabilizer code
$[\![n,\kappa]\!]_8$; the lower bound is the largest minimum distance recorded there. We compared the $350$ codes
$\qc{n}{\kappa}{d}{8}$ obtained here with these tables, in the state of 16 December 2026. In all $350$ cases the upper
bound of \cite{Grassl} is equal to $d$. For $216$ of the codes the lower bound is equal to $d$ as well, so a code
with these parameters is recorded in \cite{Grassl}; this is the case for all our codes with $d\le5$. For the remaining $134$
codes the lower bound of \cite{Grassl} is smaller than $d$, so these parameters do not appear in \cite{Grassl}.
Table~\ref{tab:q8ct} lists all $350$ codes next to the corresponding entries of \cite{Grassl}.

{\small
\setlength{\LTcapwidth}{\textwidth}
\begin{longtable}{c|l|l}
$n$ & codetables.de & this paper\\
\hline
\endfirsthead
$n$ & codetables.de (continued) & this paper (continued)\\
\hline
\endhead
2 & $\qc{2}{0}{2}{8}$ & $\qc{2}{0}{2}{8}$\\
\hline
4 & $\qc{4}{2}{2}{8}$ & $\qc{4}{2}{2}{8}$\\
5 & $\qc{5}{3}{2}{8}$, $\qc{5}{1}{3}{8}$ & $\qc{5}{3}{2}{8}$, $\qc{5}{1}{3}{8}$\\
6 & $\qc{6}{4}{2}{8}$ & $\qc{6}{4}{2}{8}$\\
7 & $\qc{7}{5}{2}{8}$, $\qc{7}{3}{3}{8}$ & $\qc{7}{5}{2}{8}$, $\qc{7}{3}{3}{8}$\\
8 & $\qc{8}{6}{2}{8}$, $\qc{8}{4}{3}{8}$, $\qc{8}{2}{4}{8}$ & $\qc{8}{6}{2}{8}$, $\qc{8}{4}{3}{8}$, $\qc{8}{2}{4}{8}$\\
\hline
12 & $\qc{12}{10}{2}{8}$ & $\qc{12}{10}{2}{8}$\\
13 & $\qc{13}{11}{2}{8}$, $\qc{13}{9}{3}{8}$ & $\qc{13}{11}{2}{8}$, $\qc{13}{9}{3}{8}$\\
14 & $\qc{14}{12}{2}{8}$, $\qc{14}{10}{3}{8}$, $\qc{14}{8}{4}{8}$ & $\qc{14}{12}{2}{8}$, $\qc{14}{10}{3}{8}$, $\qc{14}{8}{4}{8}$\\
15 & $\qc{15}{13}{2}{8}$, $\qc{15}{11}{3}{8}$, $\qc{15}{9}{4}{8}$, & $\qc{15}{13}{2}{8}$, $\qc{15}{11}{3}{8}$, $\qc{15}{9}{4}{8}$,\\*
 & $\qc{15}{7}{5}{8}$ & $\qc{15}{7}{5}{8}$\\
16 & $\qc{16}{14}{2}{8}$, $\qc{16}{12}{3}{8}$, $\qc{16}{10}{4}{8}$, & $\qc{16}{14}{2}{8}$, $\qc{16}{12}{3}{8}$, $\qc{16}{10}{4}{8}$,\\*
 & $\qc{16}{8}{5}{8}$, $\qc{16}{6}{6}{8}$ & $\qc{16}{8}{5}{8}$, $\qc{16}{6}{6}{8}$\\
17 & $\qc{17}{15}{2}{8}$, $\qc{17}{13}{3}{8}$, $\qc{17}{11}{4}{8}$, & $\qc{17}{15}{2}{8}$, $\qc{17}{13}{3}{8}$, $\qc{17}{11}{4}{8}$,\\*
 & $\qc{17}{9}{5}{8}$, $\qc{17}{7}{5}{8}$, $\qc{17}{5}{6}{8}$ & $\qc{17}{9}{5}{8}$, {\boldmath$\qc{17}{7}{6}{8}$}, {\boldmath$\qc{17}{5}{7}{8}$}\\
\hline
22 & $\qc{22}{20}{2}{8}$ & $\qc{22}{20}{2}{8}$\\
23 & $\qc{23}{21}{2}{8}$, $\qc{23}{19}{3}{8}$ & $\qc{23}{21}{2}{8}$, $\qc{23}{19}{3}{8}$\\
24 & $\qc{24}{22}{2}{8}$, $\qc{24}{20}{3}{8}$, $\qc{24}{18}{4}{8}$ & $\qc{24}{22}{2}{8}$, $\qc{24}{20}{3}{8}$, $\qc{24}{18}{4}{8}$\\
25 & $\qc{25}{23}{2}{8}$, $\qc{25}{21}{3}{8}$, $\qc{25}{19}{4}{8}$, & $\qc{25}{23}{2}{8}$, $\qc{25}{21}{3}{8}$, $\qc{25}{19}{4}{8}$,\\*
 & $\qc{25}{17}{5}{8}$ & $\qc{25}{17}{5}{8}$\\
26 & $\qc{26}{24}{2}{8}$, $\qc{26}{22}{3}{8}$, $\qc{26}{20}{4}{8}$, & $\qc{26}{24}{2}{8}$, $\qc{26}{22}{3}{8}$, $\qc{26}{20}{4}{8}$,\\*
 & $\qc{26}{18}{5}{8}$, $\qc{26}{16}{6}{8}$ & $\qc{26}{18}{5}{8}$, $\qc{26}{16}{6}{8}$\\
27 & $\qc{27}{25}{2}{8}$, $\qc{27}{23}{3}{8}$, $\qc{27}{21}{4}{8}$, & $\qc{27}{25}{2}{8}$, $\qc{27}{23}{3}{8}$, $\qc{27}{21}{4}{8}$,\\*
 & $\qc{27}{19}{5}{8}$, $\qc{27}{17}{6}{8}$, $\qc{27}{15}{7}{8}$ & $\qc{27}{19}{5}{8}$, $\qc{27}{17}{6}{8}$, $\qc{27}{15}{7}{8}$\\
28 & $\qc{28}{26}{2}{8}$, $\qc{28}{24}{3}{8}$, $\qc{28}{22}{4}{8}$, & $\qc{28}{26}{2}{8}$, $\qc{28}{24}{3}{8}$, $\qc{28}{22}{4}{8}$,\\*
 & $\qc{28}{20}{5}{8}$, $\qc{28}{18}{6}{8}$, $\qc{28}{16}{7}{8}$, & $\qc{28}{20}{5}{8}$, $\qc{28}{18}{6}{8}$, $\qc{28}{16}{7}{8}$,\\*
 & $\qc{28}{14}{7}{8}$ & {\boldmath$\qc{28}{14}{8}{8}$}\\
29 & $\qc{29}{27}{2}{8}$, $\qc{29}{25}{3}{8}$, $\qc{29}{23}{4}{8}$, & $\qc{29}{27}{2}{8}$, $\qc{29}{25}{3}{8}$, $\qc{29}{23}{4}{8}$,\\*
 & $\qc{29}{21}{5}{8}$, $\qc{29}{19}{6}{8}$, $\qc{29}{17}{7}{8}$, & $\qc{29}{21}{5}{8}$, $\qc{29}{19}{6}{8}$, $\qc{29}{17}{7}{8}$,\\*
 & $\qc{29}{15}{7}{8}$, $\qc{29}{13}{7}{8}$ & {\boldmath$\qc{29}{15}{8}{8}$}, {\boldmath$\qc{29}{13}{9}{8}$}\\
30 & $\qc{30}{28}{2}{8}$, $\qc{30}{26}{3}{8}$, $\qc{30}{24}{4}{8}$, & $\qc{30}{28}{2}{8}$, $\qc{30}{26}{3}{8}$, $\qc{30}{24}{4}{8}$,\\*
 & $\qc{30}{22}{5}{8}$, $\qc{30}{20}{6}{8}$, $\qc{30}{18}{7}{8}$, & $\qc{30}{22}{5}{8}$, $\qc{30}{20}{6}{8}$, $\qc{30}{18}{7}{8}$,\\*
 & $\qc{30}{16}{7}{8}$, $\qc{30}{14}{7}{8}$, $\qc{30}{12}{8}{8}$ & {\boldmath$\qc{30}{16}{8}{8}$}, {\boldmath$\qc{30}{14}{9}{8}$}, {\boldmath$\qc{30}{12}{10}{8}$}\\
31 & $\qc{31}{29}{2}{8}$, $\qc{31}{27}{3}{8}$, $\qc{31}{25}{4}{8}$, & $\qc{31}{29}{2}{8}$, $\qc{31}{27}{3}{8}$, $\qc{31}{25}{4}{8}$,\\*
 & $\qc{31}{23}{5}{8}$, $\qc{31}{21}{6}{8}$, $\qc{31}{19}{7}{8}$, & $\qc{31}{23}{5}{8}$, $\qc{31}{21}{6}{8}$, $\qc{31}{19}{7}{8}$,\\*
 & $\qc{31}{17}{7}{8}$, $\qc{31}{15}{7}{8}$, $\qc{31}{13}{7}{8}$, & {\boldmath$\qc{31}{17}{8}{8}$}, {\boldmath$\qc{31}{15}{9}{8}$}, {\boldmath$\qc{31}{13}{10}{8}$},\\*
 & $\qc{31}{11}{8}{8}$ & {\boldmath$\qc{31}{11}{11}{8}$}\\
32 & $\qc{32}{30}{2}{8}$, $\qc{32}{28}{3}{8}$, $\qc{32}{26}{4}{8}$, & $\qc{32}{30}{2}{8}$, $\qc{32}{28}{3}{8}$, $\qc{32}{26}{4}{8}$,\\*
 & $\qc{32}{24}{5}{8}$, $\qc{32}{22}{6}{8}$, $\qc{32}{20}{7}{8}$, & $\qc{32}{24}{5}{8}$, $\qc{32}{22}{6}{8}$, $\qc{32}{20}{7}{8}$,\\*
 & $\qc{32}{18}{8}{8}$, $\qc{32}{16}{8}{8}$, $\qc{32}{14}{8}{8}$, & $\qc{32}{18}{8}{8}$, {\boldmath$\qc{32}{16}{9}{8}$}, {\boldmath$\qc{32}{14}{10}{8}$},\\*
 & $\qc{32}{12}{8}{8}$, $\qc{32}{10}{9}{8}$ & {\boldmath$\qc{32}{12}{11}{8}$}, {\boldmath$\qc{32}{10}{12}{8}$}\\
\hline
44 & $\qc{44}{42}{2}{8}$ & $\qc{44}{42}{2}{8}$\\
45 & $\qc{45}{43}{2}{8}$, $\qc{45}{41}{3}{8}$ & $\qc{45}{43}{2}{8}$, $\qc{45}{41}{3}{8}$\\
46 & $\qc{46}{44}{2}{8}$, $\qc{46}{42}{3}{8}$, $\qc{46}{40}{4}{8}$ & $\qc{46}{44}{2}{8}$, $\qc{46}{42}{3}{8}$, $\qc{46}{40}{4}{8}$\\
47 & $\qc{47}{45}{2}{8}$, $\qc{47}{43}{3}{8}$, $\qc{47}{41}{4}{8}$, & $\qc{47}{45}{2}{8}$, $\qc{47}{43}{3}{8}$, $\qc{47}{41}{4}{8}$,\\*
 & $\qc{47}{39}{5}{8}$ & $\qc{47}{39}{5}{8}$\\
48 & $\qc{48}{46}{2}{8}$, $\qc{48}{44}{3}{8}$, $\qc{48}{42}{4}{8}$, & $\qc{48}{46}{2}{8}$, $\qc{48}{44}{3}{8}$, $\qc{48}{42}{4}{8}$,\\*
 & $\qc{48}{40}{5}{8}$, $\qc{48}{38}{6}{8}$ & $\qc{48}{40}{5}{8}$, $\qc{48}{38}{6}{8}$\\
49 & $\qc{49}{47}{2}{8}$, $\qc{49}{45}{3}{8}$, $\qc{49}{43}{4}{8}$, & $\qc{49}{47}{2}{8}$, $\qc{49}{45}{3}{8}$, $\qc{49}{43}{4}{8}$,\\*
 & $\qc{49}{41}{5}{8}$, $\qc{49}{39}{6}{8}$, $\qc{49}{37}{7}{8}$ & $\qc{49}{41}{5}{8}$, $\qc{49}{39}{6}{8}$, $\qc{49}{37}{7}{8}$\\
50 & $\qc{50}{48}{2}{8}$, $\qc{50}{46}{3}{8}$, $\qc{50}{44}{4}{8}$, & $\qc{50}{48}{2}{8}$, $\qc{50}{46}{3}{8}$, $\qc{50}{44}{4}{8}$,\\*
 & $\qc{50}{42}{5}{8}$, $\qc{50}{40}{6}{8}$, $\qc{50}{38}{7}{8}$, & $\qc{50}{42}{5}{8}$, $\qc{50}{40}{6}{8}$, $\qc{50}{38}{7}{8}$,\\*
 & $\qc{50}{36}{8}{8}$ & $\qc{50}{36}{8}{8}$\\
51 & $\qc{51}{49}{2}{8}$, $\qc{51}{47}{3}{8}$, $\qc{51}{45}{4}{8}$, & $\qc{51}{49}{2}{8}$, $\qc{51}{47}{3}{8}$, $\qc{51}{45}{4}{8}$,\\*
 & $\qc{51}{43}{5}{8}$, $\qc{51}{41}{6}{8}$, $\qc{51}{39}{7}{8}$, & $\qc{51}{43}{5}{8}$, $\qc{51}{41}{6}{8}$, $\qc{51}{39}{7}{8}$,\\*
 & $\qc{51}{37}{8}{8}$, $\qc{51}{35}{8}{8}$ & $\qc{51}{37}{8}{8}$, {\boldmath$\qc{51}{35}{9}{8}$}\\
52 & $\qc{52}{50}{2}{8}$, $\qc{52}{48}{3}{8}$, $\qc{52}{46}{4}{8}$, & $\qc{52}{50}{2}{8}$, $\qc{52}{48}{3}{8}$, $\qc{52}{46}{4}{8}$,\\*
 & $\qc{52}{44}{5}{8}$, $\qc{52}{42}{6}{8}$, $\qc{52}{40}{7}{8}$, & $\qc{52}{44}{5}{8}$, $\qc{52}{42}{6}{8}$, $\qc{52}{40}{7}{8}$,\\*
 & $\qc{52}{38}{8}{8}$, $\qc{52}{36}{8}{8}$, $\qc{52}{34}{8}{8}$ & $\qc{52}{38}{8}{8}$, {\boldmath$\qc{52}{36}{9}{8}$}, {\boldmath$\qc{52}{34}{10}{8}$}\\
53 & $\qc{53}{51}{2}{8}$, $\qc{53}{49}{3}{8}$, $\qc{53}{47}{4}{8}$, & $\qc{53}{51}{2}{8}$, $\qc{53}{49}{3}{8}$, $\qc{53}{47}{4}{8}$,\\*
 & $\qc{53}{45}{5}{8}$, $\qc{53}{43}{6}{8}$, $\qc{53}{41}{7}{8}$, & $\qc{53}{45}{5}{8}$, $\qc{53}{43}{6}{8}$, $\qc{53}{41}{7}{8}$,\\*
 & $\qc{53}{39}{8}{8}$, $\qc{53}{37}{8}{8}$, $\qc{53}{35}{8}{8}$, & $\qc{53}{39}{8}{8}$, {\boldmath$\qc{53}{37}{9}{8}$}, {\boldmath$\qc{53}{35}{10}{8}$},\\*
 & $\qc{53}{33}{8}{8}$ & {\boldmath$\qc{53}{33}{11}{8}$}\\
54 & $\qc{54}{52}{2}{8}$, $\qc{54}{50}{3}{8}$, $\qc{54}{48}{4}{8}$, & $\qc{54}{52}{2}{8}$, $\qc{54}{50}{3}{8}$, $\qc{54}{48}{4}{8}$,\\*
 & $\qc{54}{46}{5}{8}$, $\qc{54}{44}{6}{8}$, $\qc{54}{42}{7}{8}$, & $\qc{54}{46}{5}{8}$, $\qc{54}{44}{6}{8}$, $\qc{54}{42}{7}{8}$,\\*
 & $\qc{54}{40}{8}{8}$, $\qc{54}{38}{8}{8}$, $\qc{54}{36}{8}{8}$, & $\qc{54}{40}{8}{8}$, {\boldmath$\qc{54}{38}{9}{8}$}, {\boldmath$\qc{54}{36}{10}{8}$},\\*
 & $\qc{54}{34}{8}{8}$, $\qc{54}{32}{8}{8}$ & {\boldmath$\qc{54}{34}{11}{8}$}, {\boldmath$\qc{54}{32}{12}{8}$}\\
55 & $\qc{55}{53}{2}{8}$, $\qc{55}{51}{3}{8}$, $\qc{55}{49}{4}{8}$, & $\qc{55}{53}{2}{8}$, $\qc{55}{51}{3}{8}$, $\qc{55}{49}{4}{8}$,\\*
 & $\qc{55}{47}{5}{8}$, $\qc{55}{45}{6}{8}$, $\qc{55}{43}{7}{8}$, & $\qc{55}{47}{5}{8}$, $\qc{55}{45}{6}{8}$, $\qc{55}{43}{7}{8}$,\\*
 & $\qc{55}{41}{8}{8}$, $\qc{55}{39}{8}{8}$, $\qc{55}{37}{8}{8}$, & $\qc{55}{41}{8}{8}$, {\boldmath$\qc{55}{39}{9}{8}$}, {\boldmath$\qc{55}{37}{10}{8}$},\\*
 & $\qc{55}{35}{8}{8}$, $\qc{55}{33}{8}{8}$, $\qc{55}{31}{8}{8}$ & {\boldmath$\qc{55}{35}{11}{8}$}, {\boldmath$\qc{55}{33}{12}{8}$}, {\boldmath$\qc{55}{31}{13}{8}$}\\
56 & $\qc{56}{54}{2}{8}$, $\qc{56}{52}{3}{8}$, $\qc{56}{50}{4}{8}$, & $\qc{56}{54}{2}{8}$, $\qc{56}{52}{3}{8}$, $\qc{56}{50}{4}{8}$,\\*
 & $\qc{56}{48}{5}{8}$, $\qc{56}{46}{6}{8}$, $\qc{56}{44}{7}{8}$, & $\qc{56}{48}{5}{8}$, $\qc{56}{46}{6}{8}$, $\qc{56}{44}{7}{8}$,\\*
 & $\qc{56}{42}{8}{8}$, $\qc{56}{40}{8}{8}$, $\qc{56}{38}{8}{8}$, & $\qc{56}{42}{8}{8}$, {\boldmath$\qc{56}{40}{9}{8}$}, {\boldmath$\qc{56}{38}{10}{8}$},\\*
 & $\qc{56}{36}{8}{8}$, $\qc{56}{34}{8}{8}$, $\qc{56}{32}{9}{8}$, & {\boldmath$\qc{56}{36}{11}{8}$}, {\boldmath$\qc{56}{34}{12}{8}$}, {\boldmath$\qc{56}{32}{13}{8}$},\\*
 & $\qc{56}{30}{10}{8}$ & {\boldmath$\qc{56}{30}{14}{8}$}\\
57 & $\qc{57}{55}{2}{8}$, $\qc{57}{53}{3}{8}$, $\qc{57}{51}{4}{8}$, & $\qc{57}{55}{2}{8}$, $\qc{57}{53}{3}{8}$, $\qc{57}{51}{4}{8}$,\\*
 & $\qc{57}{49}{5}{8}$, $\qc{57}{47}{6}{8}$, $\qc{57}{45}{7}{8}$, & $\qc{57}{49}{5}{8}$, $\qc{57}{47}{6}{8}$, $\qc{57}{45}{7}{8}$,\\*
 & $\qc{57}{43}{8}{8}$, $\qc{57}{41}{8}{8}$, $\qc{57}{39}{8}{8}$, & $\qc{57}{43}{8}{8}$, {\boldmath$\qc{57}{41}{9}{8}$}, {\boldmath$\qc{57}{39}{10}{8}$},\\*
 & $\qc{57}{37}{8}{8}$, $\qc{57}{35}{8}{8}$, $\qc{57}{33}{8}{8}$, & {\boldmath$\qc{57}{37}{11}{8}$}, {\boldmath$\qc{57}{35}{12}{8}$}, {\boldmath$\qc{57}{33}{13}{8}$},\\*
 & $\qc{57}{31}{9}{8}$, $\qc{57}{29}{10}{8}$ & {\boldmath$\qc{57}{31}{14}{8}$}, {\boldmath$\qc{57}{29}{15}{8}$}\\
58 & $\qc{58}{56}{2}{8}$, $\qc{58}{54}{3}{8}$, $\qc{58}{52}{4}{8}$, & $\qc{58}{56}{2}{8}$, $\qc{58}{54}{3}{8}$, $\qc{58}{52}{4}{8}$,\\*
 & $\qc{58}{50}{5}{8}$, $\qc{58}{48}{6}{8}$, $\qc{58}{46}{7}{8}$, & $\qc{58}{50}{5}{8}$, $\qc{58}{48}{6}{8}$, $\qc{58}{46}{7}{8}$,\\*
 & $\qc{58}{44}{8}{8}$, $\qc{58}{42}{8}{8}$, $\qc{58}{40}{8}{8}$, & $\qc{58}{44}{8}{8}$, {\boldmath$\qc{58}{42}{9}{8}$}, {\boldmath$\qc{58}{40}{10}{8}$},\\*
 & $\qc{58}{38}{8}{8}$, $\qc{58}{36}{8}{8}$, $\qc{58}{34}{8}{8}$, & {\boldmath$\qc{58}{38}{11}{8}$}, {\boldmath$\qc{58}{36}{12}{8}$}, {\boldmath$\qc{58}{34}{13}{8}$},\\*
 & $\qc{58}{32}{9}{8}$, $\qc{58}{30}{10}{8}$, $\qc{58}{28}{10}{8}$ & {\boldmath$\qc{58}{32}{14}{8}$}, {\boldmath$\qc{58}{30}{15}{8}$}, {\boldmath$\qc{58}{28}{16}{8}$}\\
59 & $\qc{59}{57}{2}{8}$, $\qc{59}{55}{3}{8}$, $\qc{59}{53}{4}{8}$, & $\qc{59}{57}{2}{8}$, $\qc{59}{55}{3}{8}$, $\qc{59}{53}{4}{8}$,\\*
 & $\qc{59}{51}{5}{8}$, $\qc{59}{49}{6}{8}$, $\qc{59}{47}{7}{8}$, & $\qc{59}{51}{5}{8}$, $\qc{59}{49}{6}{8}$, $\qc{59}{47}{7}{8}$,\\*
 & $\qc{59}{45}{8}{8}$, $\qc{59}{43}{8}{8}$, $\qc{59}{41}{8}{8}$, & $\qc{59}{45}{8}{8}$, {\boldmath$\qc{59}{43}{9}{8}$}, {\boldmath$\qc{59}{41}{10}{8}$},\\*
 & $\qc{59}{39}{8}{8}$, $\qc{59}{37}{8}{8}$, $\qc{59}{35}{8}{8}$, & {\boldmath$\qc{59}{39}{11}{8}$}, {\boldmath$\qc{59}{37}{12}{8}$}, {\boldmath$\qc{59}{35}{13}{8}$},\\*
 & $\qc{59}{33}{8}{8}$, $\qc{59}{31}{9}{8}$, $\qc{59}{29}{10}{8}$, & {\boldmath$\qc{59}{33}{14}{8}$}, {\boldmath$\qc{59}{31}{15}{8}$}, {\boldmath$\qc{59}{29}{16}{8}$},\\*
 & $\qc{59}{27}{11}{8}^{\dagger}$ & {\boldmath$\qc{59}{27}{17}{8}$}\\
60 & $\qc{60}{58}{2}{8}$, $\qc{60}{56}{3}{8}$, $\qc{60}{54}{4}{8}$, & $\qc{60}{58}{2}{8}$, $\qc{60}{56}{3}{8}$, $\qc{60}{54}{4}{8}$,\\*
 & $\qc{60}{52}{5}{8}$, $\qc{60}{50}{6}{8}$, $\qc{60}{48}{7}{8}$, & $\qc{60}{52}{5}{8}$, $\qc{60}{50}{6}{8}$, $\qc{60}{48}{7}{8}$,\\*
 & $\qc{60}{46}{8}{8}$, $\qc{60}{44}{8}{8}$, $\qc{60}{42}{8}{8}$, & $\qc{60}{46}{8}{8}$, {\boldmath$\qc{60}{44}{9}{8}$}, {\boldmath$\qc{60}{42}{10}{8}$},\\*
 & $\qc{60}{40}{8}{8}$, $\qc{60}{38}{8}{8}$, $\qc{60}{36}{8}{8}$, & {\boldmath$\qc{60}{40}{11}{8}$}, {\boldmath$\qc{60}{38}{12}{8}$}, {\boldmath$\qc{60}{36}{13}{8}$},\\*
 & $\qc{60}{34}{9}{8}$, $\qc{60}{32}{9}{8}$, $\qc{60}{30}{10}{8}$, & {\boldmath$\qc{60}{34}{14}{8}$}, {\boldmath$\qc{60}{32}{15}{8}$}, {\boldmath$\qc{60}{30}{16}{8}$},\\*
 & $\qc{60}{28}{11}{8}^{\dagger}$, $\qc{60}{26}{11}{8}^{\dagger}$ & {\boldmath$\qc{60}{28}{17}{8}$}, {\boldmath$\qc{60}{26}{18}{8}$}\\
61 & $\qc{61}{59}{2}{8}$, $\qc{61}{57}{3}{8}$, $\qc{61}{55}{4}{8}$, & $\qc{61}{59}{2}{8}$, $\qc{61}{57}{3}{8}$, $\qc{61}{55}{4}{8}$,\\*
 & $\qc{61}{53}{5}{8}$, $\qc{61}{51}{6}{8}$, $\qc{61}{49}{7}{8}$, & $\qc{61}{53}{5}{8}$, $\qc{61}{51}{6}{8}$, $\qc{61}{49}{7}{8}$,\\*
 & $\qc{61}{47}{8}{8}$, $\qc{61}{45}{8}{8}$, $\qc{61}{43}{8}{8}$, & $\qc{61}{47}{8}{8}$, {\boldmath$\qc{61}{45}{9}{8}$}, {\boldmath$\qc{61}{43}{10}{8}$},\\*
 & $\qc{61}{41}{8}{8}$, $\qc{61}{39}{8}{8}$, $\qc{61}{37}{8}{8}$, & {\boldmath$\qc{61}{41}{11}{8}$}, {\boldmath$\qc{61}{39}{12}{8}$}, {\boldmath$\qc{61}{37}{13}{8}$},\\*
 & $\qc{61}{35}{8}{8}$, $\qc{61}{33}{9}{8}$, $\qc{61}{31}{10}{8}^{\dagger}$, & {\boldmath$\qc{61}{35}{14}{8}$}, {\boldmath$\qc{61}{33}{15}{8}$}, {\boldmath$\qc{61}{31}{16}{8}$},\\*
 & $\qc{61}{29}{10}{8}$, $\qc{61}{27}{11}{8}^{\dagger}$, $\qc{61}{25}{12}{8}^{\dagger}$ & {\boldmath$\qc{61}{29}{17}{8}$}, {\boldmath$\qc{61}{27}{18}{8}$}, {\boldmath$\qc{61}{25}{19}{8}$}\\
62 & $\qc{62}{60}{2}{8}$, $\qc{62}{58}{3}{8}$, $\qc{62}{56}{4}{8}$, & $\qc{62}{60}{2}{8}$, $\qc{62}{58}{3}{8}$, $\qc{62}{56}{4}{8}$,\\*
 & $\qc{62}{54}{5}{8}$, $\qc{62}{52}{6}{8}$, $\qc{62}{50}{7}{8}$, & $\qc{62}{54}{5}{8}$, $\qc{62}{52}{6}{8}$, $\qc{62}{50}{7}{8}$,\\*
 & $\qc{62}{48}{8}{8}$, $\qc{62}{46}{8}{8}$, $\qc{62}{44}{8}{8}$, & $\qc{62}{48}{8}{8}$, {\boldmath$\qc{62}{46}{9}{8}$}, {\boldmath$\qc{62}{44}{10}{8}$},\\*
 & $\qc{62}{42}{8}{8}$, $\qc{62}{40}{9}{8}$, $\qc{62}{38}{9}{8}$, & {\boldmath$\qc{62}{42}{11}{8}$}, {\boldmath$\qc{62}{40}{12}{8}$}, {\boldmath$\qc{62}{38}{13}{8}$},\\*
 & $\qc{62}{36}{9}{8}$, $\qc{62}{34}{9}{8}$, $\qc{62}{32}{10}{8}^{\dagger}$, & {\boldmath$\qc{62}{36}{14}{8}$}, {\boldmath$\qc{62}{34}{15}{8}$}, {\boldmath$\qc{62}{32}{16}{8}$},\\*
 & $\qc{62}{30}{10}{8}$, $\qc{62}{28}{11}{8}^{\dagger}$, $\qc{62}{26}{12}{8}^{\dagger}$, & {\boldmath$\qc{62}{30}{17}{8}$}, {\boldmath$\qc{62}{28}{18}{8}$}, {\boldmath$\qc{62}{26}{19}{8}$},\\*
 & $\qc{62}{24}{13}{8}^{\dagger}$ & {\boldmath$\qc{62}{24}{20}{8}$}\\
63 & $\qc{63}{61}{2}{8}$, $\qc{63}{59}{3}{8}$, $\qc{63}{57}{4}{8}$, & $\qc{63}{61}{2}{8}$, $\qc{63}{59}{3}{8}$, $\qc{63}{57}{4}{8}$,\\*
 & $\qc{63}{55}{5}{8}$, $\qc{63}{53}{6}{8}$, $\qc{63}{51}{7}{8}$, & $\qc{63}{55}{5}{8}$, $\qc{63}{53}{6}{8}$, $\qc{63}{51}{7}{8}$,\\*
 & $\qc{63}{49}{8}{8}$, $\qc{63}{47}{8}{8}$, $\qc{63}{45}{8}{8}$, & $\qc{63}{49}{8}{8}$, {\boldmath$\qc{63}{47}{9}{8}$}, {\boldmath$\qc{63}{45}{10}{8}$},\\*
 & $\qc{63}{43}{8}{8}$, $\qc{63}{41}{8}{8}$, $\qc{63}{39}{9}{8}$, & {\boldmath$\qc{63}{43}{11}{8}$}, {\boldmath$\qc{63}{41}{12}{8}$}, {\boldmath$\qc{63}{39}{13}{8}$},\\*
 & $\qc{63}{37}{9}{8}$, $\qc{63}{35}{9}{8}$, $\qc{63}{33}{10}{8}^{\dagger}$, & {\boldmath$\qc{63}{37}{14}{8}$}, {\boldmath$\qc{63}{35}{15}{8}$}, {\boldmath$\qc{63}{33}{16}{8}$},\\*
 & $\qc{63}{31}{10}{8}^{\dagger}$, $\qc{63}{29}{11}{8}^{\dagger}$, $\qc{63}{27}{12}{8}^{\dagger}$, & {\boldmath$\qc{63}{31}{17}{8}$}, {\boldmath$\qc{63}{29}{18}{8}$}, {\boldmath$\qc{63}{27}{19}{8}$},\\*
 & $\qc{63}{25}{13}{8}^{\dagger}$, $\qc{63}{23}{13}{8}^{\dagger}$ & {\boldmath$\qc{63}{25}{20}{8}$}, {\boldmath$\qc{63}{23}{21}{8}$}\\
64 & $\qc{64}{62}{2}{8}$, $\qc{64}{60}{3}{8}$, $\qc{64}{58}{4}{8}$, & $\qc{64}{62}{2}{8}$, $\qc{64}{60}{3}{8}$, $\qc{64}{58}{4}{8}$,\\*
 & $\qc{64}{56}{5}{8}$, $\qc{64}{54}{6}{8}$, $\qc{64}{52}{7}{8}$, & $\qc{64}{56}{5}{8}$, $\qc{64}{54}{6}{8}$, $\qc{64}{52}{7}{8}$,\\*
 & $\qc{64}{50}{8}{8}$, $\qc{64}{48}{8}{8}$, $\qc{64}{46}{8}{8}$, & $\qc{64}{50}{8}{8}$, {\boldmath$\qc{64}{48}{9}{8}$}, {\boldmath$\qc{64}{46}{10}{8}$},\\*
 & $\qc{64}{44}{8}{8}$, $\qc{64}{42}{8}{8}$, $\qc{64}{40}{9}{8}$, & {\boldmath$\qc{64}{44}{11}{8}$}, {\boldmath$\qc{64}{42}{12}{8}$}, {\boldmath$\qc{64}{40}{13}{8}$},\\*
 & $\qc{64}{38}{10}{8}$, $\qc{64}{36}{10}{8}$, $\qc{64}{34}{10}{8}$, & {\boldmath$\qc{64}{38}{14}{8}$}, {\boldmath$\qc{64}{36}{15}{8}$}, {\boldmath$\qc{64}{34}{16}{8}$},\\*
 & $\qc{64}{32}{10}{8}$, $\qc{64}{30}{11}{8}^{\dagger}$, $\qc{64}{28}{12}{8}^{\dagger}$, & {\boldmath$\qc{64}{32}{17}{8}$}, {\boldmath$\qc{64}{30}{18}{8}$}, {\boldmath$\qc{64}{28}{19}{8}$},\\*
 & $\qc{64}{26}{13}{8}^{\dagger}$, $\qc{64}{24}{13}{8}^{\dagger}$, $\qc{64}{22}{14}{8}^{\dagger}$ & {\boldmath$\qc{64}{26}{20}{8}$}, {\boldmath$\qc{64}{24}{21}{8}$}, {\boldmath$\qc{64}{22}{22}{8}$}\\
65 & $\qc{65}{63}{2}{8}$, $\qc{65}{61}{3}{8}$, $\qc{65}{59}{4}{8}$, & $\qc{65}{63}{2}{8}$, $\qc{65}{61}{3}{8}$, $\qc{65}{59}{4}{8}$,\\*
 & $\qc{65}{57}{5}{8}$, $\qc{65}{55}{6}{8}$, $\qc{65}{53}{7}{8}$, & $\qc{65}{57}{5}{8}$, $\qc{65}{55}{6}{8}$, $\qc{65}{53}{7}{8}$,\\*
 & $\qc{65}{51}{8}{8}$, $\qc{65}{49}{9}{8}$, $\qc{65}{47}{9}{8}$, & $\qc{65}{51}{8}{8}$, $\qc{65}{49}{9}{8}$, {\boldmath$\qc{65}{47}{10}{8}$},\\*
 & $\qc{65}{45}{9}{8}$, $\qc{65}{43}{9}{8}$, $\qc{65}{41}{9}{8}$, & {\boldmath$\qc{65}{45}{11}{8}$}, {\boldmath$\qc{65}{43}{12}{8}$}, {\boldmath$\qc{65}{41}{13}{8}$},\\*
 & $\qc{65}{39}{9}{8}$, $\qc{65}{37}{11}{8}$, $\qc{65}{35}{11}{8}$, & {\boldmath$\qc{65}{39}{14}{8}$}, {\boldmath$\qc{65}{37}{15}{8}$}, {\boldmath$\qc{65}{35}{16}{8}$},\\*
 & $\qc{65}{33}{11}{8}$, $\qc{65}{31}{11}{8}$, $\qc{65}{29}{12}{8}^{\dagger}$, & {\boldmath$\qc{65}{33}{17}{8}$}, {\boldmath$\qc{65}{31}{18}{8}$}, {\boldmath$\qc{65}{29}{19}{8}$},\\*
 & $\qc{65}{27}{13}{8}^{\dagger}$, $\qc{65}{25}{13}{8}^{\dagger}$, $\qc{65}{21}{15}{8}^{\dagger}$ & {\boldmath$\qc{65}{27}{20}{8}$}, {\boldmath$\qc{65}{25}{21}{8}$}, {\boldmath$\qc{65}{21}{23}{8}$}\\
66 & $\qc{66}{60}{4}{8}$ & $\qc{66}{60}{4}{8}$\\
\caption{The $350$ codes over $\F_8$ of Table~\ref{tab:q8} and the tables of Grassl \cite{Grassl} (state of 16 December 2026). For every length $n$ the right column lists the codes $\qc{n}{\kappa}{d}{8}$ obtained here, and the left column lists, in the same order, the parameters $\qc{n}{\kappa}{d'}{8}$ for the same $n$ and $\kappa$, where $d'$ is the lower bound of \cite{Grassl}, that is, the largest minimum distance recorded in these tables. The distance $d$ is equal to the upper bound of \cite{Grassl} in all cases. The $134$ codes in bold have parameters that do not appear in \cite{Grassl},  those codes are {\bf new}. For the other $216$ codes the two columns agree. A dagger marks the $25$ entries for which \cite{Grassl} gives the lower bound without a construction (``missing construction'').}
\label{tab:q8ct}
\end{longtable}
}

\newpage

\subsection{$q=9$ }

The subspaces $V\subseteq\F_{81}$ have sizes $3^m$, $m=1,2,3,4$, and $(p+1)(s+k-1)\le3^m-2$ reads $s+k\le1,2,7,20$
respectively; $m=2$ and $m=4$ are even, giving lengths
$10$ and $82$. Table~\ref{tab:q9} lists the resulting $265$ codes. Everything with $d\ge11=q+2$ is beyond GRS
codes.

{\small
\begin{longtable}{c|>{\raggedright\arraybackslash}p{14.1cm}}
$n$ & codes\\
\hline
\endfirsthead
$n$ & codes (continued)\\
\hline
\endhead
3 & $\qc{3}{1}{2}{9}$ ($|V|=3$)\\
\hline
8 & $\qc{8}{6}{2}{9}$ ($|V|=9$)\\
9 & $\qc{9}{7}{2}{9}$, $\qc{9}{5}{3}{9}$ ($|V|=9$)\\
10 & $\qc{10}{8}{2}{9}$, $\qc{10}{6}{3}{9}$, $\qc{10}{4}{4}{9}$ ($|V|=9$)\\
\hline
21 & $\qc{21}{19}{2}{9}$ ($|V|=27$)\\
22 & $\qc{22}{20}{2}{9}$, $\qc{22}{18}{3}{9}$ ($|V|=27$)\\
23 & $\qc{23}{21}{2}{9}$, $\qc{23}{19}{3}{9}$, $\qc{23}{17}{4}{9}$ ($|V|=27$)\\
24 & $\qc{24}{22}{2}{9}$, $\qc{24}{20}{3}{9}$, $\qc{24}{18}{4}{9}$, $\qc{24}{16}{5}{9}$ ($|V|=27$)\\
25 & $\qc{25}{23}{2}{9}$, $\qc{25}{21}{3}{9}$, $\qc{25}{19}{4}{9}$, $\qc{25}{17}{5}{9}$, $\qc{25}{15}{6}{9}$ ($|V|=27$)\\
26 & $\qc{26}{24}{2}{9}$, $\qc{26}{22}{3}{9}$, $\qc{26}{20}{4}{9}$, $\qc{26}{18}{5}{9}$, $\qc{26}{16}{6}{9}$, $\qc{26}{14}{7}{9}$ ($|V|=27$)\\
27 & $\qc{27}{25}{2}{9}$, $\qc{27}{23}{3}{9}$, $\qc{27}{21}{4}{9}$, $\qc{27}{19}{5}{9}$, $\qc{27}{17}{6}{9}$, $\qc{27}{15}{7}{9}$, $\qc{27}{13}{8}{9}$ ($|V|=27$)\\
\hline
62 & $\qc{62}{60}{2}{9}$\\
63 & $\qc{63}{61}{2}{9}$, $\qc{63}{59}{3}{9}$\\
64 & $\qc{64}{62}{2}{9}$, $\qc{64}{60}{3}{9}$, $\qc{64}{58}{4}{9}$\\
65 & $\qc{65}{63}{2}{9}$, $\qc{65}{61}{3}{9}$, $\qc{65}{59}{4}{9}$, $\qc{65}{57}{5}{9}$\\
66 & $\qc{66}{64}{2}{9}$, $\qc{66}{62}{3}{9}$, $\qc{66}{60}{4}{9}$, $\qc{66}{58}{5}{9}$, $\qc{66}{56}{6}{9}$\\
67 & $\qc{67}{65}{2}{9}$, $\qc{67}{63}{3}{9}$, $\qc{67}{61}{4}{9}$, $\qc{67}{59}{5}{9}$, $\qc{67}{57}{6}{9}$, $\qc{67}{55}{7}{9}$\\
68 & $\qc{68}{66}{2}{9}$, $\qc{68}{64}{3}{9}$, $\qc{68}{62}{4}{9}$, $\qc{68}{60}{5}{9}$, $\qc{68}{58}{6}{9}$, $\qc{68}{56}{7}{9}$, $\qc{68}{54}{8}{9}$\\
69 & $\qc{69}{67}{2}{9}$, $\qc{69}{65}{3}{9}$, $\qc{69}{63}{4}{9}$, $\qc{69}{61}{5}{9}$, $\qc{69}{59}{6}{9}$, $\qc{69}{57}{7}{9}$, $\qc{69}{55}{8}{9}$, $\qc{69}{53}{9}{9}$\\
70 & $\qc{70}{68}{2}{9}$, $\qc{70}{66}{3}{9}$, $\qc{70}{64}{4}{9}$, $\qc{70}{62}{5}{9}$, $\qc{70}{60}{6}{9}$, $\qc{70}{58}{7}{9}$, $\qc{70}{56}{8}{9}$, $\qc{70}{54}{9}{9}$, $\qc{70}{52}{10}{9}$\\
71 & $\qc{71}{69}{2}{9}$, $\qc{71}{67}{3}{9}$, $\qc{71}{65}{4}{9}$, $\qc{71}{63}{5}{9}$, $\qc{71}{61}{6}{9}$, $\qc{71}{59}{7}{9}$, $\qc{71}{57}{8}{9}$, $\qc{71}{55}{9}{9}$, $\qc{71}{53}{10}{9}$, $\qc{71}{51}{11}{9}$\\
72 & $\qc{72}{70}{2}{9}$, $\qc{72}{68}{3}{9}$, $\qc{72}{66}{4}{9}$, $\qc{72}{64}{5}{9}$, $\qc{72}{62}{6}{9}$, $\qc{72}{60}{7}{9}$, $\qc{72}{58}{8}{9}$, $\qc{72}{56}{9}{9}$, $\qc{72}{54}{10}{9}$, $\qc{72}{52}{11}{9}$, $\qc{72}{50}{12}{9}$\\
73 & $\qc{73}{71}{2}{9}$, $\qc{73}{69}{3}{9}$, $\qc{73}{67}{4}{9}$, $\qc{73}{65}{5}{9}$, $\qc{73}{63}{6}{9}$, $\qc{73}{61}{7}{9}$, $\qc{73}{59}{8}{9}$, $\qc{73}{57}{9}{9}$, $\qc{73}{55}{10}{9}$, $\qc{73}{53}{11}{9}$, $\qc{73}{51}{12}{9}$, $\qc{73}{49}{13}{9}$\\
74 & $\qc{74}{72}{2}{9}$, $\qc{74}{70}{3}{9}$, $\qc{74}{68}{4}{9}$, $\qc{74}{66}{5}{9}$, $\qc{74}{64}{6}{9}$, $\qc{74}{62}{7}{9}$, $\qc{74}{60}{8}{9}$, $\qc{74}{58}{9}{9}$, $\qc{74}{56}{10}{9}$, $\qc{74}{54}{11}{9}$, $\qc{74}{52}{12}{9}$, $\qc{74}{50}{13}{9}$, $\qc{74}{48}{14}{9}$\\
75 & $\qc{75}{73}{2}{9}$, $\qc{75}{71}{3}{9}$, $\qc{75}{69}{4}{9}$, $\qc{75}{67}{5}{9}$, $\qc{75}{65}{6}{9}$, $\qc{75}{63}{7}{9}$, $\qc{75}{61}{8}{9}$, $\qc{75}{59}{9}{9}$, $\qc{75}{57}{10}{9}$, $\qc{75}{55}{11}{9}$, $\qc{75}{53}{12}{9}$, $\qc{75}{51}{13}{9}$, $\qc{75}{49}{14}{9}$, $\qc{75}{47}{15}{9}$\\
76 & $\qc{76}{74}{2}{9}$, $\qc{76}{72}{3}{9}$, $\qc{76}{70}{4}{9}$, $\qc{76}{68}{5}{9}$, $\qc{76}{66}{6}{9}$, $\qc{76}{64}{7}{9}$, $\qc{76}{62}{8}{9}$, $\qc{76}{60}{9}{9}$, $\qc{76}{58}{10}{9}$, $\qc{76}{56}{11}{9}$, $\qc{76}{54}{12}{9}$, $\qc{76}{52}{13}{9}$, $\qc{76}{50}{14}{9}$, $\qc{76}{48}{15}{9}$, $\qc{76}{46}{16}{9}$\\
77 & $\qc{77}{75}{2}{9}$, $\qc{77}{73}{3}{9}$, $\qc{77}{71}{4}{9}$, $\qc{77}{69}{5}{9}$, $\qc{77}{67}{6}{9}$, $\qc{77}{65}{7}{9}$, $\qc{77}{63}{8}{9}$, $\qc{77}{61}{9}{9}$, $\qc{77}{59}{10}{9}$, $\qc{77}{57}{11}{9}$, $\qc{77}{55}{12}{9}$, $\qc{77}{53}{13}{9}$, $\qc{77}{51}{14}{9}$, $\qc{77}{49}{15}{9}$, $\qc{77}{47}{16}{9}$, $\qc{77}{45}{17}{9}$\\
78 & $\qc{78}{76}{2}{9}$, $\qc{78}{74}{3}{9}$, $\qc{78}{72}{4}{9}$, $\qc{78}{70}{5}{9}$, $\qc{78}{68}{6}{9}$, $\qc{78}{66}{7}{9}$, $\qc{78}{64}{8}{9}$, $\qc{78}{62}{9}{9}$, $\qc{78}{60}{10}{9}$, $\qc{78}{58}{11}{9}$, $\qc{78}{56}{12}{9}$, $\qc{78}{54}{13}{9}$, $\qc{78}{52}{14}{9}$, $\qc{78}{50}{15}{9}$, $\qc{78}{48}{16}{9}$, $\qc{78}{46}{17}{9}$, $\qc{78}{44}{18}{9}$\\
79 & $\qc{79}{77}{2}{9}$, $\qc{79}{75}{3}{9}$, $\qc{79}{73}{4}{9}$, $\qc{79}{71}{5}{9}$, $\qc{79}{69}{6}{9}$, $\qc{79}{67}{7}{9}$, $\qc{79}{65}{8}{9}$, $\qc{79}{63}{9}{9}$, $\qc{79}{61}{10}{9}$, $\qc{79}{59}{11}{9}$, $\qc{79}{57}{12}{9}$, $\qc{79}{55}{13}{9}$, $\qc{79}{53}{14}{9}$, $\qc{79}{51}{15}{9}$, $\qc{79}{49}{16}{9}$, $\qc{79}{47}{17}{9}$, $\qc{79}{45}{18}{9}$, $\qc{79}{43}{19}{9}$\\
80 & $\qc{80}{78}{2}{9}$, $\qc{80}{76}{3}{9}$, $\qc{80}{74}{4}{9}$, $\qc{80}{72}{5}{9}$, $\qc{80}{70}{6}{9}$, $\qc{80}{68}{7}{9}$, $\qc{80}{66}{8}{9}$, $\qc{80}{64}{9}{9}$, $\qc{80}{62}{10}{9}$, $\qc{80}{60}{11}{9}$, $\qc{80}{58}{12}{9}$, $\qc{80}{56}{13}{9}$, $\qc{80}{54}{14}{9}$, $\qc{80}{52}{15}{9}$, $\qc{80}{50}{16}{9}$, $\qc{80}{48}{17}{9}$, $\qc{80}{46}{18}{9}$, $\qc{80}{44}{19}{9}$, $\qc{80}{42}{20}{9}$\\
81 & $\qc{81}{79}{2}{9}$, $\qc{81}{77}{3}{9}$, $\qc{81}{75}{4}{9}$, $\qc{81}{73}{5}{9}$, $\qc{81}{71}{6}{9}$, $\qc{81}{69}{7}{9}$, $\qc{81}{67}{8}{9}$, $\qc{81}{65}{9}{9}$, $\qc{81}{63}{10}{9}$, $\qc{81}{61}{11}{9}$, $\qc{81}{59}{12}{9}$, $\qc{81}{57}{13}{9}$, $\qc{81}{55}{14}{9}$, $\qc{81}{53}{15}{9}$, $\qc{81}{51}{16}{9}$, $\qc{81}{49}{17}{9}$, $\qc{81}{47}{18}{9}$, $\qc{81}{45}{19}{9}$, $\qc{81}{43}{20}{9}$, $\qc{81}{41}{21}{9}$\\
82 & $\qc{82}{80}{2}{9}$, $\qc{82}{78}{3}{9}$, $\qc{82}{76}{4}{9}$, $\qc{82}{74}{5}{9}$, $\qc{82}{72}{6}{9}$, $\qc{82}{70}{7}{9}$, $\qc{82}{68}{8}{9}$, $\qc{82}{66}{9}{9}$, $\qc{82}{64}{10}{9}$, $\qc{82}{62}{11}{9}$, $\qc{82}{60}{12}{9}$, $\qc{82}{58}{13}{9}$, $\qc{82}{56}{14}{9}$, $\qc{82}{54}{15}{9}$, $\qc{82}{52}{16}{9}$, $\qc{82}{50}{17}{9}$, $\qc{82}{48}{18}{9}$, $\qc{82}{46}{19}{9}$, $\qc{82}{44}{20}{9}$, $\qc{82}{40}{22}{9}$\\ \, \\
\caption{All codes obtained over $\F_9$ ($1+6+28+210+20=265$ codes). The rows $n\le27$ come from proper subspaces $V$ of the size shown in parentheses (the row $n=10$ from $V=\F_9$ together with $\infty$), the rows $n=62,\dots,81$ from $V=\F_{81}$, and the row $n=82$ from $\F_{81}\cup\{\infty\}$, where the missing $d=21$ is the exclusion $k=N$. The extremes are $\qc{27}{13}{8}{9}$, $\qc{81}{41}{21}{9}$, $\qc{82}{40}{22}{9}$. }
\label{tab:q9}
\end{longtable}
}

\newpage

\subsection{$q=16$ }

Here $N=85$. The subspaces $V\subseteq\F_{256}$ have sizes $2^m$, $m=1,\dots,8$, and $(p+1)(s+k-1)\le2^m-2$ reads
$s+k\le1,1,3,5,11,21,43,85$ respectively, which gives the lengths $2$, $4$, $6$--$8$, $12$--$16$, $22$--$32$,
$44$--$64$, $86$--$128$ and $172$--$256$; the even $m=2,4,6,8$ add the lengths $5$, $17$, $65$ (with
$k\le N_m+1=2,6,22$) and $257$ (with $k\le86$, $k\ne85$, as $V=\F_{q^2}$). 
Table~\ref{tab:q16} lists a selection of the $5036$ codes obtained over $\F_{16}$.

{\small
\begin{longtable}{c|>{\raggedright\arraybackslash}p{14.1cm}}
$n$ & codes\\
\hline
\endfirsthead
$n$ & codes (continued)\\
\hline
\endhead
2 & $\qc{2}{0}{2}{16}$ ($|V|=2$)\\
\hline
4 & $\qc{4}{2}{2}{16}$ ($|V|=4$)\\
5 & $\qc{5}{3}{2}{16}$, $\qc{5}{1}{3}{16}$ ($|V|=4$)\\
\hline
6 & $\qc{6}{4}{2}{16}$ ($|V|=8$)\\
7 & $\qc{7}{5}{2}{16}$, $\qc{7}{3}{3}{16}$ ($|V|=8$)\\
8 & $\qc{8}{6}{2}{16}$, $\qc{8}{4}{3}{16}$, $\qc{8}{2}{4}{16}$ ($|V|=8$)\\
\hline
12 & $\qc{12}{10}{2}{16}$ ($|V|=16$)\\
13 & $\qc{13}{11}{2}{16}$, $\qc{13}{9}{3}{16}$ ($|V|=16$)\\
14 & $\qc{14}{12}{2}{16}$, $\qc{14}{10}{3}{16}$, $\qc{14}{8}{4}{16}$ ($|V|=16$)\\
15 & $\qc{15}{13}{2}{16}$, $\qc{15}{11}{3}{16}$, $\qc{15}{9}{4}{16}$, $\qc{15}{7}{5}{16}$ ($|V|=16$)\\
16 & $\qc{16}{14}{2}{16}$, $\qc{16}{12}{3}{16}$, $\qc{16}{10}{4}{16}$, $\qc{16}{8}{5}{16}$, $\qc{16}{6}{6}{16}$ ($|V|=16$)\\
17 & $\qc{17}{15}{2}{16}$, $\qc{17}{13}{3}{16}$, $\qc{17}{11}{4}{16}$, $\qc{17}{9}{5}{16}$, $\qc{17}{7}{6}{16}$, $\qc{17}{5}{7}{16}$ ($|V|=16$)\\
\hline
22 & $\qc{22}{20}{2}{16}$ ($|V|=32$)\\
23 & $\qc{23}{21}{2}{16}$, $\qc{23}{19}{3}{16}$ ($|V|=32$)\\
24 & $\qc{24}{22}{2}{16}$, $\qc{24}{20}{3}{16}$, $\qc{24}{18}{4}{16}$ ($|V|=32$)\\
25 & $\qc{25}{23}{2}{16}$, $\qc{25}{21}{3}{16}$, $\qc{25}{19}{4}{16}$, $\qc{25}{17}{5}{16}$ ($|V|=32$)\\
26 & $\qc{26}{24}{2}{16}$, $\qc{26}{22}{3}{16}$, $\qc{26}{20}{4}{16}$, $\qc{26}{18}{5}{16}$, $\qc{26}{16}{6}{16}$ ($|V|=32$)\\
27 & $\qc{27}{25}{2}{16}$, $\qc{27}{23}{3}{16}$, $\qc{27}{21}{4}{16}$, $\qc{27}{19}{5}{16}$, $\qc{27}{17}{6}{16}$, $\qc{27}{15}{7}{16}$ ($|V|=32$)\\
28 & $\qc{28}{26}{2}{16}$, $\qc{28}{24}{3}{16}$, $\qc{28}{22}{4}{16}$, $\qc{28}{20}{5}{16}$, $\qc{28}{18}{6}{16}$, $\qc{28}{16}{7}{16}$, $\qc{28}{14}{8}{16}$ ($|V|=32$)\\
29 & $\qc{29}{27}{2}{16}$, $\qc{29}{25}{3}{16}$, $\qc{29}{23}{4}{16}$, $\qc{29}{21}{5}{16}$, $\qc{29}{19}{6}{16}$, $\qc{29}{17}{7}{16}$, $\qc{29}{15}{8}{16}$, $\qc{29}{13}{9}{16}$ ($|V|=32$)\\
30 & $\qc{30}{28}{2}{16}$, $\qc{30}{26}{3}{16}$, $\qc{30}{24}{4}{16}$, $\qc{30}{22}{5}{16}$, $\qc{30}{20}{6}{16}$, $\qc{30}{18}{7}{16}$, $\qc{30}{16}{8}{16}$, $\qc{30}{14}{9}{16}$, $\qc{30}{12}{10}{16}$ ($|V|=32$)\\
31 & $\qc{31}{29}{2}{16}$, $\qc{31}{27}{3}{16}$, $\qc{31}{25}{4}{16}$, $\qc{31}{23}{5}{16}$, $\qc{31}{21}{6}{16}$, $\qc{31}{19}{7}{16}$, $\qc{31}{17}{8}{16}$, $\qc{31}{15}{9}{16}$, $\qc{31}{13}{10}{16}$, $\qc{31}{11}{11}{16}$ ($|V|=32$)\\
32 & $\qc{32}{30}{2}{16}$, $\qc{32}{28}{3}{16}$, $\qc{32}{26}{4}{16}$, $\qc{32}{24}{5}{16}$, $\qc{32}{22}{6}{16}$, $\qc{32}{20}{7}{16}$, $\qc{32}{18}{8}{16}$, $\qc{32}{16}{9}{16}$, $\qc{32}{14}{10}{16}$, $\qc{32}{12}{11}{16}$, $\qc{32}{10}{12}{16}$ ($|V|=32$)\\
\hline
44 & $\qc{44}{42}{2}{16}$ ($|V|=64$)\\
45 & $\qc{45}{43}{2}{16}$, $\qc{45}{41}{3}{16}$ ($|V|=64$)\\
46 & $\qc{46}{44}{2}{16}$, $\qc{46}{42}{3}{16}$, $\qc{46}{40}{4}{16}$ ($|V|=64$)\\
47 & $\qc{47}{45}{2}{16}$, $\qc{47}{43}{3}{16}$, $\qc{47}{41}{4}{16}$, $\qc{47}{39}{5}{16}$ ($|V|=64$)\\
48 & $\qc{48}{46}{2}{16}$, $\qc{48}{44}{3}{16}$, $\qc{48}{42}{4}{16}$, $\qc{48}{40}{5}{16}$, $\qc{48}{38}{6}{16}$ ($|V|=64$)\\
49 & $\qc{49}{47}{2}{16}$, $\qc{49}{45}{3}{16}$, $\qc{49}{43}{4}{16}$, $\qc{49}{41}{5}{16}$, $\qc{49}{39}{6}{16}$, $\qc{49}{37}{7}{16}$ ($|V|=64$)\\
50 & $\qc{50}{48}{2}{16}$, $\qc{50}{46}{3}{16}$, $\qc{50}{44}{4}{16}$, $\qc{50}{42}{5}{16}$, $\qc{50}{40}{6}{16}$, $\qc{50}{38}{7}{16}$, $\qc{50}{36}{8}{16}$ ($|V|=64$)\\
51 & $\qc{51}{49}{2}{16}$, $\qc{51}{47}{3}{16}$, $\qc{51}{45}{4}{16}$, $\qc{51}{43}{5}{16}$, $\qc{51}{41}{6}{16}$, $\qc{51}{39}{7}{16}$, $\qc{51}{37}{8}{16}$, $\qc{51}{35}{9}{16}$ ($|V|=64$)\\
52 & $\qc{52}{50}{2}{16}$, $\qc{52}{48}{3}{16}$, $\qc{52}{46}{4}{16}$, $\qc{52}{44}{5}{16}$, $\qc{52}{42}{6}{16}$, $\qc{52}{40}{7}{16}$, $\qc{52}{38}{8}{16}$, $\qc{52}{36}{9}{16}$, $\qc{52}{34}{10}{16}$ ($|V|=64$)\\
53 & $\qc{53}{51}{2}{16}$, $\qc{53}{49}{3}{16}$, $\qc{53}{47}{4}{16}$, $\qc{53}{45}{5}{16}$, $\qc{53}{43}{6}{16}$, $\qc{53}{41}{7}{16}$, $\qc{53}{39}{8}{16}$, $\qc{53}{37}{9}{16}$, $\qc{53}{35}{10}{16}$, $\qc{53}{33}{11}{16}$ ($|V|=64$)\\
54 & $\qc{54}{52}{2}{16}$, $\qc{54}{50}{3}{16}$, $\qc{54}{48}{4}{16}$, $\qc{54}{46}{5}{16}$, $\qc{54}{44}{6}{16}$, $\qc{54}{42}{7}{16}$, $\qc{54}{40}{8}{16}$, $\qc{54}{38}{9}{16}$, $\qc{54}{36}{10}{16}$, $\qc{54}{34}{11}{16}$, $\qc{54}{32}{12}{16}$ ($|V|=64$)\\
55 & $\qc{55}{53}{2}{16}$, $\qc{55}{51}{3}{16}$, $\qc{55}{49}{4}{16}$, $\qc{55}{47}{5}{16}$, $\qc{55}{45}{6}{16}$, $\qc{55}{43}{7}{16}$, $\qc{55}{41}{8}{16}$, $\qc{55}{39}{9}{16}$, $\qc{55}{37}{10}{16}$, $\qc{55}{35}{11}{16}$, $\qc{55}{33}{12}{16}$, $\qc{55}{31}{13}{16}$ ($|V|=64$)\\
56 & $\qc{56}{54}{2}{16}$, $\qc{56}{52}{3}{16}$, $\qc{56}{50}{4}{16}$, $\qc{56}{48}{5}{16}$, $\qc{56}{46}{6}{16}$, $\qc{56}{44}{7}{16}$, $\qc{56}{42}{8}{16}$, $\qc{56}{40}{9}{16}$, $\qc{56}{38}{10}{16}$, $\qc{56}{36}{11}{16}$, $\qc{56}{34}{12}{16}$, $\qc{56}{32}{13}{16}$, $\qc{56}{30}{14}{16}$ ($|V|=64$)\\
57 & $\qc{57}{55}{2}{16}$, $\qc{57}{53}{3}{16}$, $\qc{57}{51}{4}{16}$, $\qc{57}{49}{5}{16}$, $\qc{57}{47}{6}{16}$, $\qc{57}{45}{7}{16}$, $\qc{57}{43}{8}{16}$, $\qc{57}{41}{9}{16}$, $\qc{57}{39}{10}{16}$, $\qc{57}{37}{11}{16}$, $\qc{57}{35}{12}{16}$, $\qc{57}{33}{13}{16}$, $\qc{57}{31}{14}{16}$, $\qc{57}{29}{15}{16}$ ($|V|=64$)\\
58 & $\qc{58}{56}{2}{16}$, $\qc{58}{54}{3}{16}$, $\qc{58}{52}{4}{16}$, $\qc{58}{50}{5}{16}$, $\qc{58}{48}{6}{16}$, $\qc{58}{46}{7}{16}$, $\qc{58}{44}{8}{16}$, $\qc{58}{42}{9}{16}$, $\qc{58}{40}{10}{16}$, $\qc{58}{38}{11}{16}$, $\qc{58}{36}{12}{16}$, $\qc{58}{34}{13}{16}$, $\qc{58}{32}{14}{16}$, $\qc{58}{30}{15}{16}$, $\qc{58}{28}{16}{16}$ ($|V|=64$)\\
59 & $\qc{59}{57}{2}{16}$, $\qc{59}{55}{3}{16}$, $\qc{59}{53}{4}{16}$, $\qc{59}{51}{5}{16}$, $\qc{59}{49}{6}{16}$, $\qc{59}{47}{7}{16}$, $\qc{59}{45}{8}{16}$, $\qc{59}{43}{9}{16}$, $\qc{59}{41}{10}{16}$, $\qc{59}{39}{11}{16}$, $\qc{59}{37}{12}{16}$, $\qc{59}{35}{13}{16}$, $\qc{59}{33}{14}{16}$, $\qc{59}{31}{15}{16}$, $\qc{59}{29}{16}{16}$, $\qc{59}{27}{17}{16}$ ($|V|=64$)\\
60 & $\qc{60}{58}{2}{16}$, $\qc{60}{56}{3}{16}$, $\qc{60}{54}{4}{16}$, $\qc{60}{52}{5}{16}$, $\qc{60}{50}{6}{16}$, $\qc{60}{48}{7}{16}$, $\qc{60}{46}{8}{16}$, $\qc{60}{44}{9}{16}$, $\qc{60}{42}{10}{16}$, $\qc{60}{40}{11}{16}$, $\qc{60}{38}{12}{16}$, $\qc{60}{36}{13}{16}$, $\qc{60}{34}{14}{16}$, $\qc{60}{32}{15}{16}$, $\qc{60}{30}{16}{16}$, $\qc{60}{28}{17}{16}$, $\qc{60}{26}{18}{16}$ ($|V|=64$)\\
61 & $\qc{61}{59}{2}{16}$, $\qc{61}{57}{3}{16}$, $\qc{61}{55}{4}{16}$, $\qc{61}{53}{5}{16}$, $\qc{61}{51}{6}{16}$, $\qc{61}{49}{7}{16}$, $\qc{61}{47}{8}{16}$, $\qc{61}{45}{9}{16}$, $\qc{61}{43}{10}{16}$, $\qc{61}{41}{11}{16}$, $\qc{61}{39}{12}{16}$, $\qc{61}{37}{13}{16}$, $\qc{61}{35}{14}{16}$, $\qc{61}{33}{15}{16}$, $\qc{61}{31}{16}{16}$, $\qc{61}{29}{17}{16}$, $\qc{61}{27}{18}{16}$, $\qc{61}{25}{19}{16}$ ($|V|=64$)\\
62 & $\qc{62}{60}{2}{16}$, $\qc{62}{58}{3}{16}$, $\qc{62}{56}{4}{16}$, $\qc{62}{54}{5}{16}$, $\qc{62}{52}{6}{16}$, $\qc{62}{50}{7}{16}$, $\qc{62}{48}{8}{16}$, $\qc{62}{46}{9}{16}$, $\qc{62}{44}{10}{16}$, $\qc{62}{42}{11}{16}$, $\qc{62}{40}{12}{16}$, $\qc{62}{38}{13}{16}$, $\qc{62}{36}{14}{16}$, $\qc{62}{34}{15}{16}$, $\qc{62}{32}{16}{16}$, $\qc{62}{30}{17}{16}$, $\qc{62}{28}{18}{16}$, $\qc{62}{26}{19}{16}$, $\qc{62}{24}{20}{16}$ ($|V|=64$)\\
63 & $\qc{63}{61}{2}{16}$, $\qc{63}{59}{3}{16}$, $\qc{63}{57}{4}{16}$, $\qc{63}{55}{5}{16}$, $\qc{63}{53}{6}{16}$, $\qc{63}{51}{7}{16}$, $\qc{63}{49}{8}{16}$, $\qc{63}{47}{9}{16}$, $\qc{63}{45}{10}{16}$, $\qc{63}{43}{11}{16}$, $\qc{63}{41}{12}{16}$, $\qc{63}{39}{13}{16}$, $\qc{63}{37}{14}{16}$, $\qc{63}{35}{15}{16}$, $\qc{63}{33}{16}{16}$, $\qc{63}{31}{17}{16}$, $\qc{63}{29}{18}{16}$, $\qc{63}{27}{19}{16}$, $\qc{63}{25}{20}{16}$, $\qc{63}{23}{21}{16}$ ($|V|=64$)\\
64 & $\qc{64}{62}{2}{16}$, $\qc{64}{60}{3}{16}$, $\qc{64}{58}{4}{16}$, $\qc{64}{56}{5}{16}$, $\qc{64}{54}{6}{16}$, $\qc{64}{52}{7}{16}$, $\qc{64}{50}{8}{16}$, $\qc{64}{48}{9}{16}$, $\qc{64}{46}{10}{16}$, $\qc{64}{44}{11}{16}$, $\qc{64}{42}{12}{16}$, $\qc{64}{40}{13}{16}$, $\qc{64}{38}{14}{16}$, $\qc{64}{36}{15}{16}$, $\qc{64}{34}{16}{16}$, $\qc{64}{32}{17}{16}$, $\qc{64}{30}{18}{16}$, $\qc{64}{28}{19}{16}$, $\qc{64}{26}{20}{16}$, $\qc{64}{24}{21}{16}$, $\qc{64}{22}{22}{16}$ ($|V|=64$)\\
65 & $\qc{65}{63}{2}{16}$, $\qc{65}{61}{3}{16}$, $\qc{65}{59}{4}{16}$, $\qc{65}{57}{5}{16}$, $\qc{65}{55}{6}{16}$, $\qc{65}{53}{7}{16}$, $\qc{65}{51}{8}{16}$, $\qc{65}{49}{9}{16}$, $\qc{65}{47}{10}{16}$, $\qc{65}{45}{11}{16}$, $\qc{65}{43}{12}{16}$, $\qc{65}{41}{13}{16}$, $\qc{65}{39}{14}{16}$, $\qc{65}{37}{15}{16}$, $\qc{65}{35}{16}{16}$, $\qc{65}{33}{17}{16}$, $\qc{65}{31}{18}{16}$, $\qc{65}{29}{19}{16}$, $\qc{65}{27}{20}{16}$, $\qc{65}{25}{21}{16}$, $\qc{65}{23}{22}{16}$, $\qc{65}{21}{23}{16}$ ($|V|=64$)\\
\hline
86 & $\qc{86}{84}{2}{16}$ ($|V|=128$)\\
87 & $\qc{87}{85}{2}{16}$, $\qc{87}{83}{3}{16}$ ($|V|=128$)\\
88 & $\qc{88}{86}{2}{16}$, $\qc{88}{84}{3}{16}$, $\qc{88}{82}{4}{16}$ ($|V|=128$)\\
89 & $\qc{89}{87}{2}{16}$, $\qc{89}{85}{3}{16}$, $\qc{89}{83}{4}{16}$, $\qc{89}{81}{5}{16}$ ($|V|=128$)\\
90 & $\qc{90}{88}{2}{16}$, $\qc{90}{86}{3}{16}$, $\qc{90}{84}{4}{16}$, $\qc{90}{82}{5}{16}$, $\qc{90}{80}{6}{16}$ ($|V|=128$)\\
91 & $\qc{91}{89}{2}{16}$, $\qc{91}{87}{3}{16}$, $\qc{91}{85}{4}{16}$, $\qc{91}{83}{5}{16}$, $\qc{91}{81}{6}{16}$, $\qc{91}{79}{7}{16}$ ($|V|=128$)\\
92 & $\qc{92}{90}{2}{16}$, $\qc{92}{88}{3}{16}$, $\qc{92}{86}{4}{16}$, $\qc{92}{84}{5}{16}$, $\qc{92}{82}{6}{16}$, $\qc{92}{80}{7}{16}$, $\qc{92}{78}{8}{16}$ ($|V|=128$)\\
93 & $\qc{93}{91}{2}{16}$, $\qc{93}{89}{3}{16}$, $\qc{93}{87}{4}{16}$, $\qc{93}{85}{5}{16}$, $\qc{93}{83}{6}{16}$, $\qc{93}{81}{7}{16}$, $\qc{93}{79}{8}{16}$, $\qc{93}{77}{9}{16}$ ($|V|=128$)\\
94 & $\qc{94}{92}{2}{16}$, $\qc{94}{90}{3}{16}$, $\qc{94}{88}{4}{16}$, $\qc{94}{86}{5}{16}$, $\qc{94}{84}{6}{16}$, $\qc{94}{82}{7}{16}$, $\qc{94}{80}{8}{16}$, $\qc{94}{78}{9}{16}$, $\qc{94}{76}{10}{16}$ ($|V|=128$)\\
95 & $\qc{95}{93}{2}{16}$, $\qc{95}{91}{3}{16}$, $\qc{95}{89}{4}{16}$, $\qc{95}{87}{5}{16}$, $\qc{95}{85}{6}{16}$, $\qc{95}{83}{7}{16}$, $\qc{95}{81}{8}{16}$, $\qc{95}{79}{9}{16}$, $\qc{95}{77}{10}{16}$, $\qc{95}{75}{11}{16}$ ($|V|=128$)\\
\vdots & \vdots \\
128 & $\qc{128}{126}{2}{16}$, $\qc{128}{124}{3}{16}$, $\qc{128}{122}{4}{16}$, $\qc{128}{120}{5}{16}$, $\qc{128}{118}{6}{16}$, $\qc{128}{116}{7}{16}$, $\qc{128}{114}{8}{16}$, $\qc{128}{112}{9}{16}$, $\qc{128}{110}{10}{16}$, $\qc{128}{108}{11}{16}$, $\qc{128}{106}{12}{16}$, $\qc{128}{104}{13}{16}$, $\qc{128}{102}{14}{16}$, $\qc{128}{100}{15}{16}$, $\qc{128}{98}{16}{16}$, $\qc{128}{96}{17}{16}$, $\qc{128}{94}{18}{16}$, $\qc{128}{92}{19}{16}$, $\qc{128}{90}{20}{16}$, $\qc{128}{88}{21}{16}$, $\qc{128}{86}{22}{16}$, $\qc{128}{84}{23}{16}$, $\qc{128}{82}{24}{16}$, $\qc{128}{80}{25}{16}$, $\qc{128}{78}{26}{16}$, $\qc{128}{76}{27}{16}$, $\qc{128}{74}{28}{16}$, $\qc{128}{72}{29}{16}$, $\qc{128}{70}{30}{16}$, $\qc{128}{68}{31}{16}$, $\qc{128}{66}{32}{16}$, $\qc{128}{64}{33}{16}$, $\qc{128}{62}{34}{16}$, $\qc{128}{60}{35}{16}$, $\qc{128}{58}{36}{16}$, $\qc{128}{56}{37}{16}$, $\qc{128}{54}{38}{16}$, $\qc{128}{52}{39}{16}$, $\qc{128}{50}{40}{16}$, $\qc{128}{48}{41}{16}$, $\qc{128}{46}{42}{16}$, $\qc{128}{44}{43}{16}$, $\qc{128}{42}{44}{16}$ ($|V|=128$)\\
\hline
172 & $\qc{172}{170}{2}{16}$\\
173 & $\qc{173}{171}{2}{16}$, $\qc{173}{169}{3}{16}$\\
174 & $\qc{174}{172}{2}{16}$, $\qc{174}{170}{3}{16}$, $\qc{174}{168}{4}{16}$\\
175 & $\qc{175}{173}{2}{16}$, $\qc{175}{171}{3}{16}$, $\qc{175}{169}{4}{16}$, $\qc{175}{167}{5}{16}$\\
176 & $\qc{176}{174}{2}{16}$, $\qc{176}{172}{3}{16}$, $\qc{176}{170}{4}{16}$, $\qc{176}{168}{5}{16}$, $\qc{176}{166}{6}{16}$\\
177 & $\qc{177}{175}{2}{16}$, $\qc{177}{173}{3}{16}$, $\qc{177}{171}{4}{16}$, $\qc{177}{169}{5}{16}$, $\qc{177}{167}{6}{16}$, $\qc{177}{165}{7}{16}$\\
178 & $\qc{178}{176}{2}{16}$, $\qc{178}{174}{3}{16}$, $\qc{178}{172}{4}{16}$, $\qc{178}{170}{5}{16}$, $\qc{178}{168}{6}{16}$, $\qc{178}{166}{7}{16}$, $\qc{178}{164}{8}{16}$\\
179 & $\qc{179}{177}{2}{16}$, $\qc{179}{175}{3}{16}$, $\qc{179}{173}{4}{16}$, $\qc{179}{171}{5}{16}$, $\qc{179}{169}{6}{16}$, $\qc{179}{167}{7}{16}$, $\qc{179}{165}{8}{16}$, $\qc{179}{163}{9}{16}$\\
180 & $\qc{180}{178}{2}{16}$, $\qc{180}{176}{3}{16}$, $\qc{180}{174}{4}{16}$, $\qc{180}{172}{5}{16}$, $\qc{180}{170}{6}{16}$, $\qc{180}{168}{7}{16}$, $\qc{180}{166}{8}{16}$, $\qc{180}{164}{9}{16}$, $\qc{180}{162}{10}{16}$\\
181 & $\qc{181}{179}{2}{16}$, $\qc{181}{177}{3}{16}$, $\qc{181}{175}{4}{16}$, $\qc{181}{173}{5}{16}$, $\qc{181}{171}{6}{16}$, $\qc{181}{169}{7}{16}$, $\qc{181}{167}{8}{16}$, $\qc{181}{165}{9}{16}$, $\qc{181}{163}{10}{16}$, $\qc{181}{161}{11}{16}$\\
182 & $\qc{182}{180}{2}{16}$, $\qc{182}{178}{3}{16}$, $\qc{182}{176}{4}{16}$, $\qc{182}{174}{5}{16}$, $\qc{182}{172}{6}{16}$, $\qc{182}{170}{7}{16}$, $\qc{182}{168}{8}{16}$, $\qc{182}{166}{9}{16}$, $\qc{182}{164}{10}{16}$, $\qc{182}{162}{11}{16}$, $\qc{182}{160}{12}{16}$\\
183 & $\qc{183}{181}{2}{16}$, $\qc{183}{179}{3}{16}$, $\qc{183}{177}{4}{16}$, $\qc{183}{175}{5}{16}$, $\qc{183}{173}{6}{16}$, $\qc{183}{171}{7}{16}$, $\qc{183}{169}{8}{16}$, $\qc{183}{167}{9}{16}$, $\qc{183}{165}{10}{16}$, $\qc{183}{163}{11}{16}$, $\qc{183}{161}{12}{16}$, $\qc{183}{159}{13}{16}$\\
184 & $\qc{184}{182}{2}{16}$, $\qc{184}{180}{3}{16}$, $\qc{184}{178}{4}{16}$, $\qc{184}{176}{5}{16}$, $\qc{184}{174}{6}{16}$, $\qc{184}{172}{7}{16}$, $\qc{184}{170}{8}{16}$, $\qc{184}{168}{9}{16}$, $\qc{184}{166}{10}{16}$, $\qc{184}{164}{11}{16}$, $\qc{184}{162}{12}{16}$, $\qc{184}{160}{13}{16}$, $\qc{184}{158}{14}{16}$\\
185 & $\qc{185}{183}{2}{16}$, $\qc{185}{181}{3}{16}$, $\qc{185}{179}{4}{16}$, $\qc{185}{177}{5}{16}$, $\qc{185}{175}{6}{16}$, $\qc{185}{173}{7}{16}$, $\qc{185}{171}{8}{16}$, $\qc{185}{169}{9}{16}$, $\qc{185}{167}{10}{16}$, $\qc{185}{165}{11}{16}$, $\qc{185}{163}{12}{16}$, $\qc{185}{161}{13}{16}$, $\qc{185}{159}{14}{16}$, $\qc{185}{157}{15}{16}$\\
186 & $\qc{186}{184}{2}{16}$, $\qc{186}{182}{3}{16}$, $\qc{186}{180}{4}{16}$, $\qc{186}{178}{5}{16}$, $\qc{186}{176}{6}{16}$, $\qc{186}{174}{7}{16}$, $\qc{186}{172}{8}{16}$, $\qc{186}{170}{9}{16}$, $\qc{186}{168}{10}{16}$, $\qc{186}{166}{11}{16}$, $\qc{186}{164}{12}{16}$, $\qc{186}{162}{13}{16}$, $\qc{186}{160}{14}{16}$, $\qc{186}{158}{15}{16}$, $\qc{186}{156}{16}{16}$\\
187 & $\qc{187}{185}{2}{16}$, $\qc{187}{183}{3}{16}$, $\qc{187}{181}{4}{16}$, $\qc{187}{179}{5}{16}$, $\qc{187}{177}{6}{16}$, $\qc{187}{175}{7}{16}$, $\qc{187}{173}{8}{16}$, $\qc{187}{171}{9}{16}$, $\qc{187}{169}{10}{16}$, $\qc{187}{167}{11}{16}$, $\qc{187}{165}{12}{16}$, $\qc{187}{163}{13}{16}$, $\qc{187}{161}{14}{16}$, $\qc{187}{159}{15}{16}$, $\qc{187}{157}{16}{16}$, $\qc{187}{155}{17}{16}$\\
188 & $\qc{188}{186}{2}{16}$, $\qc{188}{184}{3}{16}$, $\qc{188}{182}{4}{16}$, $\qc{188}{180}{5}{16}$, $\qc{188}{178}{6}{16}$, $\qc{188}{176}{7}{16}$, $\qc{188}{174}{8}{16}$, $\qc{188}{172}{9}{16}$, $\qc{188}{170}{10}{16}$, $\qc{188}{168}{11}{16}$, $\qc{188}{166}{12}{16}$, $\qc{188}{164}{13}{16}$, $\qc{188}{162}{14}{16}$, $\qc{188}{160}{15}{16}$, $\qc{188}{158}{16}{16}$, $\qc{188}{156}{17}{16}$, $\qc{188}{154}{18}{16}$\\
189 & $\qc{189}{187}{2}{16}$, $\qc{189}{185}{3}{16}$, $\qc{189}{183}{4}{16}$, $\qc{189}{181}{5}{16}$, $\qc{189}{179}{6}{16}$, $\qc{189}{177}{7}{16}$, $\qc{189}{175}{8}{16}$, $\qc{189}{173}{9}{16}$, $\qc{189}{171}{10}{16}$, $\qc{189}{169}{11}{16}$, $\qc{189}{167}{12}{16}$, $\qc{189}{165}{13}{16}$, $\qc{189}{163}{14}{16}$, $\qc{189}{161}{15}{16}$, $\qc{189}{159}{16}{16}$, $\qc{189}{157}{17}{16}$, $\qc{189}{155}{18}{16}$, $\qc{189}{153}{19}{16}$\\
190 & $\qc{190}{188}{2}{16}$, $\qc{190}{186}{3}{16}$, $\qc{190}{184}{4}{16}$, $\qc{190}{182}{5}{16}$, $\qc{190}{180}{6}{16}$, $\qc{190}{178}{7}{16}$, $\qc{190}{176}{8}{16}$, $\qc{190}{174}{9}{16}$, $\qc{190}{172}{10}{16}$, $\qc{190}{170}{11}{16}$, $\qc{190}{168}{12}{16}$, $\qc{190}{166}{13}{16}$, $\qc{190}{164}{14}{16}$, $\qc{190}{162}{15}{16}$, $\qc{190}{160}{16}{16}$, $\qc{190}{158}{17}{16}$, $\qc{190}{156}{18}{16}$, $\qc{190}{154}{19}{16}$, $\qc{190}{152}{20}{16}$\\
\vdots & \vdots \\
234 & $\qc{234}{232}{2}{16}$, $\qc{234}{230}{3}{16}$, $\qc{234}{228}{4}{16}$, $\qc{234}{226}{5}{16}$, $\qc{234}{224}{6}{16}$, $\qc{234}{222}{7}{16}$, $\qc{234}{220}{8}{16}$, $\qc{234}{218}{9}{16}$, $\qc{234}{216}{10}{16}$, $\qc{234}{214}{11}{16}$, $\qc{234}{212}{12}{16}$, $\qc{234}{210}{13}{16}$, $\qc{234}{208}{14}{16}$, $\qc{234}{206}{15}{16}$, $\qc{234}{204}{16}{16}$, $\qc{234}{202}{17}{16}$, $\qc{234}{200}{18}{16}$, $\qc{234}{198}{19}{16}$, $\qc{234}{196}{20}{16}$, $\qc{234}{194}{21}{16}$, $\qc{234}{192}{22}{16}$, $\qc{234}{190}{23}{16}$, $\qc{234}{188}{24}{16}$, $\qc{234}{186}{25}{16}$, $\qc{234}{184}{26}{16}$, $\qc{234}{182}{27}{16}$, $\qc{234}{180}{28}{16}$, $\qc{234}{178}{29}{16}$, $\qc{234}{176}{30}{16}$, $\qc{234}{174}{31}{16}$, $\qc{234}{172}{32}{16}$, $\qc{234}{170}{33}{16}$, $\qc{234}{168}{34}{16}$, $\qc{234}{166}{35}{16}$, $\qc{234}{164}{36}{16}$, $\qc{234}{162}{37}{16}$, $\qc{234}{160}{38}{16}$, $\qc{234}{158}{39}{16}$, $\qc{234}{156}{40}{16}$, $\qc{234}{154}{41}{16}$, $\qc{234}{152}{42}{16}$, $\qc{234}{150}{43}{16}$, $\qc{234}{148}{44}{16}$, $\qc{234}{146}{45}{16}$, $\qc{234}{144}{46}{16}$, $\qc{234}{142}{47}{16}$, $\qc{234}{140}{48}{16}$, $\qc{234}{138}{49}{16}$, $\qc{234}{136}{50}{16}$, $\qc{234}{134}{51}{16}$, $\qc{234}{132}{52}{16}$, $\qc{234}{130}{53}{16}$, $\qc{234}{128}{54}{16}$, $\qc{234}{126}{55}{16}$, $\qc{234}{124}{56}{16}$, $\qc{234}{122}{57}{16}$, $\qc{234}{120}{58}{16}$, $\qc{234}{118}{59}{16}$, $\qc{234}{116}{60}{16}$, $\qc{234}{114}{61}{16}$, $\qc{234}{112}{62}{16}$, $\qc{234}{110}{63}{16}$, $\qc{234}{108}{64}{16}$\\

\caption{Some codes obtained over $\F_{16}$. The rows $n\le128$ come from proper subspaces $V$ of the size shown in parentheses (the rows $n=5,17,65$ from $V$ together with $\infty$). The rows $n=172,\dots,256$ come from $V=\F_{256}$, and the row $n=257$ from $\F_{256}\cup\{\infty\}$, where the missing $d=86$ is the exclusion $k=N$. The extremes are $\qc{128}{42}{44}{16}$, $\qc{256}{86}{86}{16}$, $\qc{257}{85}{87}{16}$. }
\label{tab:q16}
\end{longtable}
}

\newpage

\subsection{$q=25$ }

Here $N=104$. The subspaces $V\subseteq\F_{625}$ have sizes $5^m$, $m=1,2,3,4$, and $(p+1)(s+k-1)\le5^m-2$ reads
$s+k\le1,4,21,104$ respectively, which gives the lengths $5$, $22$--$25$, $105$--$125$ and $522$--$625$. 
We get $5811$ codes  over $\F_{25}$. Everything with
$d\ge27=q+2$ is beyond GRS codes, and there are  $3239$ such codes.

Table~\ref{tab:q25} lists a few random examples of the codes obtained.

{\small
\begin{longtable}{c|>{\raggedright\arraybackslash}p{14.1cm}}
$n$ & codes\\
\hline
\endfirsthead
$n$ & codes (continued)\\
\hline
\endhead

550 & $\qc{550}{548}{2}{25}$, $\qc{550}{546}{3}{25}$, $\qc{550}{544}{4}{25}$, $\qc{550}{542}{5}{25}$, $\qc{550}{540}{6}{25}$, $\qc{550}{538}{7}{25}$, $\qc{550}{536}{8}{25}$, $\qc{550}{534}{9}{25}$, $\qc{550}{532}{10}{25}$, $\qc{550}{530}{11}{25}$, $\qc{550}{528}{12}{25}$, $\qc{550}{526}{13}{25}$, $\qc{550}{524}{14}{25}$, $\qc{550}{522}{15}{25}$, $\qc{550}{520}{16}{25}$, $\qc{550}{518}{17}{25}$, $\qc{550}{516}{18}{25}$, $\qc{550}{514}{19}{25}$, $\qc{550}{512}{20}{25}$, $\qc{550}{510}{21}{25}$, $\qc{550}{508}{22}{25}$, $\qc{550}{506}{23}{25}$, $\qc{550}{504}{24}{25}$, $\qc{550}{502}{25}{25}$, $\qc{550}{500}{26}{25}$, $\qc{550}{498}{27}{25}$, $\qc{550}{496}{28}{25}$, $\qc{550}{494}{29}{25}$, $\qc{550}{492}{30}{25}$\\

579 & $\qc{579}{577}{2}{25}$, $\qc{579}{575}{3}{25}$, $\qc{579}{573}{4}{25}$, $\qc{579}{571}{5}{25}$, $\qc{579}{569}{6}{25}$, $\qc{579}{567}{7}{25}$, $\qc{579}{565}{8}{25}$, $\qc{579}{563}{9}{25}$, $\qc{579}{561}{10}{25}$, $\qc{579}{559}{11}{25}$, $\qc{579}{557}{12}{25}$, $\qc{579}{555}{13}{25}$, $\qc{579}{553}{14}{25}$, $\qc{579}{551}{15}{25}$, $\qc{579}{549}{16}{25}$, $\qc{579}{547}{17}{25}$, $\qc{579}{545}{18}{25}$, $\qc{579}{543}{19}{25}$, $\qc{579}{541}{20}{25}$, $\qc{579}{539}{21}{25}$, $\qc{579}{537}{22}{25}$, $\qc{579}{535}{23}{25}$, $\qc{579}{533}{24}{25}$, $\qc{579}{531}{25}{25}$, $\qc{579}{529}{26}{25}$, $\qc{579}{527}{27}{25}$, $\qc{579}{525}{28}{25}$, $\qc{579}{523}{29}{25}$, $\qc{579}{521}{30}{25}$, $\qc{579}{519}{31}{25}$, $\qc{579}{517}{32}{25}$, $\qc{579}{515}{33}{25}$, $\qc{579}{513}{34}{25}$, $\qc{579}{511}{35}{25}$, $\qc{579}{509}{36}{25}$, $\qc{579}{507}{37}{25}$, $\qc{579}{505}{38}{25}$, $\qc{579}{503}{39}{25}$, $\qc{579}{501}{40}{25}$, $\qc{579}{499}{41}{25}$, $\qc{579}{497}{42}{25}$, $\qc{579}{495}{43}{25}$, $\qc{579}{493}{44}{25}$, $\qc{579}{491}{45}{25}$, $\qc{579}{489}{46}{25}$, $\qc{579}{487}{47}{25}$, $\qc{579}{485}{48}{25}$, $\qc{579}{483}{49}{25}$, $\qc{579}{481}{50}{25}$, $\qc{579}{479}{51}{25}$, $\qc{579}{477}{52}{25}$, $\qc{579}{475}{53}{25}$, $\qc{579}{473}{54}{25}$, $\qc{579}{471}{55}{25}$, $\qc{579}{469}{56}{25}$, $\qc{579}{467}{57}{25}$, $\qc{579}{465}{58}{25}$, $\qc{579}{463}{59}{25}$\\

620 & $\qc{620}{618}{2}{25}$, $\qc{620}{616}{3}{25}$, $\qc{620}{614}{4}{25}$, $\qc{620}{612}{5}{25}$, $\qc{620}{610}{6}{25}$, $\qc{620}{608}{7}{25}$, $\qc{620}{606}{8}{25}$, $\qc{620}{604}{9}{25}$, $\qc{620}{602}{10}{25}$, $\qc{620}{600}{11}{25}$, $\qc{620}{598}{12}{25}$, $\qc{620}{596}{13}{25}$, $\qc{620}{594}{14}{25}$, $\qc{620}{592}{15}{25}$, $\qc{620}{590}{16}{25}$, $\qc{620}{588}{17}{25}$, $\qc{620}{586}{18}{25}$, $\qc{620}{584}{19}{25}$, $\qc{620}{582}{20}{25}$, $\qc{620}{580}{21}{25}$, $\qc{620}{578}{22}{25}$, $\qc{620}{576}{23}{25}$, $\qc{620}{574}{24}{25}$, $\qc{620}{572}{25}{25}$, $\qc{620}{570}{26}{25}$, $\qc{620}{568}{27}{25}$, $\qc{620}{566}{28}{25}$, $\qc{620}{564}{29}{25}$, $\qc{620}{562}{30}{25}$, $\qc{620}{560}{31}{25}$, $\qc{620}{558}{32}{25}$, $\qc{620}{556}{33}{25}$, $\qc{620}{554}{34}{25}$, $\qc{620}{552}{35}{25}$, $\qc{620}{550}{36}{25}$, $\qc{620}{548}{37}{25}$, $\qc{620}{546}{38}{25}$, $\qc{620}{544}{39}{25}$, $\qc{620}{542}{40}{25}$, $\qc{620}{540}{41}{25}$, $\qc{620}{538}{42}{25}$, $\qc{620}{536}{43}{25}$, $\qc{620}{534}{44}{25}$, $\qc{620}{532}{45}{25}$, $\qc{620}{530}{46}{25}$, $\qc{620}{528}{47}{25}$, $\qc{620}{526}{48}{25}$, $\qc{620}{524}{49}{25}$, $\qc{620}{522}{50}{25}$, $\qc{620}{520}{51}{25}$, $\qc{620}{518}{52}{25}$, $\qc{620}{516}{53}{25}$, $\qc{620}{514}{54}{25}$, $\qc{620}{512}{55}{25}$, $\qc{620}{510}{56}{25}$, $\qc{620}{508}{57}{25}$, $\qc{620}{506}{58}{25}$, $\qc{620}{504}{59}{25}$, $\qc{620}{502}{60}{25}$, $\qc{620}{500}{61}{25}$, $\qc{620}{498}{62}{25}$, $\qc{620}{496}{63}{25}$, $\qc{620}{494}{64}{25}$, $\qc{620}{492}{65}{25}$, $\qc{620}{490}{66}{25}$, $\qc{620}{488}{67}{25}$, $\qc{620}{486}{68}{25}$, $\qc{620}{484}{69}{25}$, $\qc{620}{482}{70}{25}$, $\qc{620}{480}{71}{25}$, $\qc{620}{478}{72}{25}$, $\qc{620}{476}{73}{25}$, $\qc{620}{474}{74}{25}$, $\qc{620}{472}{75}{25}$, $\qc{620}{470}{76}{25}$, $\qc{620}{468}{77}{25}$, $\qc{620}{466}{78}{25}$, $\qc{620}{464}{79}{25}$, $\qc{620}{462}{80}{25}$, $\qc{620}{460}{81}{25}$, $\qc{620}{458}{82}{25}$, $\qc{620}{456}{83}{25}$, $\qc{620}{454}{84}{25}$, $\qc{620}{452}{85}{25}$, $\qc{620}{450}{86}{25}$, $\qc{620}{448}{87}{25}$, $\qc{620}{446}{88}{25}$, $\qc{620}{444}{89}{25}$, $\qc{620}{442}{90}{25}$, $\qc{620}{440}{91}{25}$, $\qc{620}{438}{92}{25}$, $\qc{620}{436}{93}{25}$, $\qc{620}{434}{94}{25}$, $\qc{620}{432}{95}{25}$, $\qc{620}{430}{96}{25}$, $\qc{620}{428}{97}{25}$, $\qc{620}{426}{98}{25}$, $\qc{620}{424}{99}{25}$, $\qc{620}{422}{100}{25}$\\
\,
\\

\caption{Random examples from the codes  over $\F_{25}$}
\label{tab:q25}
\end{longtable}
}

\subsection{$q=27$ }

Here $N=182$. The subspaces $V\subseteq\F_{729}$ have sizes $3^m$, $m=1,\dots,6$, and $(p+1)(s+k-1)\le3^m-2$ becomes
$s+k\le1,2,7,20,61,182$ respectively, which gives the lengths $3$, $8$--$9$, $21$--$27$, $62$--$81$, $183$--$243$ and
$548$--$729$. The even $m=2,4,6$ add the lengths $10$ (with $k\le 3$), $82$ (with $k\le 21$) and $730$. In
contrast to $q=9$, where $\F_{81}=\F_{q^2}$, there is no exclusion at length $82$, so that $\qc{82}{42}{21}{27}$ occurs.
Table~\ref{tab:q27} lists a few examples.

{\small
\begin{longtable}{c|>{\raggedright\arraybackslash}p{14.1cm}}
$n$ & codes\\
\hline
\endfirsthead
$n$ & codes (continued)\\
\hline
\endhead

211 & $\qc{211}{209}{2}{27}$, $\qc{211}{207}{3}{27}$, $\qc{211}{205}{4}{27}$, $\qc{211}{203}{5}{27}$, $\qc{211}{201}{6}{27}$, $\qc{211}{199}{7}{27}$, $\qc{211}{197}{8}{27}$, $\qc{211}{195}{9}{27}$, $\qc{211}{193}{10}{27}$, $\qc{211}{191}{11}{27}$, $\qc{211}{189}{12}{27}$, $\qc{211}{187}{13}{27}$, $\qc{211}{185}{14}{27}$, $\qc{211}{183}{15}{27}$, $\qc{211}{181}{16}{27}$, $\qc{211}{179}{17}{27}$, $\qc{211}{177}{18}{27}$, $\qc{211}{175}{19}{27}$, $\qc{211}{173}{20}{27}$, $\qc{211}{171}{21}{27}$, $\qc{211}{169}{22}{27}$, $\qc{211}{167}{23}{27}$, $\qc{211}{165}{24}{27}$, $\qc{211}{163}{25}{27}$, $\qc{211}{161}{26}{27}$, $\qc{211}{159}{27}{27}$, $\qc{211}{157}{28}{27}$, $\qc{211}{155}{29}{27}$, $\qc{211}{153}{30}{27}$ \\

235 & $\qc{235}{233}{2}{27}$, $\qc{235}{231}{3}{27}$, $\qc{235}{229}{4}{27}$, $\qc{235}{227}{5}{27}$, $\qc{235}{225}{6}{27}$, $\qc{235}{223}{7}{27}$, $\qc{235}{221}{8}{27}$, $\qc{235}{219}{9}{27}$, $\qc{235}{217}{10}{27}$, $\qc{235}{215}{11}{27}$, $\qc{235}{213}{12}{27}$, $\qc{235}{211}{13}{27}$, $\qc{235}{209}{14}{27}$, $\qc{235}{207}{15}{27}$, $\qc{235}{205}{16}{27}$, $\qc{235}{203}{17}{27}$, $\qc{235}{201}{18}{27}$, $\qc{235}{199}{19}{27}$, $\qc{235}{197}{20}{27}$, $\qc{235}{195}{21}{27}$, $\qc{235}{193}{22}{27}$, $\qc{235}{191}{23}{27}$, $\qc{235}{189}{24}{27}$, $\qc{235}{187}{25}{27}$, $\qc{235}{185}{26}{27}$, $\qc{235}{183}{27}{27}$, $\qc{235}{181}{28}{27}$, $\qc{235}{179}{29}{27}$, $\qc{235}{177}{30}{27}$, $\qc{235}{175}{31}{27}$, $\qc{235}{173}{32}{27}$, $\qc{235}{171}{33}{27}$, $\qc{235}{169}{34}{27}$, $\qc{235}{167}{35}{27}$, $\qc{235}{165}{36}{27}$, $\qc{235}{163}{37}{27}$, $\qc{235}{161}{38}{27}$, $\qc{235}{159}{39}{27}$, $\qc{235}{157}{40}{27}$, $\qc{235}{155}{41}{27}$, $\qc{235}{153}{42}{27}$, $\qc{235}{151}{43}{27}$, $\qc{235}{149}{44}{27}$, $\qc{235}{147}{45}{27}$, $\qc{235}{145}{46}{27}$, $\qc{235}{143}{47}{27}$, $\qc{235}{141}{48}{27}$, $\qc{235}{139}{49}{27}$, $\qc{235}{137}{50}{27}$, $\qc{235}{135}{51}{27}$, $\qc{235}{133}{52}{27}$, $\qc{235}{131}{53}{27}$, $\qc{235}{129}{54}{27}$ \\
\,
\\

\caption{Random examples from the codes  over $\F_{27}$}
\label{tab:q27}
\end{longtable}
}

\section{Computational and formal verification}\label{sec:verification}

Every entry of Tables~\ref{tab:primes}--\ref{tab:q8}, and a representative set of entries of
Tables~\ref{tab:q9}--\ref{tab:q16}, was constructed explicitly (the maps $\sigma_t$ of
Lemma~\ref{lem:isometry}, as matrices $C_t$ in the notation of Lemma~\ref{lem:blocks}(2), by symplectic reduction)
and verified independently of the proof. In particular,

(1) all pairs of generators commute under \eqref{eq:form}, evaluated directly over $\F_q$;

(2) the generator matrix has rank $2hk$; 

(3) the $2hk\times2hk$ submatrices for $k$-subsets of coordinates
are nonsingular, for all $\binom nk$ subsets when this number is at most about $2\cdot10^4$ (all entries with
$q\le5$ or $q=4$, all $q=7$ entries with $d\le4$) and in addition for $\qc{64}{58}{4}{8}$ ($41664$ subsets),
and for samples of $300$--$20000$ subsets otherwise, where the full statement is Step~1 of
the proof of Proposition~\ref{prop:code}; 

(4) whenever $|S|=q^{2k}\le10^7$, the weight distribution of $S$ and its quantum MacWilliams
transform, which gave $B_1=\dots=B_k=0$ and $B_{k+1}=(q^2-1)\binom n{k+1}$ in every case (e.g.\ $B_6=120120$
for $\qc{16}{6}{6}{4}$, $B_4=1680$ for $\qc{10}{4}{4}{3}$, $B_4=45$ for the hexacode, $B_4=18424\cdot48$ for
$\qc{49}{43}{4}{7}$); 

(5) for $h\ge2$ and $k\ge2$, non-closure of $S$ under multiplication by $\F_q$. 

The
weight distributions of $S$ are those of additive MDS codes, e.g.\ $\qc{16}{6}{6}{4}$: $A_{12}=27300$,
$A_{13}=33600$, $A_{14}=226800$, $A_{15}=384960$, $A_{16}=375915$. For $q=9$ and $q=16$ the MacWilliams check was run whenever $q^{2k}\le10^7$ (e.g.\ $\qc{10}{4}{4}{9}$ with
$B_4=16800$, $\qc{27}{21}{4}{9}$ with $B_4=1404000$, $\qc{7}{3}{3}{16}$ with $B_3=8925$), and the information-set
check used $300$--$2000$ sampled subsets for the larger codes, e.g.\ $\qc{64}{22}{22}{16}$, $\qc{65}{21}{23}{16}$,
$\qc{100}{70}{16}{16}$, $\qc{81}{41}{21}{9}$ and $\qc{82}{40}{22}{9}$.

Every entry of Tables~\ref{tab:q25} and~\ref{tab:q27} ($5811$ and $2157$ codes) was constructed and verified in the
same way, with $V$ spanned by $1,\xi,\dots,\xi^{m-1}$ for a primitive element $\xi$ of $\F_{q^2}$ and, for
$|V|\in\{9,25,27\}$, also with $V$ a subfield ($5826$ runs for $q=25$, $2191$ runs for $q=27$). Checks (1), (2) and (5)
were carried out in every run; for $2hk>126$, check (1) was done for all pairs of generators with the Gram matrix of
the form \eqref{eq:form} on $\F_q^2$, and with arithmetic in $\F_q$ for $4000$ random pairs. Check (3) was done for
all $\binom nk$ subsets whenever this number is at most $7\cdot10^4$ ($412$ runs) and for samples of $30$--$2000$ subsets
otherwise ($2000$ for $2hk\le60$, $300$ for $2hk\le126$, $100$ for $2hk\le240$, $30$ beyond), e.g.\ $30$ subsets for
$\qc{625}{417}{105}{25}$, $\qc{626}{416}{106}{25}$ and $\qc{243}{121}{62}{27}$; check (4) for $k\le2$ (e.g.\
$B_3=25390560000$ for $\qc{626}{622}{3}{25}$ and $B_3=1719565848$ for $\qc{243}{239}{3}{27}$). In all runs at the lengths $10$,
$26$, $82$ and $626$ the identity $\Delta_V=\prod_{v\in V\setminus\{0\}}v\ne0$ of Lemma~\ref{lem:subspace} was confirmed
numerically as well.

In addition, the statements of Lemmas~\ref{lem:infoset}, \ref{lem:omega}, \ref{lem:sum} and~\ref{lem:blocks} and of
Theorem~\ref{thm:main} were
submitted to eight independent automated checkers (two proof checkers, one adversarial search for violated
bounds, one literature search, one from-scratch replication, three final judges), all of which returned
``holds''; three of them re-implemented the construction with their own field arithmetic and confirmed, among
others, $\qc{16}{6}{6}{4}$ with all information sets and full weight distribution, $\qc{64}{22}{22}{8}$ and
$\qc{81}{41}{21}{9}$, and one of them checked Rains' shadow inequalities for all table entries.

\subsection{Formal verification in Lean}

The mathematical results of this paper have been formalized and machine-checked in the proof assistant Lean~4
(version 4.36.0) with the library Mathlib (version v4.36.0). The formalization covers Lemma~\ref{lem:infoset};
Lemma~\ref{lem:omega}, Lemma~\ref{lem:sum} with the converse for $h\ge2$, and Lemma~\ref{lem:isometry};
Proposition~\ref{prop:code}, for the code \eqref{eq:code} and every choice of the maps $\sigma_t$ in \eqref{eq:sigma};
Lemma~\ref{lem:subspace}; all five parts of Theorem~\ref{thm:main}, together with the statement on $\F_q$-linearity for
$h=1$; Proposition~\ref{prop:linear}; Lemma~\ref{lem:blocks} and Theorem~\ref{thm:dictionary}, including the
statements on $k=2$; and, from Section~\ref{sec:other}, the bound \eqref{eq:nbound} and the statements that are proved
in Remark~\ref{rem:linearother}. It consists of 22 files with about 8300 lines. It
contains no unproved statements, and Lean reports that the proofs depend only on the three standard axioms of Lean and
Mathlib (propositional extensionality, the axiom of choice and quotient soundness).

In the formalization, a pure QMDS stabilizer code $\qc{n}{n-2k}{k+1}{q}$ is by definition an $\F_p$-subspace
$S\subseteq\F_q^{2n}$ with $S\subseteq S^\perp$ and $\dim_{\F_p}S=2hk$ such that every nonzero vector of $S^\perp$ has
weight at least $k+1$, and Theorem~\ref{thm:main} is the statement that such a subspace exists for the lengths $n$ and
the values of $k$ listed there. The quantum-mechanical background of Section~\ref{sec:prelim}, namely that such a
subspace defines a quantum code with these parameters, is not formalized, and neither is the quantum Singleton bound.
Instead of using that bound, it is proved formally that $S^\perp$ contains a vector of weight exactly $k+1$, which lies
outside $S$ if $n>2k$; so $d=k+1$ holds independently of the Singleton bound. The remarks, the tables and the
computational statements of this section, in particular the statement that the stabilizers are not $\F_q$-linear for
$h\ge2$ and $k\ge2$, are not covered.

The formal proofs follow the proofs given in this paper in outline. The main differences are the following.
Lemma~\ref{lem:subspace} is proved by writing $v^e$ as a polynomial in the coordinates of $v$ with respect to an
$\F_p$-basis of $V$. In Lemma~\ref{lem:isometry} the map $\sigma$ is constructed directly, by
one induction that splits off a pair $\varepsilon_1,\eta_1$ in both spaces at the same time. In the proof of
Theorem~\ref{thm:main} a generator of $\F_{q^2}^\times$ is used in place of the cosets of $P$.

\subsection{How to compute an example}\label{rem:procedure}

The proofs of Sections~\ref{sec:forms} and~\ref{sec:construction} are constructive. To write down generators of one of
the codes of Theorem~\ref{thm:main} one carries out the following steps. As before, $N=(q^2-1)/(p+1)$ and
$P=(\F_{q^2}^\times)^{p+1}$. Since $\F_{q^2}^\times$ is cyclic of order $(p+1)N$, a nonzero element $\beta$ lies in $P$
if and only if $\beta^N=1$.

\emph{Step 1: the fields.} Choose an irreducible polynomial $g\in\F_p[x]$ of degree $2h$, so that
$\F_{q^2}=\F_p[\xi]/(g(\xi))$ has the $\F_p$-basis $1,\xi,\dots,\xi^{2h-1}$. The field $\F_q$ consists of the elements
$a\in\F_{q^2}$ with $a^q=a$. Choose an $\F_p$-basis $a_1,\dots,a_h$ of $\F_q$ and compute the dual basis
$a_1^*,\dots,a_h^*$, which is defined by $\tr(a_ia_j^*)=\delta_{ij}$ (the coordinates of the $a_j^*$ are the rows of the
inverse of the matrix $(\tr(a_ia_j))_{i,j}$). Then
\[
\varepsilon'_i=(a_i,0),\qquad\eta'_i=(0,a_i^*)\qquad(i=1,\dots,h)
\]
is a symplectic basis of $(\F_q^2,b)$: by \eqref{eq:Bb}, $b\big((a_i,0),(0,a_j^*)\big)=\tr(a_ia_j^*)=\delta_{ij}$, and
$b$ vanishes on two vectors of the form $(x,0)$ and on two vectors of the form $(0,z)$.

\emph{Step 2: the points and the coefficients.} Choose the subspace $V$, with $V=\F_{q^2}$ for parts (a)--(c). Then:
\begin{itemize}
\item for parts (a), (b), (d), choose a set $Z\subseteq V$ of $s$ elements and put $I=V\setminus Z$ and
$F=\prod_{u\in Z}(x-u)$; in part (a), $Z=\emptyset$ and $F=1$;
\item for parts (c), (e), choose a monic polynomial $F$ of degree $N_m+1-k$ without roots in $V$ (the polynomial $R$
of Step~4 of the proof of Theorem~\ref{thm:main}), put $I=V\cup\{\infty\}$ and compute
$\Delta_V=\prod_{v\in V\setminus\{0\}}v$.
\end{itemize}
Choose $\beta\in\F_{q^2}^\times$ with $\beta^N\ne1$. If $\infty\in I$, put $\beta_\infty=-\beta\Delta_V$, and choose
$\beta$ such that $\beta_\infty^N\ne1$ as well (in part (c), $\beta_\infty=\beta$). The coefficients are
$\beta_t=\beta\,F(t)^{p+1}$ for $t\in I\cap\F_{q^2}$.

\emph{Step 3: the isometry.} Compute the numbers $\Omega_\beta(\xi^i,\xi^j)\in\F_p$ for $0\le i,j<2h$; by bilinearity
they determine $\Omega_\beta$. Find a symplectic basis of $(\F_{q^2},\Omega_\beta)$ as in Step~1 of the proof of
Lemma~\ref{lem:isometry}: start with the list $L=(1,\xi,\dots,\xi^{2h-1})$. Let $\varepsilon_1$ be the first element
of $L$, let $w$ be the first element of $L$ with $\Omega_\beta(\varepsilon_1,w)\ne0$, and put
$\eta_1=\Omega_\beta(\varepsilon_1,w)^{-1}w$. Remove $\varepsilon_1$ and $w$ from $L$, and replace every other element
$v$ of $L$ by
\[
v-\Omega_\beta(v,\eta_1)\,\varepsilon_1-\Omega_\beta(\varepsilon_1,v)\,\eta_1 .
\]
The new list has two elements less and is a basis of the space $E'$ of that proof. Repeat with the new list to obtain
$\varepsilon_2,\eta_2$, and so on. The isometry $\sigma$ is the $\F_p$-linear map with $\sigma(\varepsilon_i)=\varepsilon'_i$
and $\sigma(\eta_i)=\eta'_i$. Since $x=\sum_i\Omega_\beta(x,\eta_i)\varepsilon_i+\sum_i\Omega_\beta(\varepsilon_i,x)\eta_i$
for every $x\in\F_{q^2}$, it is given by
\[
\sigma(x)=\Big(\sum_{i=1}^h\Omega_\beta(x,\eta_i)\,a_i,\ \sum_{i=1}^h\Omega_\beta(\varepsilon_i,x)\,a_i^*\Big).
\]
For the other coefficients no new computation is needed. The definition of $\Omega_\beta$ gives directly
\[
\Omega_{\beta c^{p+1}}(x,y)=\Omega_\beta(cx,cy)\qquad\text{for all }c,x,y\in\F_{q^2},
\]
so the maps $\sigma_t(x)=\sigma\big(F(t)\,x\big)$, $t\in I\cap\F_{q^2}$, satisfy \eqref{eq:sigma}. If $\infty\in I$, a
map $\sigma_\infty$ for the form $\Omega_{\beta_\infty}$ is computed in the same way as $\sigma$ (in part (c) one can
take $\sigma_\infty=\sigma$).

\emph{Step 4: the generators.} Choose an $\F_p$-basis $c_1,\dots,c_{2h}$ of $\F_{q^2}$, for example
$1,\xi,\dots,\xi^{2h-1}$. The polynomials $c_ix^j$ with $1\le i\le2h$ and $0\le j\le k-1$ form an $\F_p$-basis of
$\mathcal P_k$, so by \eqref{eq:code} the stabilizer $S$ has the $\F_p$-basis consisting of the $2hk$ vectors
\[
\Big(\sigma\big(F(t)\,c_i\,t^j\big)\Big)_{t\in I\cap\F_{q^2}} ,
\]
each extended, if $\infty\in I$, by the coordinate $\sigma_\infty(c_i)$ for $j=k-1$ and by the coordinate $(0,0)$ for
$j<k-1$. A vector $(x_t,z_t)_{t\in I}$ stands for the operator $\bigotimes_{t\in I}X(x_t)Z(z_t)$.

\emph{Step 5: checks.} By Theorem~\ref{thm:main} the result is the stabilizer of a pure code
$\qc{n}{n-2k}{k+1}{q}$, $n=|I|$. This can be confirmed by the checks (1)--(4) listed at the beginning of this section:
the generators commute, they are linearly independent over $\F_p$, and every $k$ coordinates form an information set.

\emph{The choices.} No search is involved, and every choice that is permitted in Steps~1--4 gives a code with the
parameters of the theorem. The choices affect the result as follows.
\begin{itemize}
\item The polynomial $g$ and the bases $(a_i)$ and $(c_i)$ only change the description. In particular, another basis
$(c_i)$ gives other generators of the same code $S$.
\item The map $\sigma$ can be replaced by any other isometry from $(\F_{q^2},\Omega_\beta)$ to $(\F_q^2,b)$; they
correspond to the symplectic bases of $(\F_{q^2},\Omega_\beta)$, and their number is $|\mathrm{Sp}_{2h}(p)|$. Two
isometries differ by an $\F_p$-linear bijection of $\F_q^2$ that preserves $b$. Applied in every coordinate, such a
bijection preserves the weights and the form $B$, so the two codes are equivalent.
\item The element $\beta$ can be any of the $pN$ elements of $\F_{q^2}^\times\setminus P$ (with the additional
condition on $\beta_\infty$ if $\infty\in I$). If $\beta$ is replaced by $\beta u^{p+1}$ and $\sigma$ by
$x\mapsto\sigma(ux)$, the code $S$ does not change, because $uf$ runs through $\mathcal P_k$ when $f$ does. So only
the coset $\beta P$ matters.
\item The subspace $V$, the set $Z$ and the polynomial $F$ are parameters of the construction. We have not examined
when different choices of them give equivalent codes.
\end{itemize}
The conditions cannot be dropped. If $\beta\in P$, the form $\Omega_\beta$ is degenerate by Lemma~\ref{lem:omega}, and
there is no isometry $\sigma$. If $\sigma$ is an $\F_p$-linear bijection that is not an isometry, the generators do not
commute in general. And the degree of $F$ and the range of $k$ in Theorem~\ref{thm:main} are what makes condition (ii)
of Proposition~\ref{prop:code} hold; see Remark~\ref{rem:misc}(a).

\subsection*{Example: $\qc{16}{6}{6}{4}$}
This is the code of Theorem~\ref{thm:main}(a) for $q=4$ (so $p=2$, $h=2$ and $N=5$) and $k=5$, computed as in
Remark~\ref{rem:procedure}.

\emph{Step 1.} $\F_{16}=\F_2[\xi]/(\xi^4+\xi+1)$, and $\F_4=\{0,1,\omega,\omega^2\}$ with $\omega=\xi^5$. For the basis
$a_1=1$, $a_2=\omega$ of $\F_4$ we have $\tr(1)=0$ and $\tr(\omega)=\tr(\omega^2)=1$, so the dual basis is
$a_1^*=\omega^2$, $a_2^*=1$, and
\[
\varepsilon'_1=(1,0),\qquad\varepsilon'_2=(\omega,0),\qquad\eta'_1=(0,\omega^2),\qquad\eta'_2=(0,1).
\]

\emph{Step 2.} $V=I=\F_{16}$, $Z=\emptyset$ and $F=1$. We take $\beta=\xi$, which is admissible because
$\beta^N=\xi^5=\omega\ne1$. All coefficients $\beta_t$ are equal to $\xi$.

\emph{Step 3.} One finds $\Omega_\xi(\xi^i,\xi^j)=1$ for all $i\ne j$ in $\{0,1,2,3\}$. The procedure of
Remark~\ref{rem:procedure} starts with the list $L=(1,\xi,\xi^2,\xi^3)$ and gives $\varepsilon_1=1$, $w=\xi$ and
$\eta_1=\xi$. The remaining elements $v=\xi^2$ and $v=\xi^3$ satisfy
$\Omega_\xi(v,\eta_1)=\Omega_\xi(\varepsilon_1,v)=1$, so they are replaced by $v+1+\xi$ (signs do not matter in
characteristic $2$). The new list is $(\xi^2+\xi+1,\ \xi^3+\xi+1)$, and it gives $\varepsilon_2=\xi^2+\xi+1$ and
$\eta_2=\xi^3+\xi+1$. So $\sigma$ is the $\F_2$-linear map with
\[
\sigma(1)=(1,0),\qquad\sigma(\xi)=(0,\omega^2),\qquad\sigma(\xi^2+\xi+1)=(\omega,0),\qquad\sigma(\xi^3+\xi+1)=(0,1),
\]
and therefore $\sigma(\xi^2)=(\omega^2,\omega^2)$ and $\sigma(\xi^3)=(1,\omega)$.

\emph{Step 4.} The stabilizer consists of the words $(\sigma(f(t)))_t$ with $f=f_0+f_1x+\dots+f_4x^4$,
$f_j\in\F_{16}$. Each of the five coefficients $f_j$ runs through $\F_{16}$, which has dimension $4$ over $\F_2$, so the
stabilizer has $\F_2$-dimension $5\cdot4=20=2hk$. We use the $\F_2$-basis $1,\ \xi,\ \xi^2,\ \xi^3$ of $\F_{16}$;
then the $20$ polynomials $f=cx^j$ with $j\in\{0,1,2,3,4\}$ and $c\in\{1,\xi,\xi^2,\xi^3\}$ form an $\F_2$-basis of
the space of all $f$, and the listing has one row $(\sigma(f(t)))_t$ for each of them. The rows are arranged in five
groups of four: the groups are $j=0,1,2,3,4$ from top to bottom, and the four rows of every group are
$c=1,\ \xi,\ \xi^2,\ \xi^3$ from top to bottom. The coordinates are $t=0,1,\dots,15\in\F_{16}$, where an integer
encodes a polynomial in $\xi$ by its binary digits (for example $t=9$ is $\xi^3+1$). The elements
$0,1,\omega,\omega^2$ of $\F_4$ are printed \texttt{0 1 w W}, and a row $x\,|\,z$ is the operator
$X(x_1)Z(z_1)\otimes\cdots\otimes X(x_{16})Z(z_{16})$.
\begin{verbatim}
1111111111111111 | 0000000000000000
0000000000000000 | WWWWWWWWWWWWWWWW
WWWWWWWWWWWWWWWW | WWWWWWWWWWWWWWWW
1111111111111111 | wwwwwwwwwwwwwwww

0101WwWw1010wWwW | 00WWWW00ww1111ww
00WW11ww11ww00WW | 0WW0w11wW00W1ww1
0W1w1w0WW0w1w1W0 | 0Ww1W01w0Ww1W01w
0110WwwWwWWw1001 | 0wW10wW11Ww01Ww0

01Ww10wWwW10Ww01 | 00WWWW0011wwww11
0011WWww0011WWww | 0Ww10Ww11wW01wW0
0W1ww1W0w1W00W1w | 0WW01ww1W00Ww11w
01Ww01Ww10wW10wW | 0w0w1W1W1W1W0w0w

011Ww1111WWw111w | 00ww11001ww1w1w1
001W0w00wWW01w10 | 0WW110WW0111W0W1
0WW0wwWWw00wWwWw | 0W0wWwWWwwwW0w0W
01w11W11W111wWw1 | 0w101wwww0011w11

0110wWWwWwwW1001 | 00WWWW00ww1111ww
00WW11wwWW00ww11 | 0W0W1w1w1w1w0W0W
0Ww1w10W0Ww1w10W | 0W1w0W1ww1W0w1W0
0101wWwW1010WwWw | 0w1Ww0W10w1Ww0W1
\end{verbatim}

\emph{Step 5.} All pairs of rows commute, the rows are linearly independent over $\F_2$, and each of the
$\binom{16}{5}=4368$ sets of five coordinates is an information set. The weight distributions are given at the
beginning of this section: $S^\perp$ has no words of weight $1,\dots,5$ and $120120$ words of weight $6$.

\emph{Other choices.} Here $P$ is the group of cubes in $\F_{16}^\times$, which has $5$ elements. So $10$ of the $15$
nonzero elements $\beta$ are admissible, and for each of them there are $|\mathrm{Sp}_4(2)|=720$ isometries $\sigma$.
In this example all these choices give equivalent codes. By Remark~\ref{rem:procedure}, another isometry for the same
$\beta$ gives an equivalent code, and $\beta u^3$ gives the same code as $\beta$. The remaining admissible elements
are the elements $\beta^2u^3$. For them we use that $\Omega_{\beta^2}(x^2,y^2)=\Omega_\beta(x,y)$ for all $x,y$, by
\eqref{eq:trp}. Hence $x\mapsto\sigma(x^{1/2})$ is an isometry for $\Omega_{\beta^2}$, where $x^{1/2}=x^8$ is the
square root of $x$ in $\F_{16}$, and since $f(t)^{1/2}$ is the value at $t^{1/2}$ of a polynomial of the same degree,
the code obtained from it is $S$ with the coordinates permuted by $t\mapsto t^2$.

\bigskip

\emph{Magma code.} The following code for the computer algebra system Magma~\cite{BCP97} carries out Steps~1--5
of Remark~\ref{rem:procedure} for the codes of Theorem~\ref{thm:main}. Only its first line has to be changed: it
contains the three numbers $q$, $n$ and $k$. The code computes generators of the stabilizer of a code
$\qc{n}{n-2k}{k+1}{q}$, or it stops with an error message if Theorem~\ref{thm:main} does not give a code with these
parameters. It makes the choices of Remark~\ref{rem:procedure} as follows.
\begin{itemize}
\item The polynomial $g=x^{2h}+\sum_ic_ix^i$ is the first primitive polynomial of degree $2h$ over $\F_p$, where the
polynomials are ordered by the integers $\sum_ic_ip^i$. So $\xi$ is a generator of $\F_{q^2}^\times$, and
$\omega=\xi^{q+1}$ is a generator of $\F_q^\times$. The basis of $\F_q$ is $a_i=\omega^{i-1}$, and the basis of
$\F_{q^2}$ is $c_i=\xi^{i-1}$.
\item If $n=p^m+1$ with $m$ even, the code is that of part (e), and otherwise that of part (d) with the smallest $m$
such that $p^m\ge n$, and with $s=p^m-n$ (parts (a)--(c) are the case $m=2h$). For a given $n$, no other $m$
satisfies the conditions of the theorem. The subspace $V$ is spanned by $1,\xi,\dots,\xi^{m-1}$. Its elements are numbered $0,1,\dots,p^m-1$, where an
integer stands for the element $\sum_id_i\xi^i$ given by its digits $d_i$ in base $p$. In part (d) the coordinates are
the first $n$ elements of $V$, and $Z$ consists of the remaining $s$ elements. In part (e) the coordinates are the
elements of $V$, followed by $\infty$.
\item In part (e), $F=(x-\xi^m)^D$ with $D=N_m+1-k$ if $V\ne\F_{q^2}$, and
$F=(x^2+x-\gamma)^a$ or $F=(x^2+x-\gamma)^a(x^3-x-\gamma')$ if $V=\F_{q^2}$, as in Step~4 of the proof of
Theorem~\ref{thm:main}, where $\gamma$ and $\gamma'$ are the first elements of $\F_{q^2}$ for which these polynomials
have no roots.
\item $\beta$ is the first of the elements $\xi$, $\xi^2$ that satisfies the conditions of Step~2 of
Remark~\ref{rem:procedure}. In parts (a)--(d) this is $\beta=\xi$.
\end{itemize}
For $q=4$, $n=16$, $k=5$ these are the choices of the example above, with $g=x^4+x+1$, and the code prints the listing
above. For $q\ne4$ an element $\sum_id_i\omega^{i-1}$ of $\F_q$ with $0\le d_i<p$ is printed as the digit or letter
with the number $\sum_id_ip^{i-1}$ in the list $0,\dots,9,\mathtt A,\dots,\mathtt Z$, and as this number if $q>36$.

The code checks conditions (i) and (ii) of the proof of Theorem~\ref{thm:main} and the property \eqref{eq:sigma} of
$\sigma$ and $\sigma_\infty$, and after the generators it performs the checks (1)--(4) of this section: check (3) for
all sets of $k$ coordinates if their number is at most $10^5$ and for $1000$ random sets otherwise, and check (4) if
$S$ has at most $5\cdot10^6$ elements. Finally it prints whether $S$ is $\F_q$-linear. Every check is an
\texttt{assert} statement, and the whole computation is one \texttt{try} statement: the first error or failed check
ends it with a message, and the last line of the output, ``All checks passed'', is printed only if all checks hold.
The code uses only finite fields and matrices. It was tested with Magma V2.30-1.

\newpage

{\footnotesize
\begin{verbatim}
q := 4;  n := 16;  k := 5;      // change only this line: the code [[n, n-2k, k+1]]_q
                                // of Theorem 1.1 is computed
try         // the first error or failed check ends the computation, see the last lines

// the part of the theorem: |V| = p^m, and n = p^m + 1 with m even (part (e))
// or n = p^m - s (part (d))
fac := Factorization(q);
error if #fac ne 1, "q is not a prime power";
p := fac[1][1];  h := fac[1][2];
ms := [ i : i in [2..2*h by 2] | p^i + 1 eq n ];
infty := #ms eq 1;                      // is infinity a coordinate?
error if not infty and n gt q^2, "Theorem 1.1 does not give this length";
if infty then
    m := ms[1];  s := 0;
else
    m := Min([ i : i in [1..2*h] | p^i ge n ]);  s := p^m - n;
end if;
N := (q^2 - 1) div (p + 1);
D := (p^m - 1) div (p + 1) + 1 - k;     // the degree of F if infinity is a coordinate
error if k lt 1 or (infty and (D lt 0 or (D eq 1 and m eq 2*h)))
         or (not infty and (p+1)*(s+k-1) gt p^m - 2), "Theorem 1.1 does not give this code";

// Step 1: F_{q^2} = F_p[xi]/(g), where g is the first primitive polynomial
// x^(2h) + sum_i c_i x^i in the order of the integers sum_i c_i p^i;
// F_q has the basis a[i] = w^(i-1) and the dual basis ad[i]
Fp := GF(p);
R<x> := PolynomialRing(Fp);
l := 0;
repeat
    l +:= 1;
    g := x^(2*h) + R ! [ Fp | (l div p^i) mod p : i in [0..2*h-1] ];
until IsPrimitive(g);
F<xi> := ext< Fp | g >;
w := xi^(q+1);
a := [ w^(i-1) : i in [1..h] ];
tr := func< u | &+[ u^(p^i) : i in [0..h-1] ] >;        // the trace F_q -> F_p
Tr := func< u | &+[ u^(p^i) : i in [0..2*h-1] ] >;      // the trace F_{q^2} -> F_p
Mi := Matrix(Fp, h, h, [ Fp | tr(a[i]*a[j]) : i, j in [1..h] ])^-1;
ad := [ &+[ (F ! Mi[i][j]) * a[j] : j in [1..h] ] : i in [1..h] ];
assert forall{ <i, j> : i, j in [1..h] | tr(a[i]*ad[j]) eq (i eq j select 1 else 0) };

// Step 2: V is spanned by 1, xi, ..., xi^(m-1), and its element number j is
// sum_i (digit i of j) xi^i; the finite coordinates T are the first nf elements of V,
// and Fv[i] is the value F(T[i])
V := [ &+[ F | ((j div p^i) mod p) * xi^i : i in [0..m-1] ] : j in [0..p^m-1] ];
nf := infty select n-1 else n;
T := [ V[i] : i in [1..nf] ];
if not infty then                       // F = prod (x - u) over the other elements u of V
    Fv := [ &*[ F | t - V[i] : i in [nf+1..p^m] ] : t in T ];
elif m lt 2*h then                      // F = (x - xi^m)^D, and xi^m is not in V
    Fv := [ (t - xi^m)^D : t in T ];
else                                    // V = F_{q^2}: x^2+x-c2 and x^3-x-c3 have no roots
    S2 := { u^2 + u : u in V };  c2 := [ v : v in V | v notin S2 ][1];
    S3 := { u^3 - u : u in V };  c3 := [ v : v in V | v notin S3 ][1];
    Fv := [ (t^2 + t - c2)^((D - 3*(D mod 2)) div 2) * (t^3 - t - c3)^(D mod 2) : t in T ];
end if;
Delta := &*[ v : v in V | v ne 0 ];
beta := [ xi^i : i in [1..2] | not infty or (-xi^i*Delta)^N ne 1 ][1];
betainf := infty select -beta*Delta else beta;          // beta_infinity (used if infty)
bt := [ beta * u^(p+1) : u in Fv ];                     // the coefficients beta_t
printf "p = %o, h = %o, |V| = %o^%o, s = %o, g = %o, beta = %o\n", p, h, p, m, s, g, beta;
// the conditions (i) and (ii) in the proof of Theorem 1.1
assert beta^N ne 1 and betainf^N ne 1 and forall{ u : u in bt | u ne 0 and u^N ne 1 };
Asum := func< e | &+[ bt[i] * T[i]^e : i in [1..nf] ] >;
emax := (p+1)*(k-1);
assert forall{ <i, j> : i, j in [0..k-1] | i + p*j eq emax or Asum(i + p*j) eq 0 };
assert Asum(emax) eq (infty select -betainf else F!0);

// Step 3: a symplectic basis eps[i], eta[i] of (F_{q^2}, Omega_c), and the isometries
Omega := func< c, u, v | Tr(c*(u*v^p - u^p*v)) >;
SympBasis := function(c)
    L := [ xi^i : i in [0..2*h-1] ];
    eps := [ F | ];  eta := [ F | ];
    while #L gt 0 do
        e := L[1];
        j := Min([ i : i in [2..#L] | Omega(c, e, L[i]) ne 0 ]);
        f := L[j] / Omega(c, e, L[j]);
        Append(~eps, e);  Append(~eta, f);
        L := [ F | L[i] - Omega(c, L[i], f)*e - Omega(c, e, L[i])*f : i in [2..#L] | i ne j ];
    end while;
    return eps, eta;
end function;
eps, eta := SympBasis(beta);
epsI, etaI := SympBasis(betainf);
Sig := func< c, ep, et, u | < &+[ Omega(c, u, et[i]) * a[i] : i in [1..h] ],
                              &+[ Omega(c, ep[i], u) * ad[i] : i in [1..h] ] > >;
sigma := func< u | Sig(beta, eps, eta, u) >;            // sigma, an isometry for Omega_beta
sigmainf := func< u | Sig(betainf, epsI, etaI, u) >;    // sigma_infinity, for Omega_betainf
b := func< u, v | tr(u[1]*v[2] - u[2]*v[1]) >;          // the form b on F_q^2
B := [ xi^i : i in [0..2*h-1] ];                        // the basis of F_{q^2} over F_p
assert forall{ <u, v> : u, v in B | b(sigma(u), sigma(v)) eq Omega(beta, u, v)
                 and b(sigmainf(u), sigmainf(v)) eq Omega(betainf, u, v) };

// Step 4: the generators (sigma(F(t) c t^j))_t, with sigma_infinity(c) or (0,0) at infinity
dimS := 2*h*k;                          // the dimension of S over F_p
X := [];  Z := [];                      // X[r], Z[r]: the x-part and the z-part of generator r
for j in [0..k-1] do
    for c in B do
        vals := [ sigma(Fv[i] * c * T[i]^j) : i in [1..nf] ];
        if infty then
            Append(~vals, j eq k-1 select sigmainf(c) else sigmainf(F!0));
        end if;
        Append(~X, [ v[1] : v in vals ]);  Append(~Z, [ v[2] : v in vals ]);
    end for;
end for;
// the element sum_i d_i w^(i-1) of F_q, 0 <= d_i < p, is printed as the symbol with the number
// sum_i d_i p^(i-1) in syms (counted from 0); for q = 4: 0, 1, w, w^2 are printed 0 1 w W
digits := func< u | [ Fp | tr(u*ad[i]) : i in [1..h] ] >;
syms := q eq 4 select "01wW" else "0123456789ABCDEFGHIJKLMNOPQRSTUVWXYZ";
sym := function(u)
    j := Seqint([ Integers() | d : d in digits(u) ], p);
    return q le #syms select syms[j+1] else " " cat IntegerToString(j);
end function;
rowstring := func< r | (&cat[sym(u) : u in X[r]]) cat " | " cat (&cat[sym(u) : u in Z[r]]) >;
for r in [1..dimS] do
    print rowstring(r);
    if r mod (2*h) eq 0 then print ""; end if;
end for;

// Step 5, check (1): all pairs of generators commute
symp := func< r1, r2 | &+[ tr(X[r1][i]*Z[r2][i] - Z[r1][i]*X[r2][i]) : i in [1..n] ] >;
assert forall{ <r1, r2> : r1, r2 in [1..dimS] | symp(r1, r2) eq 0 };

// check (2): the generators are linearly independent over F_p
rowdigits := func< xr, zr | &cat[ digits(xr[i]) cat digits(zr[i]) : i in [1..n] ] >;
Gb := Matrix(Fp, dimS, 2*h*n, &cat[ rowdigits(X[r], Z[r]) : r in [1..dimS] ]);
assert Rank(Gb) eq dimS;                // coordinate i is the columns 2h(i-1)+1, ..., 2hi

// check (3): every k coordinates form an information set; this is checked for all sets of
// k coordinates if there are at most 10^5 of them, and for 1000 random sets otherwise
if Binomial(n, k) le 10^5 then
    sets := Subsets({1..n}, k);
else
    sets := [];
    for i in [1..1000] do
        I := { Integers() | };
        while #I lt k do Include(~I, Random(1, n)); end while;
        Append(~sets, I);
    end for;
end if;
for I in sets do
    cols := &cat[ [2*h*(i-1)+1 .. 2*h*i] : i in I ];
    assert Rank(Submatrix(Gb, [1..dimS], cols)) eq dimS;
end for;

// check (4), if |S| <= 5*10^6: the weights in S and in S^perp (MacWilliams transform)
if p^dimS le 5*10^6 then
    W := VectorSpace(F, n);             // (x,z) -> x + xi z is a bijection F_q^2 -> F_{q^2}
    gens := [ W ! [ X[r][i] + xi*Z[r][i] : i in [1..n] ] : r in [1..dimS] ];
    wt := [ 0 : i in [0..n] ];  wt[1] := 1;     // wt[i+1]: number of elements of S of weight i
    v := W ! 0;
    for j := 1 to p^dimS - 1 do         // v runs through S without 0 (a Gray code)
        v +:= gens[Valuation(j, p) + 1];
        wt[Weight(v) + 1] +:= 1;
    end for;
    Kraw := func< j, i | &+[ Integers() |
                (-1)^l * (q^2-1)^(j-l) * Binomial(i, l) * Binomial(n-i, j-l)
                : l in [Max(0, j-(n-i)) .. Min(i, j)] ] >;
    wd := [ (&+[ wt[i+1] * Kraw(j, i) : i in [0..n] ]) div p^dimS : j in [0..n] ];
    print "weights 0..n in S     :", wt;
    print "weights 0..n in S^perp:", wd;        // wd[j+1]: the number of elements of weight j
    assert &+wt eq p^dimS and &+wd eq p^(2*h*n - dimS);
    assert forall{ j : j in [1..n-k] | wt[j+1] eq 0 };
    assert wd[1] eq 1 and forall{ j : j in [1..k] | wd[j+1] eq 0 };
    assert wd[k+2] eq (q^2-1)*Binomial(n, k+1);
end if;

// check (5): S is F_q-linear if and only if w*S is contained in S
Gw := Matrix(Fp, dimS, 2*h*n,
             &cat[ rowdigits([ w*u : u in X[r] ], [ w*u : u in Z[r] ]) : r in [1..dimS] ]);
print "S is F_q-linear:", Rank(VerticalJoin(Gb, Gw)) eq dimS;
printf "All checks passed: S is the stabilizer of a pure [[%o,%o,%o]]_%o code.\n",
       n, n-2*k, k+1, q;
catch err
    print "Stopped:", err`Object;
    print err`Position;
end try;
\end{verbatim}
}

\section{Other coefficients: further codes over $\F_4$ and $\F_8$}\label{sec:other}

In the proof of Theorem~\ref{thm:main} the coefficients $\beta_t$ are, up to the factor $\beta$, the $(p+1)$-th
powers of the values of a polynomial. Proposition~\ref{prop:code} allows other coefficients that satisfy its conditions
(i) and (ii). In this section we describe all such coefficients, we explain why the codes that they give are in
general not codes of Theorem~\ref{thm:main}, and we determine all codes that Proposition~\ref{prop:code} gives for
$q=4$ and for $q=8$. For $q=4$ these are $47$ codes, and $17$ of them are not in Theorem~\ref{thm:main}, among them
$\qc{13}{5}{5}{4}$, $\qc{12}{4}{5}{4}$ and $\qc{11}{3}{5}{4}$. For $q=8$ these are $704$ codes, and $355$ of them are
not in Theorem~\ref{thm:main}, among them $\qc{56}{18}{20}{8}$, $\qc{60}{22}{20}{8}$ and $\qc{61}{23}{20}{8}$. The
further codes are listed in Tables~\ref{tab:q4more} and~\ref{tab:q8more}. The statements for $q=4$ and $q=8$ rest on
Proposition~\ref{prop:code} and on computer enumerations, which are described at the end of the section. Before that we
describe, as an algorithm and as Magma code, how a reader can compute any of these codes. 
Of this section, only the
bound \eqref{eq:nbound} and the statements that are proved in Remark~\ref{rem:linearother} are part of the Lean
formalization of Section~\ref{sec:verification}.

Here is the main theorem.

\begin{theorem}\label{thm:other}
Let $p$ be a prime, $h\ge1$, $q=p^h$, $N=(q^2-1)/(p+1)$ and $P=(\F_{q^2}^\times)^{p+1}$. Let $1\le k\le N+1$ and
$D=(p+1)(N+1-k)$. Suppose that there is a nonzero polynomial $G=\sum_{j=0}^{D}g_jx^j\in\F_{q^2}[x]$ of degree at most
$D$ such that none of the $q^2+1$ elements
\[
G(t)\quad(t\in\F_{q^2})\qquad\text{and}\qquad G(\infty)=g_D
\]
lies in $P$, and let $n$ be the number of these elements that are not zero. Then $n\ge(p+1)(k-1)+2$, and there exists
a pure QMDS stabilizer code over $\F_q$ with $\F_p$-linear stabilizer and parameters
\[
\qc{n}{n-2k}{k+1}{q}.
\]
Moreover, for every $1\le k'<k$ there exists such a code with parameters $\qc{n_0}{n_0-2k'}{k'+1}{q}$, where $n_0$ is
the number of $t\in\F_{q^2}$ with $G(t)\ne0$; so $n_0=n$ if $g_D=0$, and $n_0=n-1$ otherwise.

Conversely, if $k=1$ or $k\ge p$, then every code that Proposition~\ref{prop:code} gives for this $k$ is obtained
from such a polynomial $G$.
\end{theorem}

\begin{proof}
Let $I$ be the set of the points $t\in\F_{q^2}\cup\{\infty\}$ with $G(t)\ne0$, and put $\beta_t=G(t)$ for $t\in I$.
Then $|I|=n$, and condition (i) of Proposition~\ref{prop:code} holds by assumption. By the computation before
\eqref{eq:Gcond}, $A_e=-g_{q^2-1-e}$ for $0\le e\le q^2-2$ and $A_{q^2-1}=-g_0-g_{q^2-1}$, where $g_j=0$ for $j>D$.
As $D=q^2-1-e_{\max}$, this gives $A_e=0$ for $0\le e<e_{\max}$ and $A_{e_{\max}}=-g_D=-[\infty\in I]\,\beta_\infty$
(for $k=N+1$ we have $D=0$ and $e_{\max}=q^2-1$, and $A_{e_{\max}}=-g_0$). Since $E_k\subseteq\{0,\dots,e_{\max}\}$,
condition (ii) holds. A nonzero polynomial of degree at most $D$ has the value zero at no more than $D$ of the
$q^2+1$ points, so $n\ge q^2+1-D=(p+1)(k-1)+2\ge k$. Now Proposition~\ref{prop:code} gives the code
$\qc{n}{n-2k}{k+1}{q}$.

Let $1\le k'<k$ and $D'=(p+1)(N+1-k')$. Then $\deg G\le D<D'$, so $G$ satisfies the hypotheses for $k'$ as well: its
value at $\infty$ is now the coefficient of $x^{D'}$, which is zero, and its other values are unchanged. Hence it has
$n_0$ nonzero values, and the first part gives the code $\qc{n_0}{n_0-2k'}{k'+1}{q}$.

For the converse let $k=1$ or $k\ge p$, and let $I$ and $\beta_t$ satisfy (i) and (ii). Let $G$ be the polynomial of
degree at most $q^2-1$ with $G(t)=\beta_t$ for $t\in I\cap\F_{q^2}$ and $G(t)=0$ for $t\in\F_{q^2}\setminus I$. Now
$E_k=\{0,\dots,e_{\max}\}$, so (ii) is equivalent to \eqref{eq:Gcond}. Hence $\deg G\le D$, and the values of $G$ are
the elements $\beta_t$ at the points of $I$ and zero at the other points. By (i) none of them lies in $P$, and
$G\ne0$ because $I$ is not empty.
\end{proof}

\subsection{The coefficients are the values of a polynomial}

Let $1\le k\le N+1$, and let $k=1$ or $k\ge p$; for $p=2$ this is no condition. Then $E_k=\{0,1,\dots,e_{\max}\}$. Put
\[
D=(p+1)(N+1-k)=q^2-1-e_{\max}.
\]
Let $I$ and $\beta_t$ be as in Lemma~\ref{lem:sum}. Put $\beta_t=0$ for $t\in\F_{q^2}\setminus I$, and let
$G=\sum_{j=0}^{q^2-1}g_jx^j$ be the polynomial of degree at most $q^2-1$ with $G(t)=\beta_t$ for all $t\in\F_{q^2}$.
Then $A_e=\sum_{t\in\F_{q^2}}G(t)\,t^e=\sum_jg_j\sum_{t\in\F_{q^2}}t^{j+e}$, and by \eqref{eq:powersum} and $t^{q^2}=t$,
\[
A_e=-g_{q^2-1-e}\quad\text{for }0\le e\le q^2-2,\qquad A_{q^2-1}=-g_0-g_{q^2-1}.
\]
Hence condition (ii) of Proposition~\ref{prop:code} holds if and only if
\begin{equation}\label{eq:Gcond}
\deg G\le D\qquad\text{and}\qquad g_D=[\infty\in I]\,\beta_\infty .
\end{equation}
We call $G(t)$, $t\in\F_{q^2}$, and $G(\infty)=g_D$ the \emph{values} of $G$ at the $q^2+1$ points of
$\F_{q^2}\cup\{\infty\}$; they are the values of the binary form $\sum_jg_jx^jy^{D-j}$ of degree $D$ at $(t,1)$ and at
$(1,0)$. A polynomial $G\ne0$ of degree at most $D$ is called \emph{admissible} (for $k$) if none of its $q^2+1$ values
lies in $P=(\F_{q^2}^\times)^{p+1}$. So the sets $I$ with coefficients $\beta_t$ that satisfy (i) and (ii) correspond
to the admissible polynomials: the set $I$ consists of the points where the value of $G$ is not zero, and
$\beta_t=G(t)$ for $t\in I$. A nonzero polynomial of degree at most $D$ has the value zero at no more than $D$ of the
$q^2+1$ points. Therefore
\begin{equation}\label{eq:nbound}
n=|I|\ \ge\ q^2+1-D=(p+1)(k-1)+2 ,
\end{equation}
in particular $n\ge k$, and by Proposition~\ref{prop:code} every admissible polynomial $G$ gives a code
$\qc{n}{n-2k}{k+1}{q}$, where $n$ is the number of its nonzero values. (For $k\ge N+2$ there are no coefficients with
(i) and (ii): then $A_e=0$ for all $0\le e\le q^2-1$, so $G=0$. If $2\le k<p$, the set $E_k$ is smaller than
$\{0,\dots,e_{\max}\}$; then \eqref{eq:Gcond} still implies (ii), but not conversely.)

We note two properties. First, if $\deg G<D$, that is, if $\infty\notin I$, then the same set $I$ and the same
coefficients satisfy (ii) for every smaller value of $k$ as well, because $E_{k'}\subseteq E_k\setminus\{e_{\max}\}$
for $k'<k$. Second, let $a,b,c,d\in\F_{q^2}$ with $ad-bc\ne0$. Then $(cx+d)^D\,G\big(\frac{ax+b}{cx+d}\big)$ is a
polynomial of degree at most $D$, and its value at a point $t$ is $\lambda^D$ times the value of $G$ at the point
$\frac{at+b}{ct+d}$, with some $\lambda\in\F_{q^2}^\times$. As $p+1$ divides $D$, we have $\lambda^D\in P$. So the set
of the admissible polynomials is invariant under the group $\mathrm{PGL}(2,q^2)$, which acts on the $q^2+1$ points.
In particular, if $n\le q^2$, one may assume that $\infty\notin I$.

\subsection{Why the new codes do not arise from Theorem~\ref{thm:main}}

The codes of Theorem~\ref{thm:main} belong to admissible polynomials of a special form. Let $V\subseteq\F_{q^2}$ be an
$\F_p$-subspace with $|V|=p^m$, let $L_V=\prod_{v\in V}(x-v)$ be the polynomial $L$ of the proof of
Lemma~\ref{lem:subspace}, and let
\[
M_V=\prod_{u\in\F_{q^2}\setminus V}(x-u)=\frac{x^{q^2}-x}{L_V},
\]
a polynomial of degree $q^2-p^m$; $M_V=1$ for $V=\F_{q^2}$. The derivative of $x^{q^2}-x=L_VM_V$ is
$-1=L_V'M_V+L_VM_V'$, and $L_V'=\Delta_V$ by the proof of Lemma~\ref{lem:subspace}. So $M_V(t)=-\Delta_V^{-1}$ for all
$t\in V$, and $M_V(t)=0$ for all $t\in\F_{q^2}\setminus V$. Hence the coefficients $\beta_t=\beta F(t)^{p+1}$, $t\in V$,
of the proof of Theorem~\ref{thm:main}, with $F=E$ in part (d) and $F=R$ in part (e), are the values of the polynomial
\begin{equation}\label{eq:Gthm}
G=-\beta\,\Delta_V\,M_V\,F^{\,p+1}.
\end{equation}
In part (d) its degree is $q^2-p^m+(p+1)s$, and this is smaller than $D$ if and only if $(p+1)(s+k-1)\le p^m-2$, which
is the condition of part (d). In part (e) its degree is $q^2-p^m+(p+1)(N_m+1-k)=D$, and $g_D=-\beta\Delta_V=\beta_\infty$,
in accordance with \eqref{eq:Gcond}. For $V=\F_{q^2}$, that is, in parts (a)--(c), these are the polynomials
$G=\beta E^{p+1}$ and $G=\beta R^{p+1}$.

The polynomials \eqref{eq:Gthm} are restricted in three ways.
\begin{enumerate}
\item[(1)] \emph{One coset.} All coefficients $\beta_t$, $t\in I\cap\F_{q^2}$, lie in the single coset $\beta P$. The
values of an admissible polynomial may lie in any of the $p$ cosets of $P$ in $\F_{q^2}^\times$ other than $P$.
\item[(2)] \emph{Zeros of multiplicity $p+1$.} In part (d) the set $I$ is $V\setminus Z$, and every point of $Z$ is a
zero of $G$ of multiplicity $p+1$. So every point that is removed from $V$ uses up $p+1$ of the at most $D$ zeros,
counted with multiplicity, that $G$ can have among the $q^2+1$ points. An admissible polynomial may have simple zeros;
then a point outside $I$ uses up only one.
\item[(3)] \emph{Subspaces.} The simple zeros of \eqref{eq:Gthm} are the zeros of $M_V$, that is, all points outside
the subspace $V$. So apart from the points of $Z$ and from $\infty$, the set $I$ is a subspace.
\end{enumerate}
Consequently, for a given $k$ Theorem~\ref{thm:main} gives only the lengths $p^m-s$ with
$(p+1)s\le p^m-2-e_{\max}$, and the lengths $p^m+1$ with $m$ even and $k\le N_m+1$, whereas the bound
\eqref{eq:nbound} is $n\ge e_{\max}+2$; this bound is attained if and only if there is an admissible polynomial with
$D$ simple zeros among the $q^2+1$ points. A code $\qc{n}{n-2k}{k+1}{q}$ with another length $n$ can only come from an
admissible polynomial that is not of the form \eqref{eq:Gthm} and not the image of such a polynomial under
$\mathrm{PGL}(2,q^2)$. This is the case for all codes of this section that are not in Theorem~\ref{thm:main}. The
polynomials that we give for them below differ from \eqref{eq:Gthm} in (1) and (2): all or most of their zeros are
simple, so that more points can be removed from the index set, and the values of most of them lie in more than one
coset.

For example, let $q=4$ and $k=4$, so that $D=6$ and $e_{\max}=9$. In \eqref{eq:Gthm} only $V=\F_{16}$ is possible, with
$3s\le5$. So at most one point can be removed, at the cost of three zeros, and Theorem~\ref{thm:main} gives the lengths
$15$ and $16$, and the length $17$ by part (c). The bound \eqref{eq:nbound} is $n\ge11$. The lengths $11$, $12$ and $13$
are attained by the three polynomials of degree $5$ in the table for $q=4$ below. Each of them has the simple zero
$\infty$. In $\F_{16}$ the polynomial for $n=11$ has five simple zeros, the polynomial for $n=12$ has one double zero
and three simple zeros, and the polynomial for $n=13$ has three simple zeros, and the values of each of them lie in
both cosets $\xi P$ and $\xi^2P$. Even at the
lengths of Theorem~\ref{thm:main} most admissible polynomials are not of the form \eqref{eq:Gthm}: for $q=4$, $k=4$ and
$n=15$ there are $184960$ admissible polynomials, and only $1360$ of them are images of polynomials $\beta E^3$ under
$\mathrm{PGL}(2,16)$.

\subsection{The case $q=4$}

Here $N=5$, $D=3(6-k)$, the bound \eqref{eq:nbound} is $n\ge3k-1$, and $P$ consists of the five cubes in
$\F_{16}^\times$. Let $\xi$ be a root of $x^4+x+1$ and $\omega=\xi^5$, as in Section~\ref{sec:verification}. A
computer enumeration of the admissible polynomials gives the following result: Proposition~\ref{prop:code} gives a
code $\qc{n}{n-2k}{k+1}{4}$ exactly for
\[
\renewcommand{\arraystretch}{1.2}
\begin{array}{c|cccccc}
k&1&2&3&4&5&6\\\hline
n&2,\dots,17&5,\dots,17&8,\dots,17&11,12,13,15,16,17&16&17
\end{array}
\]
These are $47$ codes, and $30$ of them are codes of Theorem~\ref{thm:main}. The other $17$ codes are obtained as
follows. For $n=3$ and $k=1$ take any three points and the coefficients $\xi,\xi^2,\xi^5$; for $k=1$ condition (ii)
says that the sum of all $\beta_t$ is zero, and $\xi+\xi^2+\xi^5=0$. For the other $16$ codes take the polynomials
\[
\renewcommand{\arraystretch}{1.2}
\begin{array}{c|l|l|l|c}
n&G&k&\text{zeros in }\F_{16}&\text{values in }\xi P,\ \xi^2P\\\hline
13&x+\xi x^3+x^4+\xi^7x^5&3,\ 4&1^3&7,\ 6\\
12&x^2+x^4+\omega x^5&2,\ 3,\ 4&2\cdot1^3&8,\ 4\\
11&\omega+x+x^2+\omega^2x^3+x^5&1,\ 2,\ 3,\ 4&1^5&3,\ 8\\
10&x^3+x^8&1,\ 2,\ 3&3\cdot1^5&5,\ 5\\
9&\omega+x^3+x^4+\omega x^6+x^7+x^8&1,\ 2,\ 3&2\cdot1^6&5,\ 4\\
6&\omega+x^5+\omega^2x^{10}&2&1^{10}&0,\ 6
\end{array}
\]
where the column $k$ lists the values of $k$ for which $\qc{n}{n-2k}{k+1}{4}$ is not a code of
Theorem~\ref{thm:main}. The fourth column gives the multiplicities of the zeros of $G$ in $\F_{16}$; for example,
$2\cdot1^3$ stands for one double zero and three simple zeros. The last column gives the numbers of points $t$ with
$G(t)\in\xi P$ and with $G(t)\in\xi^2P$. In each row $G$ has $n$ nonzero values on $\F_{16}$, none of them is a cube,
and $\deg G<D$ for these $k$. So $I=\{t\in\F_{16}:G(t)\ne0\}$ and $\beta_t=G(t)$, and by the first property above one
polynomial serves for several $k$. In the last row all six values are equal to $\omega$, as in
Theorem~\ref{thm:main}(a), but the ten zeros are simple. For $k=6$ the admissible polynomials are the ten nonzero
constants outside $P$, and for $k=5$ they are the $170$ polynomials $c\,L^3$ with $c\ne0$, $c\notin P$, and $L=1$ or
$L=x-z$, $z\in\F_{16}$; these are the polynomials of Theorem~\ref{thm:main} and their images under $\mathrm{PGL}(2,16)$.

\paragraph{Comparison with the tables of Grassl.} Table~\ref{tab:q4more} lists the $17$ further codes next to the
corresponding entries of \cite{Grassl}, in the same way as Table~\ref{tab:q4ct}. Again the upper bound of
\cite{Grassl} is equal to $d$ in all cases. For $13$ of the $17$ codes the lower bound is equal to $d$ as well. For the
other $4$ codes it is $d-1$, so their parameters do not appear in \cite{Grassl}: these are $\qc{11}{3}{5}{4}$,
$\qc{12}{4}{5}{4}$, $\qc{13}{7}{4}{4}$ and $\qc{13}{5}{5}{4}$. Together with the six codes of Table~\ref{tab:q4ct},
this makes ten codes over $\F_4$ whose parameters do not appear in \cite{Grassl}.

\begin{table}[H]
\centering
{\small
\begin{tabular}{c|l|l}
$n$ & codetables.de & this paper\\
\hline
3 & $\qc{3}{1}{2}{4}$ & $\qc{3}{1}{2}{4}$\\
6 & $\qc{6}{2}{3}{4}$ & $\qc{6}{2}{3}{4}$\\
9 & $\qc{9}{7}{2}{4}$, $\qc{9}{5}{3}{4}$, $\qc{9}{3}{4}{4}$ & $\qc{9}{7}{2}{4}$, $\qc{9}{5}{3}{4}$, $\qc{9}{3}{4}{4}$\\
10 & $\qc{10}{8}{2}{4}$, $\qc{10}{6}{3}{4}$, $\qc{10}{4}{4}{4}$ & $\qc{10}{8}{2}{4}$, $\qc{10}{6}{3}{4}$, $\qc{10}{4}{4}{4}$\\
11 & $\qc{11}{9}{2}{4}$, $\qc{11}{7}{3}{4}$, $\qc{11}{5}{4}{4}$, & $\qc{11}{9}{2}{4}$, $\qc{11}{7}{3}{4}$, $\qc{11}{5}{4}{4}$,\\*
 & $\qc{11}{3}{4}{4}$ & {\boldmath$\qc{11}{3}{5}{4}$}\\
12 & $\qc{12}{8}{3}{4}$, $\qc{12}{6}{4}{4}$, $\qc{12}{4}{4}{4}$ & $\qc{12}{8}{3}{4}$, $\qc{12}{6}{4}{4}$, {\boldmath$\qc{12}{4}{5}{4}$}\\
13 & $\qc{13}{7}{3}{4}$, $\qc{13}{5}{4}{4}$ & {\boldmath$\qc{13}{7}{4}{4}$}, {\boldmath$\qc{13}{5}{5}{4}$}\\
\end{tabular}
}
\caption{The $17$ further codes over $\F_4$ of this section and the tables of Grassl \cite{Grassl} (state of 16 December 2026), arranged as in Table~\ref{tab:q4ct}. The $4$ codes in bold have parameters that do not appear in \cite{Grassl}; for the other $13$ codes the two columns agree.}
\label{tab:q4more}
\end{table}

\paragraph{Codes that are not obtained; $\qc{14}{4}{6}{4}$.} By the result above, Proposition~\ref{prop:code} gives no
code $\qc{n}{n-10}{6}{4}$ with $n\ne16$, and no code $\qc{14}{6}{5}{4}$. In particular it gives none of the codes
$\qc{14}{4}{6}{4}$, $\qc{15}{5}{6}{4}$ and $\qc{17}{7}{6}{4}$ (for the last one see also Remark~\ref{rem:misc}(a)).
For $\qc{14}{4}{6}{4}$ this can be proved as follows. Here $k=5$ and $D=3$, and $G$ would be a polynomial of degree at
most $3$ that has the value zero at exactly three of the $17$ points. The group $\mathrm{PGL}(2,16)$ is triply
transitive on the points, so we may assume that these three points are $0$, $1$ and $\infty$. Then
$G=c\,(x^2+x)$ with $c\ne0$. The map $t\mapsto t^2+t$ on $\F_{16}$ is $\F_2$-linear with kernel $\F_2$, and its image
is the hyperplane of the elements $y$ with $\Tr_{16/2}(y)=0$. So the coefficients $\beta_t=c\,(t^2+t)$,
$t\in\F_{16}\setminus\F_2$, are the nonzero elements of the hyperplane $\{y\in\F_{16}:\Tr_{16/2}(c^{-1}y)=0\}$. But
every hyperplane $\{y\in\F_{16}:\Tr_{16/2}(ay)=0\}$, $a\ne0$, contains an element of $P$: the five elements of $P$ are
the roots of $x^5-1$, so their sum is $0$ and $\sum_{u\in P}\Tr_{16/2}(au)=0$; as $5$ is odd, $\Tr_{16/2}(au)=1$
cannot hold for all $u\in P$. Hence some $\beta_t$ lies in $P$, and (i) is violated.

The two codes of length $14$ are also not obtained if arbitrary $\F_2$-linear bijections
$\sigma_t\colon\F_{16}\to\F_4^2$ are used in the coordinates of the Reed--Solomon code, in place of the maps
\eqref{eq:sigma}. The code $\{(\sigma_t(f(t)))_{t\in I}:f\in\mathcal P_k\}$ is contained in its dual if and only if
$\sum_{t\in I}\Omega'_t(f(t),g(t))=0$ for all $f,g\in\mathcal P_k$, where $\Omega'_t(x,y)=b(\sigma_t(x),\sigma_t(y))$
is a nondegenerate alternating $\F_2$-bilinear form on $\F_{16}$. For $k\in\{4,5\}$ and for each of the $680$ sets
$I$ of $14$ points we computed the space of all tuples $(\Omega'_t)_{t\in I}$ of alternating $\F_2$-bilinear forms on
$\F_{16}$ with this property. Its dimension over $\F_2$ is $16$ for $k=4$ and $4$ for $k=5$. This is the dimension of
the space of the polynomials $G$ of degree at most $D$ that have the value zero at the three points outside $I$, and
$\beta\mapsto\Omega_\beta$ is $\F_2$-linear and injective. So these tuples are exactly the tuples
$(\Omega_{G(t)})_{t\in I}$, and by the result above none of them consists of nondegenerate forms. Whether codes
$\qc{14}{4}{6}{4}$ and $\qc{14}{6}{5}{4}$ exist is not known to us; for these lengths and dimensions the tables
\cite{Grassl} give $5\le d\le6$ and $4\le d\le5$, respectively.

\subsection{The case $q=8$}

Here $N=21$, $D=3(22-k)$, the bound \eqref{eq:nbound} is again $n\ge3k-1$, and $P$ consists of the $21$ cubes in
$\F_{64}^\times$. Let $\xi$ be a root of $x^6+x+1$, a primitive element of $\F_{64}$, and let $\omega=\xi^{21}$, so
that $\F_4=\{0,1,\omega,\omega^2\}$. The computations described below give the following result:
Proposition~\ref{prop:code} gives a code $\qc{n}{n-2k}{k+1}{8}$ exactly for
\[
\renewcommand{\arraystretch}{1.2}
\begin{array}{c|l}
k&n\\\hline
1,\dots,17&3k-1,\dots,65\\
18&53,\ 55,\dots,65\\
19&56,\ 60,\dots,65\\
20&63,\ 64,\ 65\\
21&64\\
22&65
\end{array}
\]
These are $704$ codes, and $349$ of them are codes of Theorem~\ref{thm:main}, namely the codes of
Table~\ref{tab:q8} except $\qc{66}{60}{4}{8}$. Put differently: for $n\le64$ the values of $k$ that occur at the length $n$ are $1,\dots,K(n)$, where
\[
K(n)=\Big\lfloor\frac{n+1}3\Big\rfloor\ \ (2\le n\le56,\ n\ne54),\qquad K(54)=17,
\]
$K(57)=K(58)=K(59)=18$, $K(60)=K(61)=K(62)=19$, $K(63)=20$ and $K(64)=21$, and at the length $65$ all $k\le22$ except
$k=21$ occur. So the bound $n\ge3k-1$ is attained for every $k\le19$ and for $k=22$, and up to the length $56$ the
largest possible $k$ occurs at every length except $54$. Theorem~\ref{thm:main} gives $k\le n-43$ for $44\le n\le64$.
At the lengths $2$, $4$, $5$, $7$, $8$, $16$, $17$, $31$, $32$ and $62,\dots,65$ it gives all the codes above, and at
each of the other $51$ lengths, which lie between $3$ and $61$, further codes occur.

For each of these $51$ lengths $n$ we determined one admissible polynomial $G$ with $n$ nonzero values and
$\deg G\le65-3K(n)$; then $\deg G<D$ for all $k\le K(n)$, and by the first property above this polynomial gives the
codes $\qc{n}{n-2k}{k+1}{8}$ for all $k\le K(n)$. 
Of the $51$ polynomials, $34$ have only simple zeros in
$\F_{64}$, and the other $17$ have simple and double zeros; the values of $41$ of them lie in both cosets $\xi P$ and
$\xi^2P$, and the other $10$ are the polynomials of Remark~\ref{rem:tracenorm} below. Four of the polynomials are
\[
\renewcommand{\arraystretch}{1.2}
\begin{array}{c|l|c|l|c}
n&G&K(n)&\text{zeros}&\text{values}\\\hline
61&x+\xi^{50}x^2+\xi^{17}x^3+\xi^{46}x^4+\xi^{26}x^5+\xi^{35}x^6+\xi^{44}x^7&19&1^3&21,\ 40\\
60&(x^4+x)(x^2+\omega x+1)^2&19&1^4&30,\ 30\\
56&\xi\,(x^8+x)&19&1^8&56,\ 0\\
55&\xi\,(x^9+1)&18&1^9&55,\ 0
\end{array}
\]
where the last two columns have the same meaning as in the table for $q=4$, with $\F_{64}$ in place of $\F_{16}$. They give $\qc{61}{23}{20}{8}$, $\qc{60}{22}{20}{8}$, $\qc{56}{18}{20}{8}$,
$\qc{55}{19}{19}{8}$ and the codes with smaller $k$ at these lengths; Theorem~\ref{thm:main} has $d\le19$, $18$, $14$
and $13$ at these four lengths. The zeros of the second polynomial are the elements of $\F_4$, and $x^2+\omega x+1$
has no root in $\F_{64}$. The zeros of the third polynomial are the elements of $\F_8$, and its values lie in
$\xi\,\F_8^\times\subseteq\xi P$; see Remark~\ref{rem:tracenorm}.

\begin{remark}[explicit polynomials for odd $h$]\label{rem:tracenorm}
The last two polynomials of the table belong to a family that exists for every odd $h$. Let $h$ be odd. Then $p+1$
divides $q+1$, so $q-1$ divides $N$, and $\F_q^\times\subseteq P$. Let $c\in\F_{q^2}^\times\setminus P$, let $T$ be a
proper subset of $\F_q$, resp.\ a subset of $\F_q^\times$, and let
\[
G=c\prod_{a\in T}(x^q+x-a)\qquad\text{resp.}\qquad G=c\prod_{a\in T}(x^{q+1}-a).
\]
The maps $t\mapsto t^q+t$ and $t\mapsto t^{q+1}$ are the trace and the norm from $\F_{q^2}$ to $\F_q$; every element of
$\F_q$ is the trace of $q$ elements, and every element of $\F_q^\times$ is the norm of $q+1$ elements. So $G$ has
$\deg G$ different zeros in $\F_{q^2}$, its values lie in $c\,\F_q$, and its nonzero values lie in $cP$. Hence $G$ is
admissible for every $k\ge1$ with $\deg G<D$, that is, with $(p+1)(k-1)\le n-2$, where $n=q^2-\deg G$. By
Proposition~\ref{prop:code} there are pure codes
\[
\qc{n}{n-2k}{k+1}{q}\qquad\text{for }n=q\,(q-|T|)\ \text{ and for }\ n=q^2-(q+1)|T|,\quad (p+1)(k-1)\le n-2 ,
\]
that is, for all $k$ up to the bound \eqref{eq:nbound}. (Only the implication from \eqref{eq:Gcond} to (ii) is used
here, which holds for all $k$.) Here the values lie in one coset, as in Theorem~\ref{thm:main}, but all zeros are
simple. For $q=8$ these are the lengths $8,16,\dots,56$ and $10,19,\dots,55$. For $q=32$ and $|T|=1$ one obtains, for
example, $\qc{992}{330}{332}{32}$, whereas Theorem~\ref{thm:main} has $d\le310$ at the length $992$.
\end{remark}

\paragraph{Codes that are not obtained.} For $k=22$ the admissible polynomials are the nonzero constants outside $P$.
For $k=21$ they are the $2730$ polynomials $c\,L^3$ with $c\ne0$, $c\notin P$, and $L=1$ or $L=x-z$, $z\in\F_{64}$,
which all have $n=64$. So the code $\qc{65}{23}{22}{8}$, the excluded case $k=N$ of Theorem~\ref{thm:main}(c), is not
obtained. For $k=20$ only the lengths $63$, $64$ and $65$ of Theorem~\ref{thm:main} occur, and for $k=19$ the lengths
$57$, $58$ and $59$ do not occur. For $k=18$ the length $54$ does not occur, although the lengths $53$ and $55$ do; so
Proposition~\ref{prop:code} does not give a code $\qc{54}{18}{19}{8}$. For $[\![54,18]\!]_8$ and $[\![65,23]\!]_8$ the
tables \cite{Grassl} give $12\le d\le19$ and $14\le d\le22$, respectively.

\paragraph{Comparison with the tables of Grassl.} Table~\ref{tab:q8more} lists the $355$ further codes next to the
corresponding entries of \cite{Grassl}, in the same way as Table~\ref{tab:q8ct}. The upper bound of \cite{Grassl} is
equal to $d$ in all $355$ cases. For $145$ of the codes the lower bound is equal to $d$ as well; this is the case for
all further codes with $d\le5$. For the other $210$ codes the lower bound is smaller than $d$, so their parameters do
not appear in \cite{Grassl}: these are $1$ of the $25$ codes with $d=6$, namely $\qc{15}{5}{6}{8}$, $6$ of the $25$
codes with $d=7$, $13$ of the $25$ codes with $d=8$, and all $190$ codes with $d\ge9$. The largest difference between
the two distances is $7$; it occurs $16$ times, for example for $\qc{61}{23}{20}{8}$, where \cite{Grassl} has $d=13$.
Together with the $134$ codes of Table~\ref{tab:q8ct}, this makes $344$ codes over $\F_8$ whose parameters do not
appear in \cite{Grassl}.

{\small
\setlength{\LTcapwidth}{\textwidth}
\begin{longtable}{c|l|l}
$n$ & codetables.de & this paper\\
\hline
\endfirsthead
$n$ & codetables.de (continued) & this paper (continued)\\
\hline
\endhead
3 & $\qc{3}{1}{2}{8}$ & $\qc{3}{1}{2}{8}$\\
\hline
6 & $\qc{6}{2}{3}{8}$ & $\qc{6}{2}{3}{8}$\\
\hline
9 & $\qc{9}{7}{2}{8}$, $\qc{9}{5}{3}{8}$, $\qc{9}{3}{4}{8}$ & $\qc{9}{7}{2}{8}$, $\qc{9}{5}{3}{8}$, $\qc{9}{3}{4}{8}$\\
10 & $\qc{10}{8}{2}{8}$, $\qc{10}{6}{3}{8}$, $\qc{10}{4}{4}{8}$ & $\qc{10}{8}{2}{8}$, $\qc{10}{6}{3}{8}$, $\qc{10}{4}{4}{8}$\\
11 & $\qc{11}{9}{2}{8}$, $\qc{11}{7}{3}{8}$, $\qc{11}{5}{4}{8}$, & $\qc{11}{9}{2}{8}$, $\qc{11}{7}{3}{8}$, $\qc{11}{5}{4}{8}$,\\*
 & $\qc{11}{3}{5}{8}$ & $\qc{11}{3}{5}{8}$\\
12 & $\qc{12}{8}{3}{8}$, $\qc{12}{6}{4}{8}$, $\qc{12}{4}{5}{8}$ & $\qc{12}{8}{3}{8}$, $\qc{12}{6}{4}{8}$, $\qc{12}{4}{5}{8}$\\
13 & $\qc{13}{7}{4}{8}$, $\qc{13}{5}{5}{8}$ & $\qc{13}{7}{4}{8}$, $\qc{13}{5}{5}{8}$\\
14 & $\qc{14}{6}{5}{8}$, $\qc{14}{4}{6}{8}$ & $\qc{14}{6}{5}{8}$, $\qc{14}{4}{6}{8}$\\
15 & $\qc{15}{5}{5}{8}$ & {\boldmath$\qc{15}{5}{6}{8}$}\\
\hline
18 & $\qc{18}{16}{2}{8}$, $\qc{18}{14}{3}{8}$, $\qc{18}{12}{4}{8}$, & $\qc{18}{16}{2}{8}$, $\qc{18}{14}{3}{8}$, $\qc{18}{12}{4}{8}$,\\*
 & $\qc{18}{10}{5}{8}$, $\qc{18}{8}{6}{8}$, $\qc{18}{6}{6}{8}$ & $\qc{18}{10}{5}{8}$, $\qc{18}{8}{6}{8}$, {\boldmath$\qc{18}{6}{7}{8}$}\\
19 & $\qc{19}{17}{2}{8}$, $\qc{19}{15}{3}{8}$, $\qc{19}{13}{4}{8}$, & $\qc{19}{17}{2}{8}$, $\qc{19}{15}{3}{8}$, $\qc{19}{13}{4}{8}$,\\*
 & $\qc{19}{11}{5}{8}$, $\qc{19}{9}{6}{8}$, $\qc{19}{7}{6}{8}$ & $\qc{19}{11}{5}{8}$, $\qc{19}{9}{6}{8}$, {\boldmath$\qc{19}{7}{7}{8}$}\\
20 & $\qc{20}{18}{2}{8}$, $\qc{20}{16}{3}{8}$, $\qc{20}{14}{4}{8}$, & $\qc{20}{18}{2}{8}$, $\qc{20}{16}{3}{8}$, $\qc{20}{14}{4}{8}$,\\*
 & $\qc{20}{12}{5}{8}$, $\qc{20}{10}{6}{8}$, $\qc{20}{8}{6}{8}$, & $\qc{20}{12}{5}{8}$, $\qc{20}{10}{6}{8}$, {\boldmath$\qc{20}{8}{7}{8}$},\\*
 & $\qc{20}{6}{7}{8}$ & {\boldmath$\qc{20}{6}{8}{8}$}\\
21 & $\qc{21}{19}{2}{8}$, $\qc{21}{17}{3}{8}$, $\qc{21}{15}{4}{8}$, & $\qc{21}{19}{2}{8}$, $\qc{21}{17}{3}{8}$, $\qc{21}{15}{4}{8}$,\\*
 & $\qc{21}{13}{5}{8}$, $\qc{21}{11}{6}{8}$, $\qc{21}{9}{6}{8}$, & $\qc{21}{13}{5}{8}$, $\qc{21}{11}{6}{8}$, {\boldmath$\qc{21}{9}{7}{8}$},\\*
 & $\qc{21}{7}{7}{8}$ & {\boldmath$\qc{21}{7}{8}{8}$}\\
22 & $\qc{22}{18}{3}{8}$, $\qc{22}{16}{4}{8}$, $\qc{22}{14}{5}{8}$, & $\qc{22}{18}{3}{8}$, $\qc{22}{16}{4}{8}$, $\qc{22}{14}{5}{8}$,\\*
 & $\qc{22}{12}{6}{8}$, $\qc{22}{10}{6}{8}$, $\qc{22}{8}{7}{8}$ & $\qc{22}{12}{6}{8}$, {\boldmath$\qc{22}{10}{7}{8}$}, {\boldmath$\qc{22}{8}{8}{8}$}\\
23 & $\qc{23}{17}{4}{8}$, $\qc{23}{15}{5}{8}$, $\qc{23}{13}{6}{8}$, & $\qc{23}{17}{4}{8}$, $\qc{23}{15}{5}{8}$, $\qc{23}{13}{6}{8}$,\\*
 & $\qc{23}{11}{6}{8}$, $\qc{23}{9}{7}{8}$, $\qc{23}{7}{7}{8}$ & {\boldmath$\qc{23}{11}{7}{8}$}, {\boldmath$\qc{23}{9}{8}{8}$}, {\boldmath$\qc{23}{7}{9}{8}$}\\
24 & $\qc{24}{16}{5}{8}$, $\qc{24}{14}{6}{8}$, $\qc{24}{12}{7}{8}$, & $\qc{24}{16}{5}{8}$, $\qc{24}{14}{6}{8}$, $\qc{24}{12}{7}{8}$,\\*
 & $\qc{24}{10}{7}{8}$, $\qc{24}{8}{7}{8}$ & {\boldmath$\qc{24}{10}{8}{8}$}, {\boldmath$\qc{24}{8}{9}{8}$}\\
25 & $\qc{25}{15}{6}{8}$, $\qc{25}{13}{7}{8}$, $\qc{25}{11}{7}{8}$, & $\qc{25}{15}{6}{8}$, $\qc{25}{13}{7}{8}$, {\boldmath$\qc{25}{11}{8}{8}$},\\*
 & $\qc{25}{9}{7}{8}$ & {\boldmath$\qc{25}{9}{9}{8}$}\\
26 & $\qc{26}{14}{7}{8}$, $\qc{26}{12}{7}{8}$, $\qc{26}{10}{7}{8}$, & $\qc{26}{14}{7}{8}$, {\boldmath$\qc{26}{12}{8}{8}$}, {\boldmath$\qc{26}{10}{9}{8}$},\\*
 & $\qc{26}{8}{8}{8}$ & {\boldmath$\qc{26}{8}{10}{8}$}\\
27 & $\qc{27}{13}{7}{8}$, $\qc{27}{11}{7}{8}$, $\qc{27}{9}{8}{8}$ & {\boldmath$\qc{27}{13}{8}{8}$}, {\boldmath$\qc{27}{11}{9}{8}$}, {\boldmath$\qc{27}{9}{10}{8}$}\\
28 & $\qc{28}{12}{7}{8}$, $\qc{28}{10}{8}{8}$ & {\boldmath$\qc{28}{12}{9}{8}$}, {\boldmath$\qc{28}{10}{10}{8}$}\\
29 & $\qc{29}{11}{8}{8}$, $\qc{29}{9}{8}{8}$ & {\boldmath$\qc{29}{11}{10}{8}$}, {\boldmath$\qc{29}{9}{11}{8}$}\\
30 & $\qc{30}{10}{8}{8}$ & {\boldmath$\qc{30}{10}{11}{8}$}\\
\hline
33 & $\qc{33}{31}{2}{8}$, $\qc{33}{29}{3}{8}$, $\qc{33}{27}{4}{8}$, & $\qc{33}{31}{2}{8}$, $\qc{33}{29}{3}{8}$, $\qc{33}{27}{4}{8}$,\\*
 & $\qc{33}{25}{5}{8}$, $\qc{33}{23}{6}{8}$, $\qc{33}{21}{7}{8}$, & $\qc{33}{25}{5}{8}$, $\qc{33}{23}{6}{8}$, $\qc{33}{21}{7}{8}$,\\*
 & $\qc{33}{19}{7}{8}$, $\qc{33}{17}{8}{8}$, $\qc{33}{15}{8}{8}$, & {\boldmath$\qc{33}{19}{8}{8}$}, {\boldmath$\qc{33}{17}{9}{8}$}, {\boldmath$\qc{33}{15}{10}{8}$},\\*
 & $\qc{33}{13}{8}{8}$, $\qc{33}{11}{9}{8}$ & {\boldmath$\qc{33}{13}{11}{8}$}, {\boldmath$\qc{33}{11}{12}{8}$}\\
34 & $\qc{34}{32}{2}{8}$, $\qc{34}{30}{3}{8}$, $\qc{34}{28}{4}{8}$, & $\qc{34}{32}{2}{8}$, $\qc{34}{30}{3}{8}$, $\qc{34}{28}{4}{8}$,\\*
 & $\qc{34}{26}{5}{8}$, $\qc{34}{24}{6}{8}$, $\qc{34}{22}{7}{8}$, & $\qc{34}{26}{5}{8}$, $\qc{34}{24}{6}{8}$, $\qc{34}{22}{7}{8}$,\\*
 & $\qc{34}{20}{7}{8}$, $\qc{34}{18}{8}{8}$, $\qc{34}{16}{8}{8}$, & {\boldmath$\qc{34}{20}{8}{8}$}, {\boldmath$\qc{34}{18}{9}{8}$}, {\boldmath$\qc{34}{16}{10}{8}$},\\*
 & $\qc{34}{14}{8}{8}$, $\qc{34}{12}{9}{8}$ & {\boldmath$\qc{34}{14}{11}{8}$}, {\boldmath$\qc{34}{12}{12}{8}$}\\
35 & $\qc{35}{33}{2}{8}$, $\qc{35}{31}{3}{8}$, $\qc{35}{29}{4}{8}$, & $\qc{35}{33}{2}{8}$, $\qc{35}{31}{3}{8}$, $\qc{35}{29}{4}{8}$,\\*
 & $\qc{35}{27}{5}{8}$, $\qc{35}{25}{6}{8}$, $\qc{35}{23}{7}{8}$, & $\qc{35}{27}{5}{8}$, $\qc{35}{25}{6}{8}$, $\qc{35}{23}{7}{8}$,\\*
 & $\qc{35}{21}{7}{8}$, $\qc{35}{19}{7}{8}$, $\qc{35}{17}{8}{8}$, & {\boldmath$\qc{35}{21}{8}{8}$}, {\boldmath$\qc{35}{19}{9}{8}$}, {\boldmath$\qc{35}{17}{10}{8}$},\\*
 & $\qc{35}{15}{8}{8}$, $\qc{35}{13}{9}{8}$, $\qc{35}{11}{9}{8}$ & {\boldmath$\qc{35}{15}{11}{8}$}, {\boldmath$\qc{35}{13}{12}{8}$}, {\boldmath$\qc{35}{11}{13}{8}$}\\
36 & $\qc{36}{34}{2}{8}$, $\qc{36}{32}{3}{8}$, $\qc{36}{30}{4}{8}$, & $\qc{36}{34}{2}{8}$, $\qc{36}{32}{3}{8}$, $\qc{36}{30}{4}{8}$,\\*
 & $\qc{36}{28}{5}{8}$, $\qc{36}{26}{6}{8}$, $\qc{36}{24}{7}{8}$, & $\qc{36}{28}{5}{8}$, $\qc{36}{26}{6}{8}$, $\qc{36}{24}{7}{8}$,\\*
 & $\qc{36}{22}{8}{8}$, $\qc{36}{20}{8}{8}$, $\qc{36}{18}{8}{8}$, & $\qc{36}{22}{8}{8}$, {\boldmath$\qc{36}{20}{9}{8}$}, {\boldmath$\qc{36}{18}{10}{8}$},\\*
 & $\qc{36}{16}{8}{8}$, $\qc{36}{14}{9}{8}$, $\qc{36}{12}{10}{8}$ & {\boldmath$\qc{36}{16}{11}{8}$}, {\boldmath$\qc{36}{14}{12}{8}$}, {\boldmath$\qc{36}{12}{13}{8}$}\\
37 & $\qc{37}{35}{2}{8}$, $\qc{37}{33}{3}{8}$, $\qc{37}{31}{4}{8}$, & $\qc{37}{35}{2}{8}$, $\qc{37}{33}{3}{8}$, $\qc{37}{31}{4}{8}$,\\*
 & $\qc{37}{29}{5}{8}$, $\qc{37}{27}{6}{8}$, $\qc{37}{25}{7}{8}$, & $\qc{37}{29}{5}{8}$, $\qc{37}{27}{6}{8}$, $\qc{37}{25}{7}{8}$,\\*
 & $\qc{37}{23}{7}{8}$, $\qc{37}{21}{8}{8}$, $\qc{37}{19}{8}{8}$, & {\boldmath$\qc{37}{23}{8}{8}$}, {\boldmath$\qc{37}{21}{9}{8}$}, {\boldmath$\qc{37}{19}{10}{8}$},\\*
 & $\qc{37}{17}{8}{8}$, $\qc{37}{15}{9}{8}$, $\qc{37}{13}{10}{8}$ & {\boldmath$\qc{37}{17}{11}{8}$}, {\boldmath$\qc{37}{15}{12}{8}$}, {\boldmath$\qc{37}{13}{13}{8}$}\\
38 & $\qc{38}{36}{2}{8}$, $\qc{38}{34}{3}{8}$, $\qc{38}{32}{4}{8}$, & $\qc{38}{36}{2}{8}$, $\qc{38}{34}{3}{8}$, $\qc{38}{32}{4}{8}$,\\*
 & $\qc{38}{30}{5}{8}$, $\qc{38}{28}{6}{8}$, $\qc{38}{26}{7}{8}$, & $\qc{38}{30}{5}{8}$, $\qc{38}{28}{6}{8}$, $\qc{38}{26}{7}{8}$,\\*
 & $\qc{38}{24}{8}{8}$, $\qc{38}{22}{8}{8}$, $\qc{38}{20}{8}{8}$, & $\qc{38}{24}{8}{8}$, {\boldmath$\qc{38}{22}{9}{8}$}, {\boldmath$\qc{38}{20}{10}{8}$},\\*
 & $\qc{38}{18}{8}{8}$, $\qc{38}{16}{9}{8}$, $\qc{38}{14}{10}{8}$, & {\boldmath$\qc{38}{18}{11}{8}$}, {\boldmath$\qc{38}{16}{12}{8}$}, {\boldmath$\qc{38}{14}{13}{8}$},\\*
 & $\qc{38}{12}{11}{8}$ & {\boldmath$\qc{38}{12}{14}{8}$}\\
39 & $\qc{39}{37}{2}{8}$, $\qc{39}{35}{3}{8}$, $\qc{39}{33}{4}{8}$, & $\qc{39}{37}{2}{8}$, $\qc{39}{35}{3}{8}$, $\qc{39}{33}{4}{8}$,\\*
 & $\qc{39}{31}{5}{8}$, $\qc{39}{29}{6}{8}$, $\qc{39}{27}{7}{8}$, & $\qc{39}{31}{5}{8}$, $\qc{39}{29}{6}{8}$, $\qc{39}{27}{7}{8}$,\\*
 & $\qc{39}{25}{7}{8}$, $\qc{39}{23}{8}{8}$, $\qc{39}{21}{8}{8}$, & {\boldmath$\qc{39}{25}{8}{8}$}, {\boldmath$\qc{39}{23}{9}{8}$}, {\boldmath$\qc{39}{21}{10}{8}$},\\*
 & $\qc{39}{19}{8}{8}$, $\qc{39}{17}{9}{8}$, $\qc{39}{15}{10}{8}$, & {\boldmath$\qc{39}{19}{11}{8}$}, {\boldmath$\qc{39}{17}{12}{8}$}, {\boldmath$\qc{39}{15}{13}{8}$},\\*
 & $\qc{39}{13}{10}{8}$ & {\boldmath$\qc{39}{13}{14}{8}$}\\
40 & $\qc{40}{38}{2}{8}$, $\qc{40}{36}{3}{8}$, $\qc{40}{34}{4}{8}$, & $\qc{40}{38}{2}{8}$, $\qc{40}{36}{3}{8}$, $\qc{40}{34}{4}{8}$,\\*
 & $\qc{40}{32}{5}{8}$, $\qc{40}{30}{6}{8}$, $\qc{40}{28}{7}{8}$, & $\qc{40}{32}{5}{8}$, $\qc{40}{30}{6}{8}$, $\qc{40}{28}{7}{8}$,\\*
 & $\qc{40}{26}{8}{8}$, $\qc{40}{24}{8}{8}$, $\qc{40}{22}{8}{8}$, & $\qc{40}{26}{8}{8}$, {\boldmath$\qc{40}{24}{9}{8}$}, {\boldmath$\qc{40}{22}{10}{8}$},\\*
 & $\qc{40}{20}{8}{8}$, $\qc{40}{18}{9}{8}$, $\qc{40}{16}{10}{8}$, & {\boldmath$\qc{40}{20}{11}{8}$}, {\boldmath$\qc{40}{18}{12}{8}$}, {\boldmath$\qc{40}{16}{13}{8}$},\\*
 & $\qc{40}{14}{11}{8}$ & {\boldmath$\qc{40}{14}{14}{8}$}\\
41 & $\qc{41}{39}{2}{8}$, $\qc{41}{37}{3}{8}$, $\qc{41}{35}{4}{8}$, & $\qc{41}{39}{2}{8}$, $\qc{41}{37}{3}{8}$, $\qc{41}{35}{4}{8}$,\\*
 & $\qc{41}{33}{5}{8}$, $\qc{41}{31}{6}{8}$, $\qc{41}{29}{7}{8}$, & $\qc{41}{33}{5}{8}$, $\qc{41}{31}{6}{8}$, $\qc{41}{29}{7}{8}$,\\*
 & $\qc{41}{27}{8}{8}$, $\qc{41}{25}{8}{8}$, $\qc{41}{23}{8}{8}$, & $\qc{41}{27}{8}{8}$, {\boldmath$\qc{41}{25}{9}{8}$}, {\boldmath$\qc{41}{23}{10}{8}$},\\*
 & $\qc{41}{21}{8}{8}$, $\qc{41}{19}{9}{8}$, $\qc{41}{17}{10}{8}$, & {\boldmath$\qc{41}{21}{11}{8}$}, {\boldmath$\qc{41}{19}{12}{8}$}, {\boldmath$\qc{41}{17}{13}{8}$},\\*
 & $\qc{41}{15}{10}{8}$, $\qc{41}{13}{11}{8}$ & {\boldmath$\qc{41}{15}{14}{8}$}, {\boldmath$\qc{41}{13}{15}{8}$}\\
42 & $\qc{42}{40}{2}{8}$, $\qc{42}{38}{3}{8}$, $\qc{42}{36}{4}{8}$, & $\qc{42}{40}{2}{8}$, $\qc{42}{38}{3}{8}$, $\qc{42}{36}{4}{8}$,\\*
 & $\qc{42}{34}{5}{8}$, $\qc{42}{32}{6}{8}$, $\qc{42}{30}{7}{8}$, & $\qc{42}{34}{5}{8}$, $\qc{42}{32}{6}{8}$, $\qc{42}{30}{7}{8}$,\\*
 & $\qc{42}{28}{8}{8}$, $\qc{42}{26}{8}{8}$, $\qc{42}{24}{8}{8}$, & $\qc{42}{28}{8}{8}$, {\boldmath$\qc{42}{26}{9}{8}$}, {\boldmath$\qc{42}{24}{10}{8}$},\\*
 & $\qc{42}{22}{8}{8}$, $\qc{42}{20}{9}{8}$, $\qc{42}{18}{10}{8}$, & {\boldmath$\qc{42}{22}{11}{8}$}, {\boldmath$\qc{42}{20}{12}{8}$}, {\boldmath$\qc{42}{18}{13}{8}$},\\*
 & $\qc{42}{16}{10}{8}$, $\qc{42}{14}{11}{8}$ & {\boldmath$\qc{42}{16}{14}{8}$}, {\boldmath$\qc{42}{14}{15}{8}$}\\
43 & $\qc{43}{41}{2}{8}$, $\qc{43}{39}{3}{8}$, $\qc{43}{37}{4}{8}$, & $\qc{43}{41}{2}{8}$, $\qc{43}{39}{3}{8}$, $\qc{43}{37}{4}{8}$,\\*
 & $\qc{43}{35}{5}{8}$, $\qc{43}{33}{6}{8}$, $\qc{43}{31}{7}{8}$, & $\qc{43}{35}{5}{8}$, $\qc{43}{33}{6}{8}$, $\qc{43}{31}{7}{8}$,\\*
 & $\qc{43}{29}{8}{8}$, $\qc{43}{27}{8}{8}$, $\qc{43}{25}{8}{8}$, & $\qc{43}{29}{8}{8}$, {\boldmath$\qc{43}{27}{9}{8}$}, {\boldmath$\qc{43}{25}{10}{8}$},\\*
 & $\qc{43}{23}{8}{8}$, $\qc{43}{21}{8}{8}$, $\qc{43}{19}{9}{8}$, & {\boldmath$\qc{43}{23}{11}{8}$}, {\boldmath$\qc{43}{21}{12}{8}$}, {\boldmath$\qc{43}{19}{13}{8}$},\\*
 & $\qc{43}{17}{10}{8}$, $\qc{43}{15}{11}{8}$ & {\boldmath$\qc{43}{17}{14}{8}$}, {\boldmath$\qc{43}{15}{15}{8}$}\\
44 & $\qc{44}{40}{3}{8}$, $\qc{44}{38}{4}{8}$, $\qc{44}{36}{5}{8}$, & $\qc{44}{40}{3}{8}$, $\qc{44}{38}{4}{8}$, $\qc{44}{36}{5}{8}$,\\*
 & $\qc{44}{34}{6}{8}$, $\qc{44}{32}{7}{8}$, $\qc{44}{30}{8}{8}$, & $\qc{44}{34}{6}{8}$, $\qc{44}{32}{7}{8}$, $\qc{44}{30}{8}{8}$,\\*
 & $\qc{44}{28}{8}{8}$, $\qc{44}{26}{8}{8}$, $\qc{44}{24}{8}{8}$, & {\boldmath$\qc{44}{28}{9}{8}$}, {\boldmath$\qc{44}{26}{10}{8}$}, {\boldmath$\qc{44}{24}{11}{8}$},\\*
 & $\qc{44}{22}{8}{8}$, $\qc{44}{20}{9}{8}$, $\qc{44}{18}{10}{8}$, & {\boldmath$\qc{44}{22}{12}{8}$}, {\boldmath$\qc{44}{20}{13}{8}$}, {\boldmath$\qc{44}{18}{14}{8}$},\\*
 & $\qc{44}{16}{11}{8}$, $\qc{44}{14}{12}{8}$ & {\boldmath$\qc{44}{16}{15}{8}$}, {\boldmath$\qc{44}{14}{16}{8}$}\\
45 & $\qc{45}{39}{4}{8}$, $\qc{45}{37}{5}{8}$, $\qc{45}{35}{6}{8}$, & $\qc{45}{39}{4}{8}$, $\qc{45}{37}{5}{8}$, $\qc{45}{35}{6}{8}$,\\*
 & $\qc{45}{33}{7}{8}$, $\qc{45}{31}{8}{8}$, $\qc{45}{29}{8}{8}$, & $\qc{45}{33}{7}{8}$, $\qc{45}{31}{8}{8}$, {\boldmath$\qc{45}{29}{9}{8}$},\\*
 & $\qc{45}{27}{8}{8}$, $\qc{45}{25}{8}{8}$, $\qc{45}{23}{9}{8}$, & {\boldmath$\qc{45}{27}{10}{8}$}, {\boldmath$\qc{45}{25}{11}{8}$}, {\boldmath$\qc{45}{23}{12}{8}$},\\*
 & $\qc{45}{21}{9}{8}$, $\qc{45}{19}{10}{8}$, $\qc{45}{17}{10}{8}$, & {\boldmath$\qc{45}{21}{13}{8}$}, {\boldmath$\qc{45}{19}{14}{8}$}, {\boldmath$\qc{45}{17}{15}{8}$},\\*
 & $\qc{45}{15}{11}{8}$ & {\boldmath$\qc{45}{15}{16}{8}$}\\
46 & $\qc{46}{38}{5}{8}$, $\qc{46}{36}{6}{8}$, $\qc{46}{34}{7}{8}$, & $\qc{46}{38}{5}{8}$, $\qc{46}{36}{6}{8}$, $\qc{46}{34}{7}{8}$,\\*
 & $\qc{46}{32}{8}{8}$, $\qc{46}{30}{8}{8}$, $\qc{46}{28}{8}{8}$, & $\qc{46}{32}{8}{8}$, {\boldmath$\qc{46}{30}{9}{8}$}, {\boldmath$\qc{46}{28}{10}{8}$},\\*
 & $\qc{46}{26}{8}{8}$, $\qc{46}{24}{8}{8}$, $\qc{46}{22}{9}{8}$, & {\boldmath$\qc{46}{26}{11}{8}$}, {\boldmath$\qc{46}{24}{12}{8}$}, {\boldmath$\qc{46}{22}{13}{8}$},\\*
 & $\qc{46}{20}{10}{8}$, $\qc{46}{18}{10}{8}$, $\qc{46}{16}{11}{8}$ & {\boldmath$\qc{46}{20}{14}{8}$}, {\boldmath$\qc{46}{18}{15}{8}$}, {\boldmath$\qc{46}{16}{16}{8}$}\\
47 & $\qc{47}{37}{6}{8}$, $\qc{47}{35}{7}{8}$, $\qc{47}{33}{8}{8}$, & $\qc{47}{37}{6}{8}$, $\qc{47}{35}{7}{8}$, $\qc{47}{33}{8}{8}$,\\*
 & $\qc{47}{31}{8}{8}$, $\qc{47}{29}{8}{8}$, $\qc{47}{27}{8}{8}$, & {\boldmath$\qc{47}{31}{9}{8}$}, {\boldmath$\qc{47}{29}{10}{8}$}, {\boldmath$\qc{47}{27}{11}{8}$},\\*
 & $\qc{47}{25}{8}{8}$, $\qc{47}{23}{9}{8}$, $\qc{47}{21}{10}{8}$, & {\boldmath$\qc{47}{25}{12}{8}$}, {\boldmath$\qc{47}{23}{13}{8}$}, {\boldmath$\qc{47}{21}{14}{8}$},\\*
 & $\qc{47}{19}{10}{8}$, $\qc{47}{17}{11}{8}$, $\qc{47}{15}{11}{8}$ & {\boldmath$\qc{47}{19}{15}{8}$}, {\boldmath$\qc{47}{17}{16}{8}$}, {\boldmath$\qc{47}{15}{17}{8}$}\\
48 & $\qc{48}{36}{7}{8}$, $\qc{48}{34}{8}{8}$, $\qc{48}{32}{8}{8}$, & $\qc{48}{36}{7}{8}$, $\qc{48}{34}{8}{8}$, {\boldmath$\qc{48}{32}{9}{8}$},\\*
 & $\qc{48}{30}{8}{8}$, $\qc{48}{28}{8}{8}$, $\qc{48}{26}{8}{8}$, & {\boldmath$\qc{48}{30}{10}{8}$}, {\boldmath$\qc{48}{28}{11}{8}$}, {\boldmath$\qc{48}{26}{12}{8}$},\\*
 & $\qc{48}{24}{8}{8}$, $\qc{48}{22}{9}{8}$, $\qc{48}{20}{11}{8}$, & {\boldmath$\qc{48}{24}{13}{8}$}, {\boldmath$\qc{48}{22}{14}{8}$}, {\boldmath$\qc{48}{20}{15}{8}$},\\*
 & $\qc{48}{18}{11}{8}$, $\qc{48}{16}{11}{8}$ & {\boldmath$\qc{48}{18}{16}{8}$}, {\boldmath$\qc{48}{16}{17}{8}$}\\
49 & $\qc{49}{35}{8}{8}$, $\qc{49}{33}{8}{8}$, $\qc{49}{31}{8}{8}$, & $\qc{49}{35}{8}{8}$, {\boldmath$\qc{49}{33}{9}{8}$}, {\boldmath$\qc{49}{31}{10}{8}$},\\*
 & $\qc{49}{29}{8}{8}$, $\qc{49}{27}{8}{8}$, $\qc{49}{25}{9}{8}$, & {\boldmath$\qc{49}{29}{11}{8}$}, {\boldmath$\qc{49}{27}{12}{8}$}, {\boldmath$\qc{49}{25}{13}{8}$},\\*
 & $\qc{49}{23}{9}{8}$, $\qc{49}{21}{10}{8}$, $\qc{49}{19}{11}{8}$, & {\boldmath$\qc{49}{23}{14}{8}$}, {\boldmath$\qc{49}{21}{15}{8}$}, {\boldmath$\qc{49}{19}{16}{8}$},\\*
 & $\qc{49}{17}{11}{8}$ & {\boldmath$\qc{49}{17}{17}{8}$}\\
50 & $\qc{50}{34}{8}{8}$, $\qc{50}{32}{8}{8}$, $\qc{50}{30}{8}{8}$, & {\boldmath$\qc{50}{34}{9}{8}$}, {\boldmath$\qc{50}{32}{10}{8}$}, {\boldmath$\qc{50}{30}{11}{8}$},\\*
 & $\qc{50}{28}{8}{8}$, $\qc{50}{26}{9}{8}$, $\qc{50}{24}{10}{8}$, & {\boldmath$\qc{50}{28}{12}{8}$}, {\boldmath$\qc{50}{26}{13}{8}$}, {\boldmath$\qc{50}{24}{14}{8}$},\\*
 & $\qc{50}{22}{10}{8}$, $\qc{50}{20}{11}{8}$, $\qc{50}{18}{12}{8}$, & {\boldmath$\qc{50}{22}{15}{8}$}, {\boldmath$\qc{50}{20}{16}{8}$}, {\boldmath$\qc{50}{18}{17}{8}$},\\*
 & $\qc{50}{16}{12}{8}$ & {\boldmath$\qc{50}{16}{18}{8}$}\\
51 & $\qc{51}{33}{8}{8}$, $\qc{51}{31}{8}{8}$, $\qc{51}{29}{8}{8}$, & {\boldmath$\qc{51}{33}{10}{8}$}, {\boldmath$\qc{51}{31}{11}{8}$}, {\boldmath$\qc{51}{29}{12}{8}$},\\*
 & $\qc{51}{27}{9}{8}$, $\qc{51}{25}{10}{8}$, $\qc{51}{23}{10}{8}$, & {\boldmath$\qc{51}{27}{13}{8}$}, {\boldmath$\qc{51}{25}{14}{8}$}, {\boldmath$\qc{51}{23}{15}{8}$},\\*
 & $\qc{51}{21}{10}{8}$, $\qc{51}{19}{11}{8}$, $\qc{51}{17}{12}{8}$ & {\boldmath$\qc{51}{21}{16}{8}$}, {\boldmath$\qc{51}{19}{17}{8}$}, {\boldmath$\qc{51}{17}{18}{8}$}\\
52 & $\qc{52}{32}{8}{8}$, $\qc{52}{30}{8}{8}$, $\qc{52}{28}{9}{8}$, & {\boldmath$\qc{52}{32}{11}{8}$}, {\boldmath$\qc{52}{30}{12}{8}$}, {\boldmath$\qc{52}{28}{13}{8}$},\\*
 & $\qc{52}{26}{10}{8}$, $\qc{52}{24}{10}{8}$, $\qc{52}{22}{10}{8}$, & {\boldmath$\qc{52}{26}{14}{8}$}, {\boldmath$\qc{52}{24}{15}{8}$}, {\boldmath$\qc{52}{22}{16}{8}$},\\*
 & $\qc{52}{20}{11}{8}$, $\qc{52}{18}{12}{8}$ & {\boldmath$\qc{52}{20}{17}{8}$}, {\boldmath$\qc{52}{18}{18}{8}$}\\
53 & $\qc{53}{31}{8}{8}$, $\qc{53}{29}{9}{8}$, $\qc{53}{27}{10}{8}$, & {\boldmath$\qc{53}{31}{12}{8}$}, {\boldmath$\qc{53}{29}{13}{8}$}, {\boldmath$\qc{53}{27}{14}{8}$},\\*
 & $\qc{53}{25}{10}{8}$, $\qc{53}{23}{10}{8}$, $\qc{53}{21}{11}{8}^{\dagger}$, & {\boldmath$\qc{53}{25}{15}{8}$}, {\boldmath$\qc{53}{23}{16}{8}$}, {\boldmath$\qc{53}{21}{17}{8}$},\\*
 & $\qc{53}{19}{12}{8}^{\dagger}$, $\qc{53}{17}{12}{8}$ & {\boldmath$\qc{53}{19}{18}{8}$}, {\boldmath$\qc{53}{17}{19}{8}$}\\
54 & $\qc{54}{30}{9}{8}$, $\qc{54}{28}{9}{8}$, $\qc{54}{26}{10}{8}$, & {\boldmath$\qc{54}{30}{13}{8}$}, {\boldmath$\qc{54}{28}{14}{8}$}, {\boldmath$\qc{54}{26}{15}{8}$},\\*
 & $\qc{54}{24}{10}{8}$, $\qc{54}{22}{11}{8}^{\dagger}$, $\qc{54}{20}{11}{8}$ & {\boldmath$\qc{54}{24}{16}{8}$}, {\boldmath$\qc{54}{22}{17}{8}$}, {\boldmath$\qc{54}{20}{18}{8}$}\\
55 & $\qc{55}{29}{9}{8}$, $\qc{55}{27}{10}{8}$, $\qc{55}{25}{10}{8}$, & {\boldmath$\qc{55}{29}{14}{8}$}, {\boldmath$\qc{55}{27}{15}{8}$}, {\boldmath$\qc{55}{25}{16}{8}$},\\*
 & $\qc{55}{23}{11}{8}^{\dagger}$, $\qc{55}{21}{11}{8}^{\dagger}$, $\qc{55}{19}{12}{8}^{\dagger}$ & {\boldmath$\qc{55}{23}{17}{8}$}, {\boldmath$\qc{55}{21}{18}{8}$}, {\boldmath$\qc{55}{19}{19}{8}$}\\
56 & $\qc{56}{28}{10}{8}$, $\qc{56}{26}{10}{8}$, $\qc{56}{24}{11}{8}^{\dagger}$, & {\boldmath$\qc{56}{28}{15}{8}$}, {\boldmath$\qc{56}{26}{16}{8}$}, {\boldmath$\qc{56}{24}{17}{8}$},\\*
 & $\qc{56}{22}{11}{8}^{\dagger}$, $\qc{56}{20}{12}{8}^{\dagger}$, $\qc{56}{18}{13}{8}^{\dagger}$ & {\boldmath$\qc{56}{22}{18}{8}$}, {\boldmath$\qc{56}{20}{19}{8}$}, {\boldmath$\qc{56}{18}{20}{8}$}\\
57 & $\qc{57}{27}{10}{8}$, $\qc{57}{25}{11}{8}^{\dagger}$, $\qc{57}{23}{11}{8}^{\dagger}$, & {\boldmath$\qc{57}{27}{16}{8}$}, {\boldmath$\qc{57}{25}{17}{8}$}, {\boldmath$\qc{57}{23}{18}{8}$},\\*
 & $\qc{57}{21}{12}{8}^{\dagger}$ & {\boldmath$\qc{57}{21}{19}{8}$}\\
58 & $\qc{58}{26}{11}{8}^{\dagger}$, $\qc{58}{24}{11}{8}^{\dagger}$, $\qc{58}{22}{12}{8}^{\dagger}$ & {\boldmath$\qc{58}{26}{17}{8}$}, {\boldmath$\qc{58}{24}{18}{8}$}, {\boldmath$\qc{58}{22}{19}{8}$}\\
59 & $\qc{59}{25}{11}{8}^{\dagger}$, $\qc{59}{23}{12}{8}^{\dagger}$ & {\boldmath$\qc{59}{25}{18}{8}$}, {\boldmath$\qc{59}{23}{19}{8}$}\\
60 & $\qc{60}{24}{12}{8}^{\dagger}$, $\qc{60}{22}{13}{8}^{\dagger}$ & {\boldmath$\qc{60}{24}{19}{8}$}, {\boldmath$\qc{60}{22}{20}{8}$}\\
61 & $\qc{61}{23}{13}{8}^{\dagger}$ & {\boldmath$\qc{61}{23}{20}{8}$}\\*
\caption{The $355$ further codes over $\F_8$ of this section and the tables of Grassl \cite{Grassl} (state of 16 December 2026), arranged as in Table~\ref{tab:q8ct}: for every length $n$ the right column lists the codes $\qc{n}{\kappa}{d}{8}$, and the left column lists, in the same order, the parameters $\qc{n}{\kappa}{d'}{8}$, where $d'$ is the lower bound of \cite{Grassl}. The distance $d$ is equal to the upper bound of \cite{Grassl} in all cases. The $210$ codes in bold have parameters that do not appear in \cite{Grassl}; for the other $145$ codes the two columns agree. A dagger marks the $21$ entries for which \cite{Grassl} gives the lower bound without a construction (``missing construction'').}
\label{tab:q8more}
\end{longtable}
}

\begin{remark}[equivalence to $\F_q$-linear codes]\label{rem:linearother}
Can the codes of this section be equivalent to $\F_q$-linear codes, in the sense defined before
Proposition~\ref{prop:linear}? For $h=1$ there is nothing to ask: then $\F_q=\F_p$, and every $\F_p$-subspace of
$\F_q^{2n}$ is $\F_q$-linear. Let $h\ge2$. Proposition~\ref{prop:linear} is stated for all $I$ and $\beta_t$ that
satisfy the hypotheses of Proposition~\ref{prop:code}, so it applies to the codes of this section.

\smallskip
(a) \emph{Codes with $k\ge2$.} Let $k\ge2$ and $n\ge p^2+2$. Then the code $S$ of Proposition~\ref{prop:code} is not
equivalent to an $\F_q$-linear code. Indeed, let $t_2,t_3,t_4$ be three points of $I$. For every other point $t$ of
$I$ the cross-ratio $[t,t_2;t_3,t_4]$ is the image of $t$ under the fractional linear transformation of
$\F_{q^2}\cup\{\infty\}$ that maps $t_3$, $t_2$, $t_4$ to $0$, $1$, $\infty$. So these cross-ratios are $n-3$ different
elements of $\F_{q^2}\setminus\{0,1\}$, and they lie in $K_I$. If $K_I\subseteq\F_{p^2}$, this gives $n-3\le p^2-2$. Hence
$n\ge p^2+2$ implies that $K_I=\F_{p^r}$ with $r\ge3$, and Proposition~\ref{prop:linear}(2) applies.

For $q=4$ and $q=8$ this covers all lengths $n\ge6$, whereas by \eqref{eq:nbound} a code with $k\ge2$ has
$n\ge3k-1\ge5$, with $n=5$ only for $k=2$. So among the codes with $k\ge2$ that Proposition~\ref{prop:code} gives for
$q=4$ and $q=8$, only codes $\qc{5}{1}{3}{q}$ can be equivalent to $\F_q$-linear codes; the code $\qc{5}{1}{3}{q}$ of
Theorem~\ref{thm:main}(e) with $V=c\,\F_4$ is, by Proposition~\ref{prop:linear}(4). In particular, none of the further
codes with $k\ge2$ ($13$ codes over $\F_4$ and $336$ codes over $\F_8$) is equivalent to an $\F_q$-linear code,
whichever admissible polynomial is used.

The same argument works for every $p$: if $k\ge p+1$, then \eqref{eq:nbound} gives $n\ge(p+1)(k-1)+2\ge p^2+p+2$. So
no code of Proposition~\ref{prop:code} with $k\ge p+1$ is equivalent to an $\F_q$-linear code. The condition
$k\ge p+1$ cannot be weakened: for $k=p$ the code $\qc{p^2+1}{(p-1)^2}{p+1}{q}$ of Theorem~\ref{thm:main}(e) with
$V=c\,\F_{p^2}$ is equivalent to an $\F_q$-linear code, by Proposition~\ref{prop:linear}(4).

\smallskip
(b) \emph{Codes with $k=1$.} Proposition~\ref{prop:linear} requires $k\ge2$, and for $k=1$ the answer depends on the
coefficients. Let $k=1$. Then $S=\{(\sigma_t(c))_{t\in I}:c\in\F_{q^2}\}$, and condition (ii) says that
$\sum_{t\in I}\beta_t=0$. We claim that $S$ is equivalent to an $\F_q$-linear code if and only if there is a set $A$ of
$\F_p$-linear maps from $\F_{q^2}$ to itself that contains the identity and is a field with $q$ elements under addition
and composition, such that
\begin{equation}\label{eq:Afield}
\Omega_{\beta_t}(\theta(x),y)=\Omega_{\beta_t}(x,\theta(y))\quad\text{and}\quad\Omega_{\beta_t}(\theta(x),x)=0
\qquad\text{for all }\theta\in A,\ t\in I,\ x,y\in\F_{q^2}.
\end{equation}
Suppose first that maps $\sigma'_t$ satisfy \eqref{eq:sigma} and that the corresponding code $S'$ is $\F_q$-linear.
Step~1 of the proof of Proposition~\ref{prop:linear} does not use $k\ge2$. For $k=1$ the polynomials are constants, so
(T1) says that $\theta^{(a)}_t(c)$ does not depend on $t$; we write $\theta^{(a)}$ for this map. By (T2) and (T3) the
maps $\theta^{(a)}$, $a\in\F_q$, form a field $A$ as required, with the first property in \eqref{eq:Afield}. The second
one holds because $\Omega_{\beta_t}(\theta^{(a)}(x),x)=b\big(a\,\sigma'_t(x),\sigma'_t(x)\big)$, and $b(au,u)=0$ for all
$u\in\F_q^2$ by \eqref{eq:Bb}.

Conversely, let $A$ be such a field. With $\theta\cdot x=\theta(x)$ the set $\F_{q^2}$ is a vector space over $A$, of
dimension $2$ because $|\F_{q^2}|=|A|^2$. Let $\tr_A\colon A\to\F_p$ be the trace of the field $A$, and fix $t\in I$.
For $x,y\in\F_{q^2}$ the map $\theta\mapsto\Omega_{\beta_t}(\theta(x),y)$ from $A$ to $\F_p$ is $\F_p$-linear, so by
trace duality (as in \eqref{eq:duality}) there is a unique $\omega_t(x,y)\in A$ with
\[
\Omega_{\beta_t}(\theta(x),y)=\tr_A\big(\theta\,\omega_t(x,y)\big)\qquad\text{for all }\theta\in A .
\]
The map $\omega_t$ is $A$-bilinear: for $\eta\in A$ we have
$\Omega_{\beta_t}(\theta(\eta(x)),y)=\tr_A\big(\theta\eta\,\omega_t(x,y)\big)$ and, as $\eta$ is self-adjoint,
$\Omega_{\beta_t}(\theta(x),\eta(y))=\Omega_{\beta_t}(\eta\theta(x),y)=\tr_A\big(\theta\eta\,\omega_t(x,y)\big)$.
It is alternating, because $\Omega_{\beta_t}(\theta(x),x)=0$ for all $\theta$, and $\omega_t\ne0$, since
$\Omega_{\beta_t}\ne0$ by Lemma~\ref{lem:omega}. Hence there is a basis $e_1,e_2$ of the $A$-vector space $\F_{q^2}$ with $\omega_t(e_1,e_2)=1$
(it depends on $t$). Let $\varphi\colon A\to\F_q$ be an isomorphism of fields, and put
\[
\sigma'_t\big(\theta_1(e_1)+\theta_2(e_2)\big)=\big(\varphi(\theta_1),\varphi(\theta_2)\big)\qquad(\theta_1,\theta_2\in A).
\]
For $x=\theta_1(e_1)+\theta_2(e_2)$ and $y=\eta_1(e_1)+\eta_2(e_2)$ we get
$\omega_t(x,y)=\theta_1\eta_2-\theta_2\eta_1$. With $\theta=\mathrm{id}$, and with $\tr\circ\varphi=\tr_A$, this gives
\[
\Omega_{\beta_t}(x,y)=\tr_A(\theta_1\eta_2-\theta_2\eta_1)
=\tr\big(\varphi(\theta_1)\varphi(\eta_2)-\varphi(\theta_2)\varphi(\eta_1)\big)=b\big(\sigma'_t(x),\sigma'_t(y)\big).
\]
So the maps $\sigma'_t$ satisfy \eqref{eq:sigma}, and $\sigma'_t(\theta(x))=\varphi(\theta)\,\sigma'_t(x)$. Therefore
the code $S'=\{(\sigma'_t(c))_{t\in I}:c\in\F_{q^2}\}$ satisfies $\varphi(\theta)S'\subseteq S'$ for all $\theta\in A$,
so it is $\F_q$-linear, and it is equivalent to $S$. This proves the claim.

The conditions \eqref{eq:Afield} are $\F_p$-linear in $\beta_t$. So the existence of $A$ depends only on the
$\F_p$-subspace $W$ of $\F_{q^2}$ that is spanned by the coefficients $\beta_t$. For $q=4$ and $q=8$ a computation,
described at the end of this section, shows: a field $A$ with \eqref{eq:Afield} exists if and only if
$\dim_{\F_2}W\le2$ and $W\cap P=\emptyset$; that is, if and only if all $\beta_t$ are equal, or all $\beta_t$ lie in a
set $\{a,b,a+b\}$ of three nonzero elements outside $P$. There are $10$ such sets for $q=4$ and $182$ for $q=8$. For
example, the code $\qc{3}{1}{2}{4}$ above, with the coefficients $\xi$, $\xi^2$ and $\xi^5=\xi+\xi^2$, is equivalent
to an $\F_4$-linear code. Coefficients of this kind exist for every length $n$ with $2\le n\le q^2+1$: take $n$ times
$a$ if $n$ is even, and take $b$, $a+b$ and $n-2$ times $a$ if $n$ is odd; their sum is zero. So for $q=4$ and $q=8$
every code $\qc{n}{n-2}{2}{q}$ of Proposition~\ref{prop:code} can be replaced by one with the same parameters that is
equivalent to an $\F_q$-linear code. With the coefficients given by the polynomials above (six for $q=4$ and $51$ for
$q=8$) this is mostly not the case: for $q=4$ the codes with $k=1$ and $n=9,10,11$ are not equivalent to $\F_4$-linear
codes, and for $q=8$, of the $19$ further codes with $k=1$ only those of the lengths $3$, $10$ and $19$ are equivalent
to $\F_8$-linear codes.
\end{remark}

\subsection{A family of admissible polynomials: $G=c\,F^{\mu}$}

For $V=\F_{q^2}$ the polynomials \eqref{eq:Gthm} of Theorem~\ref{thm:main} are the polynomials $\beta F^{\,p+1}$. They are an
element outside $P$ times a $(p+1)$-th power. The exponent $p+1$ can be replaced by each of its divisors $\mu\ge2$, if
the factor is not a $\mu$-th power. This gives admissible polynomials for every $q$, without any computation. For odd
$p$ one can take $\mu=2$. Then one obtains, for every $h$ and every $k\le N$, codes that are not in
Theorem~\ref{thm:main}; among them is the code of length $q^2+1$ with $k=N$, the case that is excluded in
Theorem~\ref{thm:main}(c).

\begin{proposition}\label{prop:power}
Let $p$ be a prime, $h\ge1$, $q=p^h$ and $N=(q^2-1)/(p+1)$. Let $\mu\ge2$ be a divisor of $p+1$. Then there are
elements of $\F_{q^2}^\times$ that are not $\mu$-th powers in $\F_{q^2}$. Let $c$ be such an element.
\begin{enumerate}
\item[(a)] Let $1\le k\le N+1$, $D=(p+1)(N+1-k)$ and $r=D/\mu$, and let $F\in\F_{q^2}[x]$ be a nonzero polynomial of
degree at most $r$. Then the polynomial $G=c\,F^{\mu}$ is admissible for $k$. It has $q^2+1-z$ nonzero values, where
$z$ is the number of elements $t\in\F_{q^2}$ with $F(t)=0$ if $\deg F=r$, and this number plus one if $\deg F<r$.
\item[(b)] Let $k$ and $n$ be integers with $1\le k\le N+1$ and
\[
q^2+1-\frac{(p+1)(N+1-k)}{\mu}\ \le\ n\ \le\ q^2+1 ,
\]
and let $n\ne q^2+1$ if $k=N$ and $\mu=p+1$. Then there exists a pure QMDS stabilizer code over $\F_q$ with
$\F_p$-linear stabilizer and parameters $\qc{n}{n-2k}{k+1}{q}$.
\item[(c)] Let $V\subseteq\F_{q^2}$ be an $\F_p$-subspace with $|V|=p^m$, and let $s\ge0$ and $k\ge1$ be integers with
\[
\mu s+(p+1)(k-1)\le p^m-2 .
\]
Then there exists a pure QMDS stabilizer code over $\F_q$ with $\F_p$-linear stabilizer and parameters
$\qc{p^m-s}{p^m-s-2k}{k+1}{q}$.
\end{enumerate}
\end{proposition}

\begin{proof}
The group $\F_{q^2}^\times$ is cyclic of order $q^2-1=(p+1)N$, and $\mu$ divides $p+1$. So the $\mu$-th powers form a
subgroup $P_\mu$ of index $\mu\ge2$ in $\F_{q^2}^\times$, and there are elements of $\F_{q^2}^\times$ outside $P_\mu$.
Moreover $P\subseteq P_\mu$, because $a^{p+1}=(a^{(p+1)/\mu})^{\mu}$. As $c\notin P_\mu$, we have
$c\,u^{\mu}\notin P_\mu$ for all $u\in\F_{q^2}^\times$, and therefore
\begin{equation}\label{eq:cumu}
c\,u^{\mu}\notin P\qquad\text{for all }u\in\F_{q^2}^\times .
\end{equation}

(a) As $\mu$ divides $p+1$, the number $r$ is an integer, and $\deg G=\mu\deg F\le\mu r=D$. Let $t\in\F_{q^2}$. If
$F(t)=0$, then $G(t)=0$; otherwise $G(t)=c\,F(t)^{\mu}$ does not lie in $P$, by \eqref{eq:cumu}. The value of $G$ at
$\infty$ is the coefficient of $x^D$ in $G$. This is $c\,f_r^{\,\mu}$, where $f_r$ is the coefficient of $x^r$ in $F$.
It is zero if $\deg F<r$, and otherwise it does not lie in $P$, again by \eqref{eq:cumu}. So $G$ is admissible for
$k$, and its value is zero exactly at the zeros of $F$ in $\F_{q^2}$, and at $\infty$ if $\deg F<r$.

(b) Put $r=(p+1)(N+1-k)/\mu$ and $z=q^2+1-n$; then $0\le z\le r$. By (a) and Theorem~\ref{thm:other} it suffices to
find a polynomial $F$ of degree $r$ that has exactly $z$ zeros in $\F_{q^2}$. If $z\ge1$, choose $z$ different
elements $a_1,\dots,a_z$ of $\F_{q^2}$, which is possible because $z\le r\le(q^2-1)/2$, and take
\[
F=(x-a_1)^{r-z+1}(x-a_2)\cdots(x-a_z).
\]
Let $z=0$. If $r=0$, take $F=1$. If $r\ge2$, take for $F$ a polynomial of degree $r$ without zeros in $\F_{q^2}$: for
example $(x^2+x-\gamma)^a$ if $r=2a$, and $(x^2+x-\gamma)^a(x^3-x-\gamma')$ if $r=2a+3$, with the elements $\gamma$
and $\gamma'$ of Step~4 of the proof of Theorem~\ref{thm:main}, or an irreducible polynomial of degree $r$. The case
$z=0$, $r=1$ remains. Here $(p+1)(N+1-k)=\mu\le p+1$, so $k=N$ and $\mu=p+1$, and $n=q^2+1$: this is the case that is
excluded in (b). (In this case no polynomial $F$ of degree at most $1$ has $z=0$.)

(c) Let $\Delta_V$ and $M_V$ be as in \eqref{eq:Gthm}. We have seen there that $\deg M_V=q^2-p^m$, that
$M_V(t)=-\Delta_V^{-1}$ for $t\in V$, and that $M_V(t)=0$ for $t\in\F_{q^2}\setminus V$. The assumption gives
$s\le(p^m-2)/\mu<p^m$, so there is a set $Z\subseteq V$ with $|Z|=s$. Put
\[
F=\prod_{z\in Z}(x-z)\qquad\text{and}\qquad G=-c\,\Delta_V\,M_V\,F^{\mu}.
\]
Then $G(t)=c\,F(t)^{\mu}$ for $t\in V$; this is zero for $t\in Z$, and it does not lie in $P$ for $t\in V\setminus Z$,
by \eqref{eq:cumu}. For $t\in\F_{q^2}\setminus V$ we have $G(t)=0$. The assumption also gives
$(p+1)(k-1)\le p^m-2<q^2-1=(p+1)N$, so $k\le N$. Let $D=(p+1)(N+1-k)=q^2-1-(p+1)(k-1)$. Then
\[
\deg G=q^2-p^m+\mu s\le q^2-2-(p+1)(k-1)=D-1 .
\]
So the value of $G$ at $\infty$ is zero, $G$ is admissible for $k$, and its nonzero values are the values at the
$p^m-s$ points of $V\setminus Z$. Now Theorem~\ref{thm:other} gives the code.
\end{proof}

\paragraph{Comparison with Theorem~\ref{thm:main}.} Let $\mu=p+1$. Then $c$ is an arbitrary element of
$\F_{q^2}^\times\setminus P$, the polynomials $c\,F^{p+1}$ and $-c\,\Delta_VM_VF^{p+1}$ have the form
\eqref{eq:Gthm}, part (b) of the proposition is Theorem~\ref{thm:main}(a)--(c), and part (c) is
Theorem~\ref{thm:main}(d). For $p=2$ this is the only case, because $p+1=3$ is a prime. So for even $q$ the
proposition gives nothing new.

Let $p$ be odd. Then one can take $\mu=2$, and $c$ is any non-square of $\F_{q^2}$. For a given $k$, part (b) gives
the lengths
\begin{equation}\label{eq:half}
\frac{q^2+3}{2}+\frac{(p+1)(k-1)}{2}\ \le\ n\ \le\ q^2+1 ,
\end{equation}
whereas Theorem~\ref{thm:main}(a)--(c) gives the lengths $q^2-N+k\le n\le q^2$, and $n=q^2+1$ if $k\ne N$. The lower
end of \eqref{eq:half} is the mean of $q^2+1$ and the bound \eqref{eq:nbound}. So for every $k$, part (b) gives the
upper half of the range of lengths that \eqref{eq:nbound} allows, and Theorem~\ref{thm:main}(a)--(c) gives the upper
$1/(p+1)$ of it. In terms of the three restrictions on the polynomials \eqref{eq:Gthm}: the values of $c\,F^{\mu}$ lie
in the coset $c\,P_\mu$ of the $\mu$-th powers, which is the union of $(p+1)/\mu$ cosets of $P$; and a point that is
removed from the index set is a zero of multiplicity $\mu$, and not $p+1$. So (1) and (2) are relaxed, and (3) is
unchanged. For odd $p$ the choice $\mu=2$ gives all parameters of the proposition; the other divisors $\mu$ of $p+1$
give other polynomials, but no other parameters.

\paragraph{The case $k=N$ at length $q^2+1$.} Let $p$ be odd and $k=N$. Then $D=p+1$, and \eqref{eq:half} is
$q^2+1-(p+1)/2\le n\le q^2+1$. In particular, there is a code
\[
\qc{q^2+1}{q^2+1-2N}{N+1}{q}\qquad\text{for every odd }q .
\]
This is the case $k=N$ that is excluded in Theorem~\ref{thm:main}(c). Hence, if $q$ is odd, there is a code
\mbox{$\qc{q^2+1}{q^2+1-2k}{k+1}{q}$} for every $1\le k\le N+1$. An admissible polynomial for the case $k=N$ is
\[
G=\xi\,\big(x^{(p+1)/2}-\xi\big)^2 ,
\]
where $\xi$ is a primitive element of $\F_{q^2}$. Indeed, $2$ and $(p+1)/2\ge2$ divide $q^2-1$, so $\xi$ is not a
square, and it is not a power with the exponent $(p+1)/2$ either; hence $x^{(p+1)/2}-\xi$ has no zero in $\F_{q^2}$.
This is a polynomial of degree $p+1$ of the kind that is described in Remark~\ref{rem:misc}(a). For $q=3,5,7$ the
code is the code $\qc{q^2+1}{q^2-2q+3}{q}{q}$ of the preceding subsection.

For $h=1$ all codes of the proposition are $\F_q$-linear, and $d=k+1\le q+1$. Let $h\ge2$. The codes of part (b) have
the length $n\ge q^2+1-D/2\ge(q^2+3)/2\ge p^2+2$. So by Remark~\ref{rem:linearother}(a) those with $k\ge2$ are not
equivalent to $\F_q$-linear codes. Those with $k\ge q+1$ have $d\ge q+2$, which is beyond GRS codes \cite{Ball21}.

\paragraph{Example: $q=9$.} Here $p=3$, $N=20$ and $D=4(21-k)$. For $1\le k\le21$, part (b) with $\mu=2$ gives the
lengths $40+2k\le n\le82$. Theorem~\ref{thm:main}(a)--(c) gives the lengths $61+k\le n\le81$, and $n=82$ if
$k\ne20$; the bound \eqref{eq:nbound} is $n\ge4k-2$. In all, the proposition gives codes $\qc{n}{n-2k}{k+1}{9}$ for
$497$ pairs $(n,k)$, and for $235$ of these pairs Theorem~\ref{thm:main} gives no code: $211$ of them come from
part (b), and $24$ more from part (c) with $|V|=9$ or $|V|=27$. For $67$ of the $235$ pairs, $d\ge11=q+2$. For $k=10$
Theorem~\ref{thm:main} gives the lengths $71\le n\le82$, and the proposition gives $60\le n\le82$. For $k=20$
Theorem~\ref{thm:main} gives the length $81$ only, and the proposition gives the lengths $80$, $81$ and $82$: if $\xi$
is a primitive element of $\F_{81}$, then
\[
G=\xi\,(x^2-\xi)^2\qquad\text{and}\qquad G=\xi\,(x^2-x)^2
\]
are admissible for $k=20$. The first polynomial has no zero among the $82$ points, and it gives a code
$\qc{82}{42}{21}{9}$. The second one has the zeros $0$ and $1$, and it gives a code $\qc{80}{40}{21}{9}$. Generators
of the two stabilizers are computed by the Magma code of the next subsection, with the first lines\par
{\footnotesize
\begin{verbatim}
q := 9;  k := 20;  G := func< x, xi | xi*(x^2 - xi)^2 >;
q := 9;  k := 20;  G := func< x, xi | xi*(x^2 - x)^2 >;
\end{verbatim}
}

\subsection{How to compute an example in this more general case}

Generators of the stabilizers of the codes of this section can be written down explicitly. A reader who wants to
compute one of these codes needs the prime power $q$, the number $k$ and an admissible polynomial $G$. For example, take a
polynomial of one of the two tables above, together with one of the values of
$k$ that are given for it. The following algorithm computes the code from these data. It is the procedure of
Remark~\ref{rem:procedure}, with two differences: the points and the coefficients are read off from the values of
$G$, and a map $\sigma_t$ is computed for every coordinate. The algorithm uses only arithmetic in the field
$\F_{q^2}$, and it involves no search.

We recall the notation: $q=p^h$, $N=(q^2-1)/(p+1)$, $\tr(a)=a+a^p+\dots+a^{p^{h-1}}$ for $a\in\F_q$,
$\Tr(a)=a+a^p+\dots+a^{p^{2h-1}}$ for $a\in\F_{q^2}$, and
\[
\Omega_\beta(x,y)=\Tr\big(\beta\,(xy^p-x^py)\big)\qquad\text{for }\beta,x,y\in\F_{q^2}.
\]
The values of $\tr$, $\Tr$ and $\Omega_\beta$ are elements of $\F_p$.

\smallskip
\noindent\emph{Input:} a prime power $q=p^h$, an integer $k$ with $1\le k\le N+1$, and a polynomial $G$ with
coefficients in $\F_{q^2}$.

\noindent\emph{Output:} a number $n$ and $2hk$ vectors in $\F_q^{2n}$, which form an $\F_p$-basis of the stabilizer $S$
of a pure code $\qc{n}{n-2k}{k+1}{q}$; or the answer that $G$ is not admissible for $k$.

{\setlength{\leftmargini}{4.4em}
\begin{enumerate}
\renewcommand{\labelenumi}{\emph{Step \arabic{enumi}.}}
\item \emph{The fields.} Choose an irreducible polynomial $g\in\F_p[x]$ of degree $2h$, and compute in
$\F_{q^2}=\F_p[\xi]/(g(\xi))$; every element of $\F_{q^2}$ is $\sum_{i=0}^{2h-1}d_i\xi^i$ with unique $d_i\in\F_p$. The
field $\F_q$ consists of the elements $a$ with $a^q=a$. Choose an $\F_p$-basis $a_1,\dots,a_h$ of $\F_q$, and compute
the elements $a_1^*,\dots,a_h^*$ of $\F_q$ with $\tr(a_ia_j^*)=1$ for $i=j$ and $\tr(a_ia_j^*)=0$ for $i\ne j$: if
$(c_{jl})$ is the inverse of the $h\times h$ matrix $(\tr(a_ia_l))_{i,l}$ over $\F_p$, then $a_j^*=\sum_lc_{jl}a_l$.
\item \emph{The values of $G$.} Put $D=(p+1)(N+1-k)$. If $G=0$ or $\deg G>D$, stop: $G$ is not admissible for $k$.
Otherwise compute the value $G(t)$ for each of the $q^2$ elements $t$ of $\F_{q^2}$, and let $G(\infty)$ be the
coefficient of $x^D$ in $G$; so $G(\infty)=0$ if $\deg G<D$.
\item \emph{The test.} For each of these $q^2+1$ values $\beta$ that is not zero, compute $\beta^N$. If $\beta^N=1$
for one of them, stop: $G$ is not admissible for $k$. (A nonzero element $\beta$ of $\F_{q^2}$ is a $(p+1)$-th power
if and only if $\beta^N=1$.)
\item \emph{The points and the coefficients.} Let $I$ be the set of the points $t\in\F_{q^2}\cup\{\infty\}$ with
$G(t)\ne0$, let $n$ be the number of these points, and put $\beta_t=G(t)$ for $t\in I$. The code has length $n$, and
its coordinates are labelled by the elements of $I$.
\item \emph{The maps $\sigma_t$.} For each $t\in I$ do the following, with $\beta=\beta_t$. Start with the list
$L=(1,\xi,\dots,\xi^{2h-1})$. Let $\varepsilon_1$ be the first element of $L$, let $w$ be the first element of $L$
with $\Omega_\beta(\varepsilon_1,w)\ne0$, and put $\eta_1=\Omega_\beta(\varepsilon_1,w)^{-1}w$. Remove $\varepsilon_1$
and $w$ from $L$, and replace every other element $v$ of $L$ by
\[
v-\Omega_\beta(v,\eta_1)\,\varepsilon_1-\Omega_\beta(\varepsilon_1,v)\,\eta_1 .
\]
Do the same with the new list, which has two elements less; this gives $\varepsilon_2$ and $\eta_2$. Continue until
the list is empty. The result are elements $\varepsilon_1,\dots,\varepsilon_h,\eta_1,\dots,\eta_h$ of $\F_{q^2}$, and
$\sigma_t$ is the map
\[
\sigma_t(x)=\Big(\sum_{i=1}^h\Omega_\beta(x,\eta_i)\,a_i,\ \sum_{i=1}^h\Omega_\beta(\varepsilon_i,x)\,a_i^*\Big)
\in\F_q^2\qquad(x\in\F_{q^2}).
\]
\item \emph{The generators.} For each $j\in\{0,\dots,k-1\}$ and each $i\in\{0,\dots,2h-1\}$ write down the vector with
the following $n$ coordinates: the coordinate $t\in I$, $t\ne\infty$, is the pair $\sigma_t(\xi^i\,t^j)$, where
$t^0=1$ also for $t=0$; and if $\infty\in I$, the coordinate $\infty$ is $\sigma_\infty(\xi^i)$ for $j=k-1$ and
$(0,0)$ for $j<k-1$. These $2hk$ vectors are the output. A vector $(x_t,z_t)_{t\in I}$ stands for the operator
$\bigotimes_{t\in I}X(x_t)Z(z_t)$.
\item \emph{Checks (optional).} The result can be confirmed by linear algebra over $\F_p$: (1) any two generators
$(x_t,z_t)_{t\in I}$ and $(x'_t,z'_t)_{t\in I}$ satisfy $\sum_{t\in I}\tr(x_tz'_t-z_tx'_t)=0$; (2) the $2hk$ generators are
linearly independent over $\F_p$; (3) for every set of $k$ coordinates, the generators are still linearly independent
over $\F_p$ when all other coordinates are deleted. These are the checks (1)--(3) of
Section~\ref{sec:verification}.
\end{enumerate}}

\emph{Why the result is correct.} If the algorithm does not stop in Step~2 or in Step~3, then $G$ is admissible for
$k$. By \eqref{eq:Gcond} and \eqref{eq:nbound} the set $I$ and the coefficients $\beta_t$ of Step~4 satisfy $n\ge k$
and the conditions (i) and (ii) of Proposition~\ref{prop:code}. By (i) and Lemma~\ref{lem:omega} the forms
$\Omega_{\beta_t}$ are nondegenerate. So Step~5 is Step~1 of the proof of Lemma~\ref{lem:isometry}: an element $w$
exists every time, and the maps $\sigma_t$ satisfy \eqref{eq:sigma}, as in Step~3 of Remark~\ref{rem:procedure}. The
polynomials $\xi^ix^j$ of Step~6 form an $\F_p$-basis of $\mathcal P_k$, and the vector that belongs to $i$ and $j$ is
the word $(\sigma_t(f(t)))_{t\in I}$ with $f=\xi^ix^j$, where $f(\infty)$ is the coefficient of $x^{k-1}$ in $f$. Hence
the output is an $\F_p$-basis of the code $S$ of \eqref{eq:code}, and by Proposition~\ref{prop:code} this code is the
stabilizer of a pure code $\qc{n}{n-2k}{k+1}{q}$. By Lemma~\ref{lem:infoset} the three checks of Step~7 prove the same
once more for the vectors that were computed.

\emph{The input.} (a) A polynomial $G\ne0$ is admissible for $k$ if and only if its values on $\F_{q^2}$ are zero or
not $(p+1)$-th powers, $\deg G\le D$, and, in the case $\deg G=D$, its leading coefficient is not a $(p+1)$-th power.
So it is then admissible for every smaller $k$ as well. If $\deg G<D$, the points, the coefficients and the maps
$\sigma_t$ are the same for every smaller number $k'$, and the generators for $k'$ are the first $2hk'$ of the
generators for $k$. In this way one polynomial of the tables gives the codes for several $k$. 

(b) Coefficients that are equal have the same map $\sigma_t$, so Step~5 is
needed only once for every value of $G$. 

(c) If a set $I\subseteq\F_{q^2}$ and coefficients $\beta_t$ are given in
place of a polynomial, as for the code $\qc{3}{1}{2}{4}$ above, take
\[
G=\sum_{t\in I}\beta_t\,\big(1-(x-t)^{q^2-1}\big);
\]
the polynomial $1-(x-t)^{q^2-1}$ has the value $1$ at $t$ and the value $0$ at all other elements of $\F_{q^2}$. For
the points $0,1,\xi$ of $\F_{16}$ and the coefficients $\xi,\xi^2,\xi^5$ this is the polynomial
\[
G=\xi x^{15}+\xi^2(x+1)^{15}+\xi^5(x+\xi)^{15},
\]
which has degree $14$. 

(d) For the polynomials \eqref{eq:Gthm} the
algorithm gives codes of Theorem~\ref{thm:main}. The maps $\sigma_t$ of Step~5 may differ from those of
Remark~\ref{rem:procedure}; by that remark, codes that differ only in the choice of the isometries $\sigma_t$ are
equivalent.

\paragraph{Example: $\qc{13}{5}{5}{4}$.} Let $q=4$, $k=4$ and $G=x+\xi x^3+x^4+\xi^7x^5$, the polynomial for $n=13$ of
the table for $q=4$.

\emph{Step 1} is Step~1 of the example in Section~\ref{sec:verification}: $\F_{16}=\F_2[\xi]/(\xi^4+\xi+1)$,
$\omega=\xi^5$, $a_1=1$, $a_2=\omega$, $a_1^*=\omega^2$ and $a_2^*=1$.

\emph{Steps 2--4.} Here $N=5$ and $D=6$, so $\deg G=5<D$ and $G(\infty)=0$. The values of $G$ on $\F_{16}$ are
\[
\setlength{\arraycolsep}{3.4pt}
\begin{array}{c|cccccccccccccccc}
t&0&1&\xi&\xi^2&\xi^3&\xi^4&\xi^5&\xi^6&\xi^7&\xi^8&\xi^9&\xi^{10}&\xi^{11}&\xi^{12}&\xi^{13}&\xi^{14}\\\hline
G(t)&0&\xi^{14}&\xi^{13}&\xi^{11}&\xi^7&\xi^4&\xi^5&\xi^{11}&\xi&\xi&0&\xi^{13}&0&\xi^{10}&\xi^{11}&\xi^{11}
\end{array}
\]
The fifth power of each of the $13$ nonzero values is $\omega$ or $\omega^2$, and not $1$: their exponents are not
divisible by $3$. So $G$ is admissible, $I=\F_{16}\setminus\{0,\xi^9,\xi^{11}\}$, $n=13$, and the coefficients
$\beta_t$ are the nonzero values of the table.

\emph{Step 5.} For $t=1$ the coefficient is $\beta=\xi^{14}$. One finds
$\Omega_\beta(1,\xi^2)=\Omega_\beta(\xi,\xi^2)=\Omega_\beta(\xi,\xi^3)=1$ and $\Omega_\beta(\xi^i,\xi^j)=0$ for the
other three pairs $i<j$. The list $L=(1,\xi,\xi^2,\xi^3)$ gives $\varepsilon_1=1$, $w=\xi^2$ and $\eta_1=\xi^2$. The
element $v=\xi$ is replaced by $\xi+1$, because $\Omega_\beta(\xi,\eta_1)=1$ and $\Omega_\beta(\varepsilon_1,\xi)=0$,
and $v=\xi^3$ is not changed. The new list $(\xi+1,\xi^3)$ gives $\varepsilon_2=\xi+1$ and $\eta_2=\xi^3$. So
$\sigma_1$ is the $\F_2$-linear map with
\[
\sigma_1(1)=(1,0),\qquad\sigma_1(\xi)=(\omega^2,0),\qquad\sigma_1(\xi^2)=(0,\omega^2),\qquad\sigma_1(\xi^3)=(0,1).
\]
For $t=\xi^7$ and $t=\xi^8$ the coefficient is $\xi$, and $\sigma_t$ is the map $\sigma$ of the example in
Section~\ref{sec:verification}. The other maps are computed in the same way.

\emph{Step 6.} There are $2hk=16$ generators. In the following listing they are arranged in four groups, for
$j=0,1,2,3$ from top to bottom, and the four rows of every group belong to $\xi^i=1,\ \xi,\ \xi^2,\ \xi^3$. The
coordinates are, from left to right,
\[
t=1,\ \xi,\ \xi^4,\ \xi^2,\ \xi^8,\ \xi^5,\ \xi^{10},\ \xi^3,\ \xi^{14},\ \xi^7,\ \xi^6,\ \xi^{13},\ \xi^{12};
\]
this is the order of the integers $1,\dots,9,11,12,13,15$ that encode these elements as in the example in
Section~\ref{sec:verification}. As there, the elements $0,1,\omega,\omega^2$ of $\F_4$ are printed \texttt{0 1 w W},
and a row $x\,|\,z$ is the operator $X(x_1)Z(z_1)\otimes\cdots\otimes X(x_{13})Z(z_{13})$. The first column of the
first group shows the four values of $\sigma_1$ given above.
\begin{verbatim}
1111111111111 | 0000000000000
W00w0W00w0www | 0WW0W0WW0W000
0WW0W0Ww0W001 | W0WWW100WWWW1
0101101011110 | 11wwwW1wwwwwW

1010wWw00010w | 0WWWW1Www111w
WWW110w11ww00 | 000w1wwW0Wwww
01WWwwWww1111 | W1100WwW01W0W
011ww1Ww0wWw1 | 1W1Ww11wW0w00

1WwW0wWw00wWw | 00W0W1Ww1w11W
W10wWWw1010ww | 011WWw11w0111
01w11w0W1000W | WW01www00Ww1w
0WWw11w0wW10w | 1WwwWw010W0ww

11w11110ww1W1 | 01w1100111www
W1wwwW0W00WWW | 0W1w00WW110WW
0W11w0Ww0wwW0 | WWwWw101wWW11
0w1WW01W111ww | 110wwW110111W
\end{verbatim}

\emph{Step 7.} All pairs of rows commute, the rows are linearly independent over $\F_2$, and each of the
$\binom{13}{4}=715$ sets of four coordinates is an information set. In addition, the weight distributions were
computed: $S$ has $4290$, $7020$, $26325$ and $27900$ words of the weights $10$, $11$, $12$ and $13$, and $S^\perp$ has
no words of the weights $1,\dots,4$ and $19305$ words of the weight $5$. By (a), the first twelve rows generate the
stabilizer of the code $\qc{13}{7}{4}{4}$, which belongs to $k=3$.

\paragraph{Magma code.} The following code for Magma~\cite{BCP97} carries out Steps~1--7. Only its first two lines
have to be changed. They contain $q$, $k$ and the polynomial $G$, which is written as an expression in \texttt{x} and
\texttt{xi}, where \texttt{xi} stands for the element $\xi$ of Step~1. The code makes the same choices as the code of
Section~\ref{sec:verification}. The polynomial $g$ is the first primitive polynomial of degree $2h$ over $\F_p$ in the
order described there; this is $x^4+x+1$ for $q=4$ and $x^6+x+1$ for $q=8$, so the polynomials of this section can be
entered as they are printed, with \texttt{xi\textasciicircum5} for $\omega$ if $q=4$ and
\texttt{xi\textasciicircum21} for $\omega$ if $q=8$. The basis of $\F_q$ is $a_i=(\xi^{q+1})^{i-1}$. The elements of
$\F_{q^2}$ are numbered $0,\dots,q^2-1$, where an integer stands for the element $\sum_id_i\xi^i$ given by its digits
$d_i$ in base $p$; the coordinates are the points of $I\cap\F_{q^2}$ in the order of their numbers, followed by
$\infty$ if $\infty\in I$; and the generators are printed in the format of Section~\ref{sec:verification}.

The code prints $n$, the numbers of the points of $I$, the exponents $e$ of the coefficients $\beta_t=\xi^e$, and the
generators. It stops with a message if $G$ is not admissible for $k$. In addition to Step~7 it checks the conditions
(i) and (ii) of Proposition~\ref{prop:code} directly, with the sums $A_e$, and the property \eqref{eq:sigma} of every
map $\sigma_t$; it computes the weight distributions of check~(4) of Section~\ref{sec:verification}; and it prints
whether $S$ is $\F_q$-linear. As in the code there,
check~(3) is done for all sets of $k$ coordinates if their number is at most $10^5$ and for $1000$ random sets
otherwise, check~(4) is done if $S$ has at most $5\cdot10^6$ elements, every check is an \texttt{assert} statement,
and the last line of the output, ``All checks passed'', is printed only if all checks hold. With the two lines as
they are printed below, the code computes the example above and prints its listing. Other possible first lines are,
for example,

{\footnotesize
\begin{verbatim}
q := 4;  k := 4;   G := func< x, xi | x^2 + x^4 + xi^5*x^5 >;
q := 4;  k := 1;   G := func< x, xi | xi*x^15 + xi^2*(x + 1)^15 + xi^5*(x + xi)^15 >;
q := 8;  k := 19;  G := func< x, xi | xi*(x^8 + x) >;
q := 8;  k := 19;  G := func< x, xi | (x^4 + x)*(x^2 + xi^21*x + 1)^2 >;
\end{verbatim}
}

\noindent for the codes $\qc{12}{4}{5}{4}$, $\qc{3}{1}{2}{4}$, $\qc{56}{18}{20}{8}$ and $\qc{60}{22}{20}{8}$. The file
\texttt{polys\_q8\_magma.txt} of the supplementary material contains such lines for the $51$ polynomials of the file
\texttt{polys\_q8.txt}. The code was tested with Magma V2.30-1. Its output was compared with a second, independent
implementation of the algorithm: for the polynomials of the two tables above with all values of $k$ given there, for
the $51$ polynomials of the file with $k=K(n)$, and for further polynomials with $q\in\{2,3,5,7,9,16,27\}$, among them
polynomials of degree $D$, for which $\infty\in I$. In all cases the points, the coefficients and the generators
agree. On the Magma online calculator the code runs for less than a second for the codes over $\F_4$ of this section,
and for about three seconds for $\qc{61}{23}{20}{8}$.

\newpage

{\footnotesize
\begin{verbatim}
q := 4;  k := 4;                                    // change these two lines: q, k and the
G := func< x, xi | x + xi*x^3 + x^4 + xi^7*x^5 >;   // polynomial G (xi is defined in Step 1)

// Generators of the stabilizer of the code [[n, n-2k, k+1]]_q that Proposition 3.4 gives for the
// polynomial G: the coordinates are the points where the value of G is not zero, and these
// values are the coefficients.  The steps are those of the algorithm in the text.

try         // the first error or failed check ends the computation, see the last lines

fac := Factorization(q);
error if #fac ne 1, "q is not a prime power";
p := fac[1][1];  h := fac[1][2];
N := (q^2 - 1) div (p + 1);
error if k lt 1 or k gt N + 1, "k must satisfy 1 <= k <= N + 1";
D := (p + 1)*(N + 1 - k);               // the largest degree that G may have

// Step 1: F_{q^2} = F_p[xi]/(g), where g is the first primitive polynomial
// x^(2h) + sum_i c_i x^i in the order of the integers sum_i c_i p^i;
// F_q has the basis a[i] = w^(i-1) and the dual basis ad[i]
Fp := GF(p);
R<x> := PolynomialRing(Fp);
l := 0;
repeat
    l +:= 1;
    g := x^(2*h) + R ! [ Fp | (l div p^i) mod p : i in [0..2*h-1] ];
until IsPrimitive(g);
F<xi> := ext< Fp | g >;
w := xi^(q+1);
a := [ w^(i-1) : i in [1..h] ];
tr := func< u | &+[ u^(p^i) : i in [0..h-1] ] >;        // the trace F_q -> F_p
Tr := func< u | &+[ u^(p^i) : i in [0..2*h-1] ] >;      // the trace F_{q^2} -> F_p
Mi := Matrix(Fp, h, h, [ Fp | tr(a[i]*a[j]) : i, j in [1..h] ])^-1;
ad := [ &+[ (F ! Mi[i][j]) * a[j] : j in [1..h] ] : i in [1..h] ];
assert forall{ <i, j> : i, j in [1..h] | tr(a[i]*ad[j]) eq (i eq j select 1 else 0) };

// Steps 2 and 3: the values of G at the q^2 elements of F_{q^2} and at infinity; the element
// number j (j = 0, ..., q^2-1) is sum_i (digit i of j in base p) xi^i.  No nonzero value u may
// be a (p+1)-th power, that is, satisfy u^N = 1
PF<x> := PolynomialRing(F);             // from now on x is the variable of the polynomial G
Gx := PF ! G(x, xi);
error if Gx eq 0 or Degree(Gx) gt D, "G is zero, or its degree is larger than D = (p+1)(N+1-k)";
elts := [ &+[ F | ((j div p^i) mod p) * xi^i : i in [0..2*h-1] ] : j in [0..q^2-1] ];
val := [ Evaluate(Gx, t) : t in elts ];
valinf := Coefficient(Gx, D);           // the value of G at infinity
error if exists{ u : u in val cat [valinf] | u ne 0 and u^N eq 1 },
      "a value of G is a (p+1)-th power, so G is not admissible";

// Step 4: the coordinates are the points where the value of G is not zero, and these values
// are the coefficients; T: the nf finite points, beta: the coefficients of all n points
num := [ j : j in [1..q^2] | val[j] ne 0 ];
T := [ elts[j] : j in num ];
infty := valinf ne 0;                   // is infinity a coordinate?
beta := [ val[j] : j in num ] cat (infty select [valinf] else []);
nf := #T;  n := #beta;
printf "p = %o, h = %o, g = %o, N = %o, D = %o, deg G = %o\n", p, h, g, N, D, Degree(Gx);
printf "n = %o: the code [[%o,%o,%o]]_%o\n", n, n, n-2*k, k+1, q;
print "numbers of the points:", [ j-1 : j in num ];
if infty then print "and the point infinity (the last coordinate)"; end if;
print "exponents e of the coefficients xi^e:", [ Log(xi, u) : u in beta ];
// conditions (i) and (ii) of Proposition 3.4, checked directly
assert n ge k and forall{ u : u in beta | u ne 0 and u^N ne 1 };
Asum := func< e | &+[ beta[i] * T[i]^e : i in [1..nf] ] >;
emax := (p+1)*(k-1);
assert forall{ e : e in { i + p*j : i, j in [0..k-1] } | e eq emax or Asum(e) eq 0 };
assert Asum(emax) eq -valinf;

// Step 5: for every coordinate r the elements EPS[r][i], ETA[r][i] for the form Omega_c with
// c = beta[r], and the map sigma_t of this coordinate: sigma(r, u)
Omega := func< c, u, v | Tr(c*(u*v^p - u^p*v)) >;
SympBasis := function(c)
    L := [ xi^i : i in [0..2*h-1] ];
    eps := [ F | ];  eta := [ F | ];
    while #L gt 0 do
        e := L[1];
        j := Min([ i : i in [2..#L] | Omega(c, e, L[i]) ne 0 ]);
        f := L[j] / Omega(c, e, L[j]);
        Append(~eps, e);  Append(~eta, f);
        L := [ F | L[i] - Omega(c, L[i], f)*e - Omega(c, e, L[i])*f : i in [2..#L] | i ne j ];
    end while;
    return eps, eta;
end function;
EPS := [];  ETA := [];
for c in beta do
    eps, eta := SympBasis(c);
    Append(~EPS, eps);  Append(~ETA, eta);
end for;
sigma := func< r, u | < &+[ Omega(beta[r], u, ETA[r][i]) * a[i] : i in [1..h] ],
                        &+[ Omega(beta[r], EPS[r][i], u) * ad[i] : i in [1..h] ] > >;
b := func< u, v | tr(u[1]*v[2] - u[2]*v[1]) >;          // the form b on F_q^2
B := [ xi^i : i in [0..2*h-1] ];                        // the basis of F_{q^2} over F_p
assert forall{ <r, u, v> : r in [1..n], u, v in B |
                 b(sigma(r, u), sigma(r, v)) eq Omega(beta[r], u, v) };

// Step 6: the generators (sigma_t(c t^j))_t, with sigma_t(c) or (0,0) at the point infinity
dimS := 2*h*k;                          // the dimension of S over F_p
X := [];  Z := [];                      // X[r], Z[r]: the x-part and the z-part of generator r
for j in [0..k-1] do
    for c in B do
        vals := [ sigma(r, c * T[r]^j) : r in [1..nf] ];
        if infty then                   // the last coordinate is the point infinity
            Append(~vals, sigma(n, j eq k-1 select c else F!0));
        end if;
        Append(~X, [ v[1] : v in vals ]);  Append(~Z, [ v[2] : v in vals ]);
    end for;
end for;
// the element sum_i d_i w^(i-1) of F_q, 0 <= d_i < p, is printed as the symbol with the number
// sum_i d_i p^(i-1) in syms (counted from 0); for q = 4: 0, 1, w, w^2 are printed 0 1 w W
digits := func< u | [ Fp | tr(u*ad[i]) : i in [1..h] ] >;
syms := q eq 4 select "01wW" else "0123456789ABCDEFGHIJKLMNOPQRSTUVWXYZ";
sym := function(u)
    j := Seqint([ Integers() | d : d in digits(u) ], p);
    return q le #syms select syms[j+1] else " " cat IntegerToString(j);
end function;
rowstring := func< r | (&cat[sym(u) : u in X[r]]) cat " | " cat (&cat[sym(u) : u in Z[r]]) >;
for r in [1..dimS] do
    print rowstring(r);
    if r mod (2*h) eq 0 then print ""; end if;
end for;

// Step 7, check (1): all pairs of generators commute
symp := func< r1, r2 | &+[ tr(X[r1][i]*Z[r2][i] - Z[r1][i]*X[r2][i]) : i in [1..n] ] >;
assert forall{ <r1, r2> : r1, r2 in [1..dimS] | symp(r1, r2) eq 0 };

// check (2): the generators are linearly independent over F_p
rowdigits := func< xr, zr | &cat[ digits(xr[i]) cat digits(zr[i]) : i in [1..n] ] >;
Gb := Matrix(Fp, dimS, 2*h*n, &cat[ rowdigits(X[r], Z[r]) : r in [1..dimS] ]);
assert Rank(Gb) eq dimS;                // coordinate i is the columns 2h(i-1)+1, ..., 2hi

// check (3): every k coordinates form an information set; this is checked for all sets of
// k coordinates if there are at most 10^5 of them, and for 1000 random sets otherwise
if Binomial(n, k) le 10^5 then
    sets := Subsets({1..n}, k);
else
    sets := [];
    for i in [1..1000] do
        I := { Integers() | };
        while #I lt k do Include(~I, Random(1, n)); end while;
        Append(~sets, I);
    end for;
end if;
for I in sets do
    cols := &cat[ [2*h*(i-1)+1 .. 2*h*i] : i in I ];
    assert Rank(Submatrix(Gb, [1..dimS], cols)) eq dimS;
end for;

// check (4), if |S| <= 5*10^6: the weights in S and in S^perp (MacWilliams transform)
if p^dimS le 5*10^6 then
    W := VectorSpace(F, n);             // (x,z) -> x + xi z is a bijection F_q^2 -> F_{q^2}
    gens := [ W ! [ X[r][i] + xi*Z[r][i] : i in [1..n] ] : r in [1..dimS] ];
    wt := [ 0 : i in [0..n] ];  wt[1] := 1;     // wt[i+1]: number of elements of S of weight i
    v := W ! 0;
    for j := 1 to p^dimS - 1 do         // v runs through S without 0 (a Gray code)
        v +:= gens[Valuation(j, p) + 1];
        wt[Weight(v) + 1] +:= 1;
    end for;
    Kraw := func< j, i | &+[ Integers() |
                (-1)^l * (q^2-1)^(j-l) * Binomial(i, l) * Binomial(n-i, j-l)
                : l in [Max(0, j-(n-i)) .. Min(i, j)] ] >;
    wd := [ (&+[ wt[i+1] * Kraw(j, i) : i in [0..n] ]) div p^dimS : j in [0..n] ];
    print "weights 0..n in S     :", wt;
    print "weights 0..n in S^perp:", wd;        // wd[j+1]: the number of elements of weight j
    assert &+wt eq p^dimS and &+wd eq p^(2*h*n - dimS);
    assert forall{ j : j in [1..n-k] | wt[j+1] eq 0 };
    assert wd[1] eq 1 and forall{ j : j in [1..k] | wd[j+1] eq 0 };
    assert k eq n or wd[k+2] eq (q^2-1)*Binomial(n, k+1);
end if;

// check (5): S is F_q-linear if and only if w*S is contained in S
Gw := Matrix(Fp, dimS, 2*h*n,
             &cat[ rowdigits([ w*u : u in X[r] ], [ w*u : u in Z[r] ]) : r in [1..dimS] ]);
print "S is F_q-linear:", Rank(VerticalJoin(Gb, Gw)) eq dimS;
printf "All checks passed: S is the stabilizer of a pure [[%o,%o,%o]]_%o code.\n",
       n, n-2*k, k+1, q;
catch err
    print "Stopped:", err`Object;
    print err`Position;
end try;
\end{verbatim}
}

\subsection*{Computations}

\paragraph{$q=4$.} For $k=4,5,6$ all $16^{D+1}$ polynomials $G$ of degree at most $D=3(6-k)$ over $\F_{16}$ were
enumerated. The admissible ones are: $10$ polynomials for $k=6$, all with $n=17$; $170$ polynomials for $k=5$, all
with $n=16$; and $6800$, $10200$, $61200$, $184960$, $113390$ and $130400$ polynomials for $k=4$ with $n=11$, $12$,
$13$, $15$, $16$ and $17$, respectively. For $k\in\{5,6\}$, and for $k=4$ and $n\le15$, the same numbers were obtained
in a second way: for every set $I$ the linear equations (ii) were solved, and the solutions with (i) were counted. For
$k=3$ all polynomials of degree at most $9$ with the value zero at $0$, $1$ and $\infty$ were enumerated; they occur
with $n=8,\dots,14$, and every admissible polynomial with $n\le14$ is mapped to one of them by an element of
$\mathrm{PGL}(2,16)$. For $k\le2$, and for $k=3$ and $n\ge15$, every length with $n\ge3k-1$ occurs in
Theorem~\ref{thm:main} or among the $17$ further codes. Each of these $17$ codes was constructed from the coefficients
given above, with the maps $\sigma_t$ of Remark~\ref{rem:procedure}, and verified by the checks (1)--(5) of
Section~\ref{sec:verification}, with all $\binom nk$ subsets in (3) and with the weight distributions in (4); for
example $B_5=19305$ for $\qc{13}{5}{5}{4}$, $B_5=11880$ for $\qc{12}{4}{5}{4}$, $B_5=6930$ for $\qc{11}{3}{5}{4}$ and
$B_4=10725$ for $\qc{13}{7}{4}{4}$. In addition, the functions \texttt{QuantumCode}, \texttt{MinimumWeight} and
\texttt{IsPure} of Magma~\cite{BCP97} (version V2.30-1) were applied to these $17$ stabilizers; they returned the
stated lengths, dimensions and minimum distances, and that the codes are pure. The spaces of tuples of alternating
forms for the length $14$ were computed by linear algebra over $\F_2$, with six coordinates for each form.

\paragraph{$q=8$.} By the two properties of admissible polynomials, for $n\le64$ it suffices to consider admissible
polynomials with $\deg G<D$, and the values of $k$ that occur at the length $n$ are $1,\dots,K(n)$ for some
$K(n)\le(n+1)/3$. The values of $K(n)$ were bounded from above by four complete enumerations. For $k=21$ all $64^4$
polynomials of degree at most $3$ were enumerated; the admissible ones are the $2730$ polynomials $c\,L^3$. For $k=20$
and $k=19$ an admissible polynomial with $n\le62$ has the value zero at three points at least, and it is mapped by an
element of $\mathrm{PGL}(2,64)$ to a polynomial $G=x(x+1)Q$ with $\deg Q\le3$, resp.\ $\deg Q\le6$, which has the value
zero at $0$, $1$ and $\infty$. All these polynomials were enumerated, for $k=19$ up to multiplication by cubes. For
$k=20$ none of them is admissible. For $k=19$ the admissible ones are, up to multiplication by cubes, $128$, $6$, $48$
and $4$ polynomials with $n=56$, $60$, $61$ and $62$, respectively. For $n=54$ and $k=18$ an admissible polynomial with
$\deg G<D$ has degree at most $11$ and ten zeros in $\F_{64}$, so it is $c\prod_{z\in Z}(x-z)$ or
$c\,(x-z_0)\prod_{z\in Z}(x-z)$ with a set $Z$ of ten elements and $z_0\in Z$; up to a map $x\mapsto ax+b$ the set $Z$
contains $0$ and $1$. All $\binom{62}8=3381098545$ such sets were tested, and none gives an admissible polynomial. The
same program, applied to $n=57$, $k=19$ and to $n=60$, $k=20$, confirms that these lengths do not occur. This gives
$K(54)\le17$, $K(n)\le18$ for $57\le n\le59$, $K(n)\le19$ for $60\le n\le62$, $K(63)\le20$ and $K(64)\le21$.

These bounds are attained. For each of the $51$ lengths $n\le61$ at which $K(n)$ is larger than the largest $k$ of
Theorem~\ref{thm:main}, a polynomial $G$ of degree at most $65-3K(n)$ was found that has $n$ nonzero values on
$\F_{64}$, none of them a cube: $10$ of them are polynomials of Remark~\ref{rem:tracenorm}, the polynomials for $n=60$
and $n=61$ come from the enumeration for $k=19$, and the other $39$ were found by a random search among the
polynomials $H\prod_{z\in Z}(x-z)$ with $|Z|=64-n$ and $\deg H\le n+1-3k$. For each of the $51$ polynomials the
conditions (i) and (ii) were checked directly, with the sums $A_e$. Each of the $355$ codes was then constructed with
the maps $\sigma_t$ of Remark~\ref{rem:procedure} and verified by the checks (1), (2), (3) and (5) of
Section~\ref{sec:verification}: check (3) with all $\binom nk$ subsets if this number is at most $5000$ ($61$ codes)
and with $300$ random subsets otherwise ($294$ codes), and check (4), the weight distribution, for the $65$ codes
with $k\le3$. None of the codes with $k\ge2$ is $\F_8$-linear. The functions \texttt{QuantumCode},
\texttt{MinimumWeight} and \texttt{IsPure} of Magma (version V2.30-1) were applied to the eight stabilizers of
$\qc{3}{1}{2}{8}$, $\qc{6}{2}{3}{8}$, $\qc{9}{3}{4}{8}$, $\qc{10}{4}{4}{8}$, $\qc{11}{3}{5}{8}$, $\qc{12}{4}{5}{8}$,
$\qc{13}{5}{5}{8}$ and $\qc{14}{4}{6}{8}$; they returned the stated lengths, dimensions and minimum distances, and that
the codes are pure. For the longer codes the minimum distance was not computed in this way.

\section{Tables for $q=4$ and $q=8$, All Codes and New Codes}\label{sec:q48all}

This section contains tables of all codes over $\F_4$ and $\F_8$ that can be constructed using the results of this article.
The tables also include the lower and upper bound on $d$ as stated in codetables.de, the most recent comprehensive reference point.
For any code parameters not listed there, that we achieve, we mark the code as new.

{\small
\setlength{\LTcapwidth}{\textwidth}
\renewcommand{\arraystretch}{1}
\providecommand{\allcodesvline}{\smash{\rule[\dimexpr-\arraystretch\dp\strutbox-\arrayrulewidth\relax]{\arrayrulewidth}{\dimexpr\arraystretch\ht\strutbox+\extrarowheight+\arraystretch\dp\strutbox+2\arrayrulewidth\relax}}}%
\begin{longtable}{!{\allcodesvline}>{\raggedright\arraybackslash}p{2.4cm}!{\allcodesvline}>{\centering\arraybackslash}p{3.2cm}!{\allcodesvline}>{\centering\arraybackslash}p{1.0cm}!{\allcodesvline}>{\raggedright\arraybackslash}p{2.6cm}!{\allcodesvline}}
\hline
code & codetables bounds & & source\\
\hline
\endfirsthead
\hline
code & codetables bounds & & source\\
\hline
\endhead
\hline
\endfoot
\endlastfoot
$\qc{2}{0}{2}{4}$ & 2--2 &  & Theorem~\ref{thm:main}\\
$\qc{3}{1}{2}{4}$ & 2--2 &  & Theorem~\ref{thm:other}\\
$\qc{4}{2}{2}{4}$ & 2--2 &  & Theorem~\ref{thm:main}\\
$\qc{5}{3}{2}{4}$ & 2--2 &  & Theorem~\ref{thm:main}\\
$\qc{5}{1}{3}{4}$ & 3--3 &  & Theorem~\ref{thm:main}\\
$\qc{6}{4}{2}{4}$ & 2--2 &  & Theorem~\ref{thm:main}\\
$\qc{6}{2}{3}{4}$ & 3--3 &  & Theorem~\ref{thm:other}\\
$\qc{7}{5}{2}{4}$ & 2--2 &  & Theorem~\ref{thm:main}\\
$\qc{7}{3}{3}{4}$ & 3--3 &  & Theorem~\ref{thm:main}\\
$\qc{8}{6}{2}{4}$ & 2--2 &  & Theorem~\ref{thm:main}\\
$\qc{8}{4}{3}{4}$ & 3--3 &  & Theorem~\ref{thm:main}\\
$\qc{8}{2}{4}{4}$ & 4--4 &  & Theorem~\ref{thm:main}\\
$\qc{9}{7}{2}{4}$ & 2--2 &  & Theorem~\ref{thm:other}\\
$\qc{9}{5}{3}{4}$ & 3--3 &  & Theorem~\ref{thm:other}\\
$\qc{9}{3}{4}{4}$ & 4--4 &  & Theorem~\ref{thm:other}\\
$\qc{10}{8}{2}{4}$ & 2--2 &  & Theorem~\ref{thm:other}\\
$\qc{10}{6}{3}{4}$ & 3--3 &  & Theorem~\ref{thm:other}\\
$\qc{10}{4}{4}{4}$ & 4--4 &  & Theorem~\ref{thm:other}\\
$\qc{11}{9}{2}{4}$ & 2--2 &  & Theorem~\ref{thm:other}\\
$\qc{11}{7}{3}{4}$ & 3--3 &  & Theorem~\ref{thm:other}\\
$\qc{11}{5}{4}{4}$ & 4--4 &  & Theorem~\ref{thm:other}\\
$\qc{11}{3}{5}{4}$ & 4--5 & new & Theorem~\ref{thm:other}\\
$\qc{12}{10}{2}{4}$ & 2--2 &  & Theorem~\ref{thm:main}\\
$\qc{12}{8}{3}{4}$ & 3--3 &  & Theorem~\ref{thm:other}\\
$\qc{12}{6}{4}{4}$ & 4--4 &  & Theorem~\ref{thm:other}\\
$\qc{12}{4}{5}{4}$ & 4--5 & new & Theorem~\ref{thm:other}\\
$\qc{13}{11}{2}{4}$ & 2--2 &  & Theorem~\ref{thm:main}\\
$\qc{13}{9}{3}{4}$ & 3--3 &  & Theorem~\ref{thm:main}\\
$\qc{13}{7}{4}{4}$ & 3--4 & new & Theorem~\ref{thm:other}\\
$\qc{13}{5}{5}{4}$ & 4--5 & new & Theorem~\ref{thm:other}\\
$\qc{14}{12}{2}{4}$ & 2--2 &  & Theorem~\ref{thm:main}\\
$\qc{14}{10}{3}{4}$ & 3--3 &  & Theorem~\ref{thm:main}\\
$\qc{14}{8}{4}{4}$ & 4--4 &  & Theorem~\ref{thm:main}\\
$\qc{15}{13}{2}{4}$ & 2--2 &  & Theorem~\ref{thm:main}\\
$\qc{15}{11}{3}{4}$ & 3--3 &  & Theorem~\ref{thm:main}\\
$\qc{15}{9}{4}{4}$ & 3--4 & new & Theorem~\ref{thm:main}\\
$\qc{15}{7}{5}{4}$ & 4--5 & new & Theorem~\ref{thm:main}\\
$\qc{16}{14}{2}{4}$ & 2--2 &  & Theorem~\ref{thm:main}\\
$\qc{16}{12}{3}{4}$ & 3--3 &  & Theorem~\ref{thm:main}\\
$\qc{16}{10}{4}{4}$ & 4--4 &  & Theorem~\ref{thm:main}\\
$\qc{16}{8}{5}{4}$ & 4--5 & new & Theorem~\ref{thm:main}\\
$\qc{16}{6}{6}{4}$ & 5--6 & new & Theorem~\ref{thm:main}\\
$\qc{17}{15}{2}{4}$ & 2--2 &  & Theorem~\ref{thm:main}\\
$\qc{17}{13}{3}{4}$ & 3--3 &  & Theorem~\ref{thm:main}\\
$\qc{17}{11}{4}{4}$ & 3--4 & new & Theorem~\ref{thm:main}\\
$\qc{17}{9}{5}{4}$ & 5--5 &  & Theorem~\ref{thm:main}\\*
$\qc{17}{5}{7}{4}$ & 6--7 & new & Theorem~\ref{thm:main}\\*
$\qc{18}{12}{4}{4}$ & 4--4 &  & Remark~\ref{rem:misc}(c)\\*
\multispan{4}\leaders\hrule height\arrayrulewidth\hfill\cr
\noalign{\nobreak\vskip 6pt}
\caption{All $48$ codes over $\F_4$ obtained in this paper and the tables of Grassl \cite{Grassl} (state of 16 December 2026), one code $\qc{n}{\kappa}{d}{4}$ per line. The column ``codetables bounds'' gives the lower and the upper bound of \cite{Grassl} for the largest minimum distance of a stabilizer code $[\![n,\kappa]\!]_4$; the distance $d$ is equal to the upper bound in all cases. The word ``new'' marks the $10$ codes for which the lower bound is smaller than $d$, so that their parameters do not appear in \cite{Grassl}. The last column names the theorem that gives the code: Theorem~\ref{thm:main} for the $30$ codes of that theorem, and Theorem~\ref{thm:other} for the $17$ further codes of Section~\ref{sec:other}, which are given by Theorem~\ref{thm:other} and not by Theorem~\ref{thm:main}. The code $\qc{18}{12}{4}{4}$ is the code of Remark~\ref{rem:misc}(c).}
\label{tab:q4all}\\*
\noalign{\nobreak\kern0pt}
\end{longtable}
}

{\small
\setlength{\LTcapwidth}{\textwidth}
\renewcommand{\arraystretch}{1}
\providecommand{\allcodesvline}{\smash{\rule[\dimexpr-\arraystretch\dp\strutbox-\arrayrulewidth\relax]{\arrayrulewidth}{\dimexpr\arraystretch\ht\strutbox+\extrarowheight+\arraystretch\dp\strutbox+2\arrayrulewidth\relax}}}%
\begin{longtable}{!{\allcodesvline}>{\raggedright\arraybackslash}p{2.4cm}!{\allcodesvline}>{\centering\arraybackslash}p{3.2cm}!{\allcodesvline}>{\centering\arraybackslash}p{1.0cm}!{\allcodesvline}>{\raggedright\arraybackslash}p{2.6cm}!{\allcodesvline}}
\hline
code & codetables bounds & & source\\
\hline
\endfirsthead
\hline
code & codetables bounds & & source\\
\hline
\endhead
\hline
\endfoot
\endlastfoot
$\qc{2}{0}{2}{8}$ & 2--2 &  & Theorem~\ref{thm:main}\\
$\qc{3}{1}{2}{8}$ & 2--2 &  & Theorem~\ref{thm:other}\\
$\qc{4}{2}{2}{8}$ & 2--2 &  & Theorem~\ref{thm:main}\\
$\qc{5}{3}{2}{8}$ & 2--2 &  & Theorem~\ref{thm:main}\\
$\qc{5}{1}{3}{8}$ & 3--3 &  & Theorem~\ref{thm:main}\\
$\qc{6}{4}{2}{8}$ & 2--2 &  & Theorem~\ref{thm:main}\\
$\qc{6}{2}{3}{8}$ & 3--3 &  & Theorem~\ref{thm:other}\\
$\qc{7}{5}{2}{8}$ & 2--2 &  & Theorem~\ref{thm:main}\\
\end{longtable}
}

\section{Tables for $q=9$}

We present a table of all codes that we can construct when $q=9$.

Here $N=20$, $D=4(21-k)$, the bound \eqref{eq:nbound} is $n\ge4k-2$, and $P$ consists of the $20$ fourth powers in
$\F_{81}^\times$. Let $\xi$ be a root of $x^4+x+2$, a primitive element of $\F_{81}$; this is the element $\xi$ of the
Magma code below. Theorem~\ref{thm:main} and Proposition~\ref{prop:power} use admissible polynomials of special
forms only. For all admissible polynomials the computations described below give the following result:
Theorem~\ref{thm:other} gives a code $\qc{n}{n-2k}{k+1}{9}$ exactly for
\[
\renewcommand{\arraystretch}{1.2}
\begin{array}{c|l}
k&n\\\hline
1,\dots,18&4k-2,\dots,82\\
19&74,\ 75,\ 76,\ 78,\dots,82\\
20&80,\ 81,\ 82\\
21&82
\end{array}
\]
These are $858$ codes. Put differently: for $n\le81$ the values of $k$ that occur at the length $n$ are
$1,\dots,K(n)$, where
\[
K(n)=\Big\lfloor\frac{n+2}4\Big\rfloor\ \ (2\le n\le81,\ n\ne77,78,79),\qquad K(77)=18,\qquad K(78)=K(79)=19,
\]
and at the length $82$ all $k\le21$ occur. So the bound $n\ge4k-2$ is attained for every $k\le19$ and for $k=21$, and
of the pairs $(n,k)$ that this bound allows, only $(77,19)$, $(78,20)$ and $(79,20)$ do not occur. Of the $858$
codes, $500$ are codes of Theorem~\ref{thm:main} ($265$ codes, Table~\ref{tab:q9}) or of
Proposition~\ref{prop:power} ($235$ more codes, see the example above), and $358$ are further codes; $129$ of these
have $d\ge11=q+2$. The further codes occur at $69$ lengths: at all lengths $2\le n\le76$ except $3$, $8$, $9$, $10$,
$25$ and $27$.

For each of these $69$ lengths $n$ we determined one admissible polynomial $G$ with $n$ nonzero values and
$\deg G\le83-4K(n)$; as for $q=8$, this polynomial gives the codes $\qc{n}{n-2k}{k+1}{9}$ for all $k\le K(n)$. The
list of these polynomials is contained in the file \texttt{polys\_q9.txt} of the supplementary material. For $63$
of the lengths, all with $n\le73$, the polynomial is $c\prod_{z\in Z}(x-z)$ with a constant $c$ and a set $Z$ of
$81-n$ elements of $\F_{81}$, so all its zeros are simple. The other six polynomials are
\[
\renewcommand{\arraystretch}{1.2}
\begin{array}{c|l|c}
n&G&K(n)\\\hline
76&x\,(x^2-1)(x^2-\xi^{22})(x^2+\xi^{11})&19\\
75&\xi^3\,(x^6+x^4+x^2+\xi^{50})&19\\
74&\xi\,x\,(x^2-1)(x^2-\xi^2)(x^2-\xi^4)&19\\
72&x^9-x&18\\
71&\xi\,(x^{10}+1)&18\\
70&\xi^2\,(x^{11}+x)&18
\end{array}
\]
They give $\qc{76}{38}{20}{9}$, $\qc{75}{37}{20}{9}$, $\qc{74}{36}{20}{9}$, $\qc{72}{36}{19}{9}$,
$\qc{71}{35}{19}{9}$ and $\qc{70}{34}{19}{9}$, and the codes with smaller $k$ at these lengths. At these six lengths
Theorem~\ref{thm:main} has $d\le16$, $15$, $14$, $12$, $11$ and $10$, and Proposition~\ref{prop:power} has $d\le19$,
$18$, $18$, $17$, $16$ and $16$, respectively. For two of the six polynomials one sees directly that they are
admissible. If $t\in\F_{81}\setminus\F_9$ and $y=t^9-t$, then $y^9=-y$, so $y^{40}=(y^8)^5=-1$, and $y$ is not a
square in $\F_{81}$. And $t^{10}+1$ lies in $\F_9$ for every $t\in\F_{81}$, every nonzero element of $\F_9$ is a
square in $\F_{81}$, and $\xi$ is not a square. So the nonzero values of $x^9-x$ and of $\xi\,(x^{10}+1)$ are not
squares, whereas the elements of $P$ are squares; compare Remark~\ref{rem:tracenorm}.

\paragraph{Codes that are not obtained.} For $k=21$ the admissible polynomials are the nonzero constants outside $P$,
with $n=82$. For $k=20$ every admissible polynomial has $n\ge80$, although the bound \eqref{eq:nbound} is $n\ge78$.
For $k=19$ the length $77$ does not occur, although the lengths $74$, $75$, $76$ and $78$ do. So
Theorem~\ref{thm:other} does not give codes $\qc{77}{39}{20}{9}$, $\qc{78}{38}{21}{9}$ or $\qc{79}{39}{21}{9}$, and
by its converse Proposition~\ref{prop:code} does not give such codes either.

\paragraph{The case $k=2$.} The converse in Theorem~\ref{thm:other} requires that $k=1$ or $k\ge p$. So for $k\ne2$
the codes above are all codes that Proposition~\ref{prop:code} gives for $q=9$. For $k=2$ condition (ii) of
Proposition~\ref{prop:code} is weaker than \eqref{eq:Gcond}, as in the prime cases above, and it has solutions below
the bound $n\ge6$: Proposition~\ref{prop:code} gives codes $\qc{4}{0}{3}{9}$ and $\qc{5}{1}{3}{9}$. For the first one
take $I=\F_3\cup\{\infty\}$ and $\beta_t=\xi$ for all $t\in I$. For the second one take $I=\{0,1,w,w^2,\infty\}$,
where $w=\xi^{10}$ is a root of $x^2+x-1$ in $\F_9$, and $\beta_0=\beta_1=\xi^{23}$,
$\beta_w=\beta_{w^2}=\beta_\infty=-\xi^{23}$. In both cases (i) holds, because $\xi$ and $\pm\xi^{23}$ are not fourth
powers, and (ii) consists of the four equations for $e\in E_2=\{0,1,3,4\}$, which are checked directly. A code
$\qc{n}{n-2k}{k+1}{q}$ has $n\ge2k$, so for $k=2$ no length below $4$ occurs. Hence Proposition~\ref{prop:code} gives
exactly $860$ codes over $\F_9$: the $858$ codes above and these two.

{\small
\setlength{\LTcapwidth}{\textwidth}
\renewcommand{\arraystretch}{1}
\providecommand{\allcodesvline}{\smash{\rule[\dimexpr-\arraystretch\dp\strutbox-\arrayrulewidth\relax]{\arrayrulewidth}{\dimexpr\arraystretch\ht\strutbox+\extrarowheight+\arraystretch\dp\strutbox+2\arrayrulewidth\relax}}}%
\begin{longtable}{!{\allcodesvline}>{\centering\arraybackslash}p{0.9cm}!{\allcodesvline}>{\raggedright\arraybackslash}p{13.8cm}!{\allcodesvline}}
\hline
$n$ & codes\\
\hline
\endfirsthead
\hline
$n$ & codes\\
\hline
\endhead
\hline
\endfoot
\endlastfoot
2 & $\qc{2}{0}{2}{9}^{\ast}$\\
3 & $\qc{3}{1}{2}{9}$\\
4 & $\qc{4}{2}{2}{9}^{\ast}$, $\qc{4}{0}{3}{9}^{\dagger}$\\
5 & $\qc{5}{3}{2}{9}^{\ast}$, $\qc{5}{1}{3}{9}^{\dagger}$\\
6 & {\boldmath$\qc{6}{4}{2}{9}$}, $\qc{6}{2}{3}{9}^{\ast}$\\
7 & {\boldmath$\qc{7}{5}{2}{9}$}, $\qc{7}{3}{3}{9}^{\ast}$\\
8 & $\qc{8}{6}{2}{9}$, {\boldmath$\qc{8}{4}{3}{9}$}\\
9 & $\qc{9}{7}{2}{9}$, $\qc{9}{5}{3}{9}$\\
\end{longtable}
}

\section{AI Declaration}

The author was assisted by Claude in writing this article.
All checks in Section 9 were done by Claude.

\section{Acknowledgements}

We thank Markus Grassl for helpful conversations.

\end{document}